\documentclass[aps,prapplied,reprint,nofootinbib,superscriptaddress,amsmath,amssymb]{revtex4-2}

\usepackage{graphicx}
\usepackage{dcolumn}
\usepackage{bm}
\usepackage{physics}
\usepackage{braket}
\usepackage{xcolor}
\usepackage{nicefrac}
\usepackage{upgreek}
\usepackage{svg}
\usepackage{xr-hyper}
\usepackage[colorlinks=true, linkcolor=blue, citecolor=blue, urlcolor=blue]{hyperref}

\begin{document}


\title{Coherent spin control of an engineered fluorescent protein at room temperature}

\author{Christopher T.-K. Lew}
\altaffiliation{These authors contributed equally to this work.}
\affiliation{
Department of Physics, RMIT University, Melbourne, Australia
}

\author{Erin S. Grant} 
\altaffiliation{These authors contributed equally to this work.}
\affiliation{
Department of Physics, RMIT University, Melbourne, Australia
}

\author{David A. Broadway}
\affiliation{
Department of Physics, RMIT University, Melbourne, Australia
}

\author{Arti Trivedi} 
\affiliation{
Department of Biology, RMIT University, Melbourne, Australia
}

\author{Alexander J. Healey}
\affiliation{
Department of Physics, RMIT University, Melbourne, Australia
}

\author{Anjay Manian}
\affiliation{
School of Science and Molecular Horizons, University of Wollongong, Wollongong, Australia
}
\affiliation{ARC Centre of
Excellence in Quantum Biotechnology, University of Wollongong, Wollongong, Australia
}

\author{Haibo Yu}
\affiliation{
School of Science and Molecular Horizons, University of Wollongong, Wollongong, Australia
}
\affiliation{ARC Centre of
Excellence in Quantum Biotechnology, University of Wollongong, Wollongong, Australia
}

\author{Xiaomeng Zhang} 
\affiliation{School of Physics, University of Melbourne, Parkville, Australia
}

\author{Blake C. Bishop} 
\affiliation{ARC Centre of Excellence in Quantum Biotechnology, University of Melbourne, Parkville, Australia
}
\affiliation{School of Physics, University of Melbourne, Parkville, Australia
}

\author{Cameron Petty} 
\affiliation{ARC Centre of Excellence in Quantum Biotechnology, University of Melbourne, Parkville, Australia
}
\affiliation{School of Physics, University of Melbourne, Parkville, Australia
}

\author{Gabriel Abrahams} 
\affiliation{Department of Engineering Science, University of Oxford, Oxford, UK
}

\author{Harrison Steel} 
\affiliation{Department of Engineering Science, University of Oxford, Oxford, UK
}

\author{Philipp Reineck} 
\affiliation{
Department of Physics, RMIT University, Melbourne, Australia
}

\author{Ravi Shukla} 
\affiliation{
Department of Biology, RMIT University, Melbourne, Australia
}

\author{Elizabeth Hinde} 
\affiliation{ARC Centre of Excellence in Quantum Biotechnology, University of Melbourne, Parkville, Australia
}
\affiliation{School of Physics, University of Melbourne, Parkville, Australia
}
\affiliation{School of Chemistry, University of Melbourne, Parkville, Australia
}

\author{Jean-Philippe Tetienne}
\email{jean-philippe.tetienne@rmit.edu.au}
\affiliation{
Department of Physics, RMIT University, Melbourne, Australia
}

\date{\today}

\begin{abstract}
Engineered fluorescent proteins have recently been shown to host optically addressable electron spins, raising the prospect of embedding quantum sensors at the heart of biological processes. However, coherent control of these spins at room temperature, a key step towards using them as quantum sensors in living cells, has remained elusive. Here, we introduce quantum spin-to-chemical amplification, a technique that maps coherent spin dynamics in protein-hosted radical pairs onto the population of a long-lived chemical intermediate, enabling high-contrast fluorescence readout. We demonstrate the technique in MagLOV2, an engineered fluorescent protein in which a radical pair forms between a bound flavin cofactor and a nearby amino acid residue. At room temperature, we observe Rabi nutations in purified MagLOV2 and in human cells expressing the protein. Using coherent spin spectroscopy, we detect signatures of intramolecular spin-spin interactions in individual cells, providing a magnetic fingerprint of the radical pair’s local molecular structure. Our results open a route to genetically targeted nanoscale magnetic resonance and, more broadly, lay the groundwork for room-temperature quantum science in living cells.
\end{abstract}

\maketitle

Recent demonstrations of optically addressable electron spins in engineered fluorescent proteins have raised the prospect of genetically targeted quantum sensing in living cells \cite{Feder2025,Xiang2025,Abrahams2026,Burd2026,Meng2026}. Because these probes are genetically encoded, they can be expressed directly in cells, targeted to specific biological structures, or even fused to a protein of interest \cite{Feder2025,Meng2026DNA}. While their magnetic field-dependent fluorescence already provides a straightforward readout mechanism for basic imaging and biosensing applications on timescales of seconds  \cite{Abrahams2026,Burd2026,Meng2026,Shan2025,Seki2026,Aghaei2026}, coherent spin control would open up a host of quantum sensing protocols for these proteins, encoding signals in the phase of a spin superposition \cite{Degen2017,Du2024}. In particular, quantum spectroscopy protocols developed for solid-state spin sensors such as nitrogen-vacancy centres in diamond could be adapted to augment proteins with the functionality to magnetically probe local molecular environments and interactions within living cells \cite{Staudacher2013,Shi2015,Lovchinsky2016,Aslam2017}. 

Coherent control of a protein-hosted spin with fluorescence readout has so far only been demonstrated for a localised triplet spin at cryogenic temperatures, removing the sensor from biological conditions \cite{Feder2025}. 
A separate line of work has focused on engineered fluorescent proteins that host photoinduced radical pairs, demonstrating incoherent spin manipulation at room temperature \cite{Xiang2025,Abrahams2026,Burd2026,Meng2026}.
These engineered proteins share the same radical-pair mechanism with naturally occurring systems such as cryptochromes \cite{Evans2013,Ikeya2021,Salvia2026}. As such, combined with coherent spin control, these proteins would be ideal model systems for testing whether and under what conditions spin coherence affects photochemical yields in living cells. 
Indeed, spin-dependent reactivity has long been a focus of spin chemistry \cite{Steiner1989,Timmel2004} and is central to the proposed radical-pair mechanism for animal magnetoreception \cite{schulten1978biomagnetic,Zadeh-Haghighi2022,Hore2016,Xu2021,Chen2026}, a prominent topic in quantum biology with key mechanistic questions still open \cite{Scholes2026,Awad2026}. Beyond sensing and spin chemistry, protein self-assembly could arrange radical pairs in ordered arrays with tunable spin-spin interactions \cite{Meng2026DNA}, providing a new route to designing and studying interacting quantum systems at room temperature.

\begin{figure*}[t]
    \centering
    \includegraphics[width=1\textwidth]{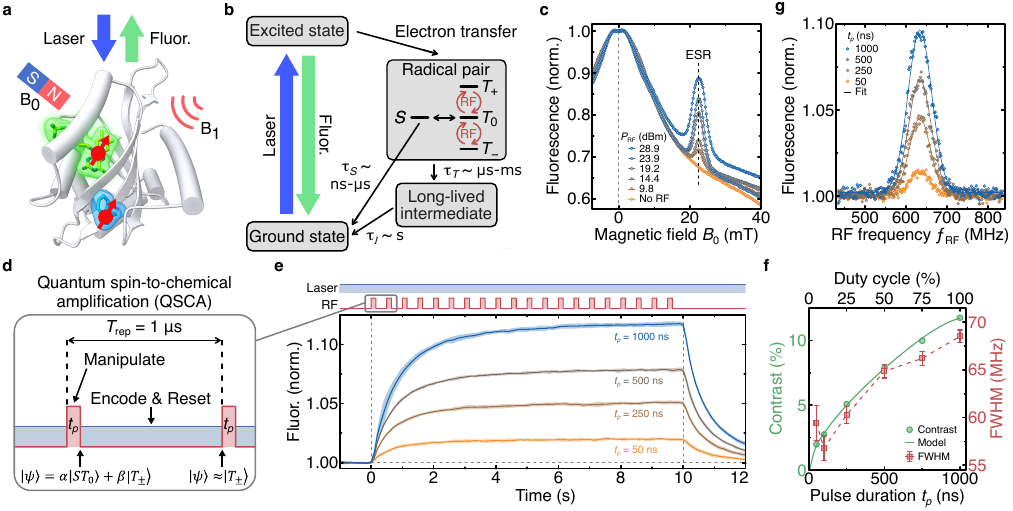}
    \caption{\textbf{Pulsed ODMR of protein-hosted radical pairs via quantum spin-to-chemical amplification.} 
    \textbf{a} Illustration of the photo-induced radical pair in the MagLOV2 protein. The two electron spins reside on the flavin cofactor (green glow) and an amino-acid residue (blue glow), respectively. The protein structure shown is that of AsLOV2 PDB code: 2V1A \cite{Halavaty2007}.
    \textbf{b} Simplified kinetic diagram capturing the key processes. The radical pair is formed by electron transfer in the excited system. In the mixed $S$ and $T_0$ states, the radical pair rapidly decays back to the ground state via back electron transfer on time scales $\tau_S\sim$~ns-\textmu s. In the $T_\pm$ states, the radical pair lives longer before forming a long-lived intermediate (LLI) through proton transfer  ($\tau_T\sim$~\textmu s-ms), which later returns to the ground state via back proton transfer with a lifetime $\tau_I\sim$~s. 
    \textbf{c} Fluorescence of a purified solution of MagLOV2 proteins as a function of the static magnetic field $B_0$, normalised to the $B_0=0$ value. A continuous-wave RF field at frequency $f_{\rm RF}=632$\,MHz is applied, with the different curves corresponding to different RF powers, $P_{\rm RF}$. The ESR condition near $B_0=22.6$\,mT is indicated by the black dashed line.
    \textbf{d} Illustration of the quantum spin-to-chemical amplification (QSCA) technique. The RF pulse manipulates the spin state of the radical pair, which is then encoded into the LLI population and reset before the next pulse. This sequence is repeated millions of times to build up a measurable change in the LLI population, which is readout via the fluorescence.  
    \textbf{e} Averaged fluorescence traces (normalised to the no-RF reference) measured under continuous laser illumination, constant magnetic field $B_0=22.7$\,mT and fixed RF frequency $f_{\rm RF}=636$\,MHz. A train of $N=10^7$ RF pulses is applied at time $t=0$ for 10\,s (i.e., repetition period $T_r=1\,$\textmu s), as shown in the sequence diagram above the plot. The different curves correspond to different pulse durations, $t_p$. The RF power is set to $P_{\rm RF}=20.4$\,dBm, matching approximately to the middle power used in c. Shaded area represents one standard deviation across 20 cycles for each pulse duration.
    \textbf{f} Green markers: RF-induced fluorescence contrast determined from the traces in e, as a function of $t_p$ (bottom axis) and duty cycle (top axis). The solid line is the prediction from a 5-level kinetic model based on b (see SI Sec. \ref{sec:pulsed_sims} for model details and parameters). Red markers: FWHM extracted from the Gaussian fits to the pulsed ODMR spectra shown in g, with error bars indicating $\pm$ one standard error from the fits.
    \textbf{g} Pulsed ODMR spectra using QSCA and obtained by scanning the RF frequency $f_{\rm RF}$ under a fixed $B_0=22.7$\,mT for various pulse durations $t_p$. QSCA parameters: $T_{\rm rep}=1\,$\textmu s, $N=5\times10^6$, $T_{\rm tot}=NT_{\rm rep}=5\,$s. The fluorescence is normalised to a no-RF reference. Solid lines are Gaussian fits. 
    } 
    \label{F1}
\end{figure*}

However, optical readout of coherently controlled spins in protein-hosted radical pairs has remained an outstanding challenge. A central difficulty is the mismatch in timescales: spin manipulation takes place on the nanosecond scale, whereas the fluorescence changes that report on the radical-pair spin dynamics can develop over seconds \cite{Kattnig2016,Xiang2025,Abrahams2026}. Here we bridge these timescales with quantum spin-to-chemical amplification (QSCA), using carefully timed pulses to repeatedly convert the outcome of spin manipulation into small changes in the population of a long-lived chemical intermediate, which accumulate into a measurable fluorescence contrast. We demonstrate QSCA in MagLOV2, a flavin-binding fluorescent protein engineered for magnetic sensitivity \cite{Abrahams2026}. At room temperature, we observe Rabi nutations and perform coherent spin spectroscopy in purified MagLOV2 and in human cells expressing the protein, resolving signatures of intramolecular spin-spin interactions at the single-cell level.

The key functional elements for these experiments are depicted in Fig. \ref{F1}a, and a simplified kinetic diagram of the system is shown in Fig. \ref{F1}b. A blue laser illuminates the MagLOV2 protein, exciting the bound flavin mononucleotide (FMN) cofactor (green glow in Fig. \ref{F1}a), and the resulting green fluorescence is detected. Occasionally, the excited FMN accepts an electron from a nearby amino-acid residue (blue glow), forming a radical pair \cite{Abrahams2026}. Static and resonant radiofrequency (RF) magnetic fields (denoted as $B_0$ and $B_1$ respectively) are used to control the spin state of the radical pair. The singlet-containing states in the $S$-$T_0$ manifold (mixed due to local hyperfine fluctuations) rapidly decay to the fluorescent ground state via back electron transfer ($\tau_S\sim$~ns-\textmu s). Meanwhile, under a sufficiently large $B_0$ field, the $T_\pm$ states do not couple to the $S$-$T_0$ manifold and instead decay over a timescale $\tau_T\sim$~\textmu s-ms to form a long-lived intermediate (LLI). 

\begin{figure*}[t]
    \centering
    \includegraphics[width=1\textwidth]{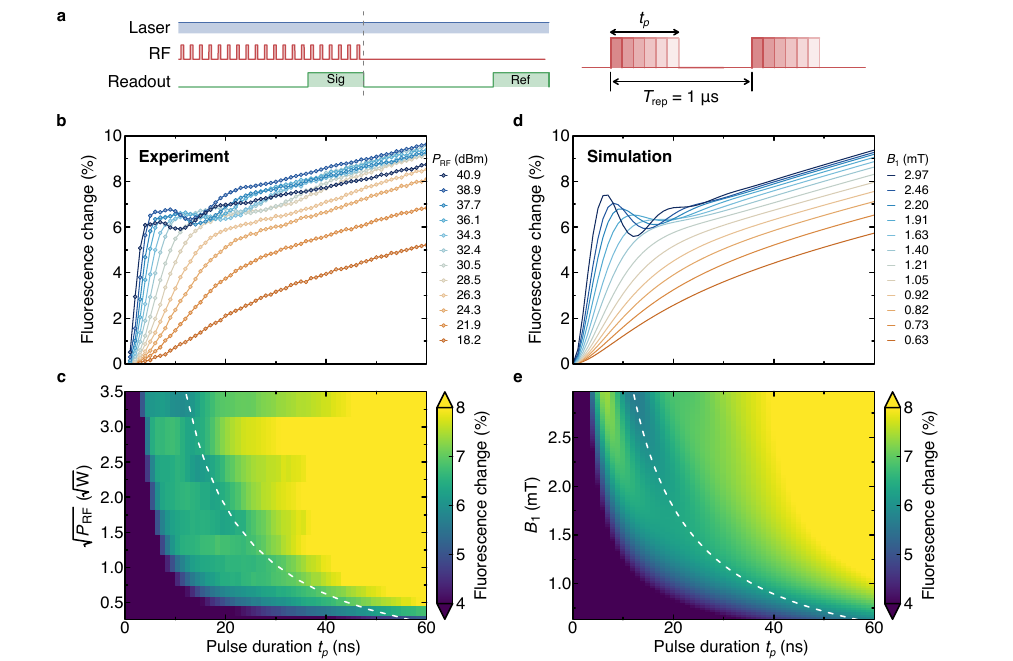}
    \caption{\textbf{Fluorescence-detected coherent control of protein-hosted radical pairs.} 
    \textbf{a} Sequence diagram of the QSCA technique for Rabi measurements. A train of $N=5\times10^6$ RF pulses of variable duration $t_p$ is applied for $T_{\rm tot}=NT_{\rm rep}=5\,$s (repetition period $T_{\rm rep}=1\,$\textmu s). The fluorescence is averaged over the last 1.5\,s of the pulse train.
    \textbf{b} Fluorescence as a function of $t_p$, for different RF peak powers $P_{\rm RF}$. The fluorescence is normalised to a no-RF reference to give a relative fluorescence change.
    \textbf{c} Heat map display of the same data in b, as a function of $t_p$ and $\sqrt{P_{\rm RF}}$. The measurements in b,c are performed on a purified solution of MagLOV2 proteins at room temperature.
    \textbf{d, e} Corresponding simulations using a 5-level kinetic model based on Fig. \ref{F1}b, with the spin-RF interaction treated quantum mechanically (see details in SI Sec. \ref{sec:pulsed_sims}). The white dashed line in c,e is the inverse law $t_{2\pi}=(\gamma_eB_1)^{-1}$ corresponding to a $2\pi$ spin rotation. The shortest Rabi period observed in experiment ($t_{2\pi}\approx12$\,ns at the highest RF power) is used to calibrate the $B_1$ field (defined as the amplitude of the resonant rotating component) for the simulations via $t_{2\pi}=(\gamma_eB_1)^{-1}$.} 
    \label{F2}
\end{figure*}

We first perform experiments on a purified solution of MagLOV2 proteins, using a custom-built widefield fluorescence microscope (see SI Sec. \ref{sec:setup}). In the absence of RF driving, the fluorescence decreases with increasing $B_0$ as the $T_\pm$ states become further decoupled from the $S$-$T_0$ manifold (Fig. \ref{F1}c), with a relative fluorescence change of $\Delta F/F_0\approx-40\%$ at $B_0=40$\,mT compared to $B_0=0$. This fluorescence drop is associated with an increased population of the $T_\pm$ states and of the LLI. When an RF field is applied (here at frequency $f_{\rm RF}=632$\,MHz), the fluorescence is partly recovered near the electron spin resonance (ESR) condition, $B_0=f_{\rm RF}/\gamma_e\approx22.6$\,mT, where $\gamma_e\approx28$\,MHz/mT is the electron gyromagnetic ratio, with the contrast increasing with RF power. The RF field acts to couple the $T_\pm$ states to the $S$-$T_0$ manifold, allowing the $T_\pm$ populations to return to the ground state directly rather than entering the LLI, leading to a slow fluorescence recovery while the LLI gets depleted (on a time scale governed by the LLI lifetime, $\tau_I\sim$~s). 

\begin{figure*}[t]
    \centering
    \includegraphics[width=2\columnwidth]{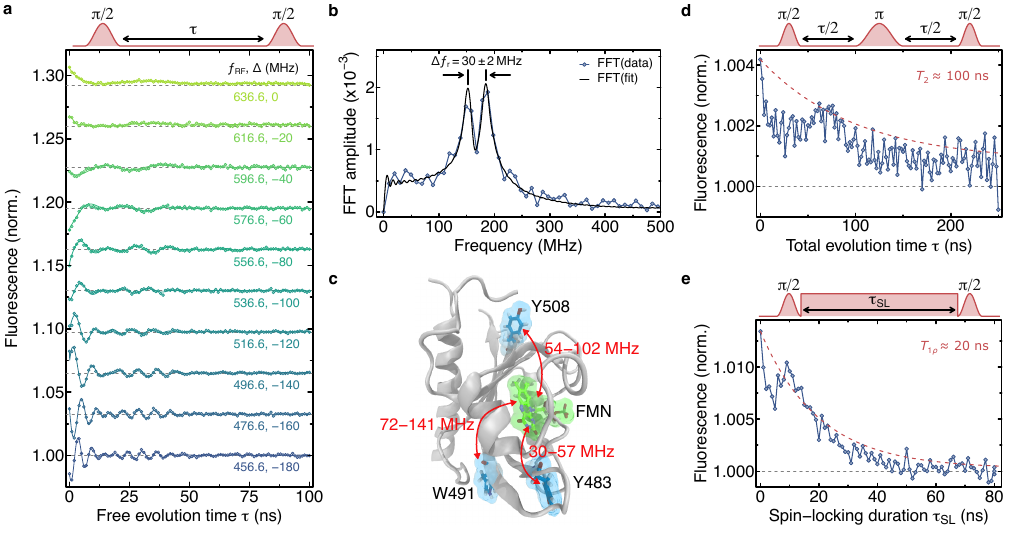}
    \caption{\textbf{Coherent spin spectroscopy with a protein-based quantum sensor.} 
    \textbf{a} Free-induction decay (Ramsey) traces for different RF driving frequencies $f_{\rm RF}$, with the corresponding detuning, $\Delta$, from the central ESR resonance ($f_r\approx636$\,MHz) also indicated. The RF pulse sequence consists of two $\pi/2$ pulses separated by a variable free evolution time $\tau$ (see schematic above the graph). The solid lines are a joint fit using two shared resonance frequencies $f_{r,1}$ and $f_{r,2}$, see text for details.
    \textbf{b} Fast Fourier transform (FFT) of the $f_{\rm RF}=456.6$\,MHz ($\Delta=-180$ MHz) trace in a, including the FFT of the joint fit (solid line).
    \textbf{c} Illustration of the amino-acid residue candidates proposed to be involved in the radical pair and their calculated $6|J|$ superexchange ranges, indicating tyrosine Y483 appears closest matched to the experimentally measured splitting in b.
    \textbf{d} Hahn echo trace consisting of two $\pi/2$ pulses separated by two variable free evolution intervals $\tau/2$ with a $\pi$ pulse inserted halfway (see schematic above the graph). The dashed line is a guide to the eye, suggesting an envelope decay time of $T_2\approx100$\,ns.
    \textbf{e} Spin locking trace consisting of two $\pi/2$ pulses separated by a spin-lock pulse of variable duration $\tau_{\mathrm{SL}}$ (see schematic above the graph). The spin-lock pulse is phase shifted by $90^\circ$ relative to the $\pi/2$ pulses, and has approximately the same $B_1$ strength as the $\pi/2$ pulses, $\gamma_eB_1\approx71$\,MHz. The dashed line is a guide to the eye, suggesting an envelope decay time of $T_{1\rho}\approx20$\,ns.
    All measurements are performed on a purified solution of MagLOV2 proteins at room temperature, using QSCA ($T_{\rm rep}=1\,$\textmu s, $N=5\times10^6$, $T_{\rm tot}=NT_{\rm rep}=5\,$s). The fluorescence is normalised to a reference phase-cycled measurement (see SI Sec.~\ref{sec:pulsedmeas} for details and raw traces).} 
    \label{F3}
\end{figure*}

The optically detected magnetic resonance (ODMR) feature in Fig. \ref{F1}c has a full width at half maximum (FWHM) linewidth of approximately $\Delta B_0\approx2.3$\,mT at the lowest RF power, or in terms of frequency, $\Delta f=\gamma_e\Delta B_0\approx65$\,MHz (see full dataset and analysis in the SI Sec. \ref{sec:CW ODMR}). This 65\,MHz linewidth is primarily due to the fine and hyperfine structures of the radical pair, but may also include contributions from the finite spin dephasing time and the finite lifetime of the $S$-$T_0$ manifold, $\tau_S$. The corresponding characteristic time, $1/\Delta f\approx15$\,ns, thus indicates that manipulation of the radical pair spin state on the nanosecond time scale is necessary in order to achieve coherent control. To enable fluorescence-based measurements of such fast spin dynamics, we develop the QSCA technique depicted in Fig. \ref{F1}d. The MagLOV2 protein is continuously illuminated while a train of RF pulses is applied. Each RF pulse prepares the radical pair in a spin state $|\psi\rangle=\alpha|ST_0\rangle+\beta|T_\pm\rangle$, where $|ST_0\rangle$ refers to the $S$-$T_0$ manifold and $\alpha$ and $\beta$ are the complex amplitudes. Following the RF pulse, the $|ST_0\rangle$ population rapidly decays to the ground state, resetting the radical pair to $|\psi\rangle\approx|T_\pm\rangle$ while encoding the probability difference, $|\alpha|^2-|\beta|^2$, into a change in fluorescence and LLI population. Although a single cycle does not typically produce a measurable fluorescence change (see simulations in SI Sec. \ref{sec:pulsed_sims}), repeating the manipulate-reset sequence millions of times over seconds while the LLI population settles allows us to build up a measurable fluorescence change, akin to an amplification effect.

Guided by simulations with an experimentally validated five-level photokinetic model (see SI Sec. \ref{SI:modelling} and \ref{sec:pulsed_sims}), we chose a pulse repetition period of \(T_{\rm rep}=1\,\mu\mathrm{s}\), long enough to allow the singlet population to decay between pulses while maintaining a high repetition rate. We test the QSCA technique by measuring the fluorescence while applying a train of $N=10^7$ RF pulses over $T_{\rm tot}=NT_{\rm rep}=10\,$s, with the pulse duration varied from $t_p=T_{\rm rep}=1\,$\textmu s (i.e., continuous-wave, CW) to $t_p=50$\,ns (5\% duty cycle), see Fig. \ref{F1}e. In all cases, the fluorescence takes several seconds to reach a steady state, consistent with the LLI lifetime. The fluorescence contrast, $\Delta F/F_0$, here defined as the fluorescence change at the end of the $T_{\rm tot}=10\,$s pulse train relative to the no-RF fluorescence, decreases from 12\% in CW to 2\% with $t_p=50$\,ns (Fig. \ref{F1}f). This is in good agreement with our kinetic model (green solid line, see SI Sec.~\ref{sec:pulsed_sims} for details). Using this technique, we can record pulsed ODMR spectra, scanning the RF frequency $f_{\rm RF}$ at a fixed $B_0=22.7$\,mT (Fig. \ref{F1}g). The FWHM of the ESR peak is reduced down to $\Delta f\approx 57$\,MHz with the shortest pulse duration of $t_p=50$\,ns (Fig. \ref{F1}f, see full dataset and analysis in SI Sec. \ref{sec:pulsedODMR}). 

To demonstrate that the technique is compatible with coherent spin manipulation, we now perform a Rabi nutation experiment by varying the pulse duration $t_p$ ($T_{\rm rep}$ remains fixed, see sequence diagram in Fig. \ref{F2}a) using high RF power capable of driving spin rotations on the nanosecond time scale. The results for a purified solution of MagLOV2 proteins at room temperature are shown in Fig. \ref{F2}b and \ref{F2}c, for a set of peak RF power, $P_{\rm RF}$. As $P_{\rm RF}$ is increased, an oscillatory behaviour emerges within the first 30\,ns, with an oscillation period that follows the expected power dependence, $t_{2\pi}=(\gamma_eB_1)^{-1}\propto P_{\rm RF}^{-1/2}$ (dashed white line in Fig. \ref{F2}c). Simulations using the 5-level photokinetic model and treating the RF-spin interaction quantum mechanically (see SI Sec.~\ref{sec:pulsed_sims} for details) show good agreement with the experiment (Fig. \ref{F2}d and \ref{F2}e). 
 
\begin{figure*}[t]
    \centering
    \includegraphics[width=1\textwidth]{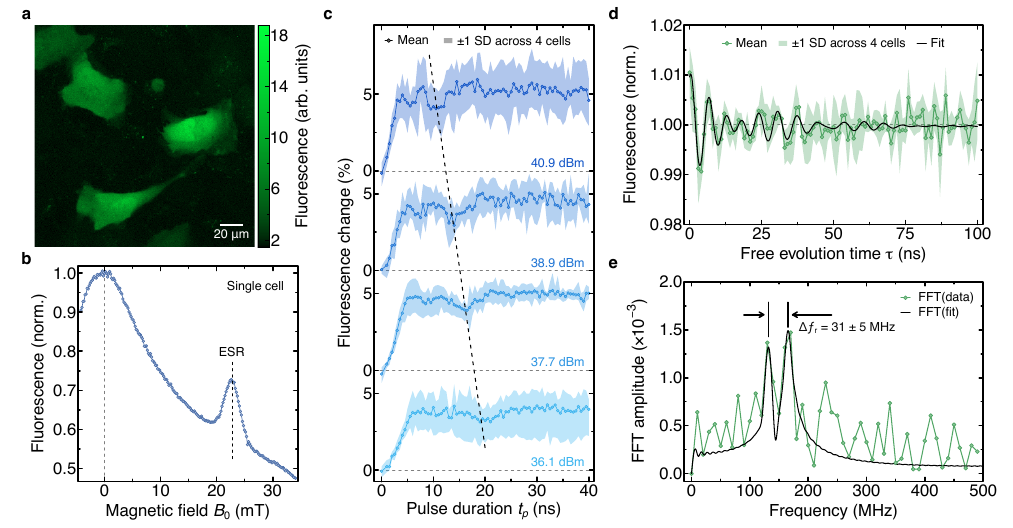}
    \caption{\textbf{Coherent spin control and spectroscopy in human cells.} 
    \textbf{a} Example fluorescence image of U2OS cells expressing MagLOV2. 
    \textbf{b} Fluorescence versus static magnetic field $B_0$ under CW RF excitation with frequency $f_{\rm RF}=636$\,MHz and power $P_{\rm RF}=18.4$\,dBm, collected from a single U2OS cell. The ESR resonance condition near $B_0=22.7$\,mT is indicated by the black dashed line.
    \textbf{c} Rabi measurements versus pulse duration $t_p$, at different RF powers. The parameters of the QSCA protocol are: pulse repetition period $T_{\rm rep}=1\,$\textmu s, $N=2\times10^6$ RF pulses per step, total time per step $T_{\rm tot}=NT_{\rm rep}=2\,$s, fluorescence averaged over the last 0.6\,s of each step. The solid lines and symbols represent the average across four different cells for each power, while the shaded regions represent $\pm$ one standard deviation across those four cells. The fluorescence is normalised by a no-RF reference at each $t_p$ step, and the averaging is performed on the normalised traces so each cell contributes equally regardless of its brightness. The black dashed line is a guide to the eye, roughly corresponding to a $2\pi$ spin rotation. 
    \textbf{d} Ramsey trace (mean $\pm$ standard deviation across four cells) recorded with an RF driving frequency $f_{\rm RF}=476$\,MHz ($\Delta=-160$ MHz) and power $P_{\rm RF}=38.9$\,dBm. The black solid line is a two-frequency fit. 
    \textbf{e} FFT of the data and fit in d. 
    All measurements were performed on U2OS cells at room temperature.} 
    \label{F4}
\end{figure*}

The observation of Rabi nutations implies that we are able to prepare a coherent superposition of spin states within the radical pair, a necessary ingredient for performing coherent spin spectroscopy. As an illustration, we next perform Ramsey interferometry by applying two $\pi/2$ RF pulses separated by a variable free evolution time, $\tau$ (Fig. \ref{F3}a). The first $\pi/2$ pulse prepares the radical pair in a superposition of $|T_\pm\rangle$ and $|ST_0\rangle$, and the second $\pi/2$ pulse converts the quantum phase accumulated between the two states into a population difference, which can then be read out optically \cite{Degen2017}. By increasing the detuning between the driving RF frequency, $f_{\rm RF}$, and the central ESR resonance $f_r$, we observe Ramsey fringes oscillating at roughly $f_{\rm RF}-f_r$, see Fig. \ref{F3}a. Noticing the presence of a beat frequency, we then jointly fit all the Ramsey traces with a sum of two oscillations at frequencies $f_{\rm RF}-f_{r,1}$ and $f_{\rm RF}-f_{r,2}$ (see details in SI Sec. \ref{sec:Ramsey}). The difference between the two resonant frequencies is found to be $\Delta f_r=30\pm2$\,MHz and corresponds to a splitting in the ESR spectrum, which can be directly visualised by taking the fast Fourier transform (FFT) of a Ramsey trace (Fig. \ref{F3}b). We attribute this splitting to the exchange coupling between the two electron spins of the radical pair, $|J|\approx h\Delta f_r/6=21\pm2$\,neV ($h$ is Planck's constant, see simulations and analysis in SI Sec. \ref{sec:pulsed_sims}). 
Combining phenomenological exchange modelling \cite{Gravell2025,Antill2026} with first-principles superexchange calculations \cite{Anderson1959,Lambert2024,Valeev2006,Neese2025} averaged over a molecular-dynamics ensemble of MagLOV2, we identify the most likely protein donor candidate as tyrosine Y483 (Fig. \ref{F3}c). The calculated exchange splitting of $\Delta f_r=30-57$\,MHz, mediated by the intervening protein medium, matches best to the measured splitting, with Y508 and tryptophan W491 appearing less compatible (see analysis in SI Sec. \ref{sec:residue}).

The overall $1/e$ decay time in the Ramsey traces is $T_2^*\approx10$\,ns (median across all detunings), characterising the effective ensemble spin dephasing. To test whether this coherence time can be extended through refocusing of quasistatic detunings (e.g. due to hyperfine fluctuations), we perform a Hahn echo measurement, where a $\pi$ spin rotation is applied between two free evolution intervals of variable duration, $\tau/2$ (Fig. \ref{F3}d). The envelope decays over a characteristic time of $T_2\approx100$\,ns, which corresponds to the effective spin phase-memory time and is here 10$\times$ longer than $T_2^*$. The Hahn echo trace also features a modulation with a revival centred at $\tau\approx70$\,ns. This agrees with the revival expected at $\tau\approx2/\Delta f_r=67\pm5$\,ns due to the effect of exchange coupling observed in the Ramsey measurement \cite{Tan1994,Zwanenburg1995}. Another pulse sequence providing some level of decoupling to fluctuations is the spin locking pulse sequence, where a $90^{\circ}$ phase-offset continuous spin-locking RF drive (Fig. \ref{F3}e) is introduced in the free evolution interval in the Ramsey sequence. Protection against environmental noise at frequencies not equal to the Rabi driving frequency set by the amplitude of the spin-locking pulse is provided in this dressed state basis. An initial single oscillation at approximately the Rabi frequency of the spin-lock pulse, which may be due to frequency detuning or dephasing during intervals between adjacent pulses \cite{Bodey2019,Yan2013}, on top of an exponential decay is observed. The effective spin-lock decay time is found to be $T_{1\rho}\approx20$\,ns (see discussion in SI Sec. \ref{sec:SL}). Taken together, these experiments demonstrate the feasibility of performing coherent spin spectroscopy using fluorescence readout of a protein-hosted radical pair at room temperature. While the results here reveal spin-spin interactions internal to the protein complex (including the bound FMN cofactor), ultimately it may be possible to coherently detect magnetic signals arising from external molecules, which we will quantify in the conclusion. 

To showcase the biological relevance of the above capabilities, we perform coherent spin measurements on human U2OS cells expressing MagLOV2 proteins at room temperature. A typical fluorescence image of individual cells is shown in Fig. \ref{F4}a. Increasing the static magnetic field $B_0$ under an applied RF frequency $f_{\rm RF}=636$\,MHz reveals a similar magnetic field effect to the purified proteins, with a clearly resolved ESR feature (Fig. \ref{F4}b). Using QSCA, we then perform a series of Rabi measurements at different RF powers, with four individual U2OS cells measured at each power (Fig. \ref{F4}c, see full dataset in SI Sec. \ref{sec:cells}). A power-dependent oscillatory structure is observed, demonstrating coherent control in single cells at room temperature. We note that the Rabi traces have a different overall envelope to the purified solution case (Fig. \ref{F2}b), and also appear to exhibit a more complex oscillatory structure at high RF power. The latter is in part due to the fact we are driving a spin pair rather than a single electron spin (see supporting simulations in SI Sec. \ref{sec:fullRabi}). Defining an effective $\pi/2$ pulse from the Rabi data, we then perform Ramsey interferometry. Using a driving frequency $f_{\rm RF}=476$\,MHz (about $-160$\,MHz detuned from the central resonance $f_r\approx636$\,MHz), Ramsey fringes with a beat frequency are clearly resolved (Fig. \ref{F4}d). A two-frequency fit indicates a splitting $\Delta f_r=31\pm5$\,MHz (mean $\pm$ standard deviation across four cells), which can be visualised directly in the FFT of the Ramsey trace (Fig. \ref{F4}e). This splitting, attributed again to the exchange coupling between the two electron spins of the radical pair, is consistent with the purified solution (Fig.~\ref{F3}b), suggesting the molecular structure of the radical pair is unchanged between the two environments. 

In summary, we have developed quantum spin-to-chemical amplification (QSCA) to optically read out coherent spin dynamics in protein-hosted radical pairs. Using MagLOV2, we demonstrated coherent control and spectroscopy at room temperature, including in living human cells expressing the protein. Combining these techniques with genetic targeting could enable intracellular nanoscale magnetic resonance, where a spin probe can be positioned near a specific protein or within a cellular compartment to examine local molecular structure, interactions and dynamics \cite{Staudacher2013,Shi2015,Lovchinsky2016,Aslam2017}. 
For example, a favourable fusion geometry could place a MagLOV2 spin within $r=2$\,nm of a radical on a target protein. This corresponds to an electron-electron dipolar coupling strength of approximately 6.5 MHz, comparable to our measured Ramsey linewidths, motivating experiments to detect such radicals.
Extending spin coherence into the microsecond regime, as observed by conventional ESR in some deuterated protein-hosted radical pair systems \cite{Bock1988,Gierer1991,Bittl1994}, could make it possible to detect small numbers of nuclear spins on a fused protein and ultimately to resolve proton-transfer events or conformational changes through their effects on the local nuclear-spin signal.

Beyond sensing, coherent control and optical readout could make self-assembled arrays of radical-pair proteins a new testbed for quantum science. Protein design could tune dipolar interactions by controlling the spacing and orientation of the radical pairs \cite{Meng2026DNA}, which could be further optimised via directed evolution \cite{Abrahams2026}, possibly  even directly in living cells \cite{Schonherr2024}. 
In the parent AsLOV2 crystal structure, FMN sites are separated by at most \(3.57\,\mathrm{nm}\) \cite{Halavaty2007}, which would result in a dipolar coupling around \(1.1\,\mathrm{MHz}\) if MagLOV2 retains this packing. This coupling would be significant enough to see appreciable phase accumulation over the current measured coherence time of \(T_2\approx 100\,\mathrm{ns}\). Combining these tunable interactions with optical readout in protein crystals \cite{Dejean2020} could enable the construction of a room-temperature quantum simulator \cite{Chicco2024}.

Coherent spin control also offers a way to test how radical-pair spin coherence affects biological processes \cite{Scholes2026,Awad2026}. Coherent spin dynamics can alter photochemical reaction yields \cite{Maeda2012}, and LOV2-based switches can translate photochemistry into changes in protein activity in living cells \cite{Wu2009,Salvia2026}. Combining these capabilities could allow electron- or proton-transfer pathways to be steered through coherent spin control and the effects on protein conformation or activity to be measured. Varying radical-pair coherence in a living cell and tracking the response from the molecular reaction to the cellular phenotype would provide a direct test of this possibility, with optical readout providing high spatial resolution potentially down to the single protein limit \cite{Losi2013}. A more speculative direction would be to introduce such systems into lab-grown neuronal networks \cite{Cai2023} and ask whether coherently controlled molecular reactions can influence signalling or information processing across the network.

As a final note, QSCA should be applicable to other radical-pair systems sharing a similar flavin-protein photophysics hinging on a long-lived photochemical intermediate, such as mScarlet3 \cite{Xiang2025,Burd2026}, other LOV-family proteins \cite{Meng2026,Salvia2026}, and naturally occurring cryptochromes \cite{Evans2013,Maeda2012,Kattnig2016}. Applying QSCA across these systems would allow the protein host to be chosen or engineered for the requirements of each application.

\begingroup
\renewcommand{\addcontentsline}[3]{}
\begin{acknowledgments}
This work was supported by the Australian Research Council through grants DP250100973, DP260101975, and CE230100021. Part of this work was supported with computational resources provided by the Australian Government through the National Computational Infrastructure National Facility and by resources provided by the Pawsey Supercomputing Research Centre, with funding from the Australian Government and the Government of Western Australia. The authors thank L. Turner for lending of the RF power meter and D. Tibben for assistance with the initial sample preparation. 
\end{acknowledgments}
\endgroup

\begingroup
\renewcommand{\addcontentsline}[3]{}
\section*{Data availability}
The data supporting the findings of this study are available within the paper and its supplementary information files. 
\endgroup

\begingroup
\renewcommand{\addcontentsline}[3]{}
\section*{Author contributions}
C.T.-K.L. and E.S.G. performed the experiments and data analysis, with assistance and inputs from D.A.B., A.J.H. and J.-P.T.
A.T., X.Z., B.B., and C.P. prepared the samples with assistance and inputs from R.S., E.H., G.A. and H.S..
J.-P.T. performed the photokinetic simulations.
A.M. and H.Y. performed the first-principle simulations.
J.-P.T., P.R., R.S. and E.H. conceived and supervised the research.
J.-P.T., C.T.-K.L, and E.S.G. wrote the manuscript, with inputs from all authors.
\endgroup

\begingroup
\renewcommand{\addcontentsline}[3]{}
\section*{Competing Interests Statement}
The authors declare no competing interests.
\endgroup

\begingroup
\renewcommand{\addcontentsline}[3]{}
\renewcommand{\bibsection}{\section*{References}} 

\endgroup

\clearpage
\onecolumngrid

\begin{center}
\textbf{\large Supporting Information}
\end{center}

\setcounter{equation}{0}
\setcounter{section}{0}
\setcounter{figure}{0}
\setcounter{table}{0}
\makeatletter
\renewcommand{\theequation}{S\arabic{equation}}
\renewcommand{\thefigure}{S\arabic{figure}}
\renewcommand{\thetable}{S\arabic{table}}

\tableofcontents

\section{Sample preparation} 
\subsection{Purified protein}
Purified protein solutions were prepared in two different laboratories to compare reproducibility according to slightly different protocols as detailed below. 

\textbf{Protocol 1:}
MagLOV2 was expressed in \textit{Escherichia coli} BL21 cells transformed with plasmid pga-01-47 \cite{Abrahams2026}. Briefly, cells were cultured overnight in 5 mL of lysogeny broth (LB) medium supplemented with ampicillin at $37^\circ\text{C}$ with shaking at 220~rpm. Cells were harvested by centrifugation at 4,000 $\times$ g for 10~min at room temperature and resuspended in 1.4~mL of lysis buffer (20~mM Tris-HCl, pH~8.0, 250~mM KCl, 10$\%$ glycerol, 10~mM imidazole, 1$
\times$ BugBuster and protease inhibitor). Following incubation for 30~min at room temperature, the lysate was centrifuged at 16,000 $\times$ g for 15~min at $4^\circ\text{C}$. The supernatant was incubated with PBS-equilibrated HisPur Ni-NTA agarose resin for 30~min with rotation. The resin was washed twice with wash buffer (20~mM Tris-HCl, pH~8.0, 250~mM KCl, 10$\%$ glycerol and 20~mM imidazole), and bound protein was eluted using elution buffer containing 20~mM Tris-HCl (pH~8.0), 250~mM KCl, 10$\%$ glycerol, protease inhibitor and 250~mM imidazole. Protein concentration was determined by measuring absorbance at 280~nm using a spectrophotometer.

\textbf{Protocol 2:}
MagLOV2 was expressed from the plasmid pga-01-47 \cite{Abrahams2026} in chemically competent \textit{E. coli} T7 Express cells (New England Biolabs, C2566), transformed by heat shock ($42^\circ\text{C}$ for 45~s), and selected on LB agar containing 100 \textmu g ml$^{-1}$ carbenicillin at $37^\circ\text{C}$. A single colony was grown in 5~ml LB containing 100 \textmu g ml$^{-1}$ carbenicillin, overnight ($37^\circ\text{C}$, 250~rpm) and was diluted 1:100 in Terrific Broth (TB; MP Biomedicals, 3046052) containing 100~\textmu g ml$^{-1}$ carbenicillin ($30^\circ\text{C}$, 250~rpm) until it reached an OD600 of 0.6. Cultures were transferred to $20^\circ\text{C}$, and induced with 0.1~mM isopropyl $\beta$-D-1-thiogalactopyranoside (IPTG) and grown for 12–15~h with shaking; cool, extended expression is commonly used for LOV-domain proteins \cite{Yee2015}. Cells were harvested by centrifugation at 4,000~g for 10~min at room temperature.
Cell pellets from 100~ml of culture were lysed in 1.4~ml of NEBExpress \textit{E. coli} Lysis Reagent (New England Biolabs, P8116S) and 1$\times$ BugBuster (Millipore, 71456) for 30~min on ice, and the lysate was cleared at 16,000~g for 15~min at $4^\circ\text{C}$. Protein was purified on His SpinTrap Co Column following the manufacturer's protocol. The column was equilibrated and loaded with binding buffer (20~mM sodium phosphate, 0.5~M NaCl, 20~mM imidazole, pH 7.4), and bound protein was eluted with elution buffer (20~mM sodium phosphate, 0.5~M NaCl, 500~mM imidazole, pH 7.4), prepared from the kit's stock solutions. Protein concentration was determined as described previously \cite{Abrahams2026}. Purified protein was heated at $95^\circ\text{C}$ for 5~min to release FMN, and FMN concentration was calculated from the absorbance at 450~nm using $\epsilon$ = 12,200~M$^{-1}$ cm$^{-1}$, assuming one FMN per protein.

\begin{figure}[h]
    \centering
    \includegraphics[width=1\textwidth]{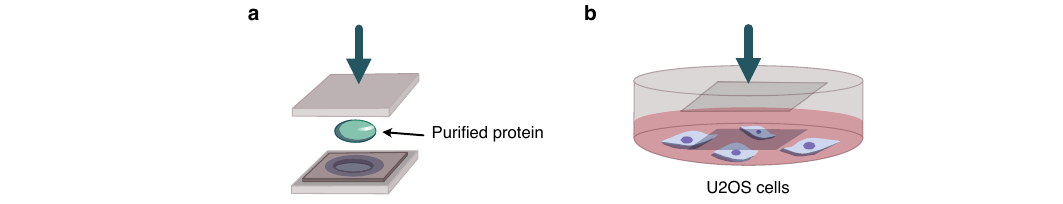}
    \caption{\textbf{Sample configurations.} (a) Purified protein and bacterial cells were measuring by sandwiching between two type-O coverslips. (b) U2OS cells were measured in a glass bottom dish with a type-O coverslip dropped onto the small volume of culturing medium to provide a viewing window. The arrow indicates the side of the optical imaging.} 
    \label{SI_figs/SampleConfig}
\end{figure}

\textbf{Fluorescence Measurements:}
For fluorescence measurements, 5~\textmu L of purified protein solution was sandwiched between two O-type coverslips held together with a slide spacer (SecureSeal, 9~mm diameter, 0.12 mm depth, from Grace Biolabs), see Fig. \ref{SI_figs/SampleConfig}a. Samples were either used at the concentration they were provided at or diluted by 50$\%$ in PBS buffer. No substantial difference in spin or optical properties was observed between these two conditions. 

\subsection{Protocol Comparison}
\begin{figure}[h]
    \centering
    \includegraphics[width=\linewidth]{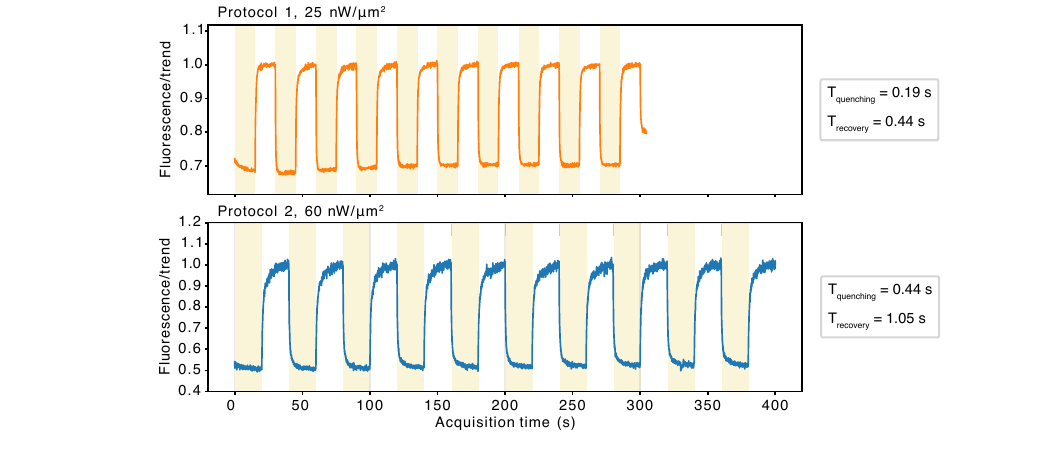}
    \caption{\textbf{MFE traces versus protein preparation protocol.} The top (bottom) graph corresponds to protein solution prepared with Protocol 1 (Protocol 2). The fluorescence traces are divided by the background trend using the procedure described in Fig. \ref{SI_figs/03_ranked_intensity_fluorescence_and_PL_trend}. The characteristic $1/e$ time for the fluorescence quenching and recovery is indicated on the right. In both samples, the quenching time (when $B_0$ is turned on) is consistently shorter than the recovery time (when $B_0$ is turned off), which is expected and discussed in detail in Sec. \ref{SI:modelling}. }
    \label{SI_figs/PurifiedComparison_MFE}
\end{figure}

We compared samples produced via these two purification protocols to assess whether there were any variations in MagLOV2 behaviour. Fig. \ref{SI_figs/PurifiedComparison_MFE} shows magnetic field effect (MFE) traces (normalised to $B_0=0$\,mT) taken from protein purified via either Protocol 1 or 2 described above. The traces show the fluorescence intensity under continuous illumination while a magnetic field $B_0=40$\,mT is turned on and off every 10 or 20\,s. These MFE traces were acquired under a laser intensity at the onset of MFE saturation (analysed and discussed in detail in Sec. \ref{SI:modelling}) for both samples. We find that there is a difference in the maximum MFE contrast observed for these samples, with $\Delta F/F_0\approx-50\%$ with Protocol 2 versus $\Delta F/F_0\approx-30\%$ with Protocol 1 in this example. However, we also found that inter-sample variation was prevalent for protein samples acquired via the same purification method on different days. In addition to differences in maximum MFE contrast, we also see in Fig. \ref{SI_figs/PurifiedComparison_MFE} a difference between the characteristic timescales of the two samples, with the MFE response being slower by a factor $\sim2$ for Protocol 2 compared to Protocol 1 despite the higher laser intensity used. Sridharan et al observed that protein concentration and solvent composition affect the MFE contrast and kinetics of MagLOV2 \cite{Sridharan2026}. Protocols 1 and 2 use different elution buffers which may therefore explain the differences we see, while variation between sample batches may be due to small variations in protein concentration and solvent composition from protocols performed on different days.   

\begin{figure}[h!]
    \centering
    \includegraphics[width=\linewidth]{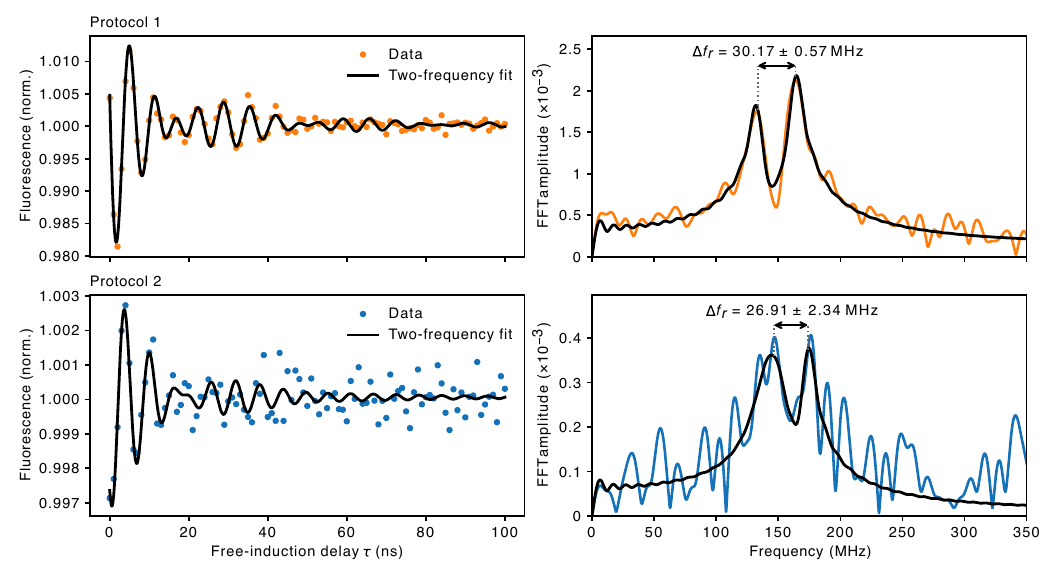}
    \caption{\textbf{Ramsey traces and FFT versus protein preparation protocol.} The top (bottom) graphs corresponds to protein solution prepared with Protocol 1 (Protocol 2). To the left, graphs of the normalised Ramsey data collected from each sample are shown with their corresponding FFT on the right. The exchange splitting, $\Delta f_r$, found from the two-frequency fit to the Ramsey traces, agrees within measurement error. }
    \label{SI_figs/PurifiedComparison_Ramsey}
\end{figure}

To test whether the protocol affects the exchange coupling of the radical pair, we performed a Ramsey measurement similar to those in Fig. \ref{F3}a,b of the main text. As shown in Fig. \ref{SI_figs/PurifiedComparison_Ramsey}, the splitting measured from a sample made with Protocol 2 roughly agrees (within uncertainty) with that measured with Protocol 1. This confirms the reproducibility of the results presented in the manuscript. All further measurements reported in the manuscript and SI utilising purified MagLOV2 were acquired via Protocol 1 and had concentrations between 1.5-5.9~mg/mL. 

\subsection{U2OS Cells}
The MagLOV2 sequence was codon-optimised for expression in human cells, synthesised by GenScript, and cloned into the pcDNA3.1 vector using NheI and BamHI restriction sites.
U2OS cells were cultured in Dulbecco’s Modified Eagle Medium (DMEM) supplemented with 10$\%$ (v/v) fetal bovine serum (Thermo Fisher Scientific) and 1× penicillin–streptomycin (Pen-Strep; Lonza) at 37°C in a humidified atmosphere containing 5$\%$ CO$_2$.
For live-cell microscopy, U2OS cells were seeded onto 35~mm glass-bottom dishes 48~hours before imaging. Cells were transiently transfected with pcDNA3.1-MagLOV2 using Lipofectamine 3000 (Thermo Fisher Scientific), according to the manufacturer's protocol, 24~hours before imaging. 
To ensure optimal imaging quality, the media volume was reduced to 1~mL and an O-type coverslip was dropped into the glass-bottom dish to provide a window for imaging with a 40x air objective, see Fig. \ref{SI_figs/SampleConfig}b. 

\section{Measurement setup} \label{sec:setup}

\subsection{Optics}

\begin{figure}[b]
    \centering
    \includegraphics[width=1\textwidth]{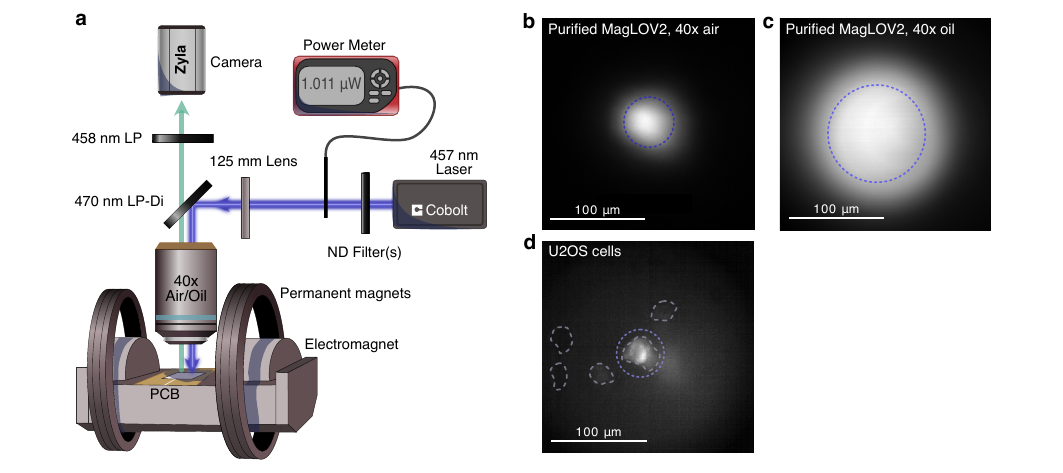}
    \caption{\textbf{Microscopy set-up and laser power density maps.} (a) The setup utilizes a 457~nm laser, 470~nm long-pass dichroic and 458~nm long-pass filter. The laser power is measured directly after the ND filters. (b,c) Full FOV showing fluorescence from a purified protein solution taken using the 40x air objective (b) or oil objective (c). The dotted line demarcates roughly the half-maximum radius of illumination. (d) A comparison image taken using the full FOV and a cell sample. Again the circular dotted line indicates roughly the half-maximum radius of illumination. Individual cells are also outlined. The difference in the laser spot size across (b-d) is likely due to scattering of the laser within the medium, which depends on the numerical aperture.} 
    \label{SI_figs/Setups}
\end{figure}

Measurements were performed on a custom-built, wide-field microscopy set-up shown in Fig. \ref{SI_figs/Setups}a. A 457\,nm CW laser (Hubner Photonics, Cobolt 06-MLD) was used for optical excitation. To minimize laser intensity noise and maximize stability, the laser was operated near maximum power of 105 mW and the output power was attenuated externally using a set of neutral density filters (Thorlabs, NExxA, with optical density xx adjusted as necessary). The laser beam was focused onto the back aperture of a 40x air objective (Nikon, S Plan Fluor ELWD 40x, NA = 0.60) using a 125 mm lens (Thorlabs, AC254-125-A), which gave a laser spot size $\sim50\,$\textmu m. Example fluorescence images are shown in Fig. \ref{SI_figs/Setups}b for a purified solution, and in Fig. \ref{SI_figs/Setups}d for a sample containing cells. For the laser intensity dependence experiments presented in Sec. \ref{SI:laser_int}, a 40x oil objective (Nikon, CFI Plan Fluor 40x, NA = 1.30) was used to maximize the photon collection at the low laser intensities, where the laser spot size was $\sim100\,$\textmu m (Fig. \ref{SI_figs/Setups}c). The excitation and collection path were separated using a 470~nm dichroic beamsplitter (Semrock, FF470-Di01-25x36) and further filtered using a 458\,nm longpass filter (Semrock, BLP01-458R-25) before being imaged with a sCMOS camera (Andor, Zyla 5.5-W USB3). 

The power density at the sample was estimated by first acquiring a reference image where the profile of the entire laser beam was visible without clipping, as shown in Fig. \ref{SI_figs/Setups}b,c. Measurements were then taken from a much smaller field of view (FOV) where the laser power density was reasonably uniform. For each laser intensity, the power was measured with a power meter (Thorlabs, S130C), and the percentage lost through the optics after this point was first characterised and subsequently subtracted from each measured power. The power fraction within the measurement FOV was then converted to an average density inside this FOV using the map in Fig. \ref{SI_figs/Setups}b or Fig. \ref{SI_figs/Setups}c as appropriate. 

For the measurements performed on the purified proteins presented in the main text in Fig.~\ref{F1} and \ref{F2}, a laser power of $\sim27\;$\textmu W was used, measured just before the focusing lens (see Fig.~\ref{SI_figs/Setups}a), corresponding to a power density of $\sim 9$ nW/\textmu$\mathrm{m}^{2}$ in the measurement FOV. This laser power was selected as a compromise between signal strength and photobleaching. A comprehensive overview of this tradeoff can be found in Sec.~\ref{SI:laser_int}. To further enhance the signal-to-noise ratio (SNR) for the coherent spin measurements presented in Fig.~\ref{F3}, the laser power was increased to $\sim50\;$\textmu W, corresponding to a power density of $\sim 16$  nW/\textmu$\mathrm{m}^{2}$.

At similar laser intensities, significant photobleaching was observed for the human cell measurements within the first few minutes after laser illumination, where the MFE contrast is substantially reduced before fully disappearing. To enable coherent spin measurements on cells presented in Fig.~\ref{F4} over several minutes, it was empirically determined that a laser power of $\sim3\;$\textmu W, corresponding to a power density of $\sim 1$ nW/\textmu$\mathrm{m}^{2}$, gave the best results. 

\subsection{Magnetic field control} \label{sec:B_ctrl}
A custom aluminum sample stage was designed to house a pair of electromagnets (APW, EM200-6-222-A) and a set (three on each side) of permanent neodymium ring magnets (AMF Magnetics, R-OD100H3ID70-N35). This configuration provided a static bias field of approximately 16.9\,mT, with the pair of electromagnets providing an additional $\pm24.1$\,mT of control ($\pm1.05$\,A) using a programmable power supply (Keithley, SMU2450), resulting in a total magnetic scanning range of $-7.1$ to $+40.9$\,mT. For the cell measurements in the glass bottom dish that required a larger optical access, the electromagnets was separated further apart and the separation between the set of permanent ring magnets was brought closer together. 

For each new sample and each time a sample is reloaded onto the sample stage to be measured, a magnetic field calibration curve is first measured by recording the fluorescence as a function of current through the electromagnets with RF driving. As the magnetic field scanning range covers both positive and negative magnetic field, the symmetry point in the MFE contrast is taken as $B_0=0$. Together with the $B_0$ field corresponding to the ESR resonance condition, a two-point calibration is performed, assuming linearity. Independent measurement using a Hall effect sensor (Diodes Incorporated, AH49HZ3-G1) placed at the center of the sample stage confirms validity of the two-point calibration procedure and minimal hysteresis is observed between forward and reverse current sweep direction.

\subsection{RF delivery} \label{sec:RF}

All RF control pulse sequences were generated using an arbitrary waveform generator (Keysight, P9336A), which was used to externally modulate an IQ modulator (Texas Instruments, TRF37T05EVM). The local oscillator was provided by a signal generator (Windfreak SynthNV PRO) and the output from the IQ modulator was first passed through a DC block (Mini-circuits, BLK-18-S+) and then amplified using a high power amplifier (Mini-circuits, ZHL-20W-13+). To minimize back reflections and suppress $3^{\text{rd}}$ order harmonics especially near saturation power, the output of the amplifier was passed through a high power lowpass filter with a cutoff frequency at 1500\,MHz (UiY, UIYLPF18026A1500NF) and a high power circulator (5o, 5o0056630500750SK) before being delivered to the printed-circuit-board (PCB) resonator.

The RF power reported throughout this work has an estimated uncertainty of $\pm0.25$ dBm and was directly measured just before the PCB, accounting for the total insertion loss from SMA cables and discrete components through the entire RF signal chain. A diode power sensor (HP, 8481D) connected to a power meter (HP, EPM-441A) was used to measure the RF power. The power sensor was precalibrated using a 30 dB reference attenuator (HP, 11708A). Two high power 30 dB attenuators (UiY, UIYCA50AN6A30) were connected in series to reduce the RF power down to within the dynamic range of the power sensor. To minimize the amount of heating through the attenuators, which can result in changes to the insertion loss of the attenuators, the RF signal was pulsed ($10\%$ duty cycle) and the power meter was operated in pulsed measurement mode. 

\begin{figure}[b]
    \centering
    \includegraphics[width=1\textwidth]{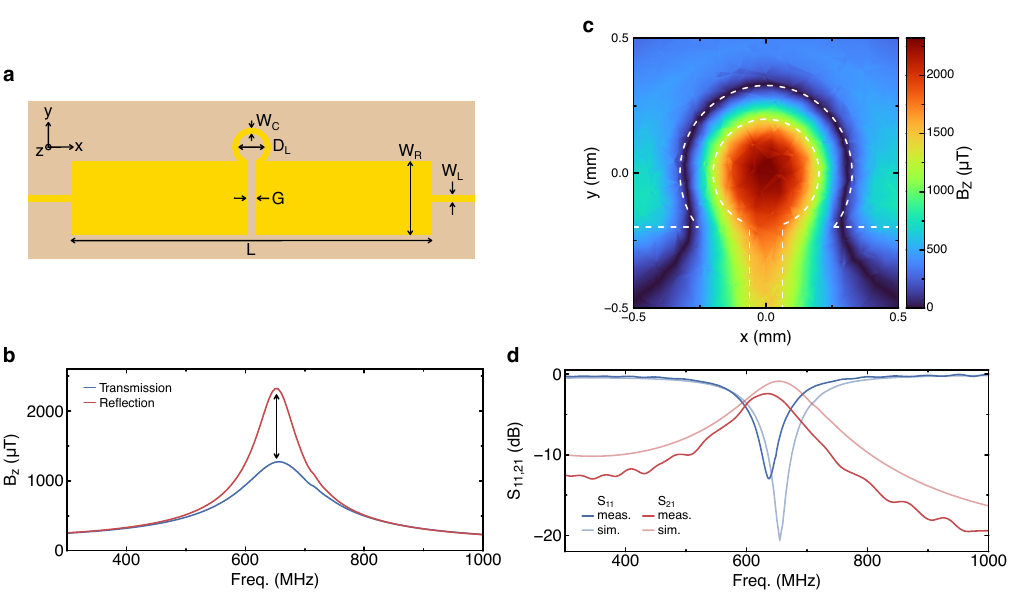}
    \caption{\textbf{RF resonator design.} (a) Simplified schematic of the RF resonator design, with key dimensions defined. See main text for more details. (b) Simulated RF magnetic field strength as a function of RF frequency at the center of the $\Omega-$loop with 1 W of input RF power in transmission (blue curve) and reflection (red curve) mode. (c) Simulated RF magnetic field distribution taken $190\,$\textmu m above the PCB with 1 W of input RF power in reflection mode. (d) Measured and simulated scattering parameters.} 
    \label{SI_figs/RF_PCB_design}
\end{figure}

To efficiently drive resonant spin transitions, a PCB resonator design inspired by \cite{savitsky2023} was used. A simplified schematic of the PCB resonator design is shown in Fig.~\ref{SI_figs/RF_PCB_design}a. At the center of the design is a $\Omega$-loop of inner diameter, $\mathrm{D_L}=400\;$\textmu m, used to concentrate the current and RF magnetic field, coupled to a half-wave transmission line resonator of length L $=80$\,mm. The length of this half-wave resonator tunes the resonant frequency and the width, $\mathrm{W_R}=10$\,mm, controls the Q-factor. A gap G $=0.125$ mm splits the half-wave resonator at the center and the $\Omega$-loop has a loop trace width of $\mathrm{W_C}=0.125$ mm. Two $50\; \Omega$ matched microstrip transmission lines of width $W_L=0.7$\,mm are connected on each side and terminated with SMA connectors (not shown). A ground plane was poured on the entire back side of the PCB. The PCB resonator was manufactured by PCBWay in standard $0.4$ mm FR4 material without soldermask. 

The dimensions selected for the PCB resonator design were informed by electromagnetic simulations using COMSOL Multiphysics. Simulation results are summarised in Fig.~\ref{SI_figs/RF_PCB_design}b-d. A unique property of the PCB resonator design is its two-port operation, which can be used to operate in either transmission or reflection mode. In transmission mode, the second port is terminated to a matched $50 \; \Omega$ load, whereas the second port is left unterminated (i.e., open) in reflection mode. In reflection mode, the RF magnetic field is approximately a factor of 1.8 stronger, as shown in Fig.~\ref{SI_figs/RF_PCB_design}b. The resonant frequency occurs at approximately 652.5 MHz with a FWHM bandwidth of 110 MHz in reflection mode (i.e., Q$\sim5.9$), generating a maximum magnific field strength of $2.32$ mT for 1 W of input RF power. All measurements were performed using reflection mode.

The simulated RF magnetic field distribution (in the z-direction) is strongest and most uniform in the center of the $\Omega$-loop.
In Fig.~\ref{SI_figs/RF_PCB_design}c, the magnetic field distribution is taken $190\,$\textmu m above the PCB, which takes into account the maximum thickness of the bottom type-O coverslip ($\sim130 \,$\textmu m, see Fig.~\ref{SI_figs/SampleConfig}), in addition to the image plane ($\sim60 \,$\textmu m) at which the measurements were taken, which we assume is approximately half the thickness of the imaging spacer used to confine the protein solution. To verify the fabricated PCB resonator operated as intended, the scattering S-parameters were measured experimentally using a spectrum analyzer (Keysight, N9320B), in conjunction with a directional coupler, and compared with simulation in Fig.~\ref{SI_figs/RF_PCB_design}d, showing good agreement. The measured resonant frequency determined from S$_{11}$ occurs at $\sim636$ MHz, slightly lower in frequency than what is predicted by simulation. We attribute this slight discrepancy to manufacturing tolerances.

The $\sqrt{P_{RF}}$ to $B_1$ conversion factor determined experimentally from the Rabi measurements in Fig.~\ref{F2} of approximately $0.85\mathrm{\;mT/\sqrt{W}}$ is nearly 3x less than the predicted conversion factor of $2.32\mathrm{\;mT/\sqrt{W}}$ from the electromagnetic simulation. While this does not directly affect the interpretation of the results and a stretch factor is introduced for the low power limit (see Ref.~\ref{SI:Rabi_nutations}), it is worth a quick discussion on potential reasons why such a large discrepancy was observed. First, additional RF power attenuation through the PCB not captured by the simulation is evident in the measured S$_{21}$ in Fig.~\ref{SI_figs/RF_PCB_design}d. Moreover, there will be a lateral and vertical uncertainty associated with the excitation and collection volume of the sample measured, resulting in an average reduction in the effective $B_1$ strength. Lastly, it is plausible that the PCB parameters, such as insertion loss and resonant frequency, may shift with temperature changes induced by high RF power used over long periods of time, such as those required here. Regardless, the PCB resonator design has experimentally enabled coherent spin driving on the nanosecond time scale with moderate RF input power, crucial for exploring biological systems.

\clearpage 

\section{Continuous-wave ODMR data} \label{sec:CW ODMR}

\begin{figure}[b]
    \centering
    \includegraphics[width=1\textwidth]{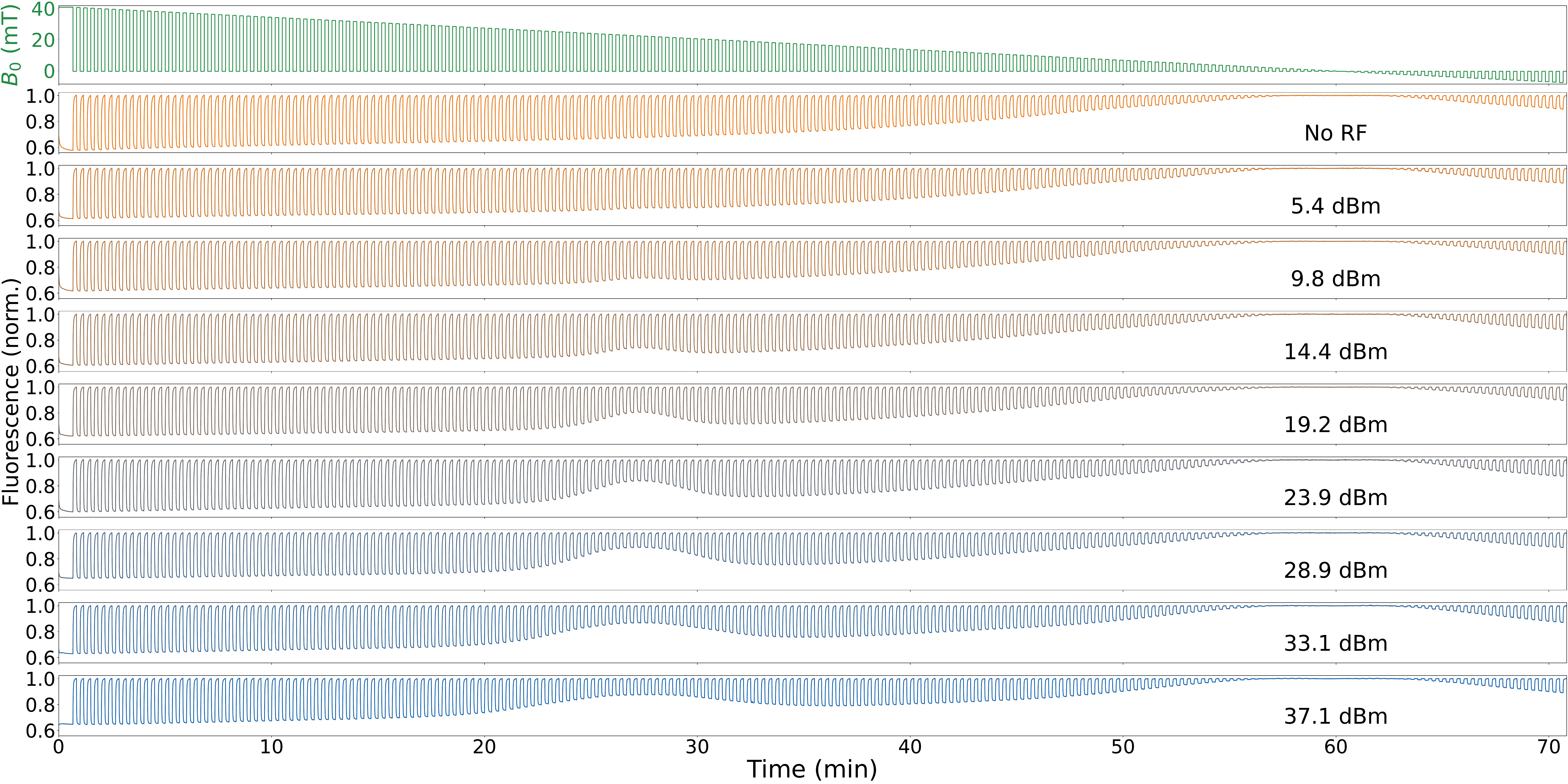}
    \caption{\textbf{Fluorescence traces measured during a $B_0$ ramp, under different RF powers.}  The magnetic field is switched on and off every 10\,s, and the $B_0$ value is incremented at every step (i.e. every 20\,s), as shown in the top graph. The fluorescence traces are divided by the background trend using the procedure described in Fig. \ref{SI_figs/03_ranked_intensity_fluorescence_and_PL_trend}.} 
    \label{SI_figs/fig_034_all_rf_powers_raw_switching_full_range}
\end{figure}

\begin{figure}[b]
    \centering
    \includegraphics[width=1\textwidth]{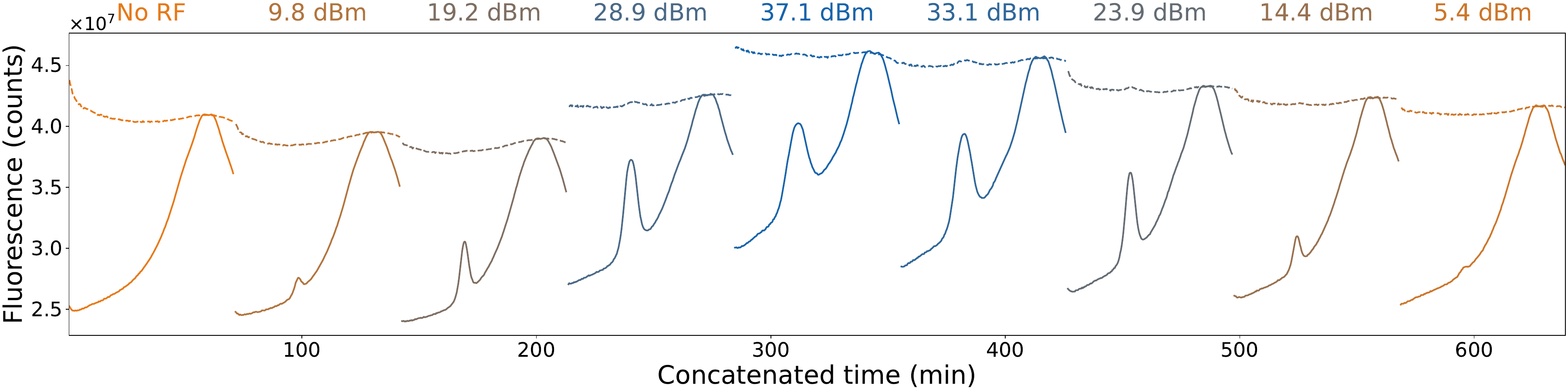}
    \caption{\textbf{Concatenated view of the mean fluorescence (last 1\,s of each $B_0$ condition) during the $B_0$ ramps.} The different RF power conditions are distinguished by colour, and are presented in the exact order the data was collected. The solid lines (dashed lines) are the mean fluorescence when the field is on (off).} 
    \label{SI_figs/fig_036_integrated_pl_concatenated_rf_labels}
\end{figure}

Here we present the full data set and describe the analysis procedure related to the CW ODMR curves in Fig. \ref{F1}c of the main text. The full fluorescence time traces are shown in Fig. \ref{SI_figs/fig_034_all_rf_powers_raw_switching_full_range}. The sequence begins by simultaneously turning on the laser and setting the field to +40\,mT to let the system settle for 40\,s, capturing the initial fluorescence decay. The magnetic field $B_0$ is then ramped from +40\,mT to $-8$\,mT in 211 steps, corresponding to a constant current ramp from $-1.05$\,A to 1.05\,A in 10~mA steps. At each $B_0$ step, the magnetic field is turned on for 10\,s, and then off ($B_0=0$) for 10\,s. The $B_0=0$ reference is used to estimate the background fluorescence trend during the acquisition, by averaging the fluorescence over the last 1\,s of each $B_0=0$ segment. Likewise, we average the fluorescence over the last 1\,s of each $B_0$ step. This leads to the traces shown in Fig. \ref{SI_figs/fig_036_integrated_pl_concatenated_rf_labels}, which is a concatenated view of the mean fluorescence at each $B_0$ condition throughout the acquisition of the entire data set. The dashed lines correspond to the $B_0=0$ condition, and therefore represents the background trend independent of magnetic field. The solid lines correspond to the magnetic field being on and ramped over time, revealing the MFE and ESR resonance. 

Looking at the $B_0=0$ data (dashed lines), we notice that the fluorescence intensity decreases over time for the first three RF conditions (no RF, 9.8 dBm, 19.2 dBm), indicating some level of photobleaching, but then increases as the power is increased (to 28.9 dBm and 37.1 dBm), before decreasing again as the power is decreased. We also notice that the MFE contrast is reduced at these highest RF powers. These correlations with RF power suggests an RF-induced heating effect which appears to increase fluorescence and decrease MFE contrast. One potential interpretation is that the higher sample temperature increases the rate of non-radiative decays. For instance, a higher decay rate from the excited $^3$FMN$^*$ state directly back to the ground state ($k_{\rm ISC}'$ in Fig. \ref{SI_figs/SI_kinetic_model}a) bypasses the slower pathway via the radical pair state, which qualitatively explains the increased fluorescence and decreased MFE contrast.    

\begin{figure}[b]
    \centering
    \includegraphics[width=0.6\textwidth]{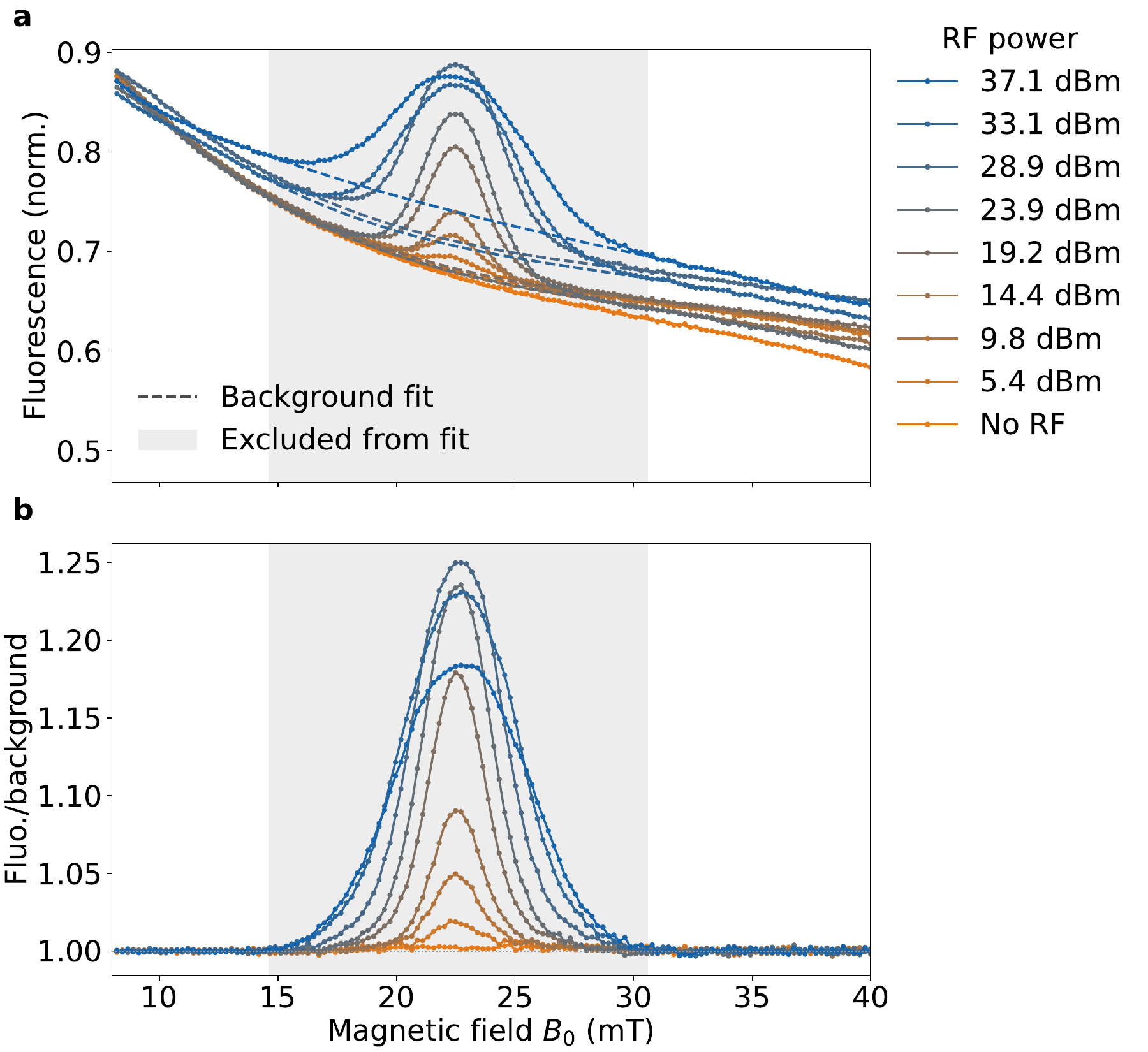}
    \caption{\textbf{Background MFE trend subtraction in ODMR spectra.} (a) Fluorescence versus $B_0$, normalised by the $B_0=0$ reference. The dashed lines are spline fits to the data excluding the ESR region indicated as grey shading. (b) Normalised ODMR spectra obtained by dividing the curves in (a) by their respective spline fit.} 
    \label{SI_figs/fig_037_publication_off_esr_background}
\end{figure}

Dividing the solid lines (magnetic field on) by the dashed lines (magnetic field off) from Fig. \ref{SI_figs/fig_036_integrated_pl_concatenated_rf_labels} and plotting against $B_0$ gives the data plotted in Fig. \ref{F1}c of the main text, where we omitted the lowest (5.4 dBm) and two highest RF powers (37.1 dBm and 33.1 dBm) for clarity. The full series of RF powers is shown in Fig. \ref{SI_figs/fig_037_publication_off_esr_background}, focusing on the 8-40\,mT range around the ESR condition. To remove the background decay due to the MFE, we fit the curves with a spline function excluding the 14-31 mT region around the ESR, shown as dashed lines in Fig. \ref{SI_figs/fig_037_publication_off_esr_background}a. We then divide the original fluorescence data with this trend line to produce the normalised ESR spectra shown in Fig. \ref{SI_figs/fig_037_publication_off_esr_background}b.  

\begin{figure}[b]
    \centering
    \includegraphics[width=0.9\textwidth]{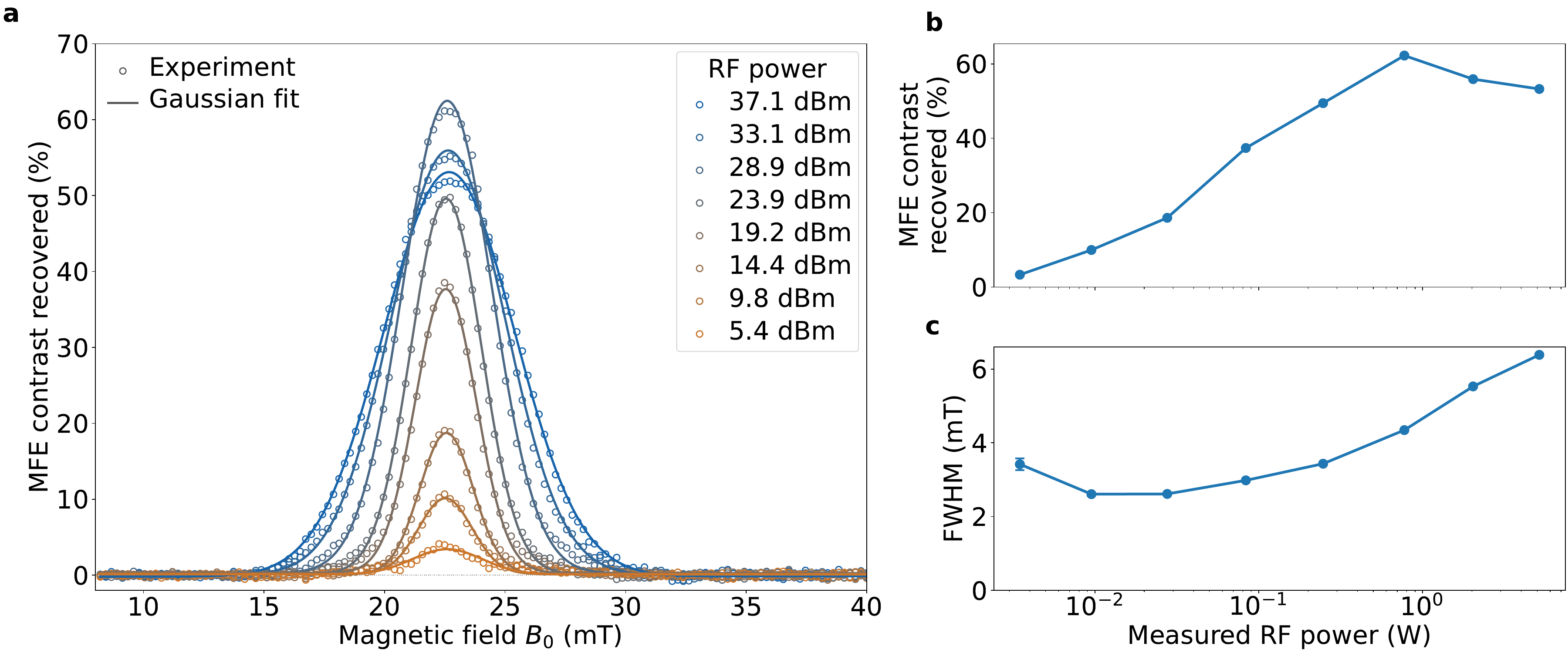}
    \caption{\textbf{Analysis of ODMR spectra versus RF power.} (a) ODMR spectra normalised to the no-RF MFE contrast, with Gaussian fits (solid lines). (b) ODMR contrast (in terms of MFE contrast recovered) as a function of RF power (converted from dBm to W). (c) FWHM versus RF power. In (b,c), error bars corresponding to $\pm$ one standard error from the fit are included but are generally smaller than the marker.} 
\label{SI_figs/fig_041_publication_esr_recovery_and_power_metrics}
\end{figure}

For the two highest RF powers in Fig. \ref{SI_figs/fig_037_publication_off_esr_background}b, we observe less contrast and significant broadening, which may be partly related to the RF-induced heating effect discussed earlier. We can partly correct for this by normalising the spectra to the MFE contrast at the magnetic field corresponding to the ESR condition under the same RF condition, using the background spline fit from above. Fig. \ref{SI_figs/fig_041_publication_esr_recovery_and_power_metrics}a shows these re-normalised ODMR spectra, with the vertical axis now a percentage of the MFE contrast recovered due to RF driving. The spectra are relatively well fit with a Gaussian function and the resulting contrast and FWHM are plotted versus RF power in Fig. \ref{SI_figs/fig_041_publication_esr_recovery_and_power_metrics}b and \ref{SI_figs/fig_041_publication_esr_recovery_and_power_metrics}c, respectively. 

We see in Fig. \ref{SI_figs/fig_041_publication_esr_recovery_and_power_metrics}b that the contrast reaches a maximum of about 60\% but decreases at the two highest RF powers. This suggests that the RF-induced heating not only affects the photokinetics but also the RF-spin interaction. Meanwhile, the FWHM steadily increases with RF power, as expected from RF power broadening. The FWHM also appears to increase slightly at the lowest RF power considered, although the low SNR prevents us from drawing further conclusions on the origin of this effect.  

\clearpage 

\section{Pulsed ODMR data} \label{sec:pulsedODMR}

\begin{figure}[b]
    \centering
    \includegraphics[width=0.7\textwidth]{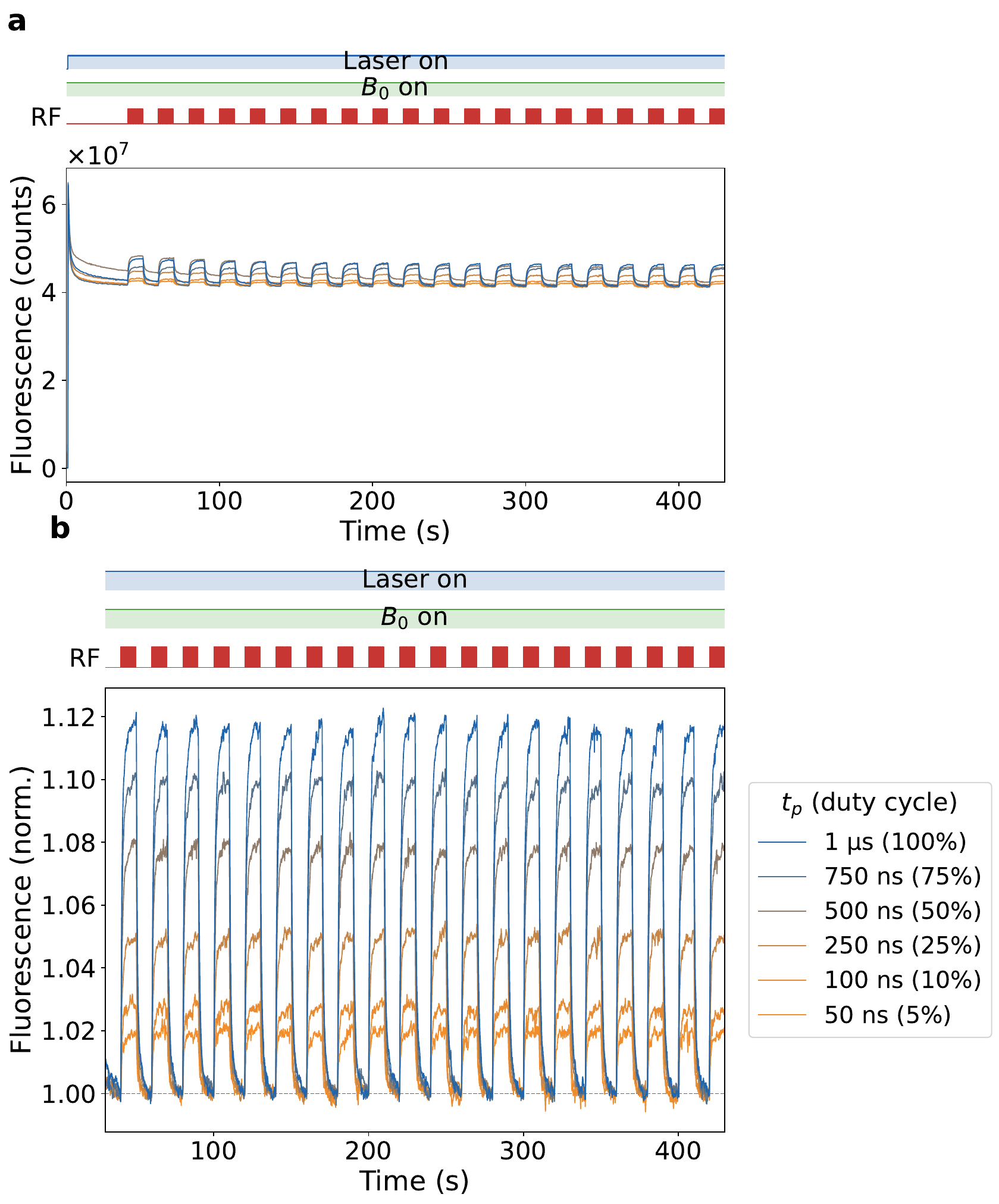}
    \caption{\textbf{Fluorescence traces for pulsed ODMR kinetics versus duty cycle.} (a) Raw traces. The laser is turned on after 1\,s, and after the fluorescence is left to settle for 30\,s, the RF pulse train is turned on and off every 10\,s. (b) Traces normalised by the RF-off background trend line constructed using the same procedure as in Fig. \ref{SI_figs/03_ranked_intensity_fluorescence_and_PL_trend}, by taking the mean fluorescence in the last 1~s of each RF-off segment. } 
    \label{SI_figs/010_RF_switching_raw_and_normalised}
\end{figure}

\subsection{Transient measurements}
Here we present the full data set and describe the analysis procedure related to the plots in Fig.~\ref{F1}e-g of the main text. Starting with the transient measurement (Fig.~\ref{F1}e of the main text), the corresponding raw fluorescence time traces are shown in Fig. \ref{SI_figs/010_RF_switching_raw_and_normalised}a. The laser is switched on after 1\,s, followed by 30\,s of settling time. Then, the train of RF pulses is applied for 10\,s, turned off for 10\,s, and so on. The magnetic field is kept constant at $B_0=22.7$\,mT and the RF frequency is fixed at $f_{\rm RF}=636$\,MHz corresponding to the ESR condition. The different traces correspond to different pulse durations $t_p$, with a fixed repetition period of $T_r=1\,$\textmu s. We first normalise the raw traces by taking the mean fluorescence in the last 1\,s of each no-RF block, linearly interpolating to create a background trend line, and dividing the raw traces by this trend line, similar to the procedure described in Fig. \ref{SI_figs/03_ranked_intensity_fluorescence_and_PL_trend}. The resulting normalised traces are shown in Fig. \ref{SI_figs/010_RF_switching_raw_and_normalised}b.

\begin{figure}[t]
    \centering
    \includegraphics[width=0.7\textwidth]{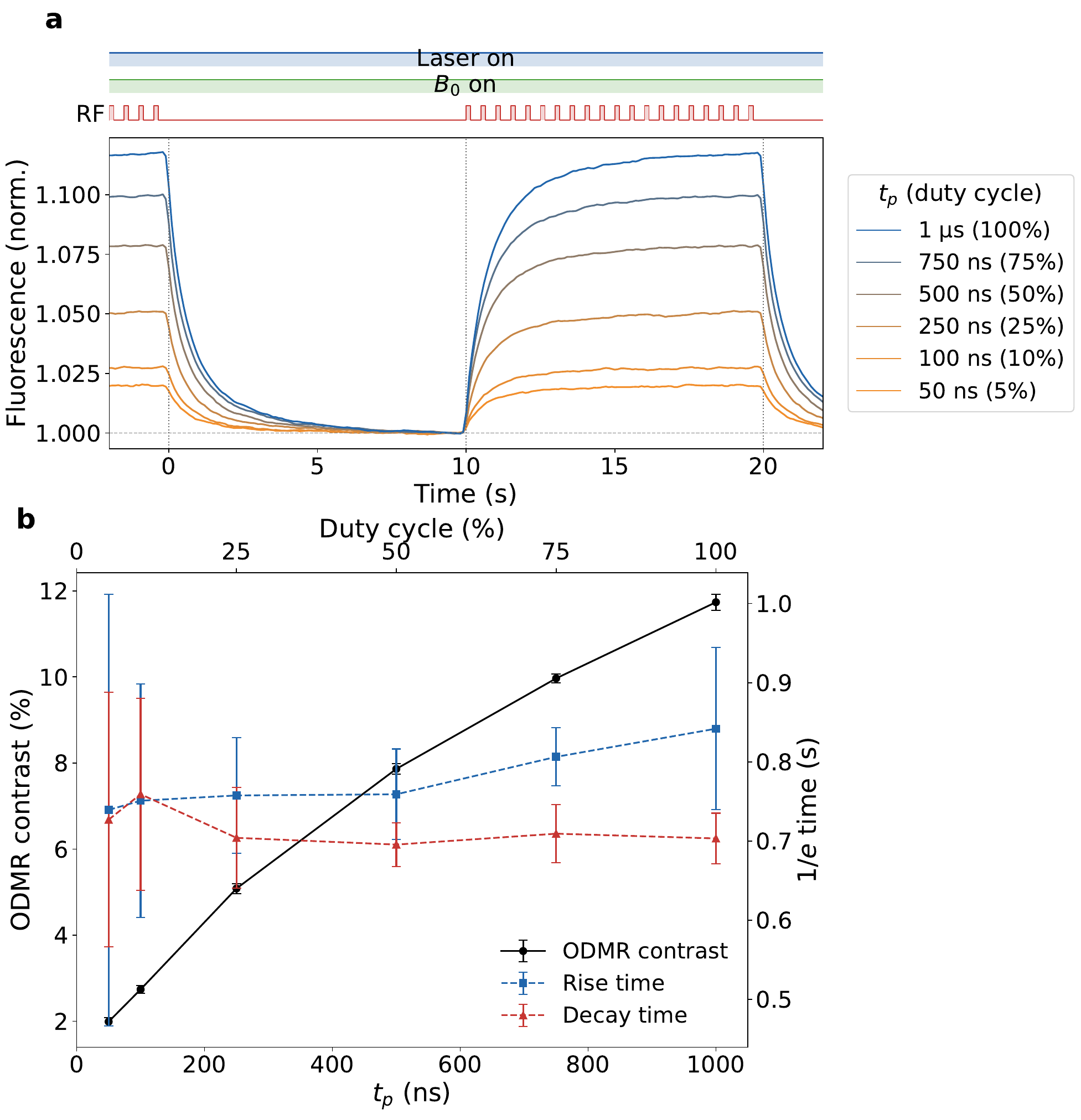}
    \caption{\textbf{Analysis of the pulsed ODMR kinetics.} (a) Average fluorescence traces during one RF off-RF on cycle (plus 2\,s before and after) obtained by averaging over the 20 cycles in Fig. \ref{SI_figs/010_RF_switching_raw_and_normalised}b. (b) ODMR contrast and $1/e$ characteristic time (rise time when RF is switched on, decay time when RF is switched off) versus pulse duration or duty cycle. The markers and error bars correspond to mean $\pm$ standard deviation from analysing the 20 individual cycles.} 
    \label{SI_figs/011_RF_switching_average_cycle_and_metrics}
\end{figure}

We then calculate the average off-on cycle (plus an extra 2\,s before and after) by averaging over the 20 cycles present in each trace. The resulting curves are shown in Fig. \ref{SI_figs/011_RF_switching_average_cycle_and_metrics}a. Fig.~\ref{F1}e of the main text shows a subset of these curves. 
The ODMR contrast is defined as the relative difference $\frac{F({\rm RF on})-F({\rm RF off})}{F({\rm RF off})}$, where $F$ is the mean fluorescence in the last 1~s of each block. This is plotted against $t_p$ in Fig. \ref{SI_figs/011_RF_switching_average_cycle_and_metrics}b, as well as in Fig.~\ref{F1}f of the main text. The error bars are the standard deviation across the 20 cycles.
We also determined the characteristic $1/e$ time of the fluorescence rise when the RF pulse train is turned on, and the decay when it is turned off. These time constants are plotted against $t_p$ in Fig. \ref{SI_figs/011_RF_switching_average_cycle_and_metrics}b and are relatively constant around 0.7-0.8\,s.

\subsection{Pulsed ODMR spectra via $B_0$ sweep}

Next, we discuss the acquisition of pulsed ODMR spectra. There are two methods to acquire ODMR spectra: scanning the static field $B_0$ under constant RF frequency $f_{\rm RF}$, or scanning the RF frequency $f_{\rm RF}$ under constant $B_0$. In the main text Fig.~\ref{F1}g, we used the second method. Here, we first present additional pulsed ODMR data acquired using the first method, which can be compared with the CW ODMR curves of the main text Fig.~\ref{F1}c. 

\begin{figure}[t]
    \centering
    \includegraphics[width=0.9\textwidth]{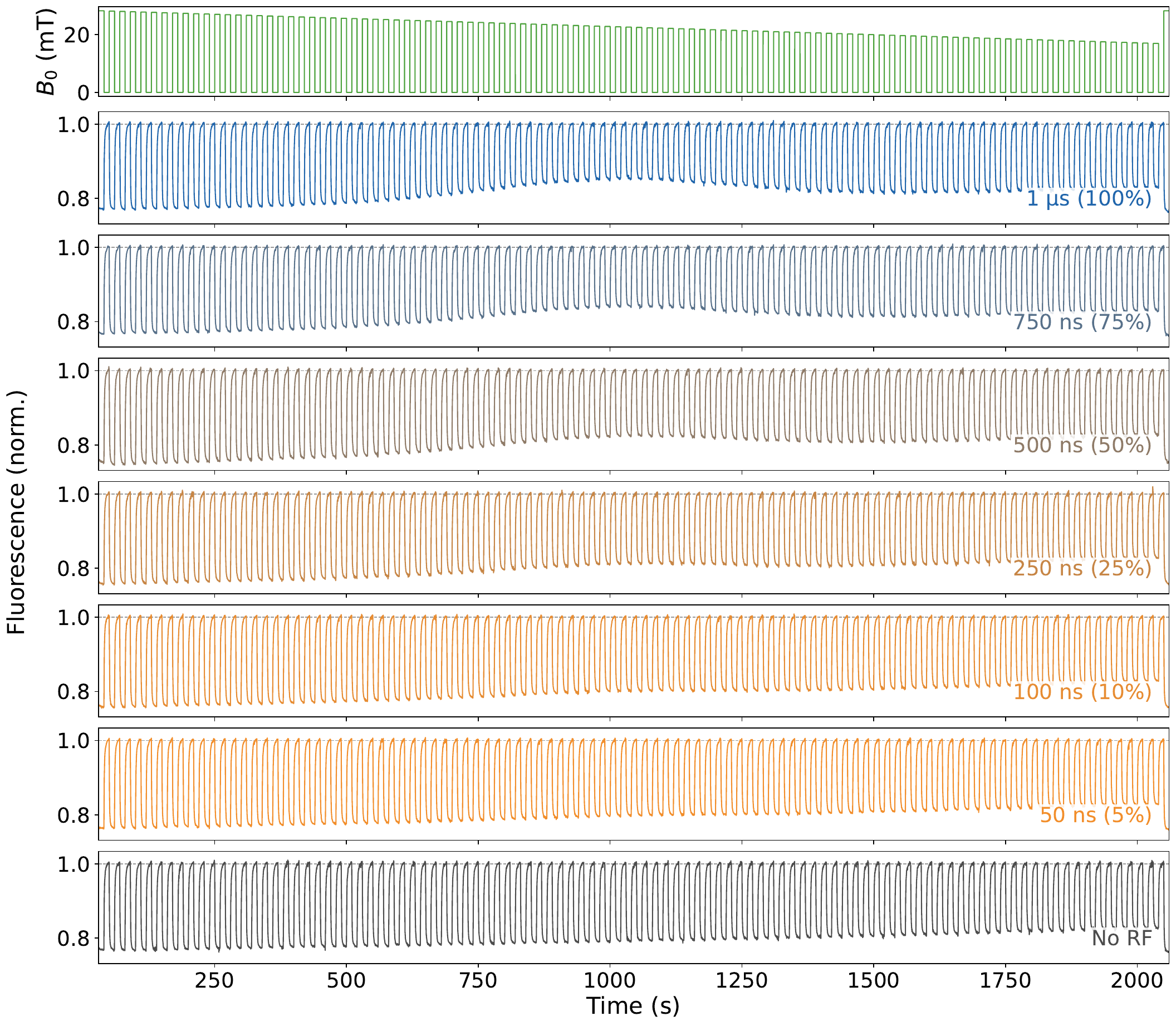}
    \caption{\textbf{Fluorescence traces for pulsed ODMR spectra versus duty cycle.} Under continuous illumination and pulsed RF, the magnetic field is switched on and off every 10\,s, and the $B_0$ value is incremented at every step (i.e. every 20\,s), as shown in the top graph. The fluorescence traces are divided by the background trend using the procedure described in Fig. \ref{SI_figs/03_ranked_intensity_fluorescence_and_PL_trend}, in this case, by taking the mean fluorescence in the last 5~s of each $B_0=0$ segment. The RF pulse duration $t_p$ and corresponding duty cycle are indicated for each trace.} 
    \label{SI_figs/002_pODMR_B_sweep_normalised_stack}
\end{figure}

The workflow to generate these pulsed ODMR spectra is similar to the CW ODMR case described in Sec. \ref{sec:CW ODMR}. Namely, the magnetic field $B_0$ is switched on and off every 10\,s while the magnitude of $B_0$ is varied under continuous laser illumination and pulsed RF irradiation. The RF frequency is fixed to $f_{\rm RF}=636$\,MHz, with a variable pulse duration $t_p$ and a fixed repetition period $T_r=1\,$\textmu s. The raw fluorescence traces are divided by the background trend using the procedure described in Fig. \ref{SI_figs/03_ranked_intensity_fluorescence_and_PL_trend}, here by taking the mean fluorescence in the last 5~s of each $B_0=0$ segment. The resulting normalised traces are shown in Fig. \ref{SI_figs/002_pODMR_B_sweep_normalised_stack}. 

\begin{figure}[t]
    \centering
    \includegraphics[width=0.6\textwidth]{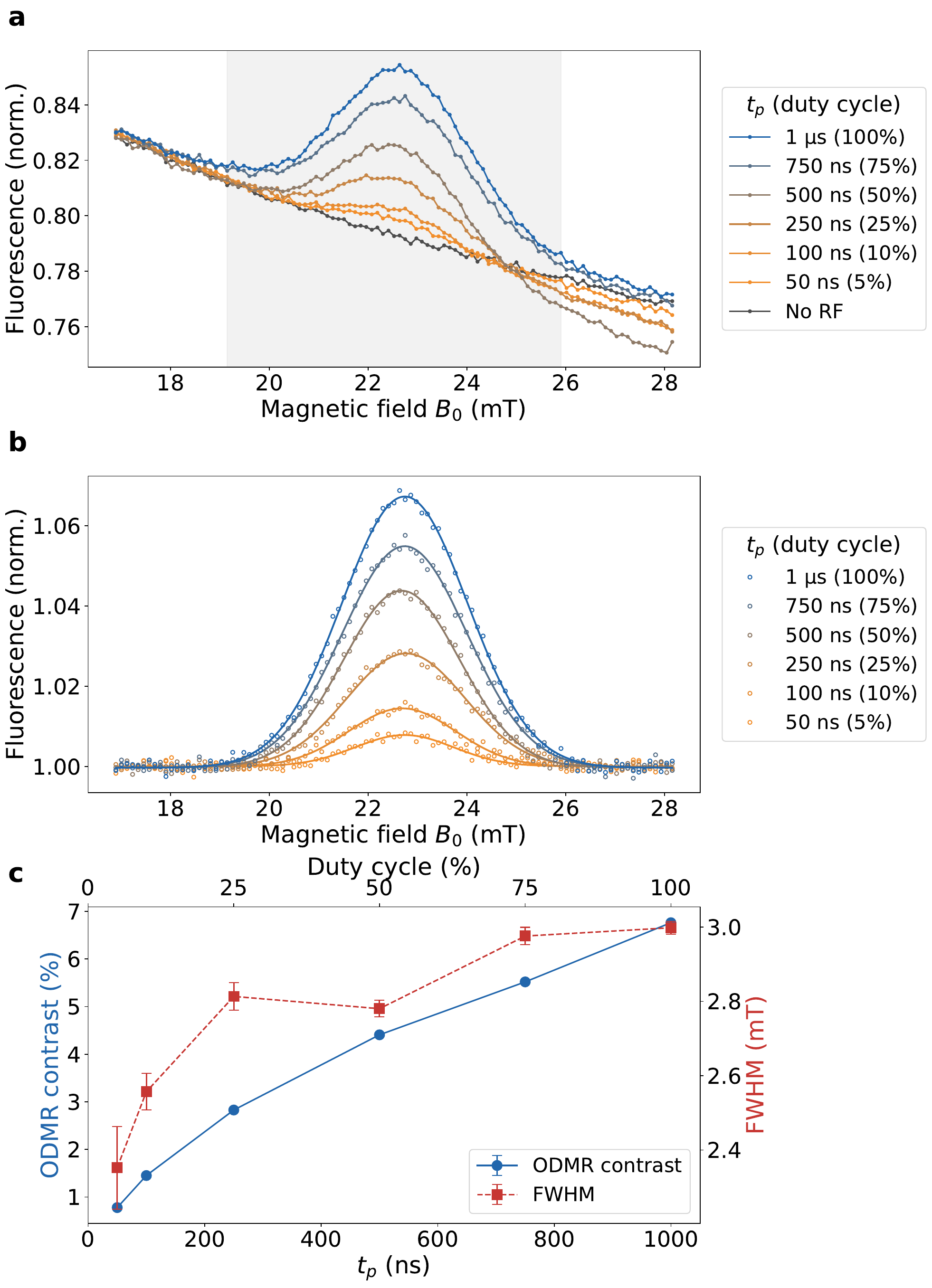}
    \caption{\textbf{Analysis of the pulsed ODMR spectra.} (a) Fluorescence averaged over the last 5\,s of each $B_0$ condition plotted against $B_0$, normalised by the $B_0=0$ reference. The shading indicates the ESR region excluded for the spline fit to the background trend. (b) Normalised ESR spectra obtained by dividing the curves in (a) by their respective spline fit. Solid lines are Gaussian fits. (c) ODMR contrast and FWHM extracted from the Gaussian fits in (b). Error bars are the $\pm1\sigma$ standard error from the fits.} 
    \label{SI_figs/008_pODMR_spectra_fits_and_metrics_column}
\end{figure}

We then take the mean fluorescence in the last 5~s of each $B_0$ step and divide that by the last 5~s of the following $B_0=0$ block. This ratio is plotted against $B_0$ in Fig. \ref{SI_figs/008_pODMR_spectra_fits_and_metrics_column}a. To remove the background decay due to the MFE, we apply a spline fit to each curve excluding the ESR region (19-26\,mT) to obtain a background no-RF trend line, which is then used to  divide the original curve. The resulting pulsed ODMR spectra are shown in Fig. \ref{SI_figs/008_pODMR_spectra_fits_and_metrics_column}b. From a Gaussian fit to the data, we extract the ODMR contrast and the FWHM, plotted against $t_p$ in Fig. \ref{SI_figs/008_pODMR_spectra_fits_and_metrics_column}c. We note that the contrast is less than that measured in the transient experiment in Fig. \ref{SI_figs/011_RF_switching_average_cycle_and_metrics}b, due to the lower RF power used here, 17.9 dBm instead of 20.4 dBm.  

\subsection{Pulsed ODMR spectra via $f_{\rm RF}$ sweep} \label{sec:pODMR}

\begin{figure}[t]
    \centering
    \includegraphics[width=1\textwidth]{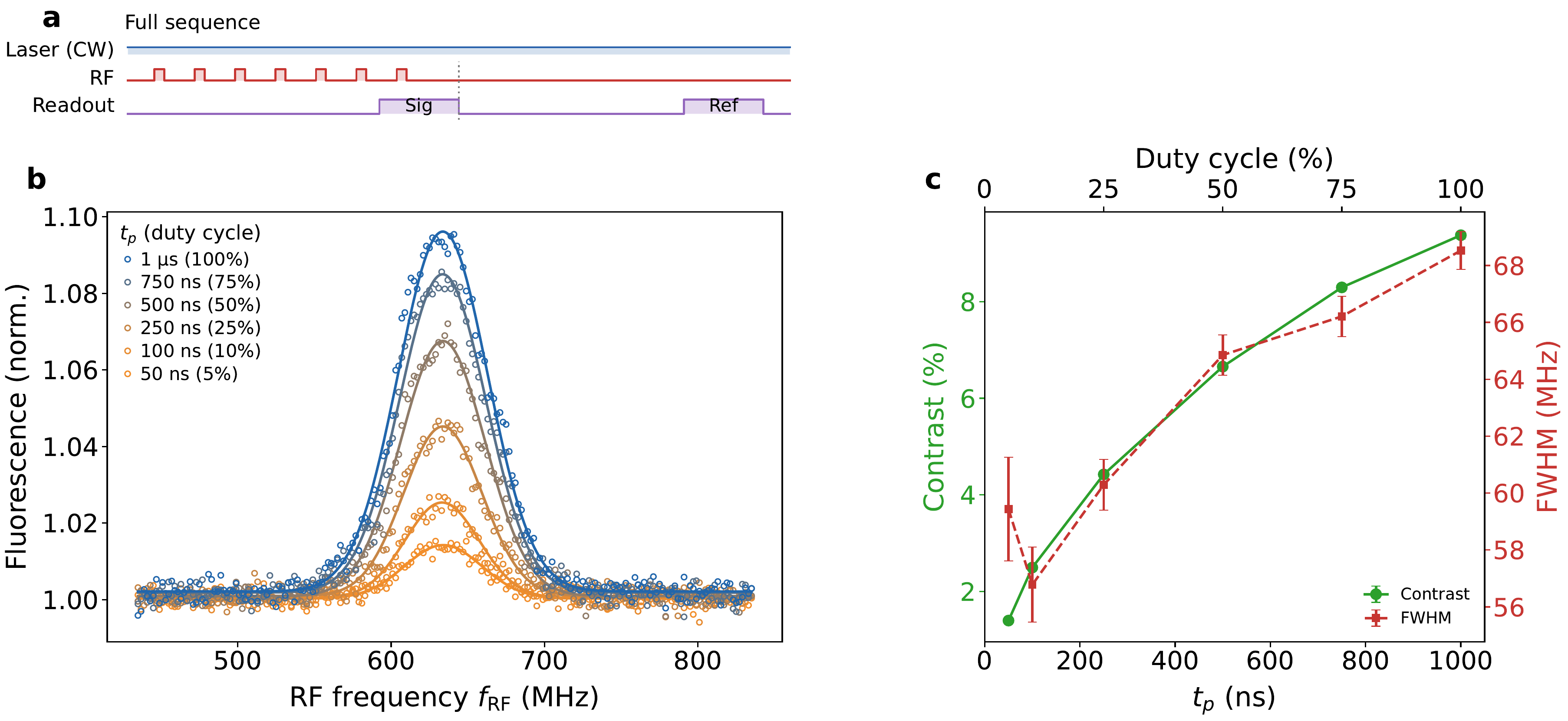}
    \caption{\textbf{Pulsed ODMR spectra via $f_{\rm RF}$ sweep.} (a) Sequence diagram: for each $f_{\rm RF}$ value, the fluorescence is measured at the end of a 5\,s RF pulse train (signal) and at the end of a 5\,s no-RF reference block (reference) immediately following the RF block. (b) Normalised spectra signal/reference versus $f_{\rm RF}$, for different pulse durations $t_p$. Solid lines are Gaussian fits. The static field is fixed to $B_0=22.7$\,mT. (c) Contrast and FWHM extracted from the fits in (b), plotted against $t_p$ and duty cycle.} 
    \label{SI_figs/002_pODMR_frequency_sweep_fitted_spectra}
\end{figure}

Rather than scanning the static field $B_0$ under constant RF frequency $f_{\rm RF}$, we can also acquire ODMR spectra by scanning the RF frequency $f_{\rm RF}$ under constant $B_0$. The measurement sequence for this is shown in Fig. \ref{SI_figs/002_pODMR_frequency_sweep_fitted_spectra}a. For each value of $f_{\rm RF}$, a train of RF pulses is applied for a total of $T_{\rm tot}=NT_{\rm rep}=5$\,s, with $N=5\times10^6$ and a repetition period $T_{\rm rep}=1\,$\textmu s, followed by a 5\,s reference block with no RF applied. The fluorescence is integrated over the last 1.5\,s of each block, producing a signal and a reference trace. The normalised traces are plotted in Fig. \ref{SI_figs/002_pODMR_frequency_sweep_fitted_spectra}b for the same series of $t_p$ values as before. Fig.~\ref{F1}g of the main text shows a subset of these spectra. The contrast and FWHM extracted from Gaussian fits are plotted against $t_p$ in Fig. \ref{SI_figs/002_pODMR_frequency_sweep_fitted_spectra}c, with the FWHM also included in Fig.~\ref{F1}f of the main text. The trends are similar to those from the $B_0$ sweep spectra, see Fig. \ref{SI_figs/008_pODMR_spectra_fits_and_metrics_column}c, with the FWHM here narrowing down to about 57\,MHz with $t_p=50$\,ns.

\begin{figure}[t]
    \centering
    \includegraphics[width=0.9\textwidth]{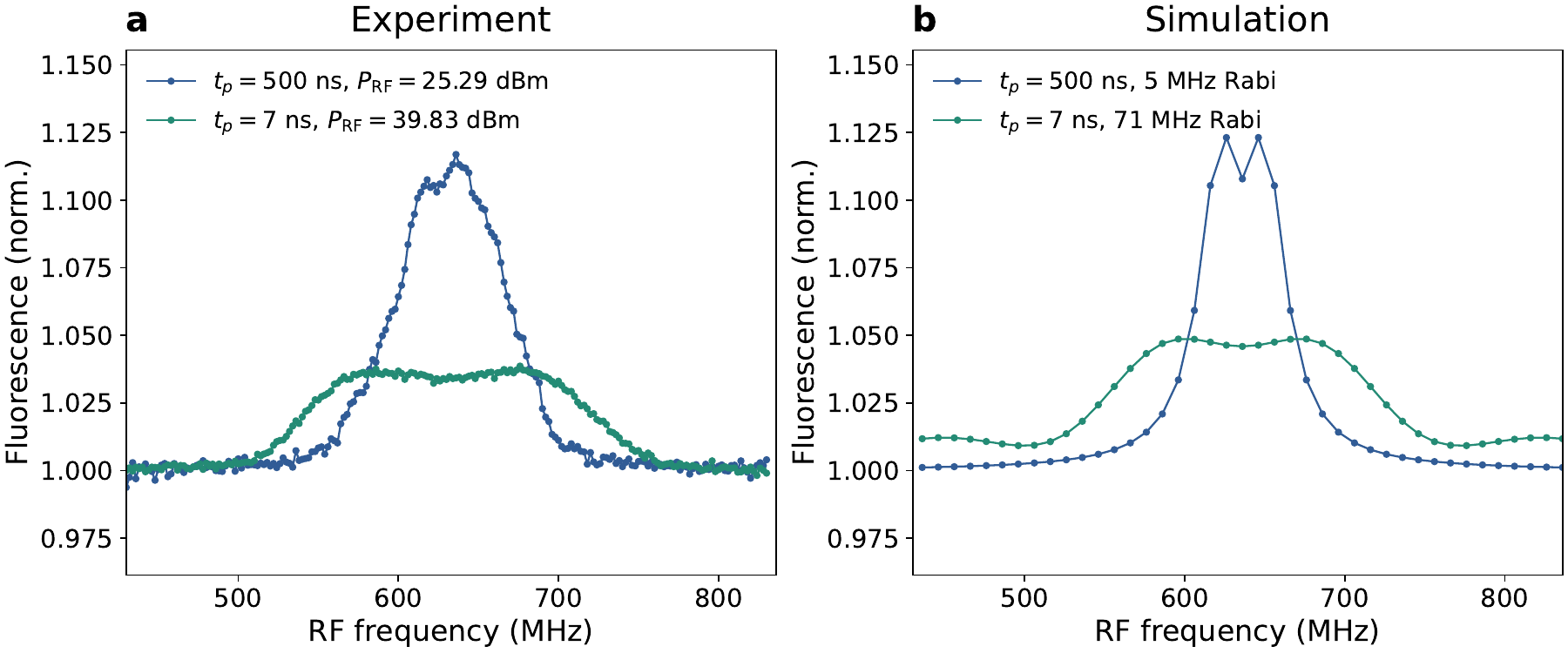}
    \caption{\textbf{Pulsed ODMR spectra at low and high RF power.} (a) Measured pODMR spectra at low and high RF power using $500$ and $7$ ns pulse duration, respectively. The fluorescence is normalised to the no-RF case. (b) Simulations using the model described in Sec. \ref{sec:fullRabi}, with parameters listed in Table \ref{table:rates}.} 
\label{SI_figs/odmr_experiment_vs_simulation}
\end{figure}

In the high RF power regime, the pulsed-ODMR (pODMR) lineshape and contrast is strikingly different to the low RF power regime, as shown in Fig. \ref{SI_figs/odmr_experiment_vs_simulation}a. Here, the pulse duration is matched to the estimated $7$\,ns $\pi$ time from a Rabi measurement for the RF power used, revealing a much broader pODMR lineshape with a slight dip in fluorescence at the resonance condition, resembling a doublet-like feature. As a comparison, the $50\%$ duty cycle pODMR spectrum at low RF power is also plotted in Fig. \ref{SI_figs/odmr_experiment_vs_simulation}a. 
The doublet feature is due to the fact that for sufficiently high $B_1$ field strength, the applied RF field can overcome the hyperfine detuning between the two electron spins in the radical pair so they become synchronised and `locked' into the $T_\pm$ states \cite{Wedge2013,Yago2024}. This results in a reduction in fluorescence contrast at the resonant frequency. The doublet is reproduced by simulations of the 4-state radical pair (combined with a photokinetic model of the optical readout) described in Sec. \ref{sec:fullRabi}, see Fig. \ref{SI_figs/odmr_experiment_vs_simulation}b.

The same spin synchronisation phenomenon manifests itself in the Rabi data (see Run 173 in Fig.~\ref{SI_figs/010_rabi_signal_reference_and_normalised}(e) for example) as a dip (or `spin beat' in the semiconductor physics literature) near the $t_p=\pi/\Omega_R$ condition where $\Omega_R$ is the Rabi frequency, discussed in Fig. \ref{SI_figs/001_mammalian_rabi_model_comparison.pdf}. This spin beat in Rabi measurements has been observed in various spin pair systems \cite{Araki2000,Lee2011, McCamey2010,Scholten2024,Robertson2025,Rizzato2025}. 
In the radical pair literature, this high $B_1$ regime is often referred to as `spin-locking' and should not be confused with the spin-locking pulse sequence used in Fig.~\ref{F3}e and Sec.~\ref{sec:SL}. To avoid confusion, references to the spin-locking technique will be explicitly referred to as the spin-locking pulse sequence. 
We note that the doublet ODMR lineshape was not captured by the CW ODMR measurement possibly due to additional heating and RF power broadening, such that pODMR is required to resolve this lineshape.

\clearpage 

\section{Rabi and multi-pulse data} \label{sec:pulsedmeas}

Here we describe the acquisition of the Rabi data shown in Fig.~\ref{F2} of the main text, and multi-pulse (Ramsey, spin locking, Hahn echo) measurements shown in Fig.~\ref{F3} of the main text.

\subsection{Rabi measurements} 

\begin{figure}[t]
    \centering
    \includegraphics[width=1\textwidth]{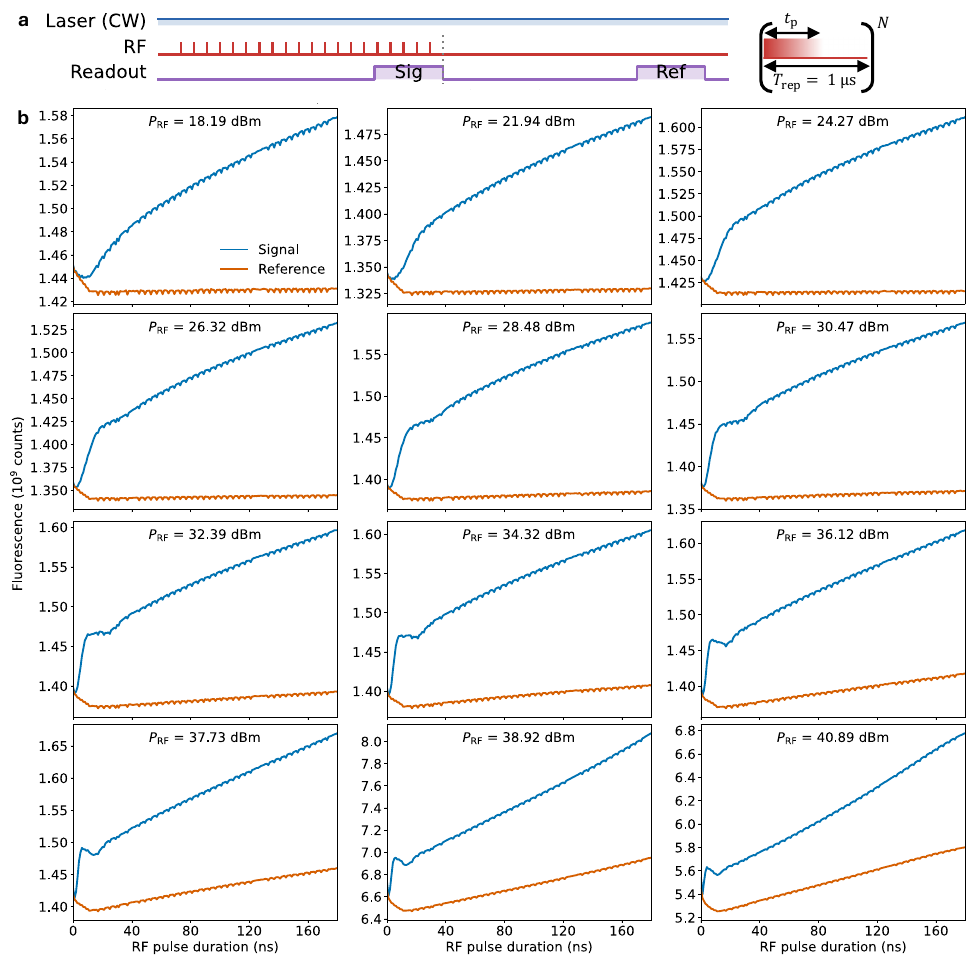}
    \caption{\textbf{Raw data for the Rabi measurements.} (a) Sequence diagram: the fluorescence is measured at the end of a 5\,s RF pulse train (signal) and at the end of a 5\,s no-RF reference block (reference) immediately following the RF block. (b) Signal and reference measurements as a function of the RF pulse duration $t_p$ for different RF powers.} 
    \label{SI_figs/01_rabi_signal_and_reference_all_powers_4x3}
\end{figure}

The sequence diagram for the Rabi measurements is shown in Fig. \ref{SI_figs/01_rabi_signal_and_reference_all_powers_4x3}a. For each value of the pulse duration $t_p$ (varied from 0 to 180\,ns in 1\,ns steps), the pulse train is repeated for a total of $T{\rm _{tot}}=NT_{\rm rep}=5$\,s, with $N=5\times10^6$ and a repetition period $T_{\rm rep}=1\,$\textmu s, followed by a 5\,s reference block with no RF applied. The fluorescence is integrated over the last 1.5\,s of each block, producing a signal trace and a reference trace. These are plotted against $t_p$ for each RF power in Fig. \ref{SI_figs/01_rabi_signal_and_reference_all_powers_4x3}b. We notice the presence of common-mode noise between the signal and reference traces. This is due to a rounding error in the acquisition software, resulting in a timing imperfection in the way the 1.5\,s averaging is implemented across the acquisition, which has been subsequently fixed for the rest of the measurements. This error does not affect the interpretation of the data, but also highlights the importance of normalisation and taking the ratio signal/reference to suppress common-mode noise. This ratio signal/reference is what is being plotted in Fig.~\ref{F2}b and c of the main text, with the $t_p$ range cropped to 0-60\,ns. 

We further notice in the raw data that both signal and reference traces decay over the first 10\,ns. This is due to the initial fluorescence decay that follows the laser being turned on. Note that the sequence already includes a 60\,s settling time after the laser is turned on before the first RF pulse train, but there is still a residual decay over the following few minutes. Furthermore, at high RF power, beyond $32$ dBm, the reference trace is seen to increase with increasing $t_p$. This is attributed to RF-induced heating, which, as discussed earlier, appears to increase the fluorescence intensity. Normalising the signal by the reference is expected to largely remove these two $t_p$-dependent effects, although there may still be a small distortion in the normalised data. For instance, the sample temperature may partly recover during the no-RF reference block, which may be further optimised by tuning the timing parameters of the QSCA protocol.

\clearpage

\subsection{Additional high-resolution Rabi measurements} \label{sec:highres}

To improve the temporal resolution in our Rabi measurements, rather than the rectangular pulses used in Fig.~\ref{F2} we implemented pulse shaping with a cosine-square amplitude profile \cite{Zopes2017}. This enables much finer variation of the pulse duration (beyond the AWG hardware sampling rate) by mapping horizontal temporal resolution onto the vertical amplitude resolution of the 16-bit AWG. The interpolated time resolution with pulse shaping is governed by the slope of the pulse envelope but the minimum pulse duration will still be limited by the AWG sampling rate (1\,ns). Aside from the experimental dataset presented in Fig.~\ref{F2}, all other measurements requiring coherent spin control using $\pi$ and $\pi/2$ pulses were performed using pulse shaping unless otherwise specified.

\begin{figure}[h]
    \centering
    \includegraphics[width=1\textwidth]{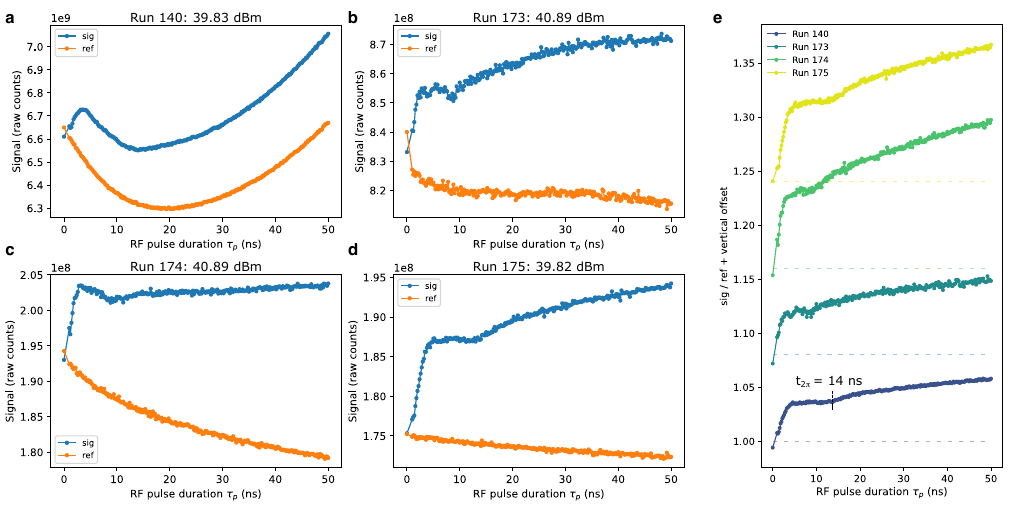}
    \caption{\textbf{High-resolution Rabi measurements.} (a)-(d) Raw signal and reference traces of example high resolution Rabi measurements as a function of the RF pulse duration $t_p$. (b) Normalised signal/reference trace from data in (a)-(d).} 
\label{SI_figs/010_rabi_signal_reference_and_normalised}
\end{figure}

Example traces of such high resolution Rabi measurements are shown in Fig. \ref{SI_figs/010_rabi_signal_reference_and_normalised}a-d (raw data) and Fig. \ref{SI_figs/010_rabi_signal_reference_and_normalised}e (normalised data). Here, the interpolated time resolution is 200\,ps. Note Runs 140 and 173 were performed using $\sim27$ \textmu W of laser power, whereas Runs 174 and 175 were performed on another purified protein sample using $\sim100$ \textmu W of laser power. 

For Run 173 at the high RF power achievable with our experimental setup, we observe a clear dip in the normalised fluorescence at approximately $t_\pi=4$\,ns, which we attribute to the onset of the spin beating effect (see Sec.~\ref{sec:fullRabi} for more details). We estimate the $2\pi$ pulse duration from Run 140 to be $t_{2\pi}=14$\,ns. The corresponding RF power setting and $t_{2\pi}$ value is used for most measurements requiring coherent spin control, balancing fast enough $\pi$ times while operating just below the maximum rating of the RF amplifier.

\clearpage

\subsection{Phase sweep measurements} 

\begin{figure}[h]
    \centering
    \includegraphics[width=1\textwidth]{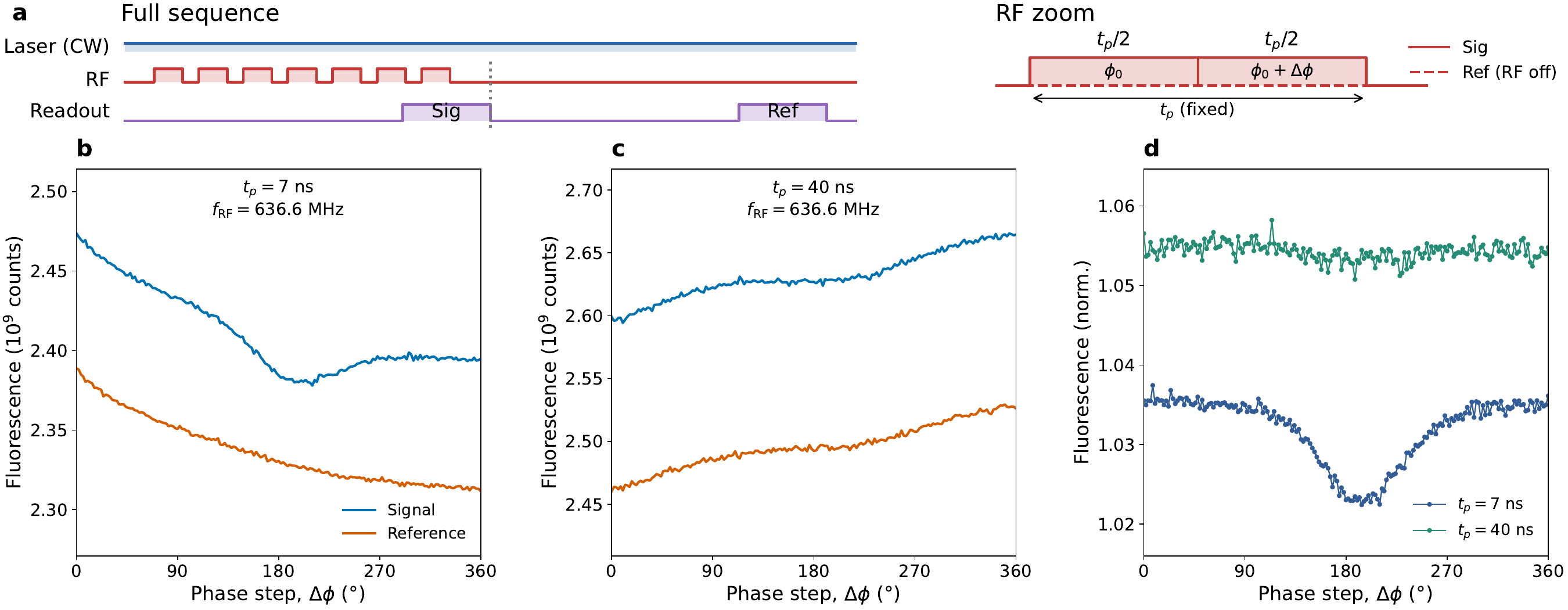}
        \caption{\textbf{Phase sweep data.} (a) Sequence diagram: the fluorescence is measured at the end of a 5\,s primary RF pulse train (signal) and at the end of a 5\,s no-RF block (reference). The RF sequence consists of a $\pi$ pulse of duration $t_p$ where the second half is phase offset by $\Delta\phi$. (b,c) Signal and reference measurements as a function of $\Delta\phi$. The two graphs correspond to two different values of $t_p$. (d) Normalised signal/reference traces from the data in (b,c).} 
    \label{SI_figs/008_phase_sweep_signal_reference_and_normalised}
\end{figure}

To independently verify the coherent nature of the RF-spin interaction, we performed a phase sweep measurement \cite{Nguyen2023,Bodey2019} as described in the sequence diagram in Fig. \ref{SI_figs/008_phase_sweep_signal_reference_and_normalised}a. Namely, the RF sequence consists of a $\pi$ pulse of fixed duration, $t_p$, where the second half of the pulse is phase offset by $\Delta\phi$ relative to the phase in the first half, $\phi_0=0$. For an incoherent interaction, the phase should not affect the final spin state. The timing parameters are otherwise identical to the Rabi experiments in the previous section. 

Fig. \ref{SI_figs/008_phase_sweep_signal_reference_and_normalised}b and c show the raw data for measurements performed at two different pulse durations, with the normalised traces shown in Fig. \ref{SI_figs/008_phase_sweep_signal_reference_and_normalised}d. With $t_p=7$\,ns, we see a dip in contrast around $\Delta\phi=180^\circ$, with a maximum contrast loss of about 40\%. The dip in fluorescence around $\Delta\phi=180^\circ$ corresponds to the situation where the second half of the pulse changes the spin rotation axis to undo the rotation during the first half. For a perfectly coherent system (without decoherence or other relaxation effects), the contrast loss should be 100\%. Thus, the observed 40\% is a measure of the amount of coherence left during the second half of the pulse. With a longer pulse duration of $t_p=40$\,ns, the phase step $\Delta\phi$ has very little effect, confirming that the coherence is mostly lost after 10-20\,ns, consistent with the loss of Rabi oscillations in Fig.~\ref{SI_figs/010_rabi_signal_reference_and_normalised} on those timescales.   

\clearpage

\subsection{Ramsey measurements} \label{sec:Ramsey}

\begin{figure}[t]
    \centering
    \includegraphics[width=1\textwidth]{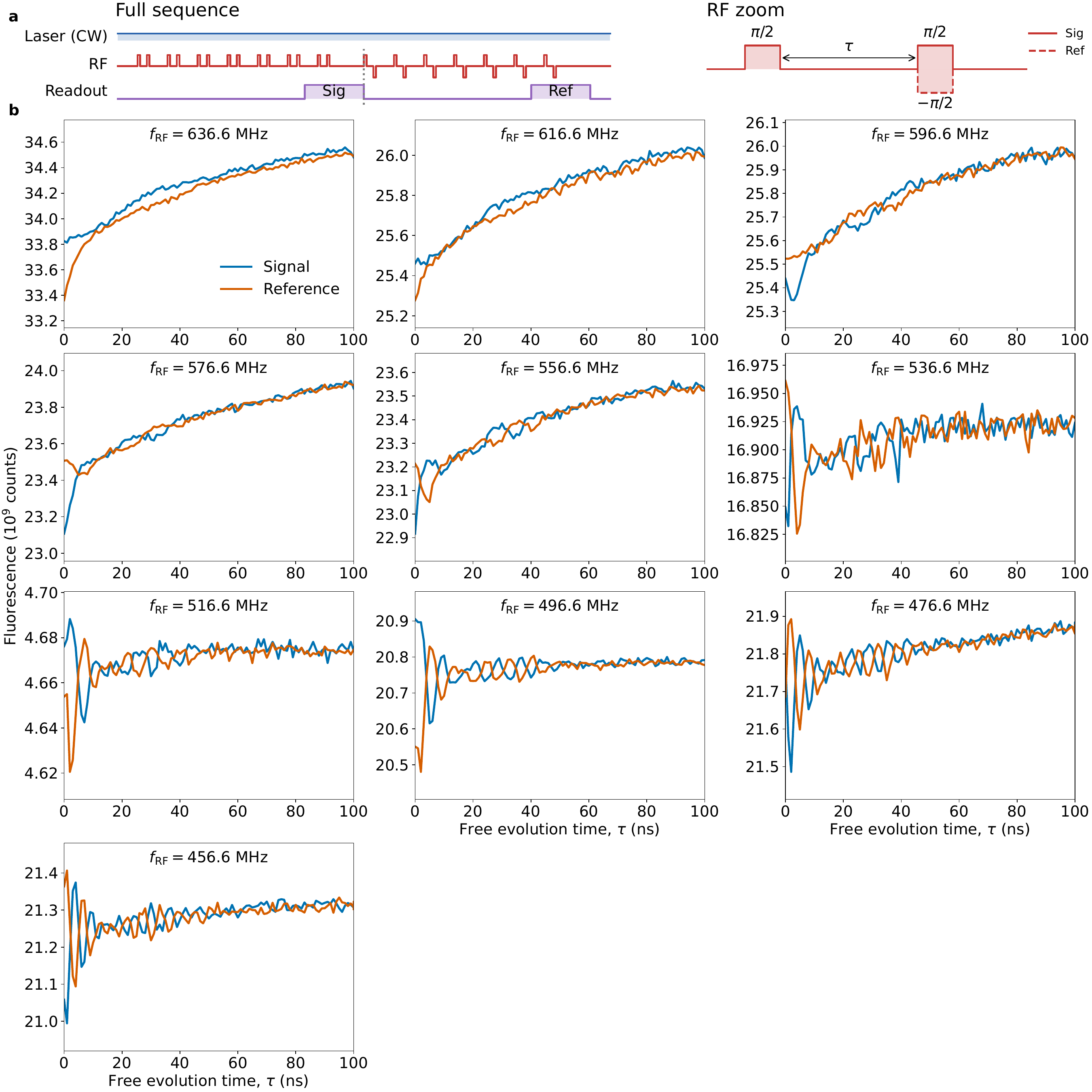}
    \caption{\textbf{Raw data for the Ramsey measurements.} (a) Sequence diagram: the fluorescence is measured at the end of a 5\,s primary RF pulse train (signal) and at the end of a 5\,s secondary pulse train (reference). The reference RF sequence differs from the signal RF sequence only by the amplitude of the final $\pi/2$ pulse which is negative (i.e. a 180$^\circ$ phase offset). (b) Signal and reference measurements as a function of the inter-pulse delay $\tau$ for different RF frequencies $f_{\rm RF}$.} 
    \label{SI_figs/004_ramsey_signal_and_reference_by_frequency}
\end{figure}

Next, we discuss the Ramsey experiments in Fig.~\ref{F3}a and b of the main text. The measurement sequence is shown in Fig. \ref{SI_figs/004_ramsey_signal_and_reference_by_frequency}a. As for Rabi, we alternate between a signal and a reference measurement for noise cancellation. Here, the reference is still a Ramsey sequence but with a negative amplitude for the final $\pi/2$ pulse (implemented by a 180$^\circ$ phase offset in the RF pulse). The Ramsey sequence is repeated $N=5\times10^6$ times with a $T_{\rm rep}=1\,$\textmu s repetition period, hence a total duration per block of $T_{\rm tot}=5$\,s. The fluorescence is integrated over the last 1.5\,s of each block. The $\pi/2$ pulse length is $t_{\pi/2}=3.5$\,ns, implemented via pulse shaping as described in Sec. \ref{sec:highres}. 

\begin{figure}[t]
    \centering
    \includegraphics[width=1\textwidth]{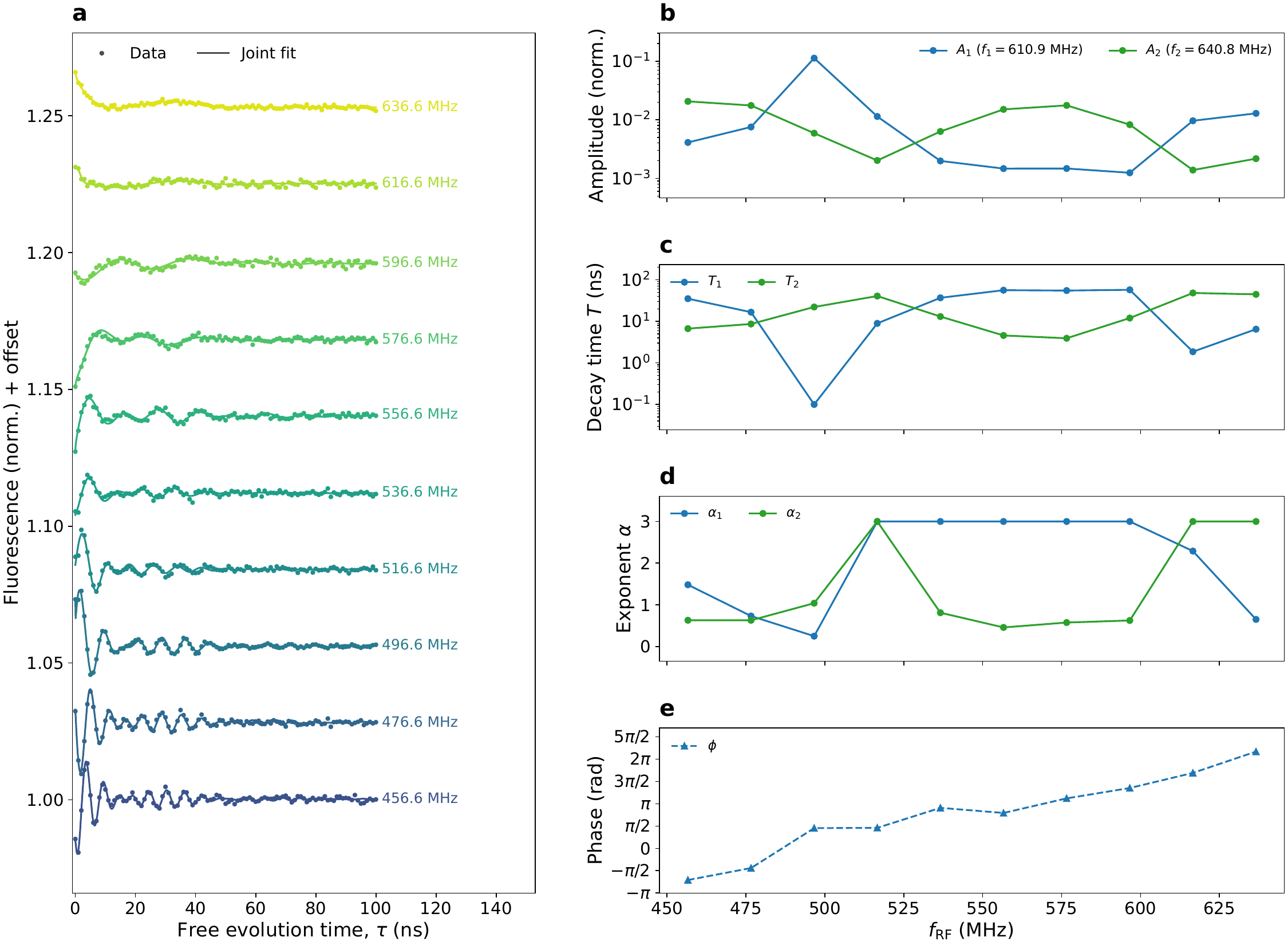}
    \caption{\textbf{Ramsey measurements analysis.} (a) Normalised signal/reference Ramsey curves for different driving frequencies $f_{\rm RF}$. The solid lines are the joint fit with two shared frequencies $f_{r,1}$ and $f_{r,2}$, see text. (b) Amplitudes, (c) damping times, and (d) stretch exponent, of the two frequency components versus $f_{\rm RF}$. (e) Shared phase offset of the two frequency components versus $f_{\rm RF}$.} 
\label{SI_figs/005_ramsey_shared_resonances_and_fit_comparison}
\end{figure}

The raw data (signal and reference traces) are shown in Fig. \ref{SI_figs/004_ramsey_signal_and_reference_by_frequency}b and the data shown in Fig.~\ref{F3}a of the main text is the normalised signal/reference of these 10 measurements, reproduced in Fig. \ref{SI_figs/005_ramsey_shared_resonances_and_fit_comparison}a.  Importantly, the oscillations seen in the normalised traces are also observed in the individual signal and reference traces with a relative phase offset of 180$^\circ$, confirming they correspond to coherent spin dephasing. 

We note that the contrast of the Ramsey fringes remains high even for detunings as large as $\Delta=-180$\,MHz, despite substantially offsetting the carrier RF frequency from the resonant frequency of the PCB resonator used. This is because the short $\pi/2$ pulses contain a broad range of frequencies which strongly overlap with the resonator's resonance, thus preserving the driving strength across detunings. This regime of pulsed ESR measurements with driving frequencies far detuned from a cavity's resonance has recently been studied in Ref.~\cite{Li2026}. 

\begin{figure}[b]
    \centering
    \includegraphics[width=4.22in]{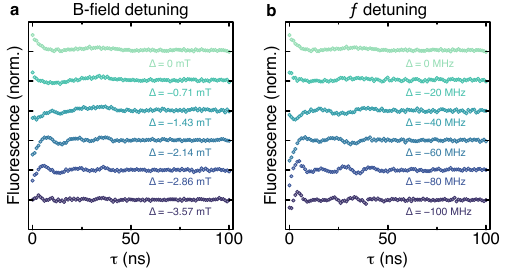}
    \caption{\textbf{Magnetic field and frequency detuning comparison for Ramsey measurements.} Side-by-side comparison of Ramsey measurements taken as a function of detuning between RF driving frequency and central ESR frequency, $\Delta=f_{\rm RF}-f_r$, with detuning introduced either by (a) offsetting the bias magnetic field $B_0=f_r/\gamma_e$ or (b) the RF driving frequency $f_{\rm RF}$.} 
    \label{SI_figs/Ramsey_detuning_comp}
\end{figure}

For completeness, a side-by-side comparison between detuning introduced by shifting the bias magnetic field (constant RF frequency) versus the RF carrier frequency (constant magnetic field) is shown in Fig.~\ref{SI_figs/Ramsey_detuning_comp}. At $\Delta=-100$\,MHz detuning, the Ramsey contrast in the bias field detuning is strongly reduced, consistent with the linewidth observed in the pODMR spectrum in Fig.~\ref{SI_figs/odmr_experiment_vs_simulation}a (green curve) driving at a $\pi$ pulse. Yet, the general lineshape of the Ramsey fringes are consistently independent of how detuning is implemented in Fig.~\ref{SI_figs/Ramsey_detuning_comp}. Therefore, to enable the study of Ramsey fringes in the large detuning regime with large signal contrast, frequency detuning was implemented. 

Using the full series of Ramsey curves at different RF driving frequencies $f_{\rm RF}$ and noticing the presence of a beat frequency indicating the presence of at least two frequency components, we performed a joint fit across all traces with two shared frequencies $f_{r,1}$ and $f_{r,2}$. Namely, the fit function is:

\begin{equation} \label{eq:Ramsey}
R_i(\tau)
= C_i + \sum_{j=1}^{2} A_{ij}
  \exp\!\left[-\left(\frac{\tau}{T_{ij}}\right)^{\alpha_{ij}}\right]
  \cos\!\left[2\pi\bigl(f_{\mathrm{RF},i}-f_{r,j}\bigr)\tau+\phi_i\right].
\end{equation}
Here $i$ indexes each trace (with RF frequency $f_{\mathrm{RF},i}$) and $j=1,2$ indexes the frequency component (frequencies $f_{r,1}$ and $f_{r,2}$). The amplitudes $A_{ij}$, damping times $T_{ij}$, and stretch exponent $\alpha_{ij}$, are independent across all traces and components. The phase offset, $\phi_i$, is shared between components. The result of the joint fit over all 10 traces is shown as solid lines in Fig. \ref{SI_figs/005_ramsey_shared_resonances_and_fit_comparison}a and Fig.~\ref{F3}a in the main text. The shared frequencies are $f_{r,1}=610.86\pm0.23$\,MHz and $f_{r,2}=640.83\pm0.24$\,MHz, where the uncertainty is from the local covariance of the joint fit. The amplitudes, damping times, and stretch exponents, are plotted against $f_{\rm RF}$ in Fig. \ref{SI_figs/005_ramsey_shared_resonances_and_fit_comparison}b-d. The extracted fit parameters fluctuate substantially, suggesting the fit may be underconstrained. However, further fit constraining (e.g. using shared damping times and exponents across components and/or traces) increased the fit residual significantly. The shared phase offset drifts with $f_{\rm RF}$ (Fig. \ref{SI_figs/005_ramsey_shared_resonances_and_fit_comparison}e), as expected for Ramsey experiments \cite{Vitanov2015}.

The important information here is the frequency difference. From the joint fit, $\Delta f_r=f_{r,2}-f_{r,1}=29.98\pm0.29$\,MHz. 

\begin{figure}[t]
    \centering
    \includegraphics[width=1\textwidth]{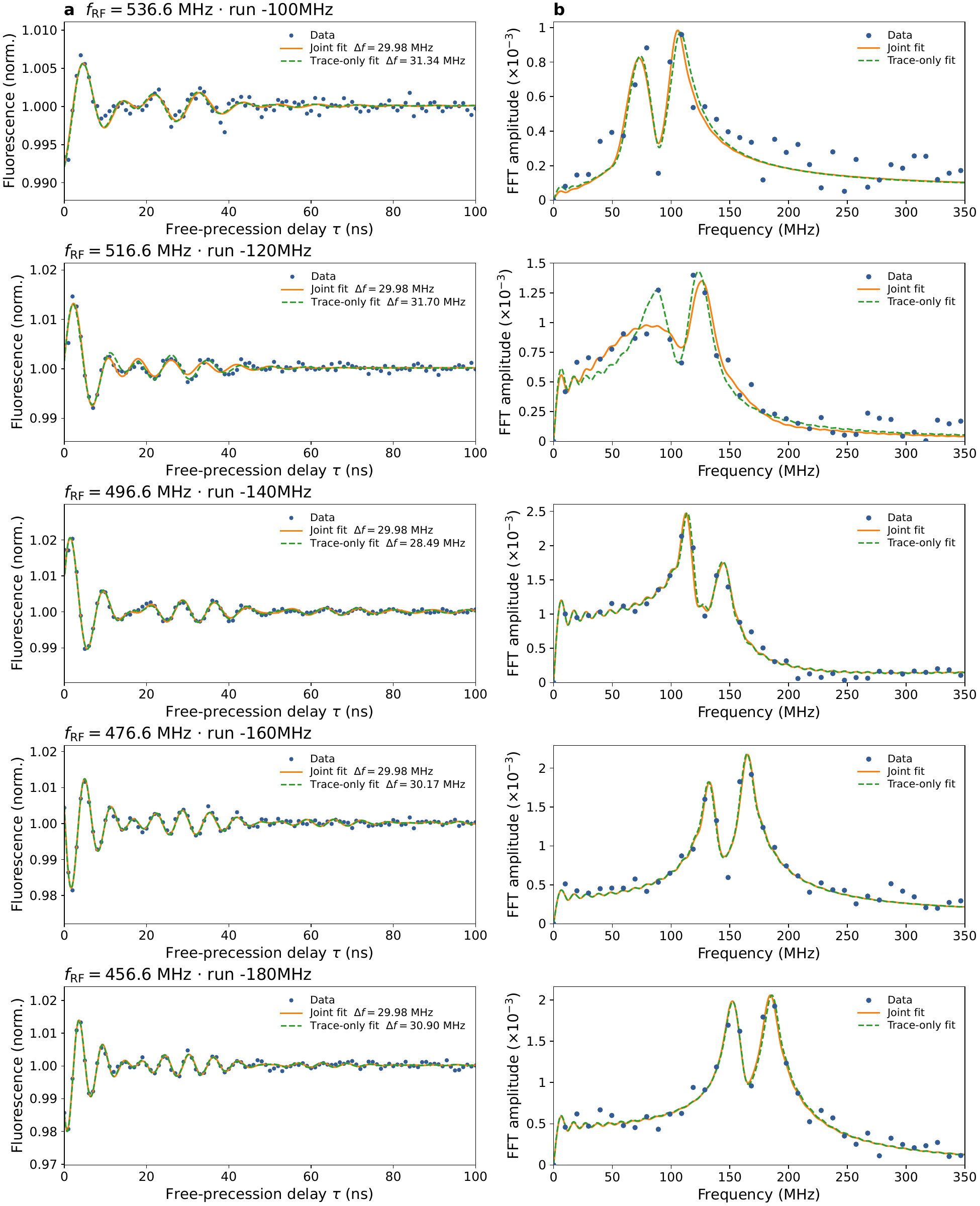}
    \caption{\textbf{FFT analysis of Ramsey traces.} a Ramsey traces for the 5 largest detunings. The orange solid lines are the joint fit (across all 10 traces). The dashed green lines are independent fits to the individual traces. The corresponding splitting $\Delta f_r$ is indicated in the legend. b FFT of the data and fits in a.} 
    \label{SI_figs/011_ramsey_joint_vs_trace_only_by_run}
\end{figure}

To test the accuracy of this value, we plot the 5 Ramsey traces with the largest detuning in Fig. \ref{SI_figs/011_ramsey_joint_vs_trace_only_by_run}a, along with the joint fit and individual fits for each trace, using the same fit function in Eq.~\ref{eq:Ramsey}. In Fig. \ref{SI_figs/011_ramsey_joint_vs_trace_only_by_run}b, we show the FFT of the same data and fits. The individual fits show marginal improvement over the joint fit, validating the joint fit model. The biggest difference is for the $f_{\rm RF}=516.6$\,MHz trace, where the joint fit appears to be out of phase with the data after about 20\,ns, as seen both in the time domain and the FFT. This may be due to drifts in the $B_0$ value across measurements, which were conducted over multiple days (and multiple samples, confirming good reproducibility overall). Nevertheless, the individual fits return splittings that are consistent within 2\,MHz, all falling within the range between $28-32$\,MHz. For instance, for the highest detuning ($f_{\rm RF}=456.6$\,MHz), the individual fit gives $\Delta f_r=30.90$\,MHz. To capture the variation in the estimates across the joint and individual fits, in the main text we reported a conservative range for the splitting, $\Delta f_r=30\pm2$\,MHz.  

We note that the ripples in the FFT of the fits are due to padding the free evolution times beyond the 0-100\,ns $\tau$ range measured with zeros, which was required to obtain a smooth curve. Instead of padding with zeros, we could use the extended fit function, but this leads to unrealistically sharp features due to long tails present in the fit for $\tau\gg100$\,ns.

\clearpage

\subsection{Hahn echo measurements}

\begin{figure}[h]
    \centering
    \includegraphics[width=1\textwidth]{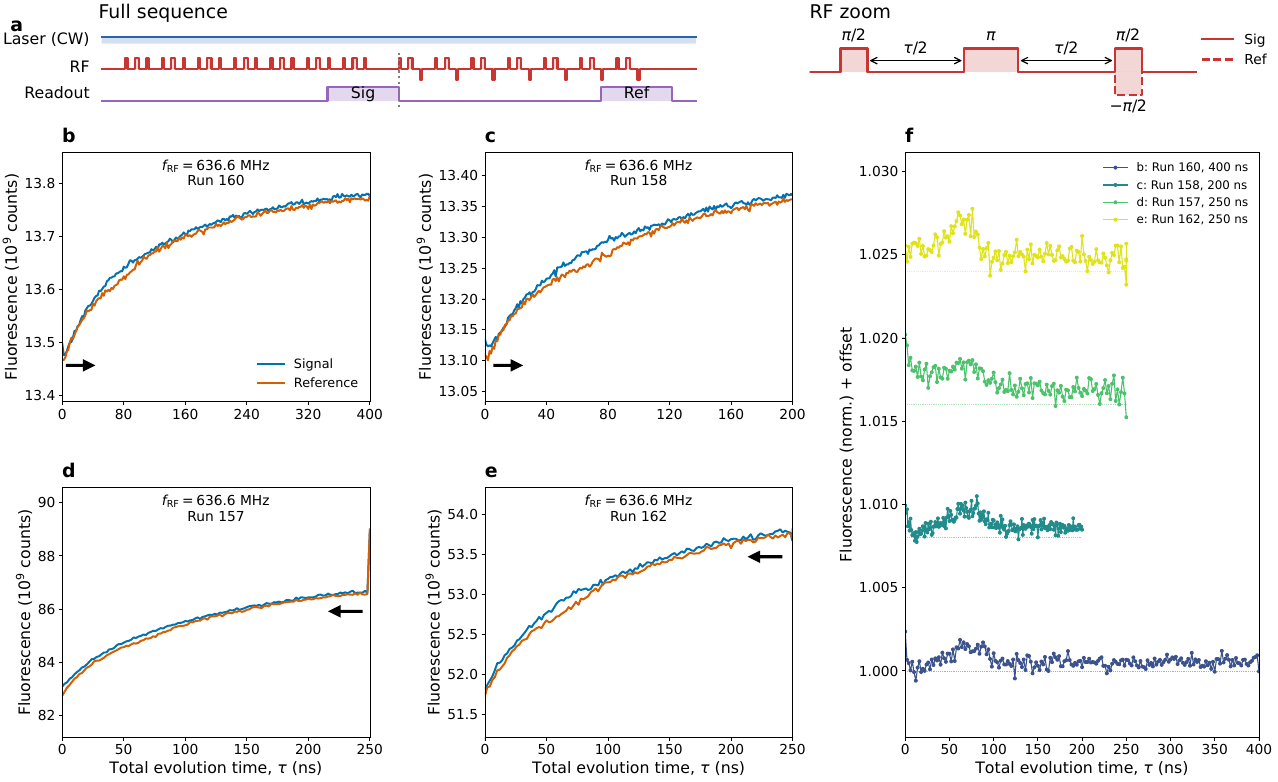}
        \caption{\textbf{Hahn echo data.} (a) Sequence diagram: the fluorescence is measured at the end of a 5\,s primary RF pulse train (signal) and at the end of a 5\,s secondary pulse train (reference). The reference RF sequence differs from the signal RF sequence only by the amplitude of the final $\pi/2$ pulse which is negative (i.e. a 180$^\circ$ phase offset). (b-e) Signal and reference measurements as a function of the total evolution time $\tau$. The different graphs correspond to different measurement runs across different days and samples. The black arrows indicate the direction of $\tau$ scanning. (f) Normalised signal/reference traces.} 
    \label{SI_figs/006_hahn_echo_signal_reference_and_normalised}
\end{figure}

The sequence diagram for the Hahn echo measurements is shown in Fig. \ref{SI_figs/006_hahn_echo_signal_reference_and_normalised}a. Like for Ramsey, we implemented pulse shaping and phase cycling of the last $\pi/2$ pulse to obtain a reference measurement for normalisation. The Hahn echo sequence is repeated $N=5\times10^6$ times with a $T_{\rm rep}=1\,$\textmu s repetition period, hence a total duration per block of $T{_{\rm tot}}=5$\,s. The fluorescence is integrated over the last 1.5\,s of each block. 

Fig. \ref{SI_figs/006_hahn_echo_signal_reference_and_normalised}(b)-(e) shows different measurement runs covering different $\tau$ ranges, taken across multiple days on different samples. Except for Run 162 shown in Fig.~\ref{SI_figs/006_hahn_echo_signal_reference_and_normalised}e and f (yellow trace) where a $t_{\pi}=7$\,ns was used, all other Hahn echo traces were performed using $t_{\pi}=5$\,ns. 

The normalised traces are shown in Fig. \ref{SI_figs/006_hahn_echo_signal_reference_and_normalised}f and all show the revival feature at around $\tau\approx70$\,ns (consistent with exchange coupling, see Sec. \ref{sec:HEsim}), demonstrating reproducibility across multiple samples over multiple days. It was noted that a large fluorescence decay is observed within the first 10 ns evolution time, which can be observed in the raw signal and reference traces in \ref{SI_figs/006_hahn_echo_signal_reference_and_normalised}b-c and is particularly pronounced for Run 160 in Fig. \ref{SI_figs/006_hahn_echo_signal_reference_and_normalised}f. Although a 60~s wait period was included after the laser was switched on, the initial fluorescence decay can still impact the start of the measurement, as observed previously in the Rabi traces in Fig.~\ref{SI_figs/01_rabi_signal_and_reference_all_powers_4x3}. To test this hypothesis, we reversed the measurement scan direction in \ref{SI_figs/006_hahn_echo_signal_reference_and_normalised}d-e, resulting in a more gradual decay in fluorescence within the first 10~ns evolution time, suggesting the initial fluorescence decay right after laser illumination is in fact artificially increased in the Hahn echo measurement. We thus select Run 157 to present in Fig.~\ref{F3}d in the main text. 

\clearpage

\subsection{Spin locking measurements} \label{sec:SL}

\begin{figure}[b]
    \centering
    \includegraphics[width=1\textwidth]{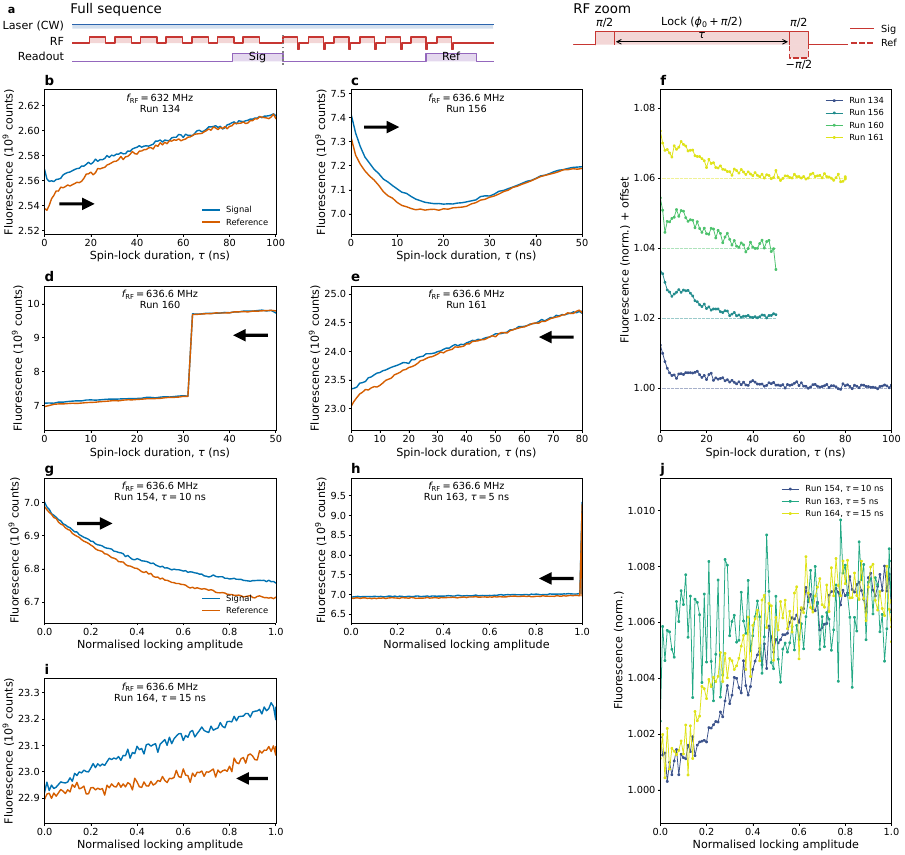}
        \caption{\textbf{Spin locking data.} (a) Sequence diagram: the fluorescence is measured at the end of a 5\,s primary RF pulse train (signal) and at the end of a 5\,s secondary pulse train (reference). The reference RF sequence differs from the signal RF sequence only by the amplitude of the final $\pi/2$ pulse which is negative (i.e. a 180$^\circ$ phase offset). (b)-(e) Raw signal and reference measurement traces as a function of the spin-lock duration $\tau$ for each individual run. (f) Normalised signal/reference traces from the data in (b)-(e). (g)-(i) Raw signal and reference traces as a function of the spin-lock pulse amplitude at fixed spin-lock pulse duration. The black arrows indicate the direction of the measurement scan. (j) Normalised signal/reference trace from the data in (g)-(i).} 
    \label{SI_figs/007_spin_locking_signal_reference_and_normalised}
\end{figure}

The sequence diagram for the spin locking pulse measurements is shown in Fig. \ref{SI_figs/007_spin_locking_signal_reference_and_normalised}a, with the usual pulse shaping and phase cycling implemented for normalisation. The timing parameters are as before: $N=5\times10^6$, $T_{\rm rep}=1\,$\textmu s, $T_{\rm tot}=5$\,s, fluorescence integrated over the last 1.5\,s of each block. The $\pi/2$ pulse length is $t_{\pi/2}=3.5$\,ns, which corresponds to a Rabi frequency of $\Omega_R=1/t_{2\pi}=71$\,MHz, where $t_{2\pi}=4t_{\pi/2}=14$\,ns. The RF amplitude during the spin-lock pulse is set the same as during the initial and final $\pi/2$ pulses, i.e. with a Rabi frequency of $\Omega_R=71$\,MHz. Thus, only the phase of the RF drive is changed during the spin-lock pulse, offset by $90^\circ$ relative to the $\pi/2$ pulses.  

Fig.~ \ref{SI_figs/007_spin_locking_signal_reference_and_normalised}b-e shows different measurement runs covering different $\tau$ ranges, taken across multiple days on different samples. The normalised traces are shown in Fig. \ref{SI_figs/007_spin_locking_signal_reference_and_normalised}f. Note that the large discontinuity observed in Run 160 in Fig.~ \ref{SI_figs/007_spin_locking_signal_reference_and_normalised}d is a result of stopping the acquisition early before scanning through the entire spin-lock pulse duration and has no effect on the results once normalised. All traces exhibit an initial single oscillation at around $\tau\sim10-15$\,ns, demonstrating reproducibility. This modulation may be related to the Rabi frequency since $1/\Omega_R=14$\,ns, although it was not reproduced by simulations with a simple model, see Sec. \ref{sec:HEsim}. As the spin-locking pulse duration is increased, the effective duty cycle of the entire RF pulse sequence also increases, which may introduce RF power induced heating. As a sanity check, measurement Runs 160 and 161 presented in Fig.~ \ref{SI_figs/007_spin_locking_signal_reference_and_normalised}d-e are performed in reverse, showing little difference in the normalised spin-locking curves in Fig.~ \ref{SI_figs/007_spin_locking_signal_reference_and_normalised}f, suggesting marginal RF heating at the low duty cycle ($<11\%)$ regime sampled.

Additionally, we performed amplitude scans with fixed spin-lock duration at $\tau=5,10, 15$\,ns. Namely, we increased the Rabi frequency from zero (i.e. no spin-lock pulse, equivalent to Ramsey sequence with fixed $\tau$) to its maximum value of $\Omega_R=1/t_{2\pi}=71$\,MHz, as shown in Fig.~ \ref{SI_figs/007_spin_locking_signal_reference_and_normalised}j. Individual raw signal and reference traces for each spin-lock duration are provided in Fig.~ \ref{SI_figs/007_spin_locking_signal_reference_and_normalised}g-i. Because the spin-locking sequence is sensitive to AC signals at a frequency matching the Rabi frequency, it can be used to perform spectroscopy of nuclear targets and may reveal a resonance for a particular Rabi frequency \cite{Loretz2013}. However, here we do not see an obvious feature, beyond the monotonic increase in fluorescence contrast, which is due to the coherence extension and decoupling from environmental noise as the stronger the spin-locking amplitude becomes the more efficiently it is to lock the spins to the transverse plane \cite{Rizzato2022}. 

\clearpage

\section{Measurements in human cells} \label{sec:cells}

\subsection{CW ODMR spectra via $B_0$ sweep}

\begin{figure}[b]
    \centering
    \includegraphics[width=1\textwidth]{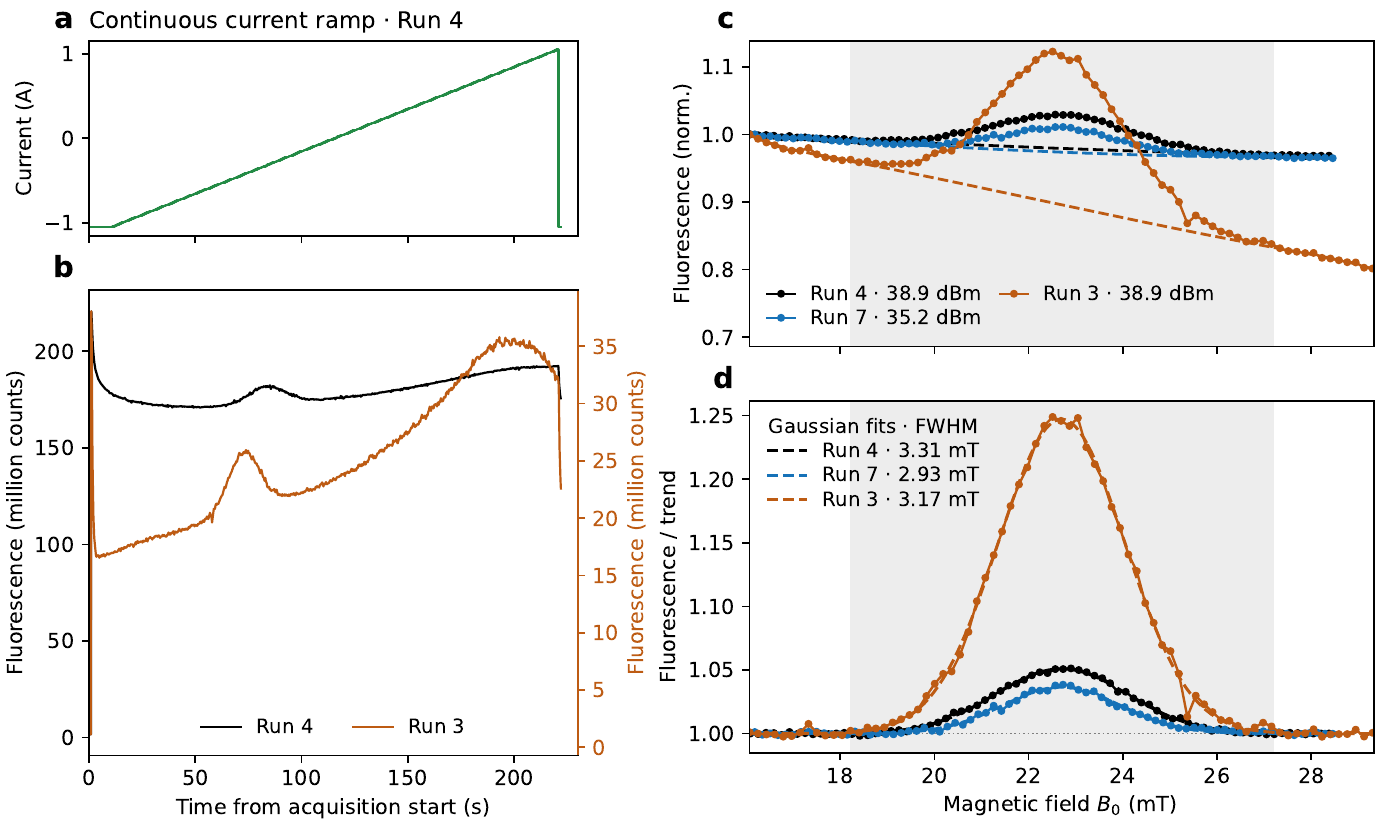}
        \caption{\textbf{CW ODMR spectra via $B_0$ sweep in human cells.} (a,b) Current (a) and raw fluorescence traces (b) as a function of time during a continuous current (hence $B_0$) ramp from -1.05 to +1.05\,A (corresponding roughly to +34\,mT to -4\,mT for Run 3), and back to -1.05\,A for 1\,s. The laser is turned on after 1\,s. An RF field at frequency $f_{\rm RF}=636$\,MHz is continuously applied. (c) Fluorescence plotted against $B_0$, including the data in (b) and another measurement from a different cell at lower RF power, zoomed in around the ESR. The dashed line is a spline fit to the background trend excluding the ESR region (shaded). Here the fluorescence traces are normalised to the first data point plotted. (d) Fluorescence traces normalised by their respective spline trend from (c). Solid lines are Gaussian fits.} 
    \label{SI_figs/fig_05_mammalian_cell_continuous_ramp_run_04}
\end{figure}

The raw data leading to Fig.~\ref{F4}b of the main text is shown in Fig. \ref{SI_figs/fig_05_mammalian_cell_continuous_ramp_run_04}a-b (Run 3, with Run 4 taken on a different cell on a different day to show reproducibility). A fluorescence trace was acquired from a single cell while ramping the current (and hence $B_0$) continuously (i.e. without interleaving with a $B_0=0$ reference) from +34\,mT down to $-4$\,mT, in 211 steps, with 1\,s per step. Upon turning the laser on at the start of the acquisition, the fluorescence decays as LLI populations build up. As seen in Fig. \ref{SI_figs/fig_05_mammalian_cell_continuous_ramp_run_04}b, the fluorescence then increases as $B_0$ is decreased, which allows us to attribute the increase primarily to the $B_0$ dependence, although we cannot rule out distortions due to background fluorescence trends. At the end of the $B_0$ ramp, the field is switched back to its initial value of $B_0=+34$\,mT and the fluorescence decreases again as expected by the MFE. We opted not to include a $B_0$ reference at each step to minimise the total measurement time, as the cells were found to lose their fluorescence significantly after typically 5 minutes.    

The curve in Fig.~\ref{F4}b of the main text is the fluorescence from Fig. \ref{SI_figs/fig_05_mammalian_cell_continuous_ramp_run_04}b (run 3) plotted against $B_0$, not including the first 10\,s of the acquisition which has visible fluorescence decay. In Fig. \ref{SI_figs/fig_05_mammalian_cell_continuous_ramp_run_04}c, we plot the same two curves on a reduced $B_0$ range around the ESR condition. We also include a third measurement (different cell again) taken at a lower RF power. Normalising by the background trend as before, we obtain the normalised ODMR spectra in Fig. \ref{SI_figs/fig_05_mammalian_cell_continuous_ramp_run_04}d. Gaussian fit to the data indicates a FWHM of 2.9\,mT at $P_{\rm RF}=35.2$\,dBm, similar to the purified solution case at the same RF power.

\subsection{Pulsed ODMR spectra via $f_{\rm RF}$ sweep}

\begin{figure}[b]
    \centering
    \includegraphics[width=1\textwidth]{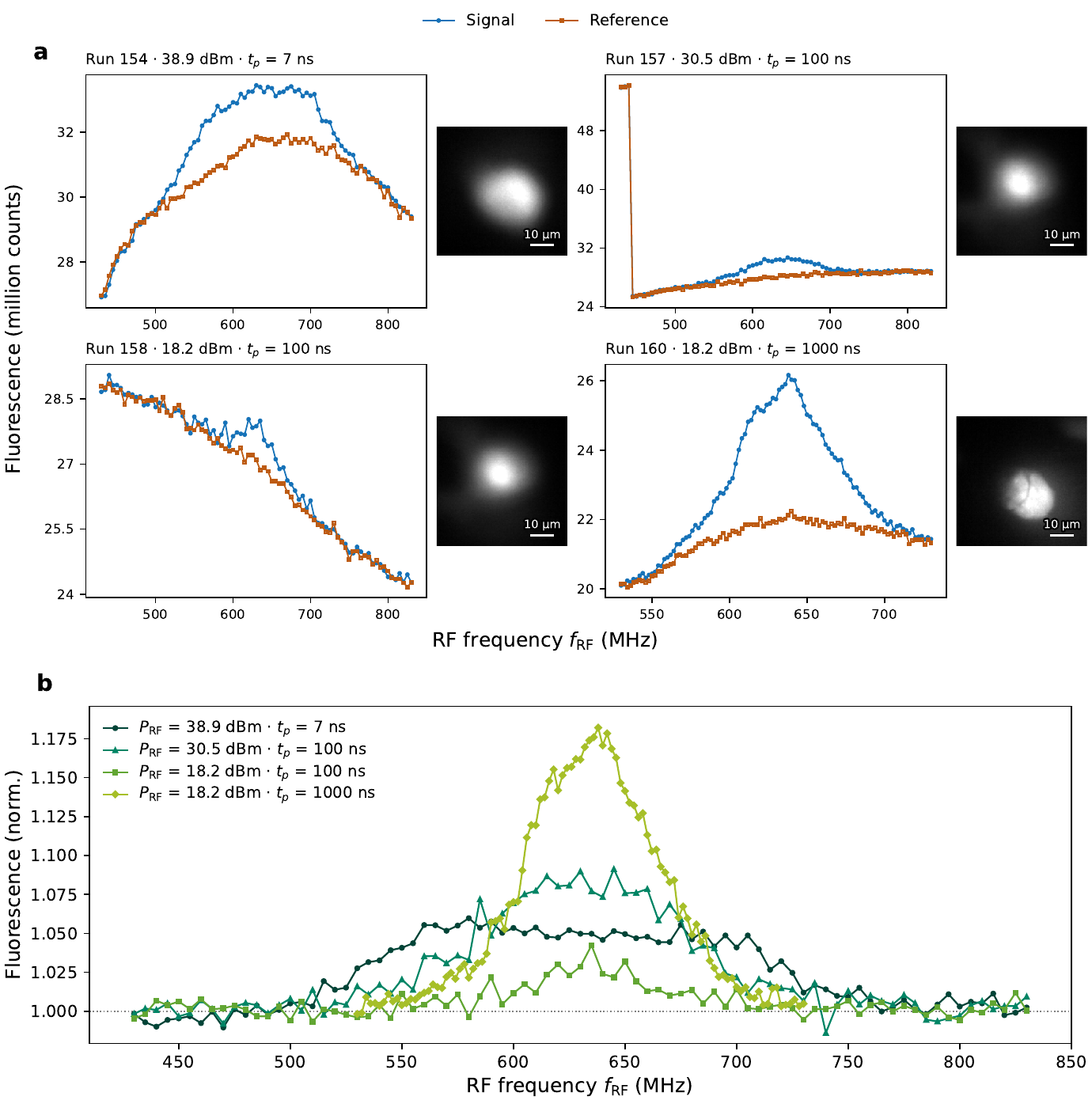}
        \caption{\textbf{Pulsed ODMR spectra via $f_{\rm RF}$ sweep in human cells.} (a) Each graph shows the signal and reference traces versus $f_{\rm RF}$, with an image of the cell measured on the side. (b) Normalised spectra based on the data in (a), with the RF power and pulsed duration indicated in the legend.} 
    \label{SI_figs/fig_04_mammalian_cell_podmr_raw_and_fluorescence}
\end{figure}

Prior to Rabi measurements, to help determine appropriate parameters for the QSCA protocol, we recorded pulsed ODMR spectra via sweeping the RF frequency $f_{\rm RF}$. Fig. \ref{SI_figs/fig_04_mammalian_cell_podmr_raw_and_fluorescence}a,b show the raw data and normalised spectra respectively, for a few different puled duration and RF power conditions.  The static field was kept constant to $B_0=22.7$\,mT. The following parameters selected for the QSCA protocol were found to retain a good contrast for pulsed compared to CW measurements: pulse repetition period $T_{\rm rep}=1\,$\textmu s, $N=2\times10^6$ RF pulses per step ($f_{\rm RF}$ value), total time per step $T_{\rm tot}=NT_{\rm rep}=2\,$s. Each 2\,s block with the RF pulse train is followed by a 2\,s no-RF reference block. The fluorescence is averaged over the last 0.6\,s (i.e. last 30\%) of each block to form the signal and reference traces. Note that the large discontinuity observed in Run 157 in Fig. \ref{SI_figs/fig_04_mammalian_cell_podmr_raw_and_fluorescence}a is a result of stopping the acquisition early before scanning through the entire RF frequency list. This does not impact the overall result, as evident in the normalised traces presented in Fig. \ref{SI_figs/fig_04_mammalian_cell_podmr_raw_and_fluorescence}b. For the high RF power pODMR spectrum, the doublet structure discussed earlier in Sec. \ref{sec:pODMR} was also observed. Fig. \ref{SI_figs/fig_04_mammalian_cell_podmr_raw_and_fluorescence}a also shows the fluorescence image of each cell measured. The fluorescence is summed across the entire image to form the traces plotted in the graphs. Note that the cells sometimes appear blurry due to sample drifts during the acquisition. 

\subsection{Rabi measurements}

\begin{figure}[b]
    \centering
    \includegraphics[width=1\textwidth]{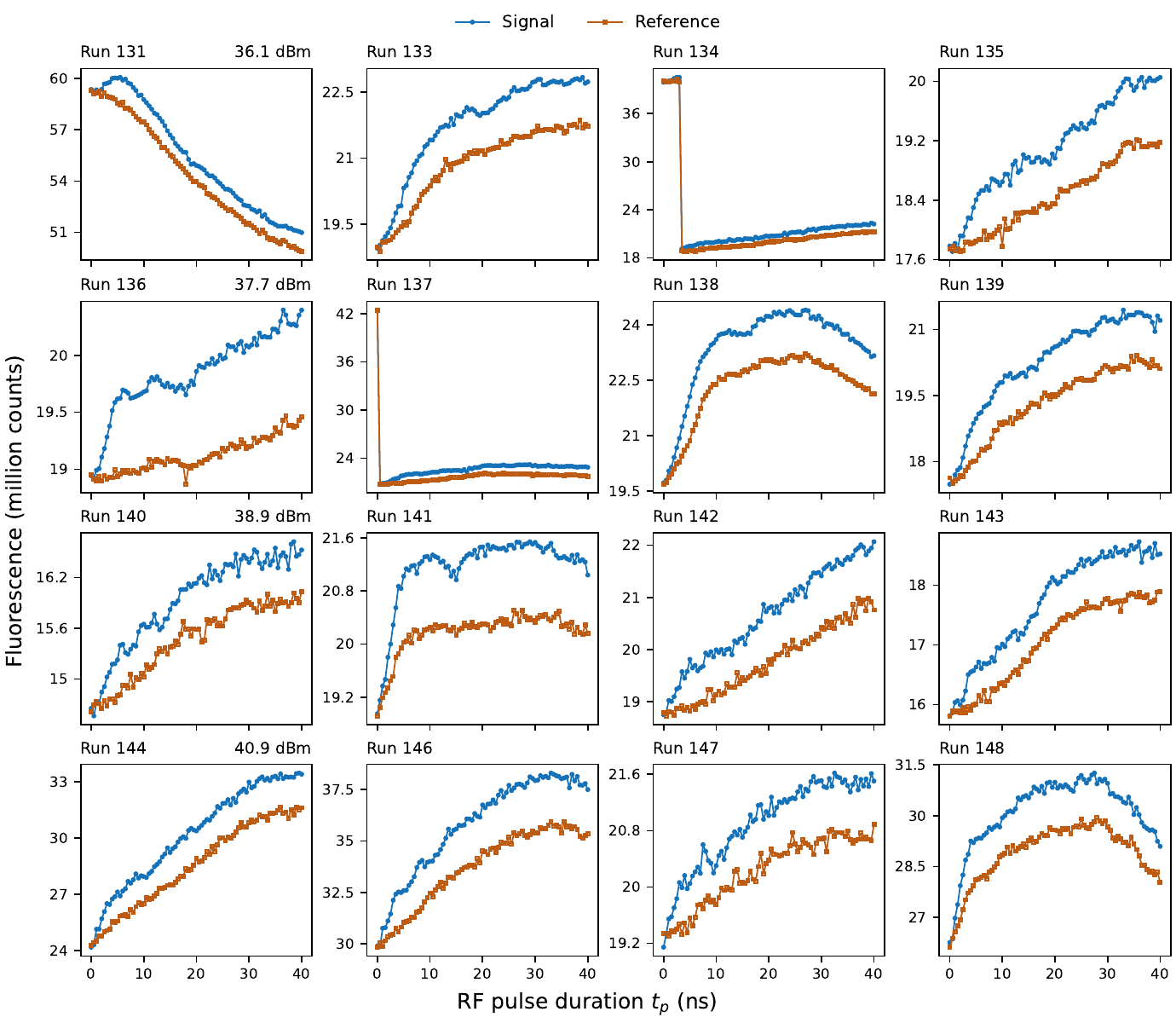}
        \caption{\textbf{Raw data for Rabi measurement in human cells.} Each graph shows the signal and reference traces versus pule duration $t_p$ for one cell, with each row corresponding to a given RF power $P_{\rm RF}$.} 
    \label{SI_figs/fig_03_mammalian_cell_rabi_raw_all_powers}
\end{figure}

\begin{figure}[b]
    \centering
    \includegraphics[width=1\textwidth]{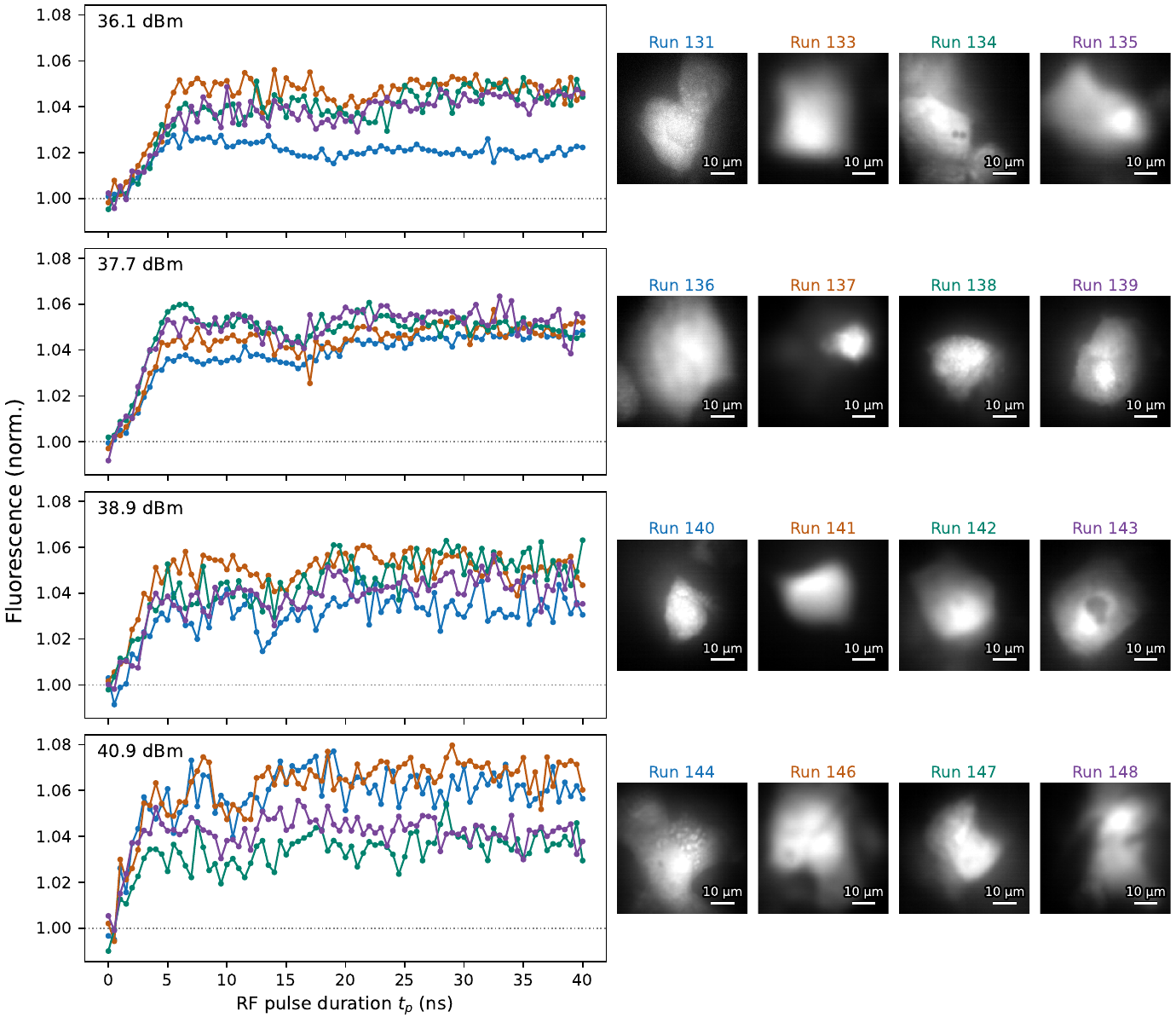}
        \caption{\textbf{Normalised Rabi traces for individual human cells.} The graph shows the signal/reference ratio for the four cells measured at each RF power, with the corresponding images next to it.} 
    \label{SI_figs/fig_02_mammalian_cell_rabi_traces_and_fluorescence}
\end{figure}

The raw data leading to Fig.~\ref{F4}c of the main text is plotted in Fig. \ref{SI_figs/fig_03_mammalian_cell_rabi_raw_all_powers}, showing the signal (with RF pulse train) and reference (no RF) traces versus pulse duration $t_p$. The static field and RF frequency were kept constant to $B_0=22.7$\,mT and $f_{\rm RF}=636$\,MHz, respectively. The parameters of the QSCA protocol were identical to the pulsed ODMR case: pulse repetition period $T_{\rm rep}=1\,$\textmu s, $N=2\times10^6$ RF pulses per step ($f_{\rm RF}$ value), total time per step $T_{\rm tot}=NT_{\rm rep}=2\,$s. Each 2\,s block with the RF pulse train is followed by a 2\,s no-RF reference block. The fluorescence is averaged over the last 0.6\,s (i.e. last 30\%) of each block to form the signal and reference traces. Again, the discontinuities observed for some measurement runs in Fig. \ref{SI_figs/fig_03_mammalian_cell_rabi_raw_all_powers} are due to prematurely stopping the acquisition before completing the entire RF pulse duration scan, which has no effect on the normalised data.  

Fig. \ref{SI_figs/fig_02_mammalian_cell_rabi_traces_and_fluorescence} shows the normalised signal/reference traces of each cell measured, grouped by RF power, alongside images of the corresponding cells. The solid lines in Fig.~\ref{F4}c of the main text correspond to the mean of the four normalised traces at each RF power, and the shaded regions represent $\pm$ one standard deviation across the four cells.

\clearpage

\subsection{Ramsey measurements}

\begin{figure}[b]
    \centering
    \includegraphics[width=1\textwidth]{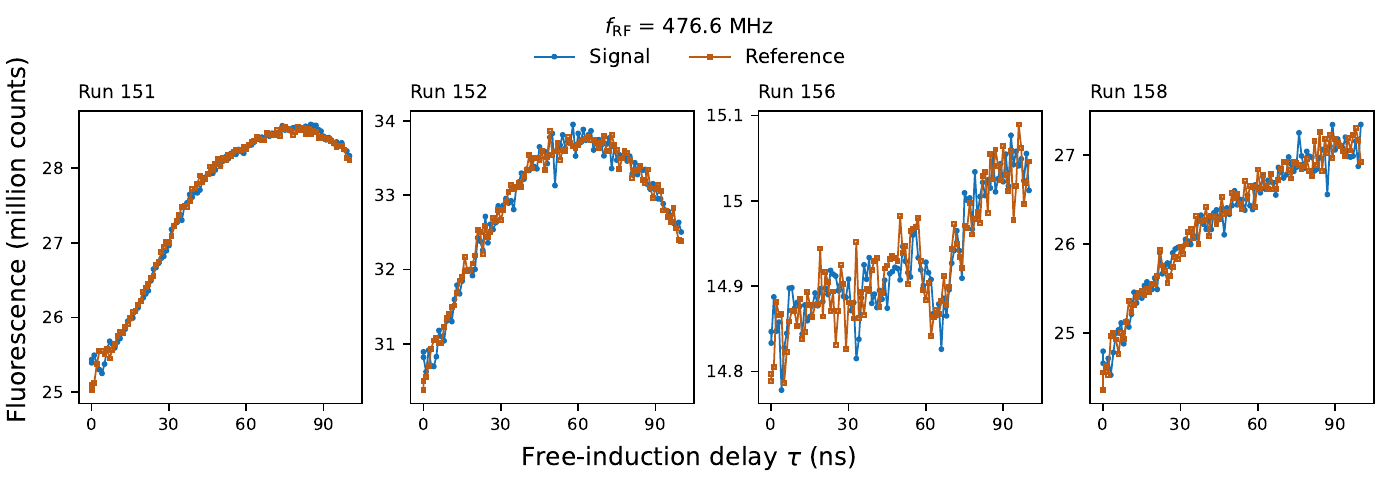}
        \caption{\textbf{Raw data for Ramsey measurement in human cells.} Each graph shows the signal and reference traces versus pulse duration $t_p$ for one cell, for RF driving frequency $f_{\rm RF}=476.6$\,MHz.} 
    \label{SI_figs/fig_12_mammalian_cell_ramsey_raw_476p6_mhz}
\end{figure}

\begin{figure}[t]
    \centering
    \includegraphics[width=1\textwidth]{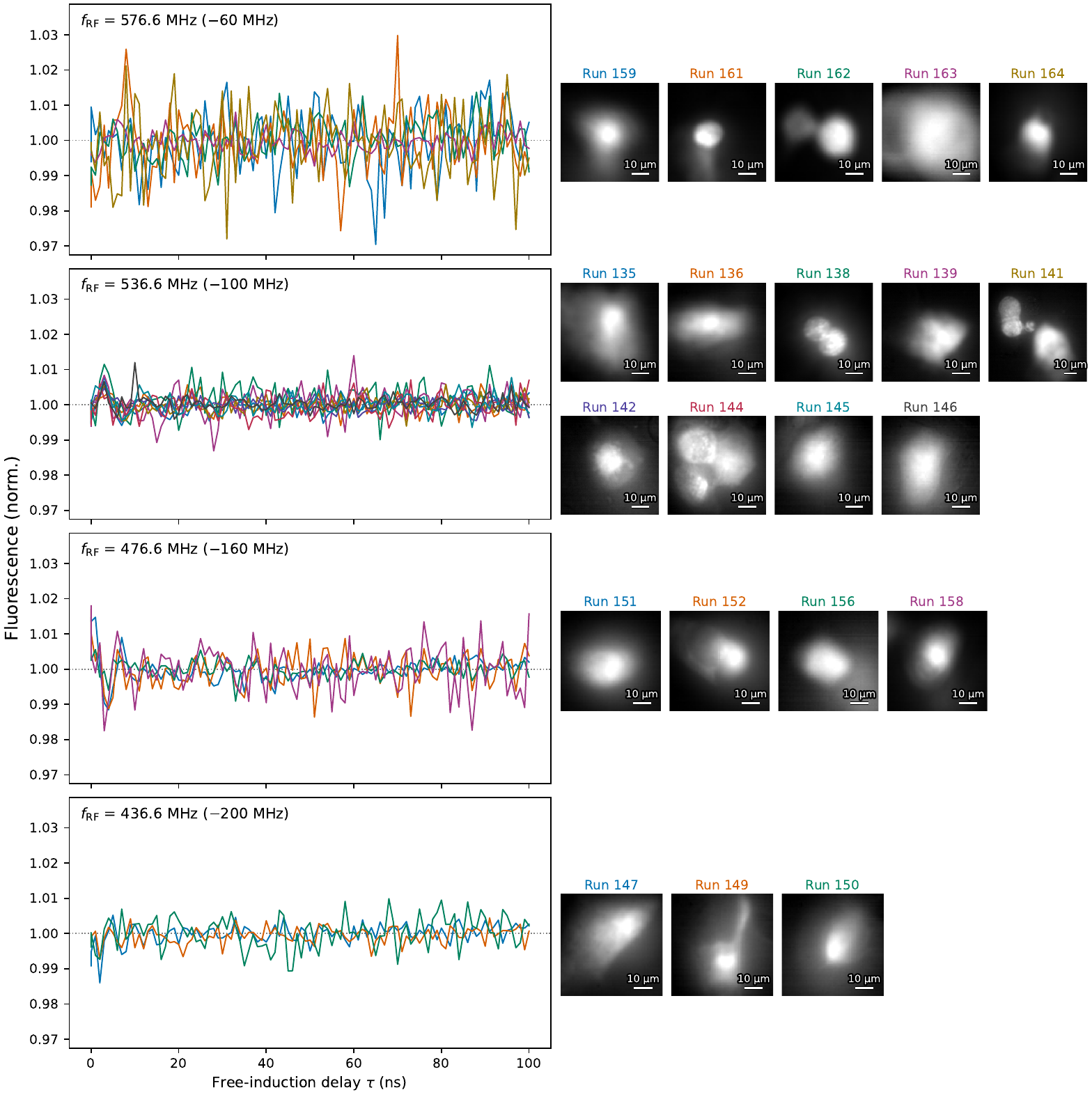}
        \caption{\textbf{Normalised Ramsey traces for individual human cells.} Each graph shows the signal/reference ratio for the individual cells measured at each $f_{\rm RF}$ value, with the corresponding images next to it.} 
    \label{SI_figs/fig_07_mammalian_cell_ramsey_traces_and_fluorescence}
\end{figure}

\begin{figure}[t]
    \centering
    \includegraphics[width=1\textwidth]{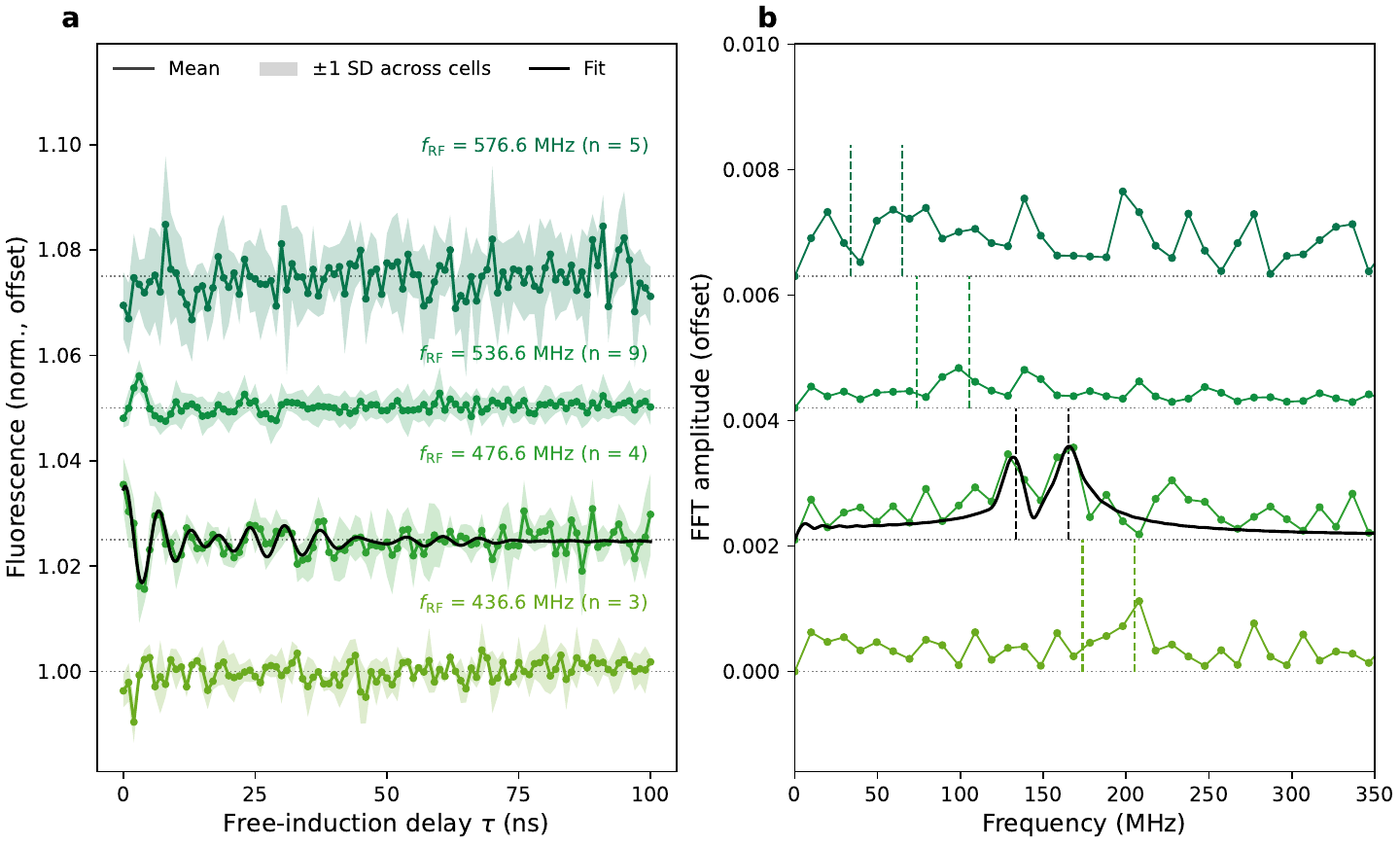}
        \caption{\textbf{Ramsey data analysis in human cells.} (a) Ramsey traces for the different $f_{\rm RF}$ values, showing mean $\pm$ standard deviation across the different cells measured. A two-frequency fit is added to the $f_{\rm RF}=476.6$\,MHz trace (thick black line). (b) FFT of the mean data in (a). The black solid line is the FFT of the fit in (a) for the $f_{\rm RF}=476.6$\,MHz case. The vertical dashed lines show the expectation for the other traces assuming the doublet inferred from the $f_{\rm RF}=476.6$\,MHz data is simply shifted following $f_{\rm RF}$.} 
    \label{SI_figs/fig_08_mammalian_cell_ramsey_mean_and_std}
\end{figure}

The raw data leading to Fig.~\ref{F4}d of the main text is shown in Fig. \ref{SI_figs/fig_12_mammalian_cell_ramsey_raw_476p6_mhz}, showing the signal and reference (differing by the phase of the last $\pi/2$ pulse) traces versus free-induction interval $\tau$. The static field and RF frequency were kept constant to $B_0=22.7$\,mT and $f_{\rm RF}=476.6$\,MHz, respectively, detuned by roughly $-160$\,MHz from the central resonance seen in the ODMR spectra, $f_r\approx636$\,MHz. The parameters of the QSCA protocol were identical to the Rabi case: pulse repetition period $T_{\rm rep}=1\,$\textmu s, $N=2\times10^6$ RF pulses per step ($f_{\rm RF}$ value), total time per step $T_{\rm tot}=NT_{\rm rep}=2\,$s. Each 2\,s block with the RF pulse train is followed by a 2\,s no-RF reference block. The fluorescence is averaged over the last 0.6\,s (i.e. last 30\%) of each block to form the signal and reference traces.   

The normalised traces (signal/reference ratio) are plotted in Fig. \ref{SI_figs/fig_07_mammalian_cell_ramsey_traces_and_fluorescence}, including not only the $f_{\rm RF}=476.6$\,MHz case but also a set of 3 other $f_{\rm RF}$ detuning values. The corresponding fluorescence image of each corresponding cell is also shown. Taking the mean and standard deviation across all cells for each $f_{\rm RF}$ detuning value, we obtain the traces in Fig. \ref{SI_figs/fig_08_mammalian_cell_ramsey_mean_and_std}a. While some structure is visible in the $f_{\rm RF}=536.6$\,MHz and $f_{\rm RF}=436.6$\,MHz traces, only the $f_{\rm RF}=476.6$\,MHz trace had a sufficient SNR to allow a reliable fit. 

The two-frequency fit of the $f_{\rm RF}=476.6$\,MHz trace using Eq. \ref{eq:Ramsey} is plotted as a solid black line. The two resonance frequencies are found to be $f_{r,1}\approx610.34$\,MHz and $f_{r,2}\approx641.76$\,MHz, with a splitting $\Delta f_r=31.42$\,MHz. To estimate the uncertainty, we similarly fit the 4 individual single-cell traces shown in Fig. \ref{SI_figs/fig_07_mammalian_cell_ramsey_traces_and_fluorescence}, which gives a mean splitting of 31.0\,MHz and a standard deviation of 5.3\,MHz. Therefore, we reported the splitting as $\Delta f_r=31\pm5$\,MHz in the main text. 

In Fig. \ref{SI_figs/fig_08_mammalian_cell_ramsey_mean_and_std}b, we plot the FFT of the mean traces for all $f_{\rm RF}$ detuning values. From the two resonance frequencies $f_{r,1}$ and $f_{r,2}$ inferred from the fit of the $f_{\rm RF}=476.6$\,MHz trace, we can predict the positions of the doublet in the FFT of the other traces by simply shifting the doublet by the amount of relative detuning of $f_{\rm RF}$. These predicted locations are indicated by vertical dashed lines in Fig. \ref{SI_figs/fig_08_mammalian_cell_ramsey_mean_and_std}b and somewhat line up with some of the structures in the data, but clearly the SNR is insufficient to reliably analyse these other traces.

\clearpage
\subsection{Comparison to control cells}
\begin{figure}[h!]
    \centering
    \includegraphics[width=\linewidth]{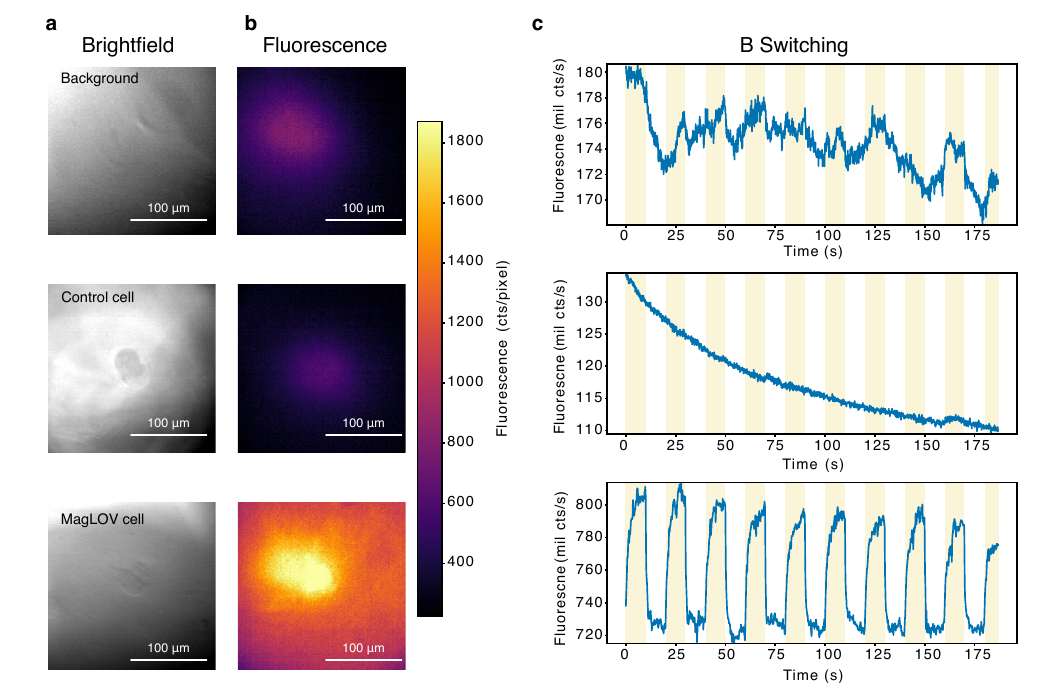}
    \caption{\textbf{Comparison to control cells not expressing MagLOV2 and background.} (a) Brightfield comparisons of an area without cells, with control cells not expressing MagLOV2, and cells that are expressing MagLOV2. (b) Corresponding fluorescence images. (c) Corresponding MFE traces, with the yellow shading indicating when the magnetic field is turned on ($B_0=34$\,mT). There is only an MFE present in the cells that are expressing MagLOV2. Note that background subtraction has not been performed on any of the MFE traces. All data were taken with the same laser intensity, camera exposure time, and B-field strengths. }
    \label{fig:SI_Blanks}
\end{figure}

To ensure that the fluorescence signal obtained from cell measurements was not due to autofluorescence or MagLOV2 that had escaped the cell membrane, we performed MFE measurements on a background area of the MagLOV2 U2OS sample, as well as a control sample of U2OS cells that had not been transfected with MagLOV2. 
Fig. \ref{fig:SI_Blanks}a and b show brightfield and fluorescence images of the background, control, and MagLOV2 expressing cells. All measurements were performed with the same conditions (laser power, exposure time and $B_0$ strength). Both the background and control cell exhibit similarly low levels of fluorescence, likely coming from the glass coverslip at the bottom of the well-plate or the cell culturing media. The cell expressing MagLOV2 however is considerably brighter and clearly shows an MFE, in contrast to the other two conditions which do not show any response to the applied $B_0$ (Fig. \ref{fig:SI_Blanks}c). It should be noted that the data has been cropped to show only the behaviour during the switching period and hence the initial fluorescence quenching behaviour observed for MagLOV2 is not shown. The fluorescence decay evident for the control cell may be bleaching of the autofluorescence signal. 

\clearpage

\section{Analysis of the photokinetics of MagLOV2}
\label{SI:modelling}

\begin{figure}[b]
    \centering
    \includegraphics[width=1\textwidth]{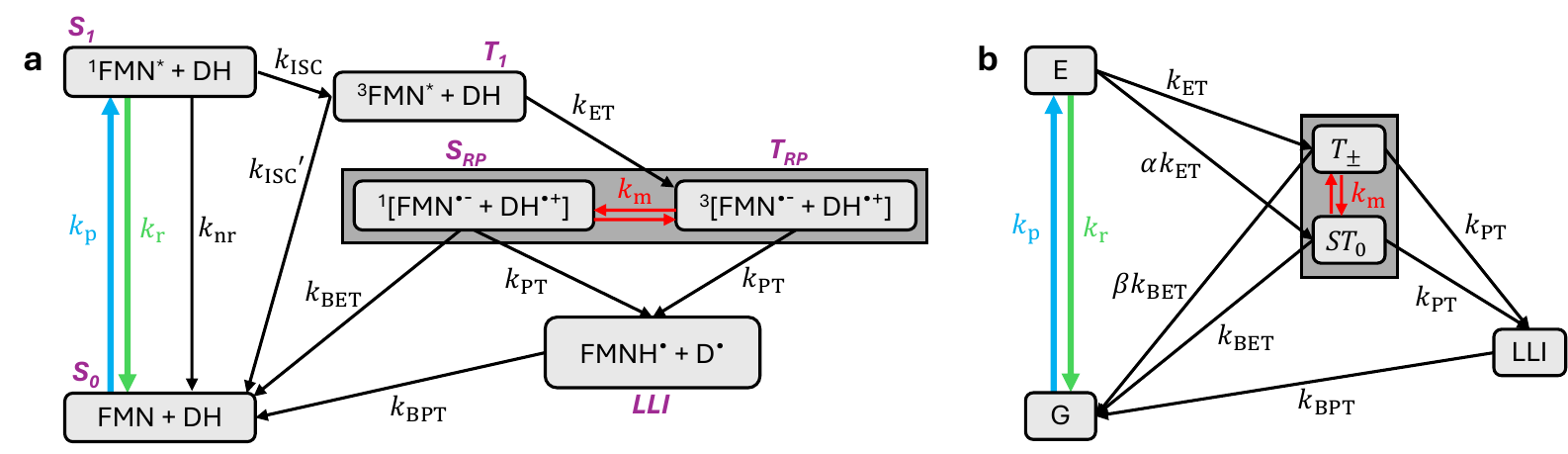}
    \caption{\textbf{Photokinetic models for MagLOV2.} (a) Model of the radical pair photosystem in MagLOV2 as described in Ref. \cite{Abrahams2026}. FMN refers to the flavin mononucleotide cofactor, D to the electron donor (an amino acid residue), and H indicates a protonated state. The asterix ($^*$) indicates an excited electronic state, and the dot ($^\bullet$) an unpaired electron. (b) Simplified model where the state $^3$FMN$^*$ is ignored, and the radical pair states are defined in terms of their singlet content: pure triplet states $T_\pm$, and mixed zero-moment singlet-triplet states $ST_0$. The transition rates are generalised to allow for non-zero branching ratios $\alpha$ and $\beta$. LLI: long-lived intermediate.} 
    \label{SI_figs/SI_kinetic_model}
\end{figure}

In this section, we report on experiments and simulations which together provided us with a quantitative understanding of the spin-dependent photokinetics of the MagLOV2 protein. This understanding then allowed us to simulate the QSCA protocol for various RF pulse sequences, including the simulations shown in Fig.~\ref{F1}f and Fig.~\ref{F2}d,e of the main text, as well as supporting simulations presented in Sec.~\ref{sec:pulsed_sims}.

\subsection{Photokinetic model}

The radical pair photosystem in MagLOV2 and other protein systems is generally described by a 6-level model such as that shown in Fig.~\ref{SI_figs/SI_kinetic_model}a \cite{Abrahams2026,Evans2013,Kattnig2016,Dejean2020,Xiang2025}. In the ground state ($S_0$), the donor D is in a protonated state (labelled DH). Upon light excitation at rate $k_{\rm p}$, the FMN cofactor is promoted to a spin-singlet state ($^1$FMN$^*$). This excited state ($S_1$) can relax back to the ground state by emitting a fluorescence photon at rate $k_r$, with possibly a competing non-radiative decay at rate $k_{\rm nr}$. Alternatively, it can undergo an intersystem crossing (ISC) to a spin-triplet state ($^3$FMN$^*$) at a rate $k_{\rm ISC}$. This rate is assumed to be $k_{\rm ISC}\ll k_{\rm r}$, i.e. the system goes through many optical cycles before it undergoes ISC. 

From this $T_1$ state, the FMN may relax directly back to the ground state via a return ISC at rate $k_{\rm ISC}'$. We note that varying $k_{\rm ISC}'$ can explain the effects of a higher temperature observed in Fig. \ref{SI_figs/fig_036_integrated_pl_concatenated_rf_labels}, see discussion in the corresponding section.  But for simplicity, in the following analysis we will take $k_{\rm nr}=k_{\rm ISC}'=0$ because the exact value of these two rates (assuming they are constant) makes no observable difference in our fluorescence-based measurements. This is because we do not have a calibrated measurement of the fluorescence rate for a single protein, nor of the absorption cross-section (i.e. the link between laser intensity and the pumping rate $k_{\rm p}$). In other words, the values of $k_{\rm nr}$ and $k_{\rm ISC}'$ affect the absolute photon rate a single protein would produce at saturation ($k_p\rightarrow\infty$) and the pumping rate $k_p$ required to reach this saturation. However, since we have no way to precisely compare these to experiments, we choose arbitrary values for these rates ($k_{\rm nr}=k_{\rm ISC}'=0$) that will set the fluorescence rate and $k_p$ scales in the simulations, without losing any generality.  

The $T_1$ state then decays to form the radical pair state via the transfer of an electron from donor D to the FMN, with rate $k_{\rm ET}$. The radical pair can exist in two different spin multiplicities: a singlet state (denoted as $S_{\rm RP}$ in Fig. \ref{SI_figs/SI_kinetic_model}a) where the spin wavefunction is anti-symmetric under electron exchange, $|S\rangle$; and a triplet state (denoted as $T_{\rm RP}$) where the spin wavefunction is symmetric under electron exchange, with three possible magnetic moments, $|T_0\rangle$, $|T_+\rangle$, $|T_-\rangle$. These four spin states can be expressed in the product basis (i.e. in terms of the $S_z$ eigenstates) as:
\begin{equation}
\begin{aligned}
|S\rangle   &= \frac{1}{\sqrt{2}}\left(\lvert\uparrow\downarrow\rangle - \lvert\downarrow\uparrow\rangle\right) \\
|T_0\rangle &= \frac{1}{\sqrt{2}}\left(\lvert\uparrow\downarrow\rangle + \lvert\downarrow\uparrow\rangle\right) \\
|T_+\rangle &= \lvert\uparrow\uparrow\rangle \\
|T_-\rangle &= \lvert\downarrow\downarrow\rangle
\end{aligned}
\label{eq:singlet-triplet}
\end{equation}

Spin selection rules for electronic transitions depend primarily on the spin multiplicity. In particular, the electron transfer should normally conserve spin multiplicity and so the radical pair is generally assumed to be born in the triplet state $T_{\rm RP}$. Likewise, the back electron transfer with rate $k_{\rm BET}$, where the electron transfers from the FMN back to the donor, is generally assumed to be only allowed for the singlet state of the radical pair, $S_{\rm RP}$, because the ground state is assumed to be a spin singlet. Additionally, the radical pair (regardless of spin state) may undergo protonation and/or deprotonation reactions, resulting in a long-lived intermediate (LLI), which returns to the ground state via slow redox reactions \cite{Abrahams2026}. There may be multiple possible LLIs with different rates, but for simplicity we consider a single LLI with rates $k_{\rm PT}$ (proton transfer, from the primary radical pair) and $k_{\rm BPT}$ (back proton transfer, to the ground state), which could correspond, for instance, to the direct proton transfer from donor to FMN, and back. 

The MFE can be modelled by introducing a two-way spin-mixing rate $k_{\rm m}$ between $S_{\rm RP}$ and $T_{\rm RP}$. In the absence of a magnetic field, $S_{\rm RP}$ and $T_{\rm RP}$ are quasi-degenerate and therefore $k_m$ is high, whereas under a static magnetic field the degeneracy is lifted and so $k_m$ is reduced. However, to model the effect of RF driving, and without adding more complexity to the model, a more accurate picture is to consider the non-zero-magnetic-moment $|T_+\rangle$ and $|T_-\rangle$ states together as one effective state (denoted as $|T_\pm\rangle$), and the zero-magnetic-moment states $|S\rangle$ and $|T_0\rangle$ as the other effective state (denoted as $|ST_0\rangle$). In the presence of a magnetic field, $|T_\pm\rangle$ has a pure triplet character, while $|ST_0\rangle$ has a mixed singlet-triplet character. The rationale is that $|S\rangle$ and $|T_0\rangle$ are generally not eigenstates because the two electrons experience their own independent hyperfine fluctations, and so $|S\rangle$ and $|T_0\rangle$ are generally mixed. In the case where these hyperfine fluctuations dominate over electron spin-spin interactions (exchange and dipolar coupling), the eigenstates are the product states \cite{Boehme2003}
\begin{equation}
\begin{aligned}
\lvert\uparrow\downarrow\rangle &= \frac{1}{\sqrt{2}}\left(|T_0\rangle + |S\rangle\right) \\
\lvert\downarrow\uparrow\rangle &= \frac{1}{\sqrt{2}}\left(|T_0\rangle - |S\rangle\right)
\end{aligned}
\end{equation}
which both have exactly 50\% singlet character and 50\% triplet character. Therefore, the eigenstates can be packaged together into one effective state with unified transition states in and out of the radical pair. Likewise, even though the RF field only couples the $|T_+\rangle$ and $|T_-\rangle$ states to $|T_0\rangle$, because the product states $\lvert\uparrow\downarrow\rangle$ and $\lvert\downarrow\uparrow\rangle$ are both 50\% $|T_0\rangle$, their populations will evolve equally under RF driving.     

This leads us to the simplified 5-level model shown in Fig. \ref{SI_figs/SI_kinetic_model}b. The two spin states of the radical pair are now our effective spin states $|T_\pm\rangle$ and $|ST_0\rangle$. We also removed the $^3$FMN$^*$ state, as will be justified shortly. With the new definition of effective spin states, the rates can be defined as follows. $k_{\rm ET}$ is the rate from the excited state E to $|T_\pm\rangle$. The rate from E to $|ST_0\rangle$ is parametrised as $\alpha k_{\rm ET}$, where $\alpha$ is a factor characterising the spin selectivity of the overall ISC and electron transfer process. For a purely triplet-born radical pair, we may assume $\alpha=0.5$ given $|ST_0\rangle$ is 50\% triplet. We will use this value $\alpha=0.5$ in the following, but it does not actually play an important role. Even when $\alpha=1$, where the radical pair is born without initial spin polarisation (a.k.a. spin correlation), we obtain similar results, because the spin polarisation is primarily produced by the spin imbalance in the decay rates {\it out of} the radical pair. The latter is characterised by the factor $\beta$, such that the decay rate from $|ST_0\rangle$ to the ground state G is $k_{\rm BET}$, and the decay rate from $|T_\pm\rangle$ to G is $\beta k_{\rm BET}$. $\beta$ should be small since the transition is nominally spin-forbidden. For simplicity, we will take $\beta=0$. In effect, the MFE contrast is related to the product of the branching ratios, $\alpha\beta$, which should be either $\alpha\beta\ll1$ (which is the case for MagLOV2) or $\alpha\beta\gg1$ to produce a large MFE \cite{Robertson2025}.           

The effect of the static magnetic field is still governed by the two-way spin mixing rate $k_{\rm m}$, which now has a more explicit physical meaning: at high $B_0$, it corresponds to the spin-lattice relaxation time which couples $|T_\pm\rangle$ to $|T_0\rangle$; while $k_{\rm m}$ is increased at low $B_0$ as hyperfine interactions become dominant over the Zeeman splitting between $|T_\pm\rangle$ and $|T_0\rangle$ \cite{Aiello2026}. To model RF driving, we can use the same parameter $k_{\rm m}$, where the presence of a resonant RF field increases $k_{\rm m}$ since it couples $|T_\pm\rangle$ and $|T_0\rangle$. Later, the kinetic model will be extended to include a quantum treatment of the RF-spin interaction, as required to model the coherent control and spectroscopy experiments. 

In the simplified model depicted in Fig. \ref{SI_figs/SI_kinetic_model}b, we removed the $^3$FMN$^*$ state for simplicity, given that doing so makes no observable difference to the predictions of the model. Indeed, just like the arbitrary choice $k_{\rm nr}=k_{\rm ISC}'=0$ discussed earlier, the rates in and out of the $^3$FMN$^*$ state only affect the fluorescence rate and $k_p$ scales in the simulations, which are not calibrated in our experiments. Therefore, removing the $^3$FMN$^*$ state from the model removes the rate $k_{\rm ISC}$, which is unknown, and leaves only $k_{\rm ET}$ in the excited state to radical pair pathway, without losing any generality. The exact value for $k_{\rm ET}$ itself also makes no observable difference to the outputs of the model. Therefore, we fix it to an arbitrary value of $k_{\rm ET}=3\times10^4\,{\rm s}^{-1}$. This value corresponds roughly to the inverse of the lifetime of $^3$FMN$^*$ measured from transient absorption measurements in iLOV, a protein with a similar MFE response to MagLOV2 \cite{Meng2026}.  
The radiative rate $k_{\rm r}$ can be determined from fluorescence lifetime measurements. This lifetime was measured to be about 3.2\,ns for a purified solution of MagLOV2 fast in Ref. \cite{Abrahams2026}, and so here we will use $k_{\rm r}=3\times10^8\,{\rm s}^{-1}$. Like $k_{\rm ET}$, the exact value of $k_{\rm r}$ makes no observable difference to the predictions of the model.  

This brings us to the rates that actually matter when comparing the model to our fluorescence measurements: $k_{\rm BET}$, $k_{\rm BPT}$, $k_{\rm m}$ (which takes two different values when the magnetic field is on versus off), and, to a much lesser extent, $k_{\rm PT}$. Unfortunately, most of these rates cannot be independently determined from fluorescence-based measurements, and joint fit to the data is required. Importantly, even by combining several types of measurements, the model remains largely underconstrained. In other words, there are many sets of parameters that can fit and match the data closely, given the measurement uncertainties and the model simplifications. Nevertheless, it is useful to obtain such sets of parameters compatible with our observations, since that allows us to then predict the response of the system under pulsed RF sequences. 

In the following subsections, we present experimental results of purified solutions of MagLOV2, alongside comparisons to the simplified model in Fig. \ref{SI_figs/SI_kinetic_model}b. For the simulations, we evolve the populations $p_i(t)$ of the five states using the classical rate equations
\begin{equation}
\frac{\mathrm{d}p_i}{\mathrm{d}t}
= \sum_{j\ne i}
  \left[k_{j\to i}(t)p_j(t)-k_{i\to j}(t)p_i(t)\right],
\qquad i=1,\ldots,5,
\end{equation}
where $k_{i\to j}$ is the transition rate from state $i$ to state $j$. The optical excitation rate $k_p(t)$ follows the laser intensity, and the spin mixing rate $k_{\rm m}(t)$ takes the value corresponding to the state of the magnetic field: $k_{\rm m,low}$ when $B_0$ is on and $k_{\rm m,high}$ when $B_0$ is off. All other rates are held constant. We solve the equations at each interval of constant $k_p$ and $k_m$, using the final populations of each interval as the initial condition for the next. The fluorescence intensity (precisely, photon emission rate per protein) is given by $k_r p_E(t)$, where $p_E$ is the population of the excited state.

\subsection{Laser intensity dependent measurements}
\label{SI:laser_int}

\begin{figure}[b]
    \centering
    \includegraphics[width=1\textwidth]{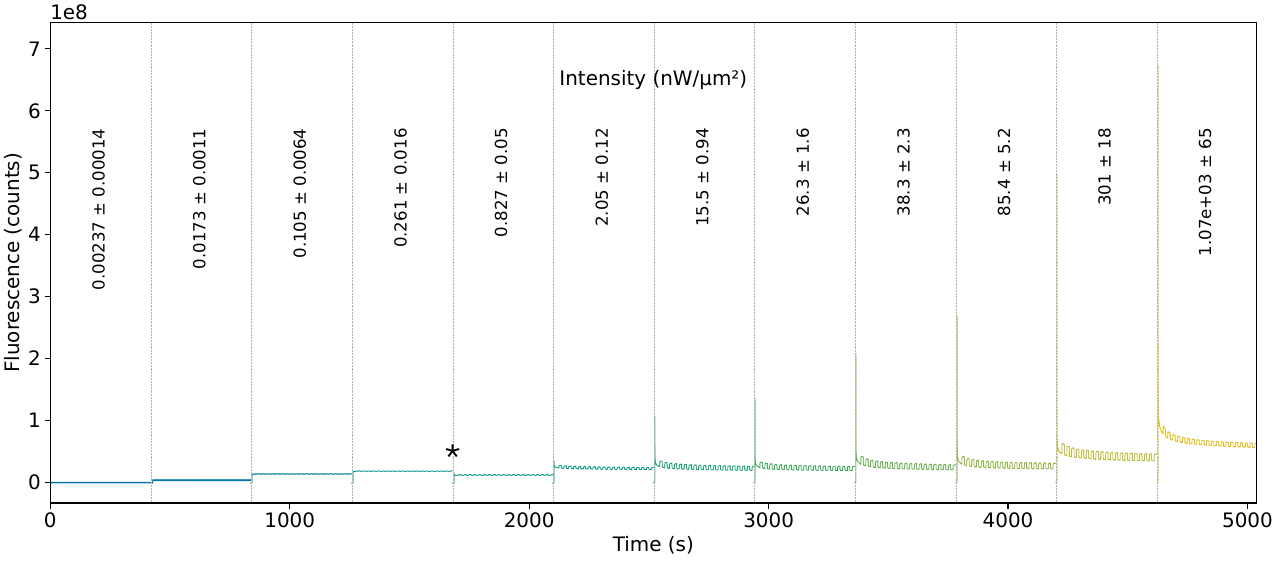}
    \caption{\textbf{Concatenated view of fluorescence time traces recorded at increasing laser intensity.} At each laser intensity, the laser is turned on, producing an initial spike, then after 20\,s the magnet is turned on ($B_0=40$\,mT) and off every 10\,s, with a total of 19 on/off cycles. The asterix indicates that additional measurements were performed between two acquisitions, which explains the small drop in fluorescence owing to additional photobleaching.} 
    \label{SI_figs/02_concatenated_PL_traces}
\end{figure}

The pumping rate $k_p$ is related to the laser intensity $I$ via $k_p = \sigma_{\mathrm{abs}} \frac{I}{h\nu}$, where $\sigma_{\mathrm{abs}}$ is the absorption cross-section and $h\nu$ the photon energy. However, in the absence of precise knowledge of $\sigma_{\mathrm{abs}}$ of FMN in MagLOV2, it is prudent to treat it as a fit parameter. To facilitate this, we systematically vary the laser intensity in order to probe the saturation of the optical cycling. Specifically, for each laser intensity, we recorded two things. First, we measure the initial fluorescence decay as the laser is switched on. Second, once the fluorescence has stabilised, under continuous illumination, we record an MFE trace, i.e. fluorescence versus time as a magnetic field $B_0=40$\,mT is switched on and off every 10\,s. A series of 12 fluorescence time traces at increasing laser intensity is shown in a concatenated view in Fig. \ref{SI_figs/02_concatenated_PL_traces}. Each sub-trace contains both the initial decay for 20\,s followed by 19 magnetic field on/off cycles. We can already notice a few things: the initial peak fluorescence as the laser is switched on increases relative to the settled fluorescence intensity, which itself grows as the laser intensity is increased. Furthermore, the relative MFE contrast also seems to get larger with intensity, at least initially.   

\begin{figure}[t]
    \centering
    \includegraphics[width=1\textwidth]{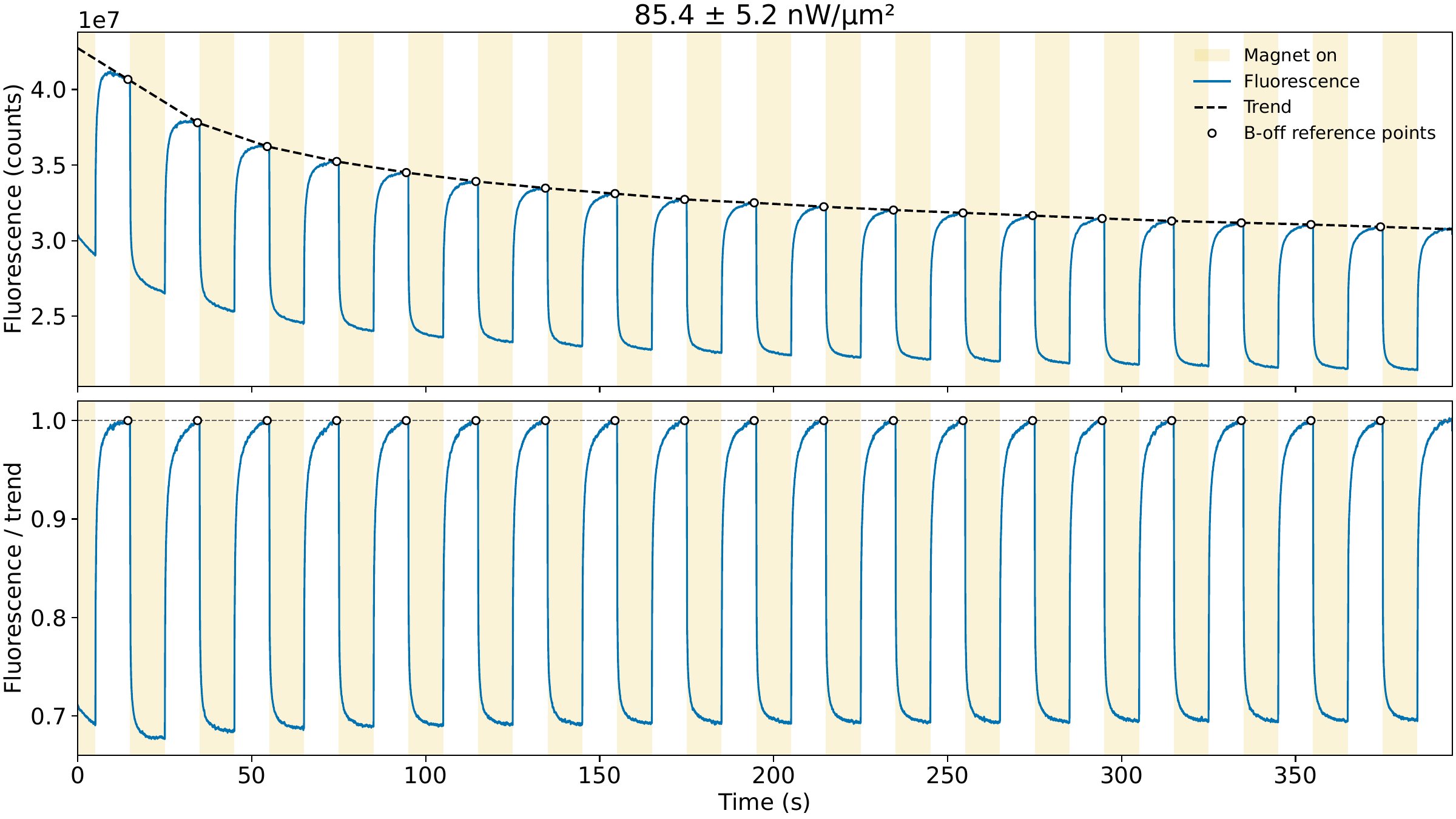}
    \caption{\textbf{Trend subtraction for MFE trace analysis.} Example MFE trace where the magnet is turned on ($B_0=40$\,mT) and off every 10\,s, under continuous laser illumination. The fluorescence is averaged over the last 1~s of each magnet-off segment (circles in top graph), and the resulting values are linearly interpolated to form a background fluorescence trend (dashed line). The raw fluorescence trace is then divided by this trend to form a normalised fluorescence trace (bottom graph).} 
    \label{SI_figs/03_ranked_intensity_fluorescence_and_PL_trend}
\end{figure}

\begin{figure}[t]
    \centering
    \includegraphics[width=0.9\textwidth]{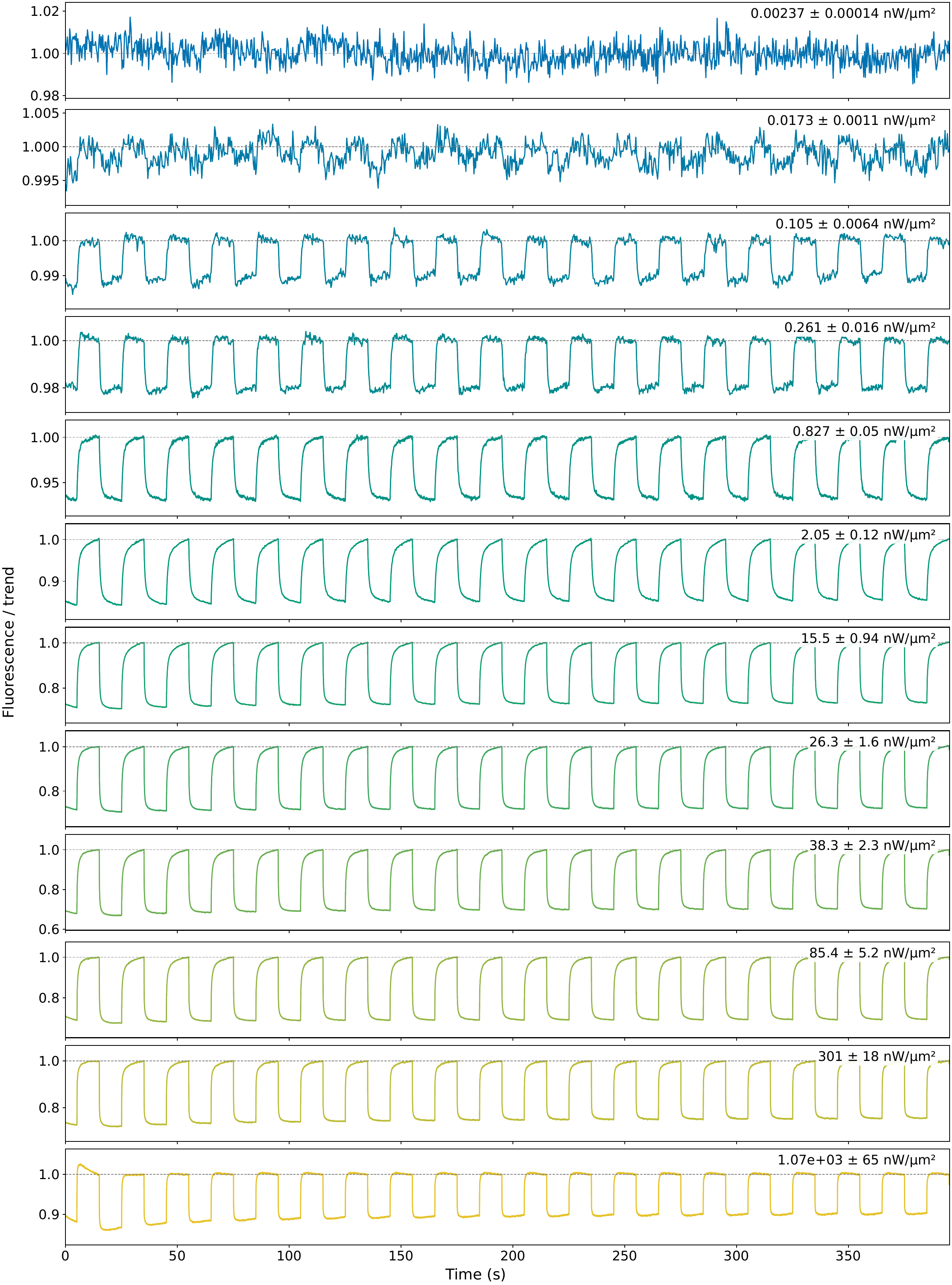}
    \caption{\textbf{Trend-normalised MFE traces versus laser intensity.} MFE traces of 19 magnetic field on/off switching cycles at 12 laser intensities, trend-normalised using the subtraction procedure outlined in Fig.~\ref{SI_figs/03_ranked_intensity_fluorescence_and_PL_trend}.} \label{SI_figs/04_stacked_trend_normalised_fluorescence}
\end{figure}

We first analyse the MFE traces. To facilitate this analysis, we subtract the background fluorescence trend as described in Fig. \ref{SI_figs/03_ranked_intensity_fluorescence_and_PL_trend}. Namely, the fluorescence is averaged over the last 1\,s of each magnet-off segment and a trend line is formed by linear interpolation. The raw fluorescence trace is then divided by this trend line. These trend-normalised traces are plotted for the 12 laser intensities considered in Fig. \ref{SI_figs/04_stacked_trend_normalised_fluorescence}. We can see that the MFE contrast emerges only for intensities $I\gtrsim 0.1$\,nW/\textmu m$^2$, a threshold we confirmed in multiple samples of purified MagLOV2 solutions. 

More intriguingly, we see that while for most intensities the fluorescence changes monotonically upon magnetic field switching, which settles within a few seconds, for the lowest intensities ($I\sim0.1-0.3$\,nW/\textmu m$^2$) as well as for the highest intensity ($I\sim1000$\,nW/\textmu m$^2$), the response is no longer monotonic, i.e. the fluorescence overshoots the settled value. This behaviour is not explainable by the simple model presented in Fig. \ref{SI_figs/SI_kinetic_model}b.  Therefore, we consider the very low and very high intensities as edge cases that we do not seek to describe here. Instead, we focus on the intermediate (and experimentally relevant) range of intensities $I\sim1-500$\,nW/\textmu m$^2$. This is also motivated by the observation that the MFE behaviour at low and high intensities is not fully consistent between samples. In particular, we did not observe the non-monotonicity in other samples of purified MagLOV2 solutions that had only slight differences (different final protein concentrations). The analysis of a second data set measured from another sample will be presented in a later subsection in Sec.~\ref{sec:sec_samp} to highlight some of the variability in the MFE response. We note that the influence of protein concentration on the photokinetics of MagLOV2 was previously observed in Ref. \cite{Sridharan2026}.

\subsection{Comparison to 5-level kinetic model}

To compare the measurements to the predictions from the model, we focus on the following 6 key observables as a function of laser intensity: fluorescence intensity, MFE contrast, characteristic time for the fluorescence quenching upon switching on the magnetic field ($T_{\rm quenching}$), characteristic time for the fluorescence recovery upon switching off the magnetic field ($T_{\rm recovery}$), relative amplitude of the fluorescence peak upon turning on the laser, and characteristic time of the fluorescence decay following this peak ($T_{\rm laser}$). All of these variables can be extracted from the data shown in Fig. \ref{SI_figs/02_concatenated_PL_traces}. 

\begin{figure}[b]
    \centering
    \includegraphics[width=0.8\textwidth]{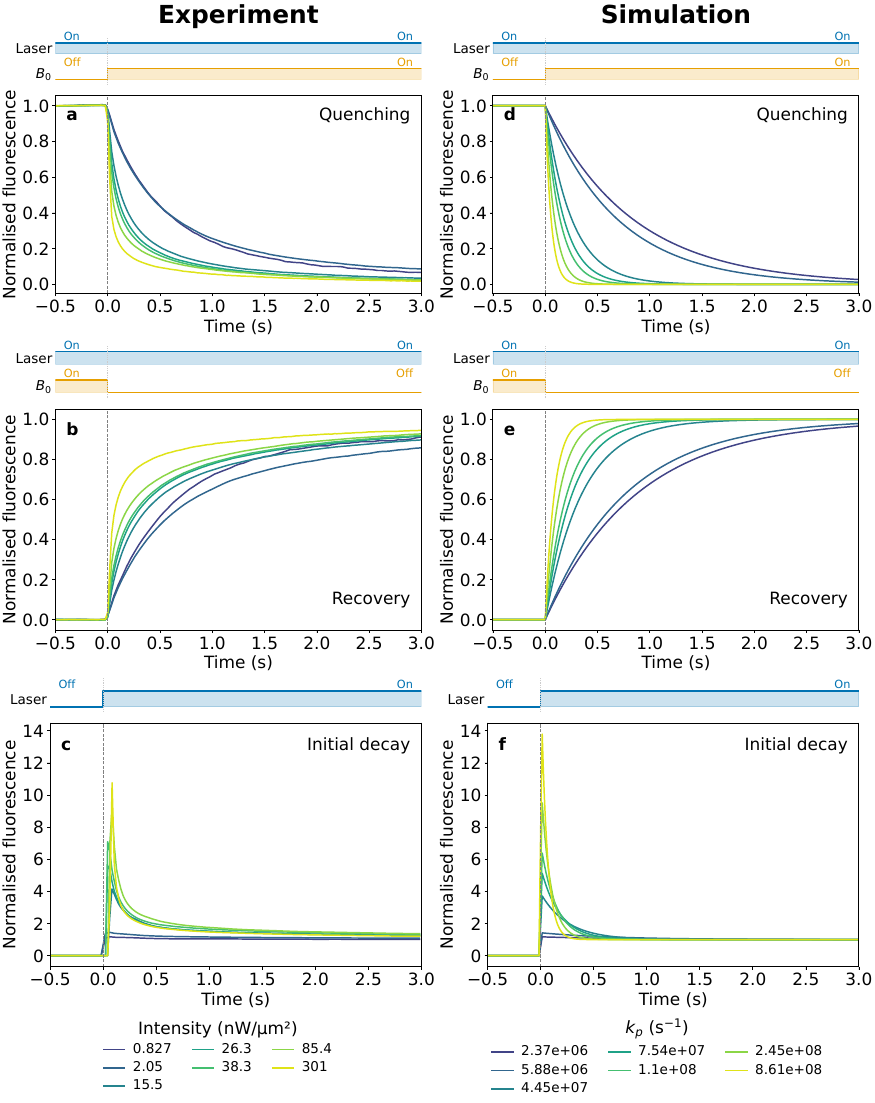}
    \caption{\textbf{Kinetics of MFE and initial decay versus laser intensity, comparing experiment and simulations.} (a) Average quenching trace following switching on of the magnetic field, averaged across 19 on/off cycles, using the data shown in Fig. \ref{SI_figs/04_stacked_trend_normalised_fluorescence}. Each trace is re-scaled vertically to its settled values evaluated just before each switching event. 
    (b) Same as (a) but for the recovery following switching off of the magnetic field.
    (c) Fluorescence response to the laser being switched on, following several minutes in the dark. Each trace is normalised to its settled value, evaluated after 20\,s.
    (d-f) Corresponding simulations using the 5-level kinetic model, with parameters listed in Table \ref{table:rates}. 
}
    \label{SI_figs/05_fitted_model_experiment_traces}
\end{figure}

To estimate the characteristic times, in Fig. \ref{SI_figs/05_fitted_model_experiment_traces}a and \ref{SI_figs/05_fitted_model_experiment_traces}b we plot the measured average quenching and recovery traces, respectively (excluding the edge cases mentioned above). As we can see, both response times $T_{\rm quenching}$ and $T_{\rm recovery}$ get shorter (faster response) as the laser intensity is increased. In Fig. \ref{SI_figs/05_fitted_model_experiment_traces}c, we plot the measured response to the laser onset. We see that the peak fluorescence increases and the characteristic time $T_{\rm laser}$ appears to shorten as the laser intensity is increased. These three characteristic times versus laser intensity are non-trivial functions of primarily the following five rates: $k_{\rm BET}$, $k_{\rm PT}$, $k_{\rm BPT}$, $k_{\rm m,low}$, and $k_{\rm m,high}$ (corresponding to magnetic field ON and OFF, respectively). As an example, in the right column of Fig. \ref{SI_figs/05_fitted_model_experiment_traces}, we show the simulated traces using the following rates: 
\begin{equation}
\begin{aligned}
k_{\rm BET} &= 7.05\times10^7\,{\rm s}^{-1} \\
k_{\rm PT} &= 1.09\times10^4\,{\rm s}^{-1} \\
k_{\rm BPT} &= 1.02\,{\rm s}^{-1} \\
k_{\rm m,low} &= 3.63\times10^7\,{\rm s}^{-1} \\
k_{\rm m,high} &= 2.58\times10^9\,{\rm s}^{-1} 
\end{aligned}
\end{equation}
While the simulations reproduce the rough trends (also predicted using a simpler 4-level model in Ref. \cite{Ross2026}), the comparison with experiment reveals an obvious challenge: the simulated traces exhibit a mono-exponential decay, while the experimental traces are clearly not mono-exponential. Attempts to fit the experimental traces show that a bi-exponential function generally provides a closer fit. However, given the bi-exponential behaviour is not captured by the model, we opted to characterise the experimental kinetics by evaluating a single overall $1/e$ time. To do this, we take the minimum and maximum fluorescence from the trace over the full 10~s window to determine the $1/e$ threshold, and read off the corresponding delay relative to the magnet or laser switching time. We can then compare the measured $1/e$ times to the simulated $1/e$ times. However, because of the clear mismatch in overall shape, the direct comparison between $1/e$ times should be taken cautiously, and we should not seek to reach a close fit between the measured and simulated $1/e$ values. We also do not attempt to change the model to reproduce the bi-exponential behaviour because there are many ways to do so (e.g. by adding distributions of rates rather than single fixed rates, or adding parallel decay pathways). This would just add more parameters to the fit without providing more physical insights. 

\begin{figure}[b]
    \centering
    \includegraphics[width=0.9\textwidth]{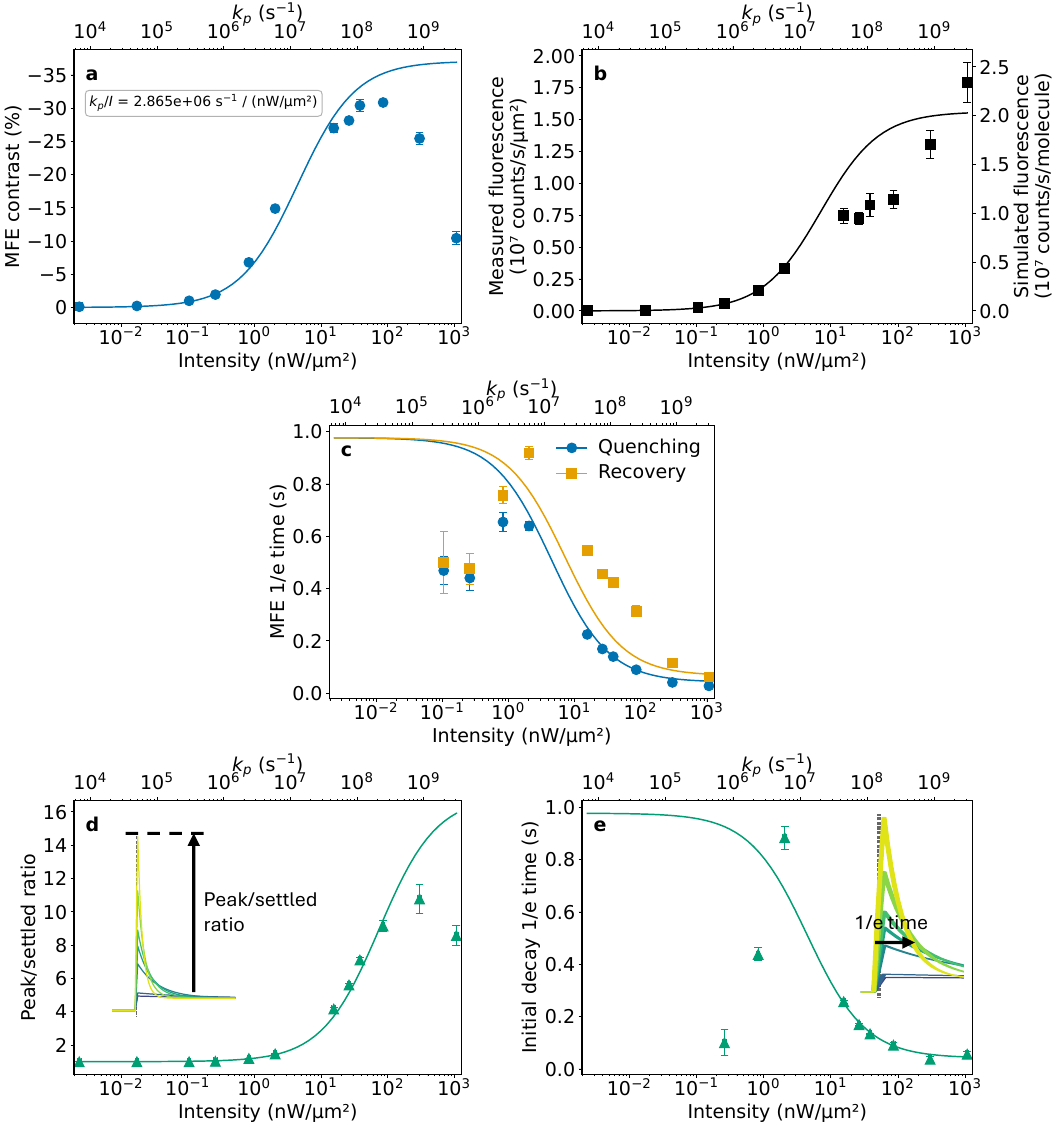}
    \caption{\textbf{Key observables versus laser intensity, compared with model.} 
    (a) MFE contrast estimated using the last 1~s of each magnet on/off condition. 
    (b) Fluorescence intensity taken from the last 1~s of the magnet-off segments. 
    (c) Characteristic $1/e$ time directly read off the quenching and recovery traces as the magnetic field is turn on and off respectively. 
    In (a-c), the data points and error bars are the mean $\pm$ standard deviation from the 19 measured on/off cycles.
    (d) Ratio of peak fluorescence to settled fluorescence read off the laser switching traces, as depicted in the inset.
    (e) Characteristic $1/e$ time of the initial fluorescence decay following laser switching.
    In (d,e), the error bars represent the error made as a result of the finite sampling time (20\,ms) which is not synchronised to the laser switching and affects the apparent peak value and the apparent laser onset.  
    In (a-e), the solid lines are simulated using the 5-level kinetic model with a single set of parameters listed in Table \ref{table:rates}, as a function of the laser pumping rate $k_p$ (top $x$-axis in each graph) which is proportional to laser intensity (bottom axis). 
}
    \label{SI_figs/06_simulation_experiment_summary_overlay}
\end{figure}

We now plot all 6 observables against laser intensity, and compare to the model using the rates listed above, see Fig. \ref{SI_figs/06_simulation_experiment_summary_overlay}. As we can see, the model captures all of the trends at least qualitatively, and quantitatively within a factor of about 2, if we ignore the edge cases mentioned before (highest and lowest intensities measured). Namely, the MFE contrast increasing with intensity to about 30\% is reproduced, but not the drop in contrast at high intensities $I\gtrsim100$\,nW/\textmu m$^2$ (Fig. \ref{SI_figs/06_simulation_experiment_summary_overlay}a). The fluorescence intensity increases with laser intensity initially, seems to saturate around $I\sim10-100$\,nW/\textmu m$^2$, and then increases again at higher intensity. This is not predicted by the model (Fig. \ref{SI_figs/06_simulation_experiment_summary_overlay}b). A possible interpretation is that additional MFE-insensitive fluorescence is being created at high laser intensity, decreasing the MFE contrast. 

\begin{figure}[b]
    \centering
    \includegraphics[width=0.9\textwidth]{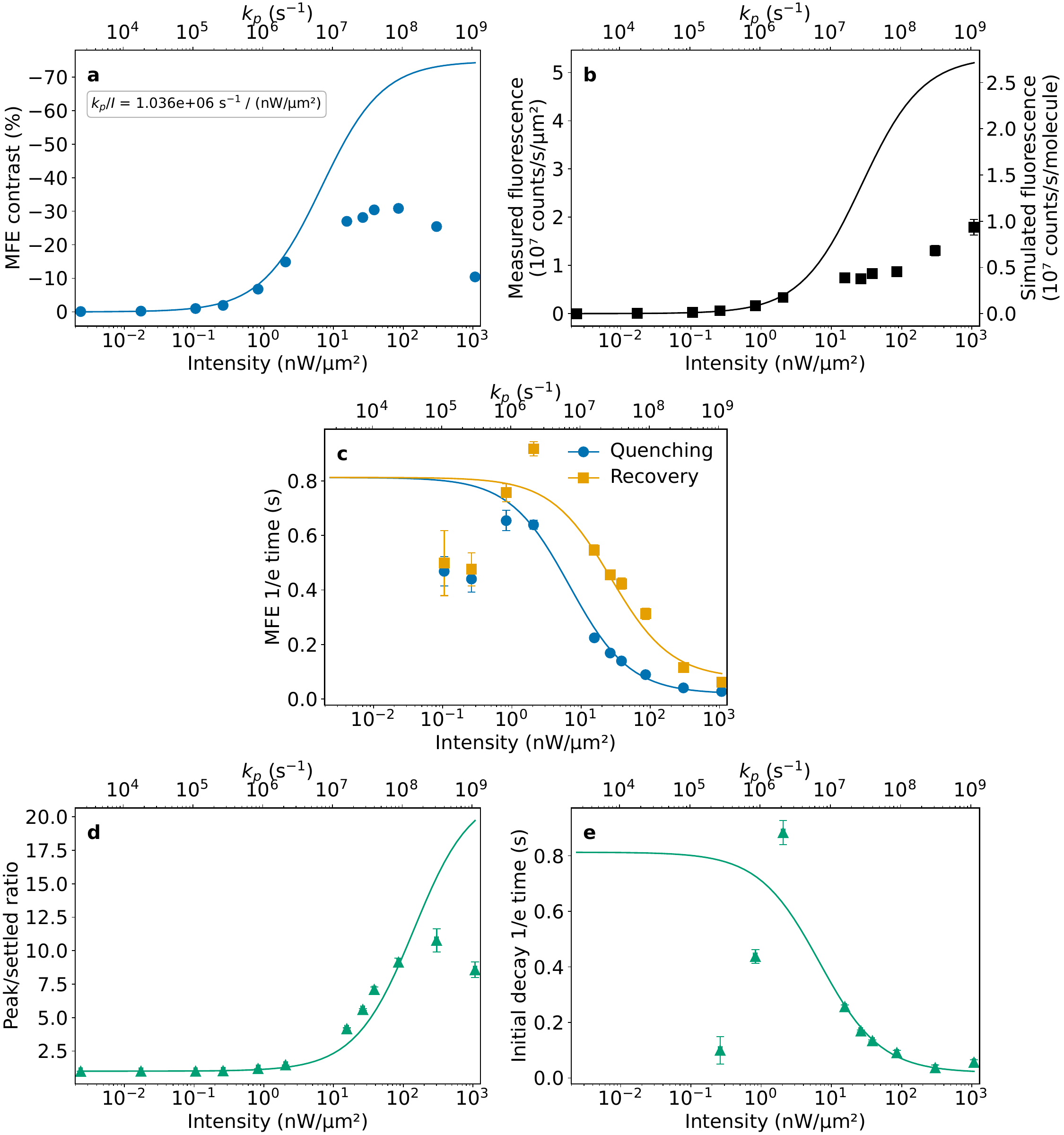}
    \caption{\textbf{Key observables versus laser intensity, compared with model using different set of rates.} Experimentally measured key observables (symbols) plotted as a function of laser intensity, compared against model (solid lines) using a different set of rates listed in Table \ref{table:rates}. See Fig. \ref{SI_figs/06_simulation_experiment_summary_overlay} and text for more details.}  \label{SI_figs/06_simulation_experiment_summary_overlay_set2}
\end{figure}

Looking at the MFE response times (Fig. \ref{SI_figs/06_simulation_experiment_summary_overlay}c), the model reproduces the shortening with increasing laser intensity and the fact that the recovery time is longer than the quenching time. However, the model underestimates by how much. It is possible to tune the rates in the model to obtain a closer match (see Fig. \ref{SI_figs/06_simulation_experiment_summary_overlay_set2}), but that then overestimates the MFE contrast, highlighting that the model remains incomplete. The short response times at the two lowest intensities correspond to the non-monotonic behaviour noted earlier, and is clearly not captured by the model. Finally, in Fig. \ref{SI_figs/06_simulation_experiment_summary_overlay}d and \ref{SI_figs/06_simulation_experiment_summary_overlay}e, we look at the relative peak amplitude upon laser switching and the associated decay time, respectively. Again, the model matches the experiment well except at the lowest and highest laser intensities. 

We conclude that the 5-level model captures reasonably well the key processes underpinning the MFE of MagLOV2. However, this remains a simplified model, which does not capture the bi-exponential behaviour nor the non-monotonicity at very low and very high laser intensities. Moreover, the rates are underconstrained in the sense that other sets of rates would give a similarly satisfactory fit to the data given the model's limitations as well as the experimental uncertainties. As an example, in Fig. \ref{SI_figs/06_simulation_experiment_summary_overlay_set2} we show the model/experiment comparison for the following set of rates: 
\begin{equation}
\begin{aligned}
k_{\rm BET} &= 2.06\times10^8\,{\rm s}^{-1} \\
k_{\rm PT} &= 2.58\times10^4\,{\rm s}^{-1} \\
k_{\rm BPT} &= 1.23\,{\rm s}^{-1} \\
k_{\rm m,low} &= 1.93\times10^7\,{\rm s}^{-1} \\
k_{\rm m,high} &= 9.77\times10^8\,{\rm s}^{-1} 
\end{aligned}
\end{equation}

The individual rates differ by up to two orders of magnitude compared to the previous set of rates, and yet the agreement with experiment is relatively similar. This set of rates fit the MFE response times better, reproducing the larger difference between quenching and recovery, while overestimating the MFE contrast by a factor of 2.5. This is a useful example because the MFE contrast is itself not necessarily a good metric, because background fluorescence can reduce the apparent MFE contrast without affecting the MFE kinetics, and we cannot easily decide which set of rates is more representative of the actual system. We note that the ratio $k_{\rm p}/I$ that converts laser intensity to pumping rate is adjusted for every new set of rates to best match the data, as given by the link between the top and bottom axes in each graph of Fig. \ref{SI_figs/06_simulation_experiment_summary_overlay} and \ref{SI_figs/06_simulation_experiment_summary_overlay_set2}.

\clearpage

\subsection{Laser intensity dependent measurements on a second sample}\label{sec:sec_samp}

\begin{figure}[b]
    \centering
    \includegraphics[width=1\textwidth]{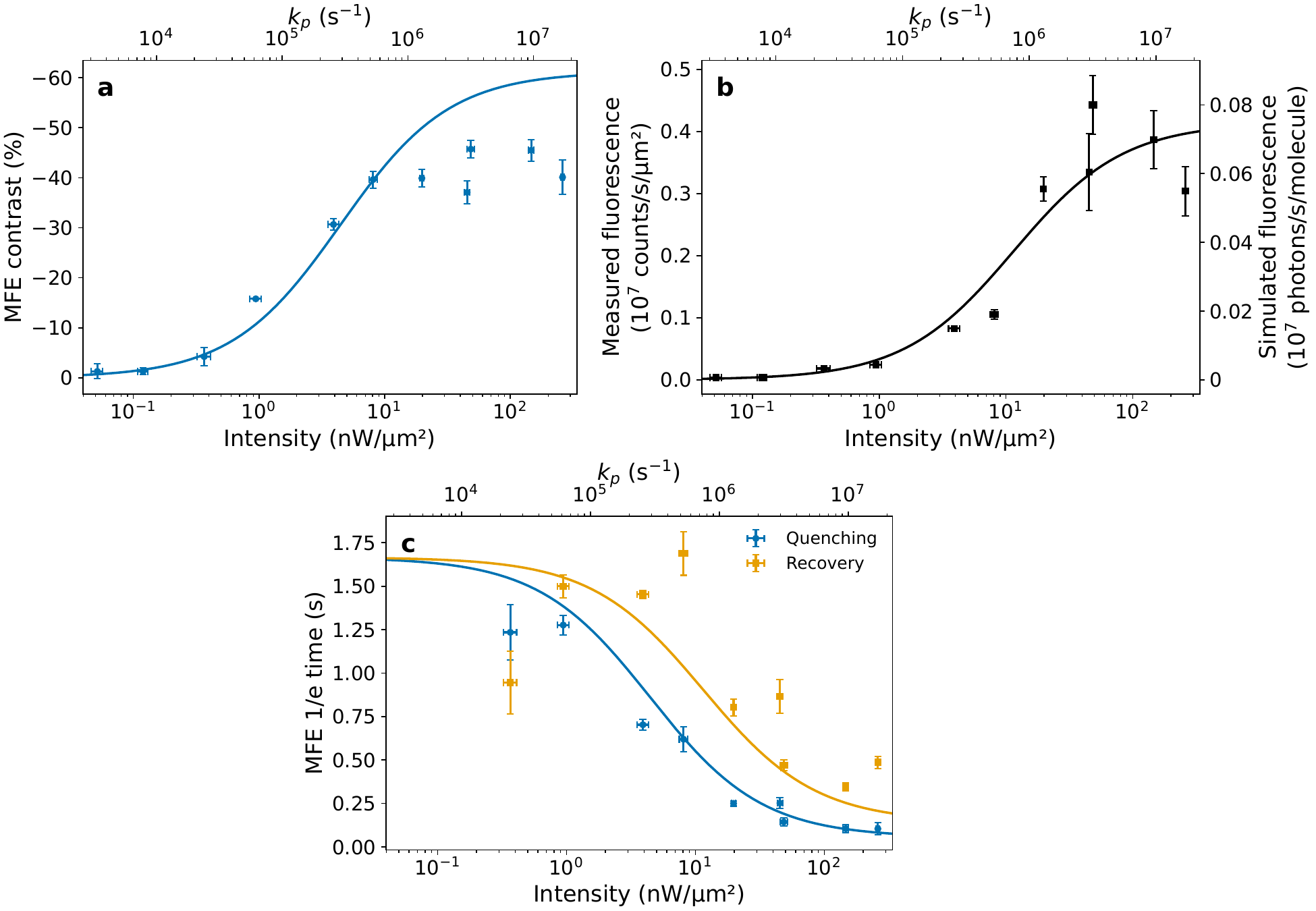}
    \caption{\textbf{Key observables versus laser intensity, measured for a different sample.} The panels (a-c) are as in Fig. \ref{SI_figs/06_simulation_experiment_summary_overlay} but for a different data set on another purified MagLOV2 solution. The solid lines are the model with parameters listed in Table \ref{table:rates}.
} 
    \label{SI_figs/figure_03_model_comparison}
\end{figure}

We performed a similar series of measurements (MFE traces versus laser intensity) on another purified solution of MagLOV2, with only a small difference in protein concentration. The comparison with the model is shown in Fig. \ref{SI_figs/figure_03_model_comparison}, where the model used the following rates: 
\begin{equation}
\begin{aligned}
k_{\rm BET} &= 2.0\times10^7\,{\rm s}^{-1} \\
k_{\rm PT} &= 2.0\times10^3\,{\rm s}^{-1} \\
k_{\rm BPT} &= 0.6\,{\rm s}^{-1} \\
k_{\rm m,low} &= 5.0\times10^6\,{\rm s}^{-1} \\
k_{\rm m,high} &= 1.0\times10^8\,{\rm s}^{-1} 
\end{aligned}
\end{equation}
The experimental results show only slight differences with the previous data set presented in Fig. \ref{SI_figs/06_simulation_experiment_summary_overlay}, with a higher MFE contrast up to 45\% instead of 30\%, and longer MFE response times up to 1.7\,s instead of 0.8\,s. 
Note that for the model here we used $\alpha=0$. This does not change the fitted curves compared to using $\alpha=0.5$, but it does affect the rates, further highlighting that the rates are underconstrained.

\clearpage

\subsection{Fluorescence recovery}

\begin{figure}[h]
    \centering
    \includegraphics[width=0.7\textwidth]{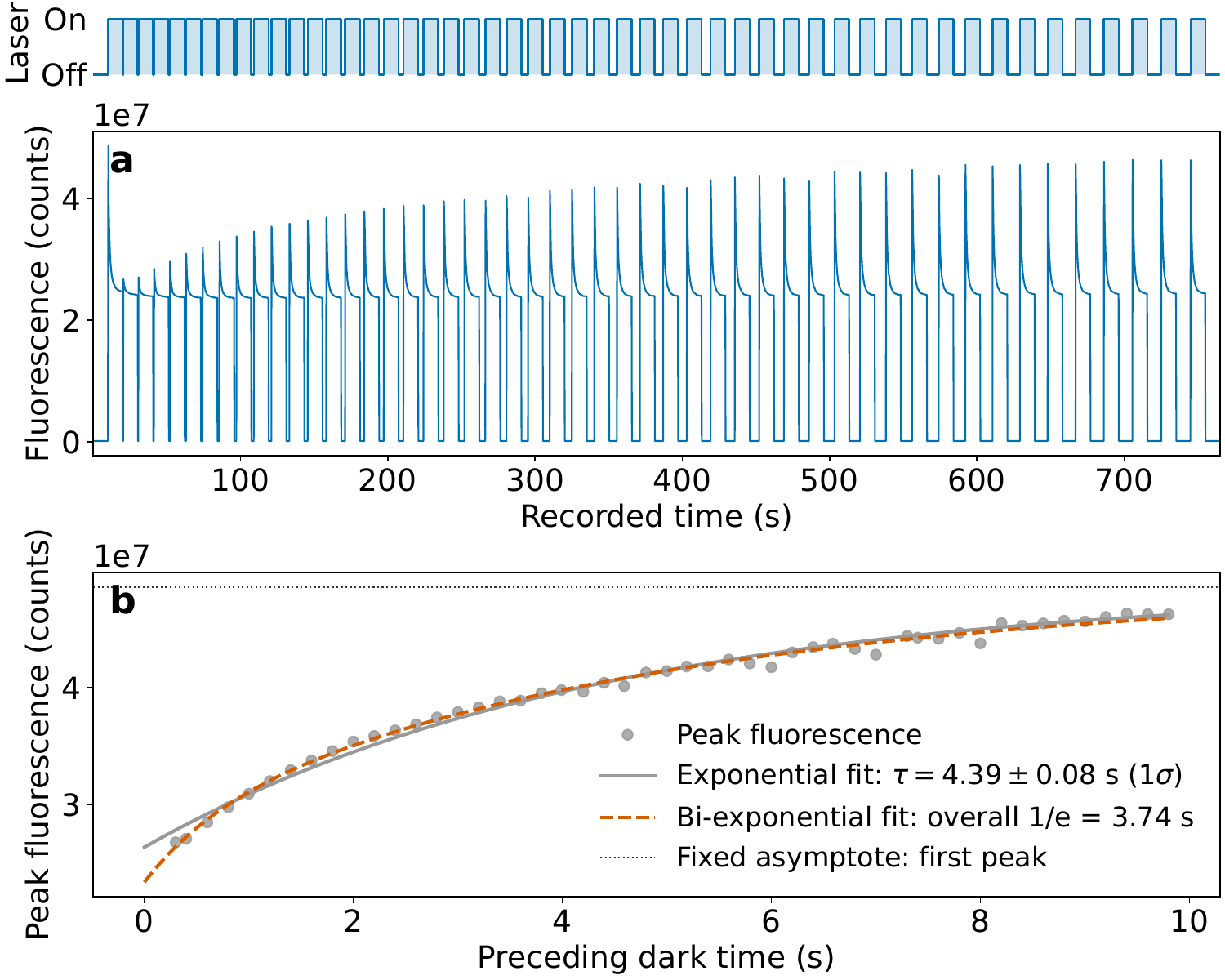}
    \caption{\textbf{Fluorescence recovery as a function of dark time.} (a) Fluorescence trace recorded under a train of 10~s laser pulses with increasing interpulse delay up to 10\,s. The sample measured is a solution of purified MagLOV2, under a laser intensity of 30\,nW/\textmu m$^2$.
} 
    \label{SI_figs/09_publication_raw_trace_peak_recovery}
\end{figure}

One rate that in principle can be determined independently from the others using fluorescence measurements is $k_{\rm BPT}$. Indeed, when the laser is turned off, after a few milliseconds the system is either in the ground state or in the LLI. Therefore, the fluorescence intensity immediately following a variable dark time $\tau$ will reveal the decay of the LLI back to the fluorescent state, which occurs at a rate $k_{\rm BPT}$. The result of this recovery experiment is shown in Fig. \ref{SI_figs/09_publication_raw_trace_peak_recovery}. As the delay $\tau$ between subsequent laser pulses is increased, the height of the following fluorescence peak also increases until the recovery is complete, which means the LLI has fully decayed back to the ground state. The peak height versus $\tau$ is best fit by a bi-exponential function, with a characteristic time of about 3.7\,s (Fig. \ref{SI_figs/09_publication_raw_trace_peak_recovery}b). However, if we use this value to set the corresponding rate as $k_{\rm BPT}=1/(3.7\,{\rm s})$, we find that the model does not match well with the measured MFE response times which are smaller than 3.7\,s by a factor 4 in Fig. \ref{SI_figs/06_simulation_experiment_summary_overlay} even though according to the model they should tend towards $1/k_{\rm BPT}$ in the low intensity limit. One possible interpretation is that the rate $k_{\rm BPT}$ determined from the recovery experiment is valid in the dark only. This will be different under continuous illumination due to parallel photochemical processes, which may plausibly affect the nature and kinetics of the long-lived intermediates. For this reason, in analysing the MFE data, we did not use the $k_{\rm BPT}$ determined from the recovery experiment and instead treat it as a fit parameter. In any case, the order of magnitude remains the same, i.e. the lifetime of the LLI is on the order of seconds, close to 4\,s in the dark and around 1\,s under illumination, with some sample to sample variation.  

\clearpage

\subsection{Summary}

The 5-level model was shown to capture well the MFE response of MagLOV2, including the laser intensity dependence. The rates used in the simulations presented in the manuscript are summarised in Table \ref{table:rates}. While the individual rates should be interpreted with caution given the model is underconstrained by our measurements, collectively a given set of rates can be used to make further predictions. We will see examples of this in the next section, extending the model to simulate the QSCA protocol for various RF pulse sequences, including what is used to produce the simulations shown in Fig.~\ref{F1}f and Fig.~\ref{F2}d-e of the main text.

Furthermore, we can make a few general observations about the photokinetics of MagLOV2 based on the model/experiment comparisons presented above. First, there is a saturation laser intensity $I_{\rm sat}\sim10$\,nW/\textmu m$^2$ above which the MFE contrast and fluorescence intensity saturates to a maximum value. This occurs once the system becomes primarily trapped in the non-fluorescent LLI. In the low intensity limit (below $I_{\rm sat}$), the MFE response times approach the lifetime of the LLI, typically around 1\,s. As the intensity is increased, the MFE response time decreases, down to below 0.1\,s. Moreover, at a given intensity, the recovery time is always larger than the quenching time. 

Finally, the initial fluorescence decay observed upon turning the laser on is a defining feature of the model, corresponding to the buildup of populations in the LLI. This initial decay occurs on a time scale bounded by the LLI lifetime, just like the MFE response times. Both peak amplitude and decay times depends on laser intensity: the higher the intensity, the more populations get trapped in the LLI and the quicker they get there.  

\begin{table}[htbp]
\centering
\caption{Parameters used in the photokinetic simulations.
The model variants are: 5L-C, five-level model with
classical radical-pair spin mixing; 5L-Q, five-level
model with quantum treatment of the RF-spin interaction;
and 7L-Q, seven-level model with four radical-pair
spin states and quantum dynamics.
All rates are in s$^{-1}$ unless otherwise specified.}
\label{table:rates}
\begin{tabular}{|l|c|c|c|c|c|c|c|}
\hline
Figures
 & \begin{tabular}[t]{@{}c@{}}
     Fig.~\ref{SI_figs/05_fitted_model_experiment_traces}d--f \\
     Fig.~\ref{SI_figs/06_simulation_experiment_summary_overlay}
   \end{tabular}
 & Fig.~\ref{SI_figs/06_simulation_experiment_summary_overlay_set2}
 & Fig.~\ref{SI_figs/figure_03_model_comparison}
 & \begin{tabular}[t]{@{}c@{}}
     Fig.~\ref{F1}f \\
     Fig.~\ref{SI_figs/004_MagLOV2_ODMR_transient_5level_quantum_PL_RP_spin_time_windows}
   \end{tabular}
 & Fig.~\ref{F2}d--e
 & \begin{tabular}[t]{@{}c@{}}
     Fig.~\ref{SI_figs/001_mammalian_rabi_model_comparison.pdf}c 
   \end{tabular}
 & \begin{tabular}[t]{@{}c@{}}
     Fig. \ref{SI_figs/odmr_experiment_vs_simulation}b \\
     Fig.~\ref{SI_figs/003_ramsey_and_pulsed_odmr_4state_RP.pdf}a,b \\
     Fig. \ref{SI_figs/SI_Eigenenergies} \\
     Fig.~\ref{SI_figs/002_hahn_echo_spin_lock_publication}      
   \end{tabular} \\
\hline
Model variant & 5L-C & 5L-C & 5L-C & 5L-Q & 5L-Q & 7L-Q & 7L-Q \\
\hline
\multicolumn{8}{l}{\textit{Photokinetic rates}} \\
\hline
$k_r$                & $3.0\times10^{8}$ & $3.0\times10^{8}$ & $3.0\times10^{8}$ & $3.0\times10^{8}$ & $3.0\times10^{8}$ & $3.0\times10^{8}$ & $3.0\times10^{8}$ \\
$k_{\rm ET}$         & $3.0\times10^{4}$ & $3.0\times10^{4}$ & $3.0\times10^{4}$ & $3.0\times10^{4}$ & $3.0\times10^{4}$ & $1.0\times10^{4}$ & $1.0\times10^{4}$ \\
$k_{\rm BET}$        & $7.05\times10^{7}$ & $2.06\times10^{8}$ & $2.0\times10^{7}$ & $1.5\times10^{7}$ & $1.5\times10^{7}$ & $3.0\times10^{7}$ & $3.0\times10^{7}$ \\
$k_{\rm PT}$         & $1.09\times10^{4}$ & $2.58\times10^{4}$ & $2.0\times10^{3}$ & $1.0\times10^{4}$ & $1.0\times10^{4}$ & $1.0\times10^{4}$ & $1.0\times10^{4}$ \\
$k_{\rm BPT}$        & $1.02$ & $1.23$ & $0.6$ & $1.0$ & $1.0$ & $1.0$ & $1.0$ \\
$k_p$                & varied & varied & varied & $4.8\times10^{5}$ & $2.2\times10^{6}$ & $2.2\times10^{6}$ & $2.2\times10^{6}$ \\
\hline
\multicolumn{8}{l}{\textit{Radical-pair spin dynamics}} \\
\hline
$k_{m,\mathrm{high}}$ & $2.58\times10^{9}$ & $9.77\times10^{8}$ & $1.0\times10^{8}$ & -- & -- & -- & -- \\
$k_{m,\mathrm{low}}$  & $3.63\times10^{7}$ & $1.93\times10^{7}$ & $5.0\times10^{6}$ & $3.1\times10^{6}$ & $3.1\times10^{6}$ & $3.1\times10^{6}$ & $3.1\times10^{6}$ \\
$\Omega_R/2\pi$ (MHz) & -- & -- & -- & 10 & varied & 92 & 71 \\
$T_\phi$ (ns)        & -- & -- & -- & 10 & 3 & 20 & 20 \\
$J$ (MHz)            & -- & -- & -- & -- & -- & 5 & 5 \\
$D$ (MHz)            & -- & -- & -- & -- & -- & 22 & 22 \\
$\delta f_i$ FWHM (MHz) & -- & -- & -- & -- & -- & 1 & 1 \\
\hline
\multicolumn{8}{l}{\textit{Other parameters}} \\
\hline
$\alpha$             & $0.5$ & $0.5$ & $0$ & $0.5$ & $0.5$ & -- & -- \\
$\beta$              & $0$ & $0$ & $0$ & $0$ & $0$ & -- & -- \\
\hline
\end{tabular}
\end{table}

\clearpage

\section{Simulations of pulsed RF sequences} \label{sec:pulsed_sims}

\subsection{Adding quantum coherence to the 5-level kinetic model}

To describe the time dynamics of the RF-spin interaction, we extend the five-level kinetic model of Fig. \ref{SI_figs/SI_kinetic_model}b by
retaining the coherence $\rho_{ST}=\langle ST_0|\rho|T_\pm\rangle$ between the
two effective states of the radical pair. In the resonant rotating frame,
the RF Hamiltonian acts only on this two-state subspace
\begin{equation}
H_{\mathrm{RF}}(t)
= \frac{\hbar\Omega_R(t)}{2}
  \left(|ST_0\rangle\langle T_\pm|+|T_\pm\rangle\langle ST_0|\right),
\end{equation}
where $\Omega_R(t)/2\pi=\gamma_eB_1$ during the RF pulse and
$\Omega_R(t)=0$ between pulses. Here $B_1$ is the effective rotating RF
field amplitude and $\gamma_e=28$\,MHz/mT.
The density matrix evolves according to
\begin{equation} \label{eq:master}
\dot{\rho}
= -\frac{i}{\hbar}[H_{\mathrm{RF}},\rho]
  + \sum_{i\to j}\mathcal{D}
    \!\left[\sqrt{k_{i\to j}}\,|j\rangle\langle i|\right]\rho
  + \mathcal{D}\!\left[
    \frac{|ST_0\rangle\langle ST_0|-|T_\pm\rangle\langle T_\pm|}
         {\sqrt{2T_\phi}}
    \right]\rho ,
\end{equation}
where $\mathcal{D}[L]\rho=L\rho L^\dagger
-\tfrac{1}{2}\{L^\dagger L,\rho\}$. The jump operators (second term in the RHS) retain the
classical transition rates, including bidirectional incoherent
$ST_0\leftrightarrow T_\pm$ mixing at rate $k_{\rm m,low}$. The final term describes
pure dephasing of $\rho_{ST}$ at rate $1/T_\phi$.
The fluorescence is calculated by averaging $k_r p_{E}(t)$ over one repetition period ($T_{\rm rep}=1\,$\textmu s) in the periodic steady state, where $p_{E}$ is the population of the excited state.

\subsection{Pulsed ODMR transient} 

\begin{figure}[t]
    \centering
    \includegraphics[width=1\textwidth]{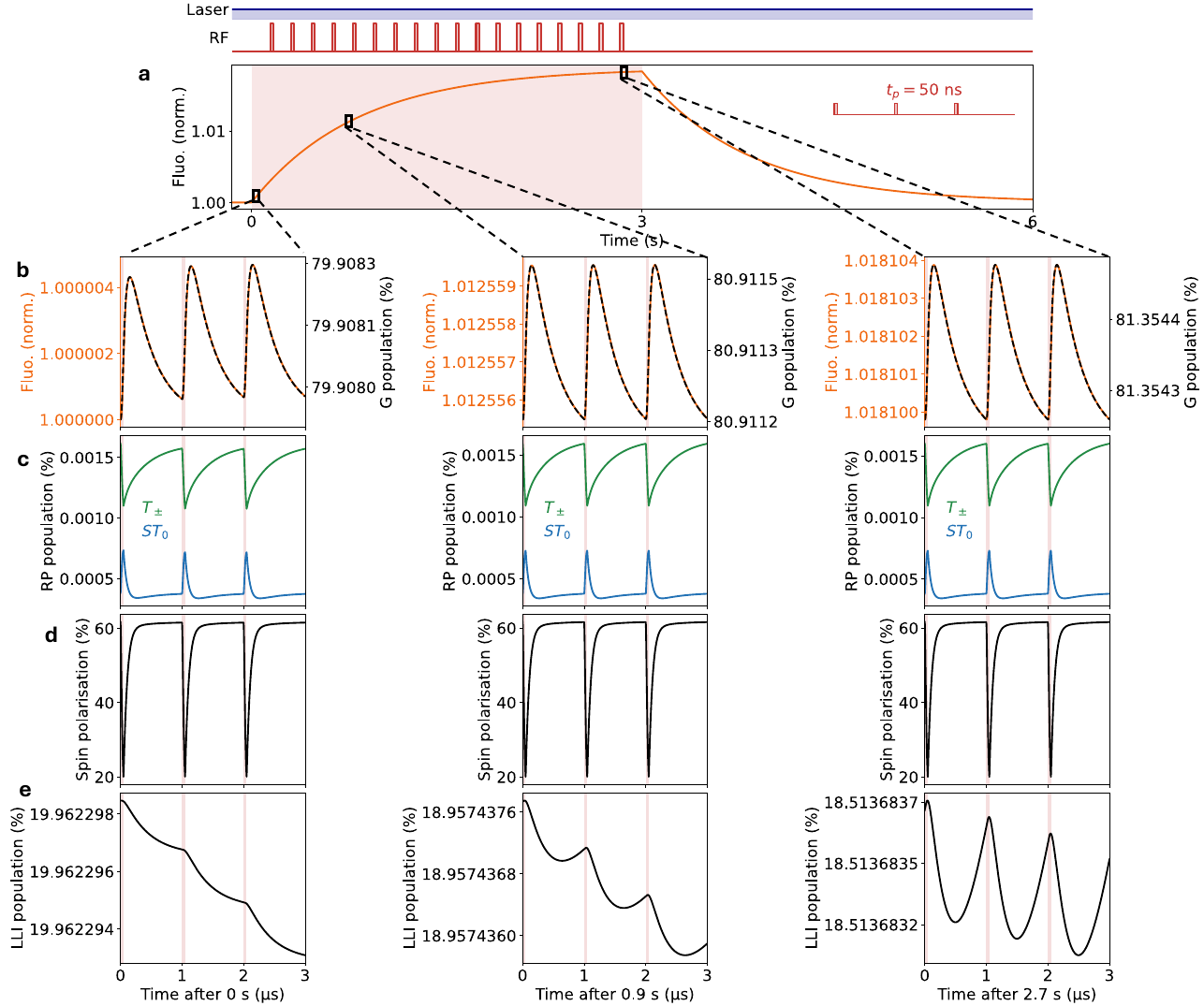}
    \caption{\textbf{Simulations of the transient PL and populations during a pulsed ODMR experiment.} 
    (a) Fluorescence trace over the entire RF pulse train, here $T_{\rm tot}=NT_{\rm rep}=3\,$s with $N=3\times10^6$ repetitions and a $T_{\rm rep}=1\,$\textmu s repetition period. 
    (b) Zoom-in on the fluorescence trace over a $3\,$\textmu s window at different time points (0, 0.9\,s, and 2.7\,s after the start of the RF pulse train). The population of the ground state is indicated via the right axis.
    (c) Populations of the radical pair effective states, $T_\pm$ and $ST_0$. 
    (d) Spin polarisation of the radical pair, defined by Eq. \ref{eq:pol}.
    (e) Population of the LLI. 
}   \label{SI_figs/004_MagLOV2_ODMR_transient_5level_quantum_PL_RP_spin_time_windows}
\end{figure}

We used this extended 5-level model to generate the steady state contrast due to a train of RF pulses (repetition period $T_{\rm rep}=1\,$\textmu s) as a function of the pulse duration $t_p$ shown in Fig.~\ref{F1}f of the main text. The parameters are listed in Table \ref{table:rates}. Using the same parameters, we can also simulate the transient population during this RF pulse train, starting from the no-RF steady state under continuous illumination, shown in Fig. \ref{SI_figs/004_MagLOV2_ODMR_transient_5level_quantum_PL_RP_spin_time_windows}a. Here we consider a pulse duration $t_p=50$\,ns, and a relatively weak RF driving ($B_1=0.36$\,mT, or 10 MHz Rabi frequency) similar to the conditions in main text Fig.~\ref{F1}e. The fluorescence increases by about 2\% in a few seconds, in agreement with the experiment (main text Fig.~\ref{F1}e).

Furthermore, we can now look at the simulated populations of the various states in the 5-level model to gain insights into how the QSCA protocol operates. First, in Fig. \ref{SI_figs/004_MagLOV2_ODMR_transient_5level_quantum_PL_RP_spin_time_windows}b we look at the fluorescence (left axis) and the ground state population $p_G$ (right axis) over a small time window of $3\,$\textmu s, corresponding to 3 RF pulses. We see that each RF pulse increases the fluorescence by a tiny amount (0.0004\%), associated with an increase in the G population by the same proportion. This confirms that the effect of a single RF pulse is not measurable (at least with the typical SNR in our experiments) and is only significant after repeating the RF pulse for seconds (in this simulation, about 2\% accumulated increase in fluorescence, associated with a 2\% increase in G population).  
In Fig. \ref{SI_figs/004_MagLOV2_ODMR_transient_5level_quantum_PL_RP_spin_time_windows}c, we plot the populations of the radical-pair states $p_{T_{\pm}}$ and $p_{ST_{0}}$. Each RF pulse mixes the spin so the two populations get closer to each other (higher $B_1$ strength can even swap the populations, as we will see with the Rabi simulations), before separating again during the no-RF interval. This is better described by a spin polarisation
\begin{equation} \label{eq:pol}
 P_{\mathrm{RP}} = \,\frac{p_{T_{\pm}}-p_{ST_{0}}} {p_{T_{\pm}}+p_{ST_{0}}} \; ,   
\end{equation}
which settles to 60\% without RF and is reduced to 20\% by the RF pulse (Fig. \ref{SI_figs/004_MagLOV2_ODMR_transient_5level_quantum_PL_RP_spin_time_windows}d). However, it is important to note that the absolute populations in the radical pair are very small, $p_{T_{\pm}}+p_{ST_{0}}\approx0.002\%$, which is why spin manipulation over the \textmu s time scale leads to similarly small fluorescence changes.

Finally, in Fig. \ref{SI_figs/004_MagLOV2_ODMR_transient_5level_quantum_PL_RP_spin_time_windows}e we plot the population of the LLI. As for the other states, the changes over the \textmu s time scale are very small. However, over the second time scale under repeated RF pulsing, the LLI population decreases measurably by about 1.5 percentage points, which corresponds to the increase in G population. 

From this simulation, we can describe the QSCA protocol as follows. Each RF pulse transfers population from $T_\pm$ to $ST_0$. This population (very small in absolute terms) adds to the ground state population, during and shortly after the RF pulse (within 10's of ns, related to $\tau_S=1/k_{\rm BET}\approx70$\,ns in this simulation). During the no-RF interval (about $1\,$\textmu s duration), the radical pair is reset to its steady state populations, dominated by $T_\pm$. After millions of repetitions of this pulse-reset cycle, the LLI has depleted due its own decay to the ground state (on the scale of its lifetime $\tau_I=1/k_{\rm BPT}=1$\,s) and the reduced refilling from $T_\pm$. This LLI depletion implies an increased ground state population and thus fluorescence by the corresponding amount.       

\subsection{Rabi nutations}
\label{SI:Rabi_nutations}
\begin{figure}[t]
    \centering
    \includegraphics[width=1\textwidth]{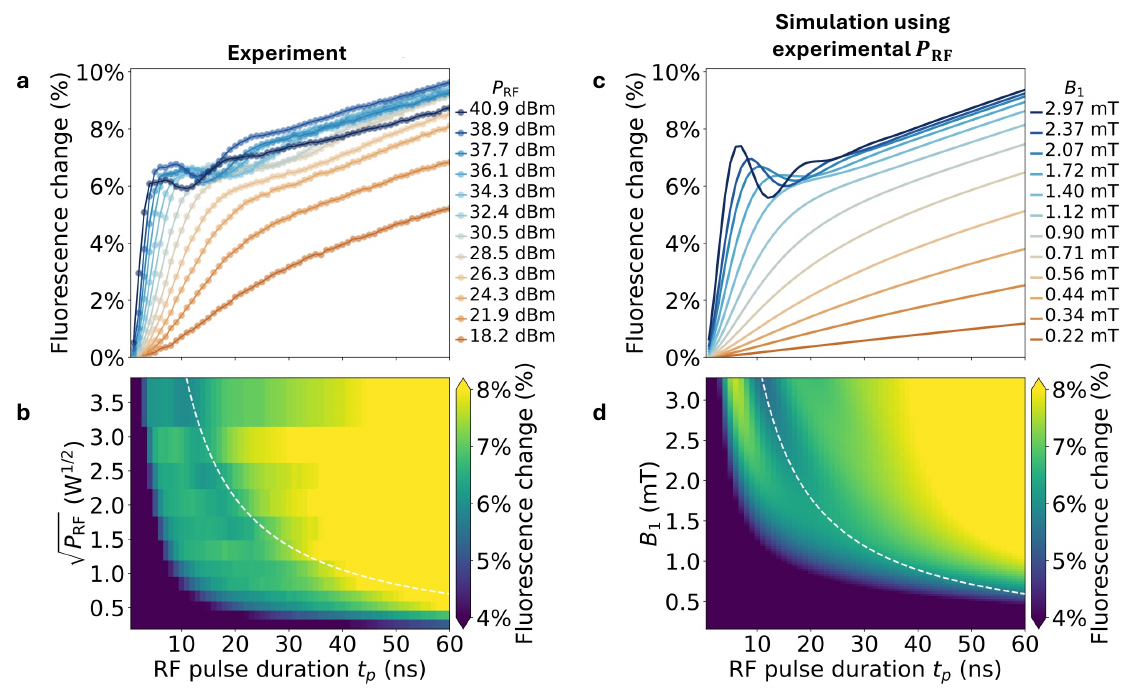}
    \caption{\textbf{Simulations of the Rabi nutations using the experimental values of $P_{\rm RF}$.} (a,b) are reproduced from main text Fig. \ref{F2}b,c. (c,d) are the simulations using the same parameters as in the main text, but with the list of $B_1$ values directly mapped to the experimentally measured $P_{\rm RF}$ values.    
} \label{SI_figs/08_rabi_power_series_ratio_heatmap_tau_B1_corrected_v2}
\end{figure}

To simulate the Rabi experiments presented in Fig.~\ref{F2}b,c of the main text, we used the same model as in the previous subsection except for a larger $k_p$ (reflecting the higher laser intensity used) and the different $B_1$ values. The latter is normally related to the RF power delivered to the PCB via $B_1\propto\sqrt{P_{\rm RF}}$. To estimate the proportionality constant, we use the Rabi period observed at the highest RF power in Fig.~\ref{F2}b of the main text, $t_{2\pi}\approx12$\,ns, which gives $B_{\rm 1,max}=1/\gamma_et_{2\pi}\approx2.97$\,mT. Then, we simulate the Rabi curves for different $B_1$ values following the experimentally measured $P_{\rm RF}$ values and using the relation $B_1=B_{\rm 1,max}\sqrt{P_{\rm RF}/P_{\rm RF,max}}$. The simulations with this direct $P_{\rm RF}$-$B_1$ mapping are shown in Fig. \ref{SI_figs/08_rabi_power_series_ratio_heatmap_tau_B1_corrected_v2}c-d next to the experimental results, Fig. \ref{SI_figs/08_rabi_power_series_ratio_heatmap_tau_B1_corrected_v2}a-b. 

Clearly, the simulations underestimate the fluorescence change at the lowest $P_{\rm RF}$ values. We also see that the white dashed line in Fig. \ref{SI_figs/08_rabi_power_series_ratio_heatmap_tau_B1_corrected_v2}b, which corresponds to $t_{2\pi}=1/\gamma_eB_1$, does not align with the experimental Rabi period. We have not been able to find a better fit by tuning the parameters of the model. Therefore, we speculate that either the model is incomplete and does not accurately capture the spin-RF interaction in the low RF power limit (possibly due to our simplified two-state effective model for the radical pair), or the direct $P_{\rm RF}$-$B_1$ mapping is incorrect. Indeed, $P_{\rm RF}$ is the power measured that is fed to the PCB, but it is possible that power losses or even the $B_1$ field distributions vary with RF power due to temperature changes at high power. It is thus plausible that the actual range of $B_1$ values experienced by the proteins is reduced compared to the range of RF power values fed to the PCB. To account for this effect, we included a stretch factor $s$ to scale the simulated $B_1$ values below $B_{\rm 1,max}=2.97$\,mT according to
\begin{equation}
B_{1,\mathrm{sim}}(P_{\mathrm{RF}})
= B_{1,\max}\left[
  1+s\left(\sqrt{\frac{P_{\mathrm{RF}}}{P_{\mathrm{RF},\max}}}-1\right)
  \right].
\end{equation}
The simulations in Fig.~\ref{F2}d-e of the main text use a stretch factor $s=0.85$, which gives a lowest simulated $B_1$ about $3\times$ higher than would otherwise be assumed with the direct mapping (0.63\,mT instead of 0.22\,mT). With this correction, the dashed line in main text Fig.~\ref{F2}c now aligns well with the observed Rabi period.

\subsection{Extension to a full spin pair model} \label{sec:fullRabi}

In the Rabi data at high RF power in main text Fig.~\ref{F2}b and Fig.~\ref{F4}c (and Fig.~\ref{SI_figs/010_rabi_signal_reference_and_normalised}(e) in the SI), the oscillations do not appear to be a simple sinusoide, even taking into account the complex envelope and experimental noise. In particular, the first fluorescence peak at around $\tau\approx5-10$\,ns (corresponding nominally to a $\pi$ spin flip) is not as sharp as the next trough ($2\pi$ flip). The suspected reason is that we are driving a weakly coupled spin pair rather than a single unpaired electron spin. When the Rabi frequency $\Omega_R=\gamma_e B_1$ is less than the hyperfine fluctuations experienced by each spin in the spin-pair, the RF drives one spin at a time on average and so the system behaves as if we were driving a single electron spin. However, when $\Omega_R$ becomes of the order of or larger than the hyperfine fluctuations, then the RF field flips both spins together, in sync. In this regime, because our readout is related to the singlet fraction of the radical pair state, the Rabi oscillations will appear to be twice as fast because a $\pi$ flip of both spins changes $T_+$ to $T_-$ and vice versa, which does not change the singlet fraction. We have already discussed this phenomenon earlier in relation to the pODMR lineshape at high RF power (Sec. \ref{sec:pODMR}). For Rabi experiments, this effect is known in the literature as spin beat, observed in various spin pair systems \cite{Araki2000,Lee2011,McCamey2010,Scholten2024,Robertson2025,Rizzato2025}. 

\begin{figure}[t]
    \centering
    \includegraphics[width=0.8\textwidth]{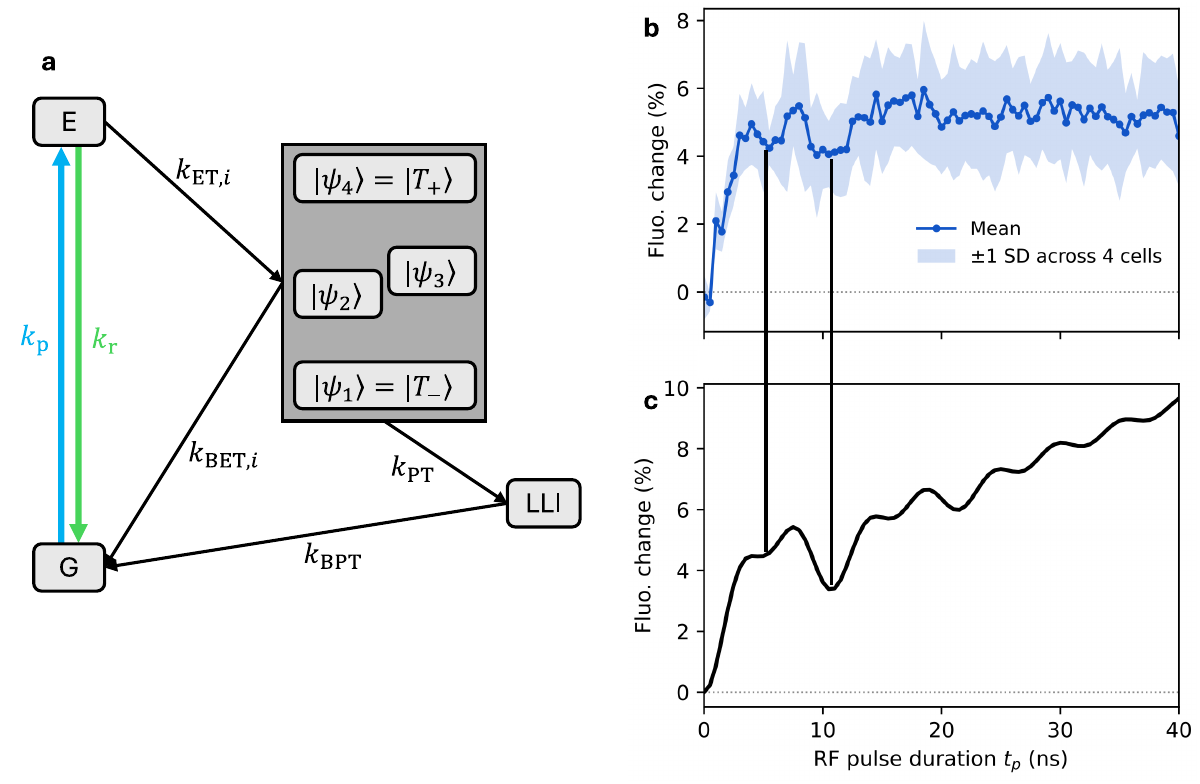}
    \caption{\textbf{Full spin pair model to simulate the Rabi nutations.} (a) 7-level photokinetic model including a 4-state radical pair. (b) Rabi trace reproduced from main text Fig. \ref{F4}c. (c) Simulation using the model in (a), see details in text. The vertical dashed lines are guides to the eye.    
} \label{SI_figs/001_mammalian_rabi_model_comparison.pdf}
\end{figure}

To test whether this explanation can plausibly explain the fine features in our data, we extend the previous 5-level model to include the full four electronic spin states of the radical pair, $\{|\psi_i\rangle\}_{i=1..4}$ (Fig. \ref{SI_figs/001_mammalian_rabi_model_comparison.pdf}a). The eigenstates can be expressed in the singlet-triplet basis, $\{|S\rangle,|T_0\rangle,|T_+\rangle,|T_-\rangle\}$, where at high $B_0$ the $|T_\pm\rangle$ states are eigenstates and $|\psi_{2,3}\rangle$ are superpositions of $|S\rangle$ and $|T_0\rangle$. 

To describe the spin pair, we use the following static laboratory-frame Hamiltonian:
\begin{align}
\frac{H_0}{h}
={}& \sum_{i=1}^{2}(f_r+\delta f_i)S_{iz}
-2J\,\mathbf S_1\cdot\mathbf S_2 +a(\theta)\left[
S_{1z}S_{2z}-\frac{S_{1x}S_{2x}+S_{1y}S_{2y}}{2}
\right],
\qquad a(\theta)=D(1-3\cos^2\theta).
\end{align}
Here $\mathbf S_i$ are dimensionless spin-$1/2$ operators, $f_r$ is the nominal electron Zeeman frequency, and $\delta f_i$ are independent hyperfine shifts. The second term in the RHS is the isotropic exchange interaction (coupling $J$ in frequency units). The last term is the high-field secular dipolar interaction, with $\theta$ the angle between the radical-pair axis and the applied magnetic field $\mathbf B_0$, and pre-factor $D$ (in frequency units). The latter depends on the pair separation $r$ according to:
\begin{equation}
D(r) = \frac{\mu_0}{4\pi}\frac{h\gamma_e^2}{r^3}
\simeq 52.04\,\mathrm{MHz}
\left(\frac{1\,\mathrm{nm}}{r}\right)^3 \; ,    \end{equation}
where $\mu_0$ is the vacuum permeability and $\gamma_e\approx28$\,MHz/mT is the gyromagnetic ratio in frequency units.
The final observable (fluorescence) will be averaged over the hyperfine shifts (independent Gaussian distributions for $\delta f_1$ and $\delta f_2$) and isotropic pair orientations (using a uniform distribution for $\cos\theta$ to cover the solid angle). 

In the frame rotating at $f_{\rm RF}$, we subtract $h f_{\rm RF}(S_{1z}+S_{2z})$ from $H_0$ and apply $H_{\rm RF}(t)=\hbar\Omega_R(t)(S_{1x}+S_{2x})$, with the same definition of $\Omega_R(t)$ as above. We can then derive a master equation similar to Eq. \ref{eq:master}, with incoherent mixing connecting $T_0$ to each of $T_+$ and $T_-$ at rate $k_m$ in each direction, and pure dephasing damping each off-diagonal element in the static eigenbasis at rate $1/T_\phi$. 

One additional difficulty here is that the electron-transfer rate from excited state to radical pair, and back-transfer rate from radical pair to ground state, are no longer constant and will instead depend on the parameters entering the static Hamiltonian. Following the treatment in Ref. \cite{Tetienne2012}, for each realisation (i.e. a given set of $\delta f_1$, $\delta f_2$, and $\theta$), we diagonalise $H_0$ and assign the electron-transfer and back-transfer rates to/from each radical-pair eigenstate $|\psi_i\rangle$ as $k_{{\rm ET},i}=k_{\rm ET}(1-w_i)$ and $k_{{\rm BET},i}=k_{\rm BET}w_i$, where $w_i=|\langle S|\psi_i\rangle|^2$ is the singlet fraction of the eigenstate. Here $k_{\rm ET}$ is defined as the triplet-only electron-transfer rate, and $k_{\rm BET}$ is the singlet-only back-transfer rate. All rates were taken as for the simulations in Fig.~\ref{F2}d--e (see Table \ref{table:rates}), with only $k_{\rm ET}$ and $k_{\rm BET}$ adjusted to account for the different definitions in the 7-level vs 5-level model; namely, $k_{\rm ET}$ was divided by 3 since it now feeds 3 triplet states instead of one, and $k_{\rm BET}$ was multiplied by 2 since it is now defined as the rate from a pure singlet state instead of from the mixed singlet-triplet $ST_0$.     

We then simulate the Rabi experiment by calculating the average fluorescence in the periodic steady state (period $T_{\rm rep}=1\,$\textmu s) with a given RF pulse duration $t_p$, and normalise to the RF-off steady-state value. An example simulation is shown in Fig. \ref{SI_figs/001_mammalian_rabi_model_comparison.pdf}c, compared with the experimental result from main text Fig.~\ref{F4}c reproduced in Fig. \ref{SI_figs/001_mammalian_rabi_model_comparison.pdf}b. The full set of parameters are listed in Table \ref{table:rates}. The additional parameters specific to the 7-level model were taken as follows: $J=5$\,MHz, $D=22$\,MHz (corresponding to a pair separation of 1.33\,nm), and a FWHM of the hyperfine $\delta f_i$ Gaussian distributions of 1\,MHz. We did not attempt to tune the parameters to get a better match to the experiment, in particular the simulation does not reproduce the relatively flat Rabi trace beyond $\tau>10$\,ns. Nevertheless, the simulation reproduces, at least qualitatively, the spin beat effect, namely the additional dip at the $\pi$ flip condition. This supports the claim that the structures seen in the Rabi data in main text Fig.~\ref{F4}c are in part physical rather than being solely due to experimental noise.    

\subsection{Ramsey simulations} \label{sec:ramseyinterpret}

To verify the interpretation of the frequency splitting seen in the Ramsey data in the main text, we used the same 7-level model as above to simulate the Ramsey experiment. For this, we apply two 3.5\,ns pulses separated by a delay $\tau$, with an on-resonance Rabi frequency of $\Omega_R/2\pi=71\,\mathrm{MHz}$, and calculate the average fluorescence $\bar I_\varphi(\tau)$ in the periodic steady state for each relative second-pulse phase $\varphi\in\{0,\pi\}$. The phase-cycled contrast is
\begin{equation} \label{eq:Ramsey_contrast}
C_{\rm R}(\tau)
=
\frac{\langle\bar I_0(\tau)\rangle}
     {\langle\bar I_\pi(\tau)\rangle}-1 \; ,
\end{equation}
where the brackets denote ensemble averaging (i.e. average over the $\delta f_1$, $\delta f_2$, and $\theta$ distributions). 

\begin{figure}[t]
    \centering
    \includegraphics[width=0.8\textwidth]{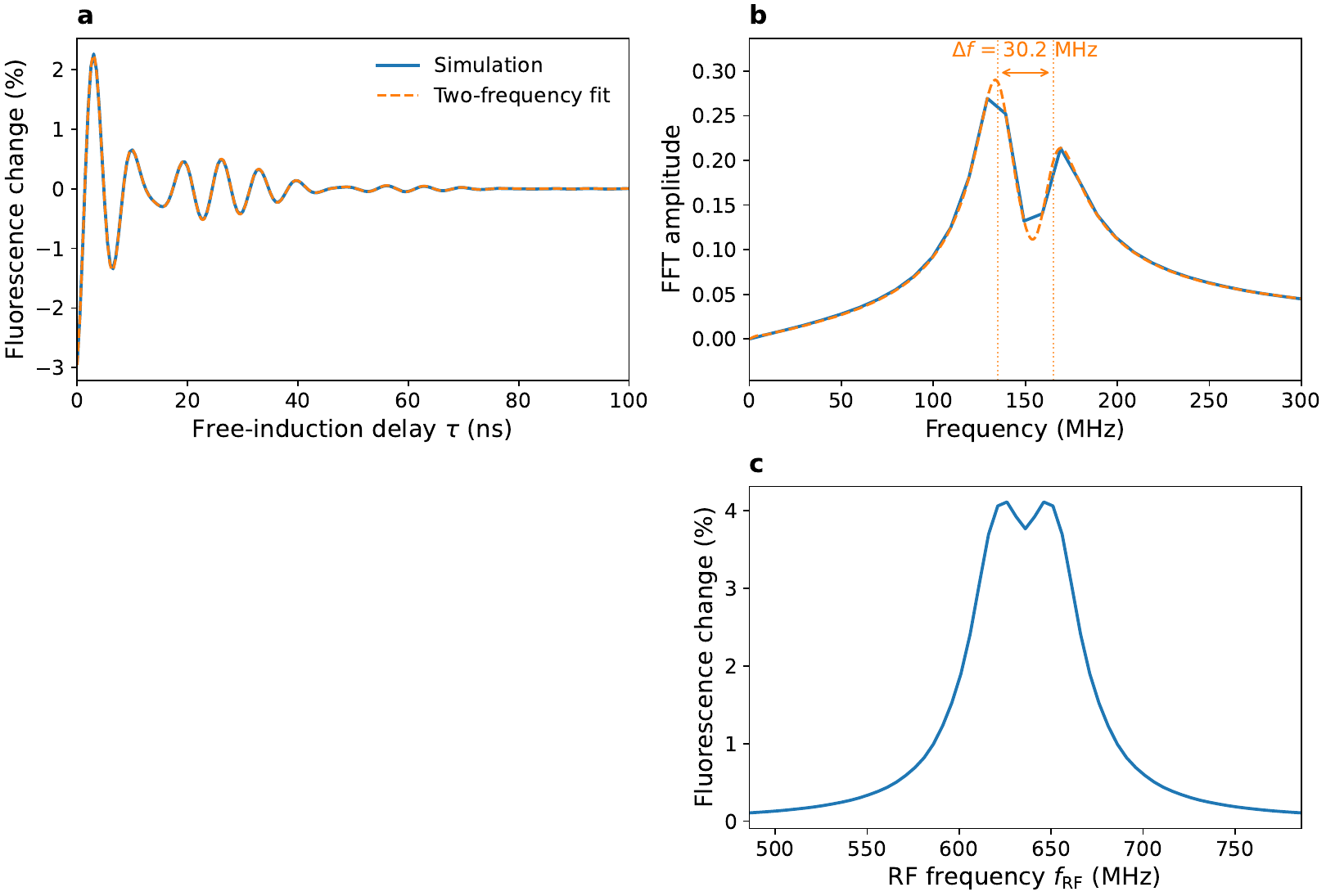}
    \caption{\textbf{Ramsey and pulsed ODMR simulations using the full spin pair model.} (a) Ramsey trace with a nominal detuning of $f_{\rm RF}-f_r=-150$\,MHz, along with a two-frequency fit. (b) FFT of the traces in (a), both simulation and fit. The difference $\Delta f_r$ between the two oscillation frequencies in the fit is indicated. (c) Simulation of a low-power pulsed ODMR spectrum. See parameters in text and Table \ref{table:rates}.    
} \label{SI_figs/003_ramsey_and_pulsed_odmr_4state_RP.pdf}
\end{figure}

An example simulation of a Ramsey trace is shown in Fig. \ref{SI_figs/003_ramsey_and_pulsed_odmr_4state_RP.pdf}a. Here we chose a nominal detuning of $f_{\rm RF}-f_r=-150$\,MHz, so the Ramsey fringes exhibit an oscillation roughly around 150\,MHz. However, a beat frequency is clearly apparent, just like in the experiment (main text Fig. \ref{F3}a). The trace is well fit with the sum of two oscillations at $f_{\rm RF}-f_{r,1}$ and $f_{\rm RF}-f_{r,2}$ using Eq. \ref{eq:Ramsey}. The difference is found to be $\Delta f_r=f_{r,2}-f_{r,1}\approx30$\,MHz. This difference $\Delta f_r$ also appears as a splitting in the FFT as expected (Fig. \ref{SI_figs/003_ramsey_and_pulsed_odmr_4state_RP.pdf}b).

For comparison, we also simulated a pulsed ODMR spectrum using the same model and parameters except in the low RF power regime to mirror our low-power ODMR experiments. Namely, we apply one RF pulse per period with $t_p=50$\,ns and $\Omega_R/2\pi=10\,\mathrm{MHz}$, and sweep $f_{\rm RF}$. The simulated spectrum does exhibits a splitting but it is less resolved than in the Ramsey simulation (Fig. \ref{SI_figs/003_ramsey_and_pulsed_odmr_4state_RP.pdf}c), confirming that Ramsey interferometry in this case is superior to ODMR spectroscopy when it comes to  resolving the fine structure. 

\begin{figure}[t]
    \centering
    \includegraphics[width=0.8\textwidth]{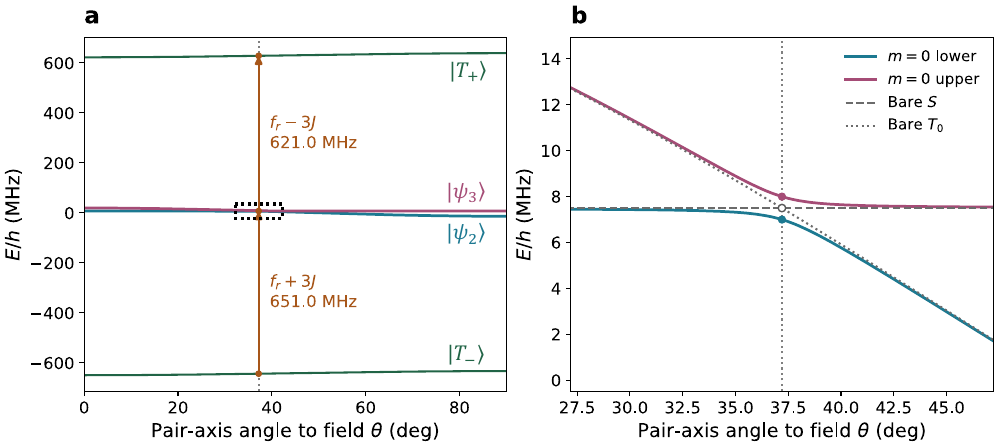}
    \caption{\textbf{Eigenenergies of the spin states versus radical pair orientation.} (a) Energies in frequency units of the four radical-pair spin states versus the angle $\theta$ entering the dipolar coupling term. Where the two zero magnetic moment states cross, the ESR transition frequencies are $f_r\pm3J$ as indicated. (b) Zoom-in around the crossing angle. The bare $S$ and $T_0$ energies (i.e. without hyperfine detuning, $\delta f_1=\delta f_2=0$) are also indicated. The parameters are listed in Table \ref{table:rates}.    
} \label{SI_figs/SI_Eigenenergies}
\end{figure}

By varying the parameters in the spin pair model, we verified that the apparent Ramsey splitting $\Delta f_r$ depends only on the exchange coupling according to $\Delta f_r\approx6|J|$, independent on the dipolar constant $D$ and the hyperfine distribution FWHM. This can be understood as follows (see supporting simulations of the eigenenergies in Fig. \ref{SI_figs/SI_Eigenenergies}). The apparent splitting arises from orientations (angle $\theta$) for which $S$ and $T_0$ become degenerate and therefore mixed due to hyperfine fluctuations. Before hyperfine mixing, the energy gap is $(E_S-E_{T_0})/h=2J+a(\theta)/2$ \cite{Boehme2003,Weber2010}. Near $a(\theta)=-4J$, the hyperfine difference strongly mixes $S$ and $T_0$, allowing RF-driven triplet transitions to acquire singlet character and contribute to the fluorescence contrast. At the crossing ($\theta\approx37^\circ$ in the simulation), the mixed levels lie approximately $3J$ above the midpoint of $T_+$ and $T_-$, which means the ESR transitions that can be observed with our fluorescence readout are at $f_r\pm3J$. These are the two frequencies probed in our Ramsey experiments, giving an apparent separation of $6|J|$. Changing $D$ (as long as $D\geq2J$) shifts the crossing angle but preserves this $6|J|$ separation to leading order. 

We note that the energy gap at the crossing angle is dictated by the assumed 1\,MHz FWHM of the hyperfine distributions, which in turn dictates the range of angles contributing to the contrast; here this range is $\theta\sim30-45^\circ$. The 1\,MHz hyperfine FWHM was chosen as it gave the best match to the data across all types of simulations (ODMR spectra, Rabi, Ramsey), but should be interpreted cautiously given the relative simplicity of the model where we neglected anisotropic hyperfine contributions from strongly coupled nuclei \cite{Hino2026} and used a basic relaxation model (spin relaxation between the triplet states only, at rate $k_m$) and spin dephasing model (dephasing of all coherence at same rate $1/T_\phi$). For example, for the Ramsey simulations analysed here, increasing the FWHM from 1 to 10\,MHz gave a similar result provided the dephasing time $T_\phi$ is increased from 20 to 100\,ns. This is probably a more realistic hyperfine broadening (leading to a much wider range of contributing orientations $\theta$), but using these parameters also made the Rabi oscillations in Fig. \ref{SI_figs/001_mammalian_rabi_model_comparison.pdf} unrealistically long-lived, illustrating that the model remains incomplete. So the set of parameters used for these simulations should be treated as a good effective set of parameters to model the system, but the individual parameters should not be considered as physically meaningful on their own. 

\clearpage

\subsection{Hahn echo and spin-locking sequence simulations} \label{sec:HEsim}

\begin{figure}[h]
    \centering
    \includegraphics[width=0.8\textwidth]{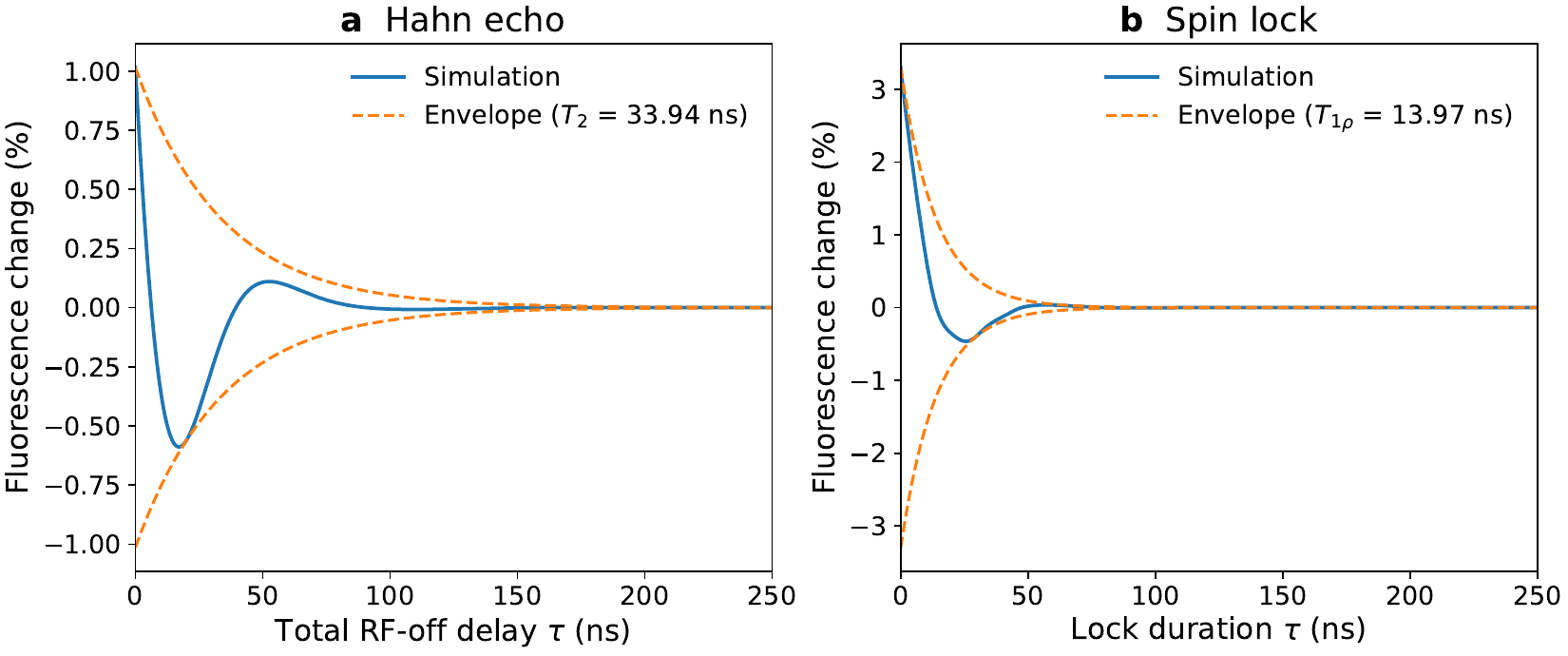}
    \caption{\textbf{Hahn echo and spin-locking sequence simulations.} (a) Hahn echo trace and (b) spin-locking sequence trace, normalised using phase cycling as in the experiment. The envelope is an exponential decay adjusted to best fit the simulated traces, with a characteristic time indiced in the legend. See parameters of the simulations in text and Table \ref{table:rates}.    
} \label{SI_figs/002_hahn_echo_spin_lock_publication}
\end{figure}

Using the same model and parameters, we then simulated the Hahn echo and spin-locking sequences. Here we take $f_{\rm RF}=636$\,MHz. For the Hahn echo simulation, we apply a 3.5\,ns pulse, wait for $\tau/2$, apply a 7.0\,ns pulse, wait for $\tau/2$, and apply a final 3.5\,ns pulse. For the spin-locking sequence, we apply a 3.5\,ns pulse, then apply a spin-lock pulse of duration $\tau$ with the same Rabi frequency of $\Omega_R/2\pi=71\,\mathrm{MHz}$ but a $90^\circ$ phase shift relative to the other pulses, and apply a final 3.5\,ns pulse. In both cases, we calculate the phase-cycled contrast using Eq. \ref{eq:Ramsey_contrast}. The simulated traces are shown in Fig. \ref{SI_figs/002_hahn_echo_spin_lock_publication}, showing some features that are qualitatively similar to those observed in the experiment of main text Fig.~\ref{F3}d-e. Namely, there is an initial dip and then a revival in the Hahn echo trace, although the dip is not as pronounced experimentally and does not go negative. Furthermore, the simulated revival occurs at a shorter $\tau$ compared to the experiment (60\,ns versus 70\,ns for Hahn echo). In contrast, the simulation does in fact reproduce the fact that the Hahn echo envelope extends to longer coherence times than the spin-locking decay, i.e. $T_2>T_{1\rho}$. However, the model is clearly too simplified to capture these observations quantitatively.    

\clearpage

\section{Radical pair candidates for MagLOV2} \label{sec:residue}

\subsection{Electron donors in MagLOV2}
    

The identity of the electron donor in the MagLOV spin-correlated radical pair remains unconfirmed. W491 is a plausible candidate based on studies of the parent AsLOV2 C450A protein, in which photochemically induced dynamic nuclear polarisation $^{13}$C NMR identified W491 as the electron donor to the flavin: the tryptophan polarisation observed on illumination was absent in the C450A/W491A mutant \cite{nas13cNMRsopwpp}. However, whether this assignment carries over to the substantially mutated MagLOV variants has not been established experimentally. The original MagLOV study did not assign a specific donor residue \cite{york2024maglov}, and the identity of the electron donor in MagLOV2 remains unresolved \cite{Abrahams2026}. We carried out molecular dynamics simulations to sample the conformational ensemble of MagLOV2 under ambient conditions and used semi-empirical approaches to identify potential electron-transfer pathways.
    
\subsubsection{\label{sectionMD}Molecular dynamics simulations of MagLOV2}

The simulations were set up using CHARMM-GUI \cite{jo2008charmmgui,lee2020charmmgui}, and the initial structure was built from the X-ray crystal structure of AsLOV2 (PDB code: 2V1A) \cite{Halavaty2007}. The protein was described using the CHARMM36m force field \cite{huang2016charmm36m}, and the CHARMM-modified TIP3P model \cite{jorgensen1983comparison} was used for the water molecules. FMN was set at the fully oxidised state with the parameters taken from Ref. \cite{aleksandrov2019molecular}. The protonation states for the titratable residues were assigned with PROPKA  \cite{olsson2011propka3}. Na$^{+}$ and Cl$^{-}$ were added to neutralise the system and maintain an ionic concentration of 0.15~M. Molecular dynamics simulations were performed using the GPU-accelerated PMEMD module of AMBER24  \cite{case2025recent}. Simulations were performed using periodic boundary conditions (PBC). The non-bonded cutoff was maintained at 12~\AA, with force switching from 10 to 12~\AA. Long-range electrostatic interactions were treated using the particle mesh Ewald method with a Fourier grid spacing of approximately 1 \AA.  The solvated system was first subjected to 5,000 steps of energy minimisation, with the first 2,500 steps performed using the steepest-descent algorithm. Positional restraints with a force constant of 1.0~kcal mol\(^{-1}\)~Å\(^{-2}\) were applied to the protein and ligand during minimisation. The minimised system was subsequently equilibrated for 125~ps in the NVT ensemble at 303.15~K using a 1~fs integration time step. Temperature was maintained using Langevin dynamics with a collision frequency of 1.0~ps\(^{-1}\) \cite{loncharich1992langevin}. Positional restraints were retained during this equilibration stage. Production molecular dynamics simulations were performed in the NPT ensemble at 303.15~K and 1~bar. Temperature was controlled using Langevin dynamics with a collision frequency of 1.0~ps\(^{-1}\) \cite{loncharich1992langevin}, while pressure was maintained using a Monte Carlo barostat with isotropic volume scaling \cite{aqvist2004molecular}. A 2~fs integration time step was used, with bonds involving hydrogen atoms constrained using SHAKE \cite{ryckaert1977numerical}. Simulations were run for 1~$\mu$s in triplicate and the coordinates were saved every 50,000 step (100~ps) for further analyses. 

\subsubsection{Electron transfer pathways}
Conformations were clustered using the \textit{k}-means method into 10 clusters and representative structures from each cluster were used for electron-transfer pathway analysis. \textsc{EHPath} \cite{teo2020correlation}, developed by Beratan and co-workers, was used to identify potential electron-transfer pathways and candidate electron donors in MagLOV2. \textsc{EHPath} describes charge transport as a network of sequential hopping steps between redox-active sites and evaluates the kinetics of individual hops based on the electronic coupling, reaction free energy, and reorganisation energy. Possible multi-step pathways are then constructed and ranked according to their overall mean residence times, with shorter mean residence times corresponding to kinetically more favourable charge-transfer pathways. The analysis was performed for representative conformations from each cluster to account for the influence of protein conformational heterogeneity on the predicted electron-transfer pathways. Our calculations identified Y483 as the most efficient electron donor, followed by Y508, and W491.
    
\subsection{Exchange}
We applied two viable methods to calculate the exchange $2J$; these are discussed below and summarised in Table~\ref{TableExchange}. 

\subsubsection{Superexchange} 
\begin{figure}[b]
\centering
\includegraphics[width=1\linewidth]{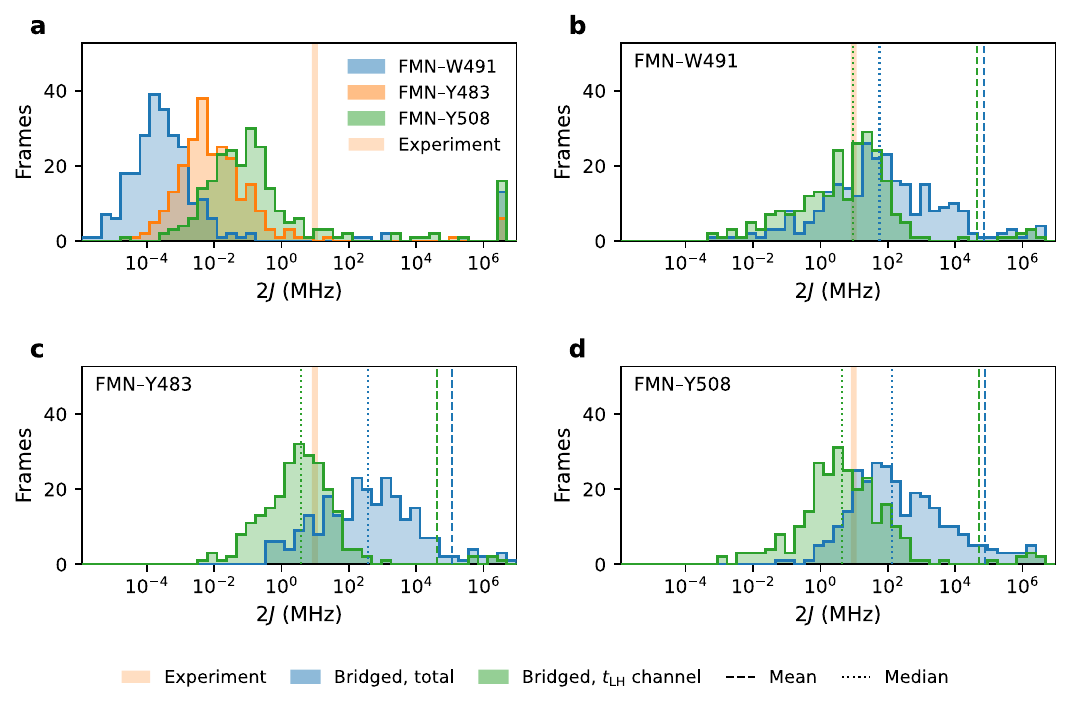}
\caption{\label{ImageSuperExchange} \textbf{Ensemble superexchange estimates of the FMN–donor exchange coupling.} (a) Simplified two-fragment model with only the flavin and the donor treated quantum mechanically, each FMN-donor candidate. All fall several orders of magnitude below experiment. Inclusion of the intermediate region within the quantum mechanical treatment for (b) FMN–W491, (c) FMN–Y483, and (d) and FMN–Y508, respectively, puts the exchange within range of experiment. Blue shows the bridged model with corrections to both charge-recombination and localised states, while green shows the bridged model with corrections only to charge-recombination. Dashed and dotted lines mark means and medians, respectively.  All computed values are the singlet–triplet splitting $2J$. The orange bands mark the experimental splitting reevaluated as $2J$ i.e. $\frac{30}{3}$~MHz; computed values must therefore be increased $\times 3$ for direct comparison with experiment.}
\end{figure}

The first method is the Anderson superexchange model corrected with radical pair orbital projections \cite{Anderson1959,Lambert2024,Valeev2006}:

\begin{equation}
    2J \;\approx\; \frac{2\,\bigl(t_{LH}\bigr)^{2}}{\Delta E_{0-RP}} \;+\; \bigl(t_{HH}\bigr)^{2}\left(\frac{1}{\Delta E_{T-RP}} - \frac{1}{\Delta E_{S-RP}}\right)\\ \; ,
\end{equation}
        
where $t_{LH}$ is the electronic coupling between the flavin lowest unoccupied molecular orbitals (LUMO) and the donor highest occupied molecular orbital (HOMO), $t_{HH}$ is the electronic coupling between the flavin HOMO and the donor HOMO, $\Delta E_{0-RP}$ is the energy of the radical pair above the ground state, $\Delta E_{T-RP}$ is the energy of the localised flavin triplet above the radical pair, and $\Delta E_{S-RP}$ is the energy of the localised flavin singlet above the radical pair. Orbitals and energies were calculated with the electrostatically embedded hybrid quantum mechanical molecular mechanical QM/MM framework on snapshots taken directly from the MD trajectories. The QM region contained the flavin isoalloxazine ring and/or the donor side chain, and was calculated at the QM/MM/TD-PBE0(D3-BJ)/ma-def2-SVP level of theory \cite{PBE,pbe01,pbe02,dspbj,dspbj1,SVP,ma} in \textsc{Orca} v6.1.1\cite{Neese2025}. The remainder of the protein was defined as the MM region, The MM region was the remainder of the protein, the solvent and the ions (Section~\ref{sectionMD}). QM/MM boundary cuts were made at C-C sites with hydrogen link atoms. The results highlighted exchange splittings much weaker than what was shown experimentally (Fig.~\ref{ImageSuperExchange}a); for the FMN-W491 radical pair, the exchange was calculated to be $\sim$300~kHz, while the tyrosine radical pairs were on the order of 1-100~kHz.

\begin{figure}[t!]
    \centering
    \includegraphics[width=0.9\linewidth]{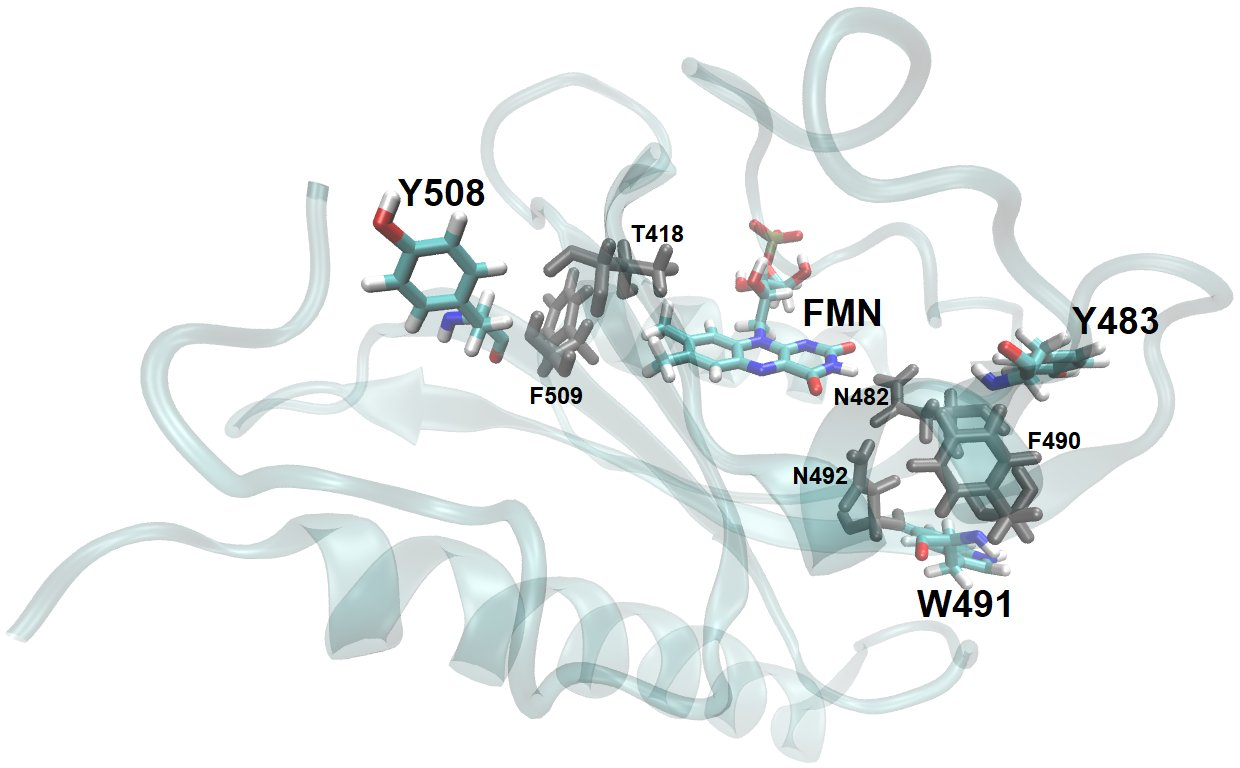}
    \caption{\label{ImageBridgeStats} \textbf{Bridging residues between FMN and each candidate donor of MagLOV2.} Residue between FMN and the donor candidates (Y483, W491, Y508) included in the expanded QM region are shown in grey.}
\end{figure}

This discrepancy arises because the protein between the radicals is absent from the QM region. In the two-fragment model, the protein between each radical pair is represented through charge-embedding, which polarise the fragments but cannot mediate electronic coupling. The computed couplings therefore describe tunnelling across an electronically inert gap, underestimating exchange by several orders of magnitude. To recover this contribution, we performed further calculations to include the bridging residues in the QM region, replacing direct couplings with an effective coupling $t^{\rm eff}$:
\begin{equation}
t^{\mathrm{eff}}_{ij} \;=\; \Bigl[\,\mathbf{H}_{PP} + \mathbf{H}_{PQ}\,\bigl(E_t - \mathbf{H}_{QQ}\bigr)^{-1}\mathbf{H}_{QP}\Bigr]_{ij} \; ,
\end{equation}
where the Hamiltonian $H$ is the Fock matrix of the bridged dimer, $P$ is the two-dimensional space spanned by the fragment orbitals $i$ and $j$ in the L\"{o}wdin-orthonormalised basis, $Q$ is its complement, and $E_t$ is the tunnelling energy at which the bridge is traversed, taken as the midpoint of the two site energies for $t_{LH}$ and the higher site energy for $t_{HH}$. The bridge was selected based on the criteria from the flavin to the donor, where each bridge site is a covalent bond, a hydrogen bond, or a through-space contact. Neighbouring backbone carbonyl and N–H/C$\alpha$–H groups were added where needed so that every QM/MM boundary falls at a C–C bond on a charge-group boundary. For FMN–W491, the pathway runs from the flavin O2, through N482 and N492. For FMN–Y483, it runs from the flavin O2 through N482 to Y483. FMN–Y508 runs from T418 and F509. The side chains of these network residues were included in the QM region of each radical pair (Fig.~\ref{ImageBridgeStats}).

The bridging residue raises $2J$ by two to three orders of magnitude and reduces the discrepancy in the exchange (Fig.~\ref{ImageSuperExchange}b-d). The resulting $6J$ ensemble-mean for FMN–W491 was found to be 104~MHz (95\% confidence interval of 72-141~MHz), while the ensembe mean for FMN-Y483 was 42~MHz (95\% confidence interval of 30-57~MHz) and Y508 was 77~MHz (95\% confidence interval of 54-102~MHz). The median enhancement of the effective coupling over the two-fragment value of the same frame is by a factor of $\sim$500 with respect to electronic couplings. $t_{LH}$ is stable for most studied configurations, while $t_{HH}$ is stable in $\sim$30\% of configurations. Analysis highlighted that both orbitals are occupied, resulting in the partitioning energy sitting close to occupied bridge levels; we therefore treat the $t_{LH}$ channel as the primary result. However, since $t_{HH}$ adds a positive contribution, the $t_{LH}$-based result should be considered a lower bound. It should also be noted that these results follow exclusion of configurations with unstable couplings or unphysical through-space couplings.

This analysis on our configurations ranks Y483 as the most likely residue donor, with Y508 ranked as a secondary donor candidate. The couplings fall just within the 95\% confidence intervals for Y483; however if the outlier datapoints are trimmed, by just 1\% from the head and tail of the distribution, the averages drop from 42~MHz to 36~MHz, in range of experiment with respect to error from DFT. 

\subsubsection{Phenomenological modelling}   
\begin{figure}[t]
    \centering
    \includegraphics[width=0.5\linewidth]{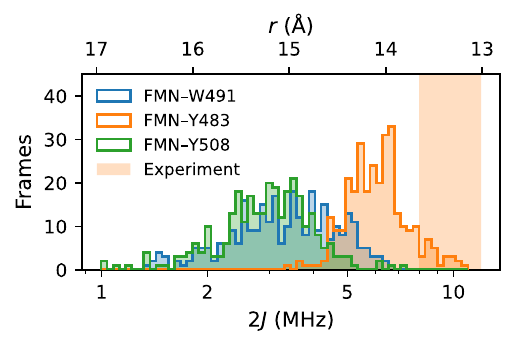}
    \caption{\label{ImageAntill} \textbf{A phenomenological isotropic exchange model based on the inter-fragment separation of the statistical ensemble of MagLOV2}. Fitting parameters were obtained from out-of-phase ESEEM measurements of the cryptochrome protein's tryptophan transport chain, for distances measured from the centre of mass of each fragment. The orange band marks the experimental splitting reevaluated as $2J$ i.e. $\frac{30}{3}$~MHz; computed values must therefore be increased $\times 3$ for direct comparison with experiment.}
\end{figure}

The second method is by using a distance-based isotropic phenomenological model:
\begin{equation}
      J\left(r\right) = J_0 e^{-\beta r}
\end{equation}
where $J_0$ and $\beta$ are experimental parameters; these properties were fit by Antill \textit{et al.} against out-of-phase ESEEM measurements of avian cryptochrome 4a \cite{Gravell2025} as $J_0 = 786.54$~mT and $\beta = 6.31\times 10^9$~m$^{-1}$, respectively. Distances were calculated using centre of mass criteria for all configurations (Fig. \ref{ImageAntill}). 
    
From this criterion, Y483 is the most consistent with experimental observations. Indeed, Y483 appears 14~\AA{} from the FMN, while W491 and Y508 appear 15~\AA{} away from FMN. Corresponding $6J$ estimates show Y483 to best agree with experiment; a 95\% confidence interval puts the exchange of Y483 as closest to experiment (at 14-26~MHz), whereas $6J$ is too small by a factor of 2 for W491 (6-17~MHz) and Y508 (5-14~MHz), respectively. 

\begin{table}[t]
    \centering
    \caption{\label{TableExchange} \textbf{Exchange estimates for each FMN--donor radical pair.} Superexchange and phenomenological values are both calculated for $2J$, with phenomenological values dependent on the centre-of-mass distance. Phenomenological values were calculated for $2J$, using centre-of-mass
    distances. All values in MHz, and are multipled by 3 to better compare to experiment ($6J=30~\pm 2$~MHz). CI; confidence interval.}
    \begin{tabular}{l |c c c c c|c}
        \hline\hline
            & \multicolumn{5}{c|}{\textbf{Superexchange}} & \textbf{Phenomenological}\\
           Radical pair & Two & \multicolumn{4}{c|}{Bridged electronic structure}\\
            & fragment & Mean w/ 95\% CI & 1\% trimmed & 3\% trimmed & 5\% trimmed & Mean w/ 95\% CI\\
        \hline
        FMN-W491 & $<$0.01 & 104 (72-141) & 86 & 77 & 60 & 10 (6-17)  \\
        FMN-Y483 & 0.02 & 42 (30-57) & 36 & 31 & 25 & 18 (14-26) \\
        FMN-Y508 & 0.11 & 77 (54-102) & 67 & 61 & 43 & 9 (5-14)  \\
        \hline
        Experiment & \multicolumn{4}{c}{$30 \pm 2$} \\
        \hline\hline
    \end{tabular}
\end{table}


\begin{thebibliography}{92}%
\makeatletter
\providecommand \@ifxundefined [1]{%
 \@ifx{#1\undefined}
}%
\providecommand \@ifnum [1]{%
 \ifnum #1\expandafter \@firstoftwo
 \else \expandafter \@secondoftwo
 \fi
}%
\providecommand \@ifx [1]{%
 \ifx #1\expandafter \@firstoftwo
 \else \expandafter \@secondoftwo
 \fi
}%
\providecommand \natexlab [1]{#1}%
\providecommand \enquote  [1]{``#1''}%
\providecommand \bibnamefont  [1]{#1}%
\providecommand \bibfnamefont [1]{#1}%
\providecommand \citenamefont [1]{#1}%
\providecommand \href@noop [0]{\@secondoftwo}%
\providecommand \href [0]{\begingroup \@sanitize@url \@href}%
\providecommand \@href[1]{\@@startlink{#1}\@@href}%
\providecommand \@@href[1]{\endgroup#1\@@endlink}%
\providecommand \@sanitize@url [0]{\catcode `\\12\catcode `\$12\catcode `\&12\catcode `\#12\catcode `\^12\catcode `\_12\catcode `\%12\relax}%
\providecommand \@@startlink[1]{}%
\providecommand \@@endlink[0]{}%
\providecommand \url  [0]{\begingroup\@sanitize@url \@url }%
\providecommand \@url [1]{\endgroup\@href {#1}{\urlprefix }}%
\providecommand \urlprefix  [0]{URL }%
\providecommand \Eprint [0]{\href }%
\providecommand \doibase [0]{https://doi.org/}%
\providecommand \selectlanguage [0]{\@gobble}%
\providecommand \bibinfo  [0]{\@secondoftwo}%
\providecommand \bibfield  [0]{\@secondoftwo}%
\providecommand \translation [1]{[#1]}%
\providecommand \BibitemOpen [0]{}%
\providecommand \bibitemStop [0]{}%
\providecommand \bibitemNoStop [0]{.\EOS\space}%
\providecommand \EOS [0]{\spacefactor3000\relax}%
\providecommand \BibitemShut  [1]{\csname bibitem#1\endcsname}%
\let\auto@bib@innerbib\@empty
\bibitem [{\citenamefont {Feder}\ \emph {et~al.}(2025)\citenamefont {Feder}, \citenamefont {Soloway}, \citenamefont {Verma}, \citenamefont {Geng}, \citenamefont {Wang}, \citenamefont {Kifle}, \citenamefont {Riendeau}, \citenamefont {Tsaturyan}, \citenamefont {Weiss}, \citenamefont {Xie} \emph {et~al.}}]{Feder2025}%
  \BibitemOpen
  \bibfield  {author} {\bibinfo {author} {\bibfnamefont {J.~S.}\ \bibnamefont {Feder}}, \bibinfo {author} {\bibfnamefont {B.~S.}\ \bibnamefont {Soloway}}, \bibinfo {author} {\bibfnamefont {S.}~\bibnamefont {Verma}}, \bibinfo {author} {\bibfnamefont {Z.~Z.}\ \bibnamefont {Geng}}, \bibinfo {author} {\bibfnamefont {S.}~\bibnamefont {Wang}}, \bibinfo {author} {\bibfnamefont {B.~B.}\ \bibnamefont {Kifle}}, \bibinfo {author} {\bibfnamefont {E.~G.}\ \bibnamefont {Riendeau}}, \bibinfo {author} {\bibfnamefont {Y.}~\bibnamefont {Tsaturyan}}, \bibinfo {author} {\bibfnamefont {L.~R.}\ \bibnamefont {Weiss}}, \bibinfo {author} {\bibfnamefont {M.}~\bibnamefont {Xie}}, \emph {et~al.},\ }\bibfield  {title} {\bibinfo {title} {A fluorescent-protein spin qubit},\ }\href@noop {} {\bibfield  {journal} {\bibinfo  {journal} {Nature}\ }\textbf {\bibinfo {volume} {645}},\ \bibinfo {pages} {73} (\bibinfo {year} {2025})}\BibitemShut {NoStop}%
\bibitem [{\citenamefont {Xiang}\ \emph {et~al.}(2025)\citenamefont {Xiang}, \citenamefont {Lampson}, \citenamefont {Hayward}, \citenamefont {York}, \citenamefont {Ingaramo},\ and\ \citenamefont {Cohen}}]{Xiang2025}%
  \BibitemOpen
  \bibfield  {author} {\bibinfo {author} {\bibfnamefont {K.~M.}\ \bibnamefont {Xiang}}, \bibinfo {author} {\bibfnamefont {H.}~\bibnamefont {Lampson}}, \bibinfo {author} {\bibfnamefont {R.~F.}\ \bibnamefont {Hayward}}, \bibinfo {author} {\bibfnamefont {A.~G.}\ \bibnamefont {York}}, \bibinfo {author} {\bibfnamefont {M.}~\bibnamefont {Ingaramo}},\ and\ \bibinfo {author} {\bibfnamefont {A.~E.}\ \bibnamefont {Cohen}},\ }\bibfield  {title} {\bibinfo {title} {Mechanism of giant magnetic field effect in a red fluorescent protein},\ }\href@noop {} {\bibfield  {journal} {\bibinfo  {journal} {Journal of the American Chemical Society}\ }\textbf {\bibinfo {volume} {147}},\ \bibinfo {pages} {18088} (\bibinfo {year} {2025})}\BibitemShut {NoStop}%
\bibitem [{\citenamefont {Abrahams}\ \emph {et~al.}(2026)\citenamefont {Abrahams}, \citenamefont {{\v{S}}tuhec}, \citenamefont {Spreng}, \citenamefont {Henry}, \citenamefont {Kempf}, \citenamefont {James}, \citenamefont {Sechkar}, \citenamefont {Stacey}, \citenamefont {Trelles-Fernandez}, \citenamefont {Antill} \emph {et~al.}}]{Abrahams2026}%
  \BibitemOpen
  \bibfield  {author} {\bibinfo {author} {\bibfnamefont {G.}~\bibnamefont {Abrahams}}, \bibinfo {author} {\bibfnamefont {A.}~\bibnamefont {{\v{S}}tuhec}}, \bibinfo {author} {\bibfnamefont {V.}~\bibnamefont {Spreng}}, \bibinfo {author} {\bibfnamefont {R.}~\bibnamefont {Henry}}, \bibinfo {author} {\bibfnamefont {I.}~\bibnamefont {Kempf}}, \bibinfo {author} {\bibfnamefont {J.}~\bibnamefont {James}}, \bibinfo {author} {\bibfnamefont {K.}~\bibnamefont {Sechkar}}, \bibinfo {author} {\bibfnamefont {S.}~\bibnamefont {Stacey}}, \bibinfo {author} {\bibfnamefont {V.}~\bibnamefont {Trelles-Fernandez}}, \bibinfo {author} {\bibfnamefont {L.~M.}\ \bibnamefont {Antill}}, \emph {et~al.},\ }\bibfield  {title} {\bibinfo {title} {Quantum spin resonance in engineered proteins for multimodal sensing},\ }\href@noop {} {\bibfield  {journal} {\bibinfo  {journal} {Nature}\ }\textbf {\bibinfo {volume} {649}},\ \bibinfo {pages} {1172} (\bibinfo {year} {2026})}\BibitemShut {NoStop}%
\bibitem [{\citenamefont {Burd}\ \emph {et~al.}(2026)\citenamefont {Burd}, \citenamefont {Bagheri}, \citenamefont {Condon}, \citenamefont {Ingaramo}, \citenamefont {Mondal}, \citenamefont {Dowlatshahi}, \citenamefont {Summers}, \citenamefont {Mukherjee}, \citenamefont {York}, \citenamefont {Wakatsuki} \emph {et~al.}}]{Burd2026}%
  \BibitemOpen
  \bibfield  {author} {\bibinfo {author} {\bibfnamefont {S.~C.}\ \bibnamefont {Burd}}, \bibinfo {author} {\bibfnamefont {N.}~\bibnamefont {Bagheri}}, \bibinfo {author} {\bibfnamefont {A.~F.}\ \bibnamefont {Condon}}, \bibinfo {author} {\bibfnamefont {M.}~\bibnamefont {Ingaramo}}, \bibinfo {author} {\bibfnamefont {S.}~\bibnamefont {Mondal}}, \bibinfo {author} {\bibfnamefont {D.~P.}\ \bibnamefont {Dowlatshahi}}, \bibinfo {author} {\bibfnamefont {J.~A.}\ \bibnamefont {Summers}}, \bibinfo {author} {\bibfnamefont {S.}~\bibnamefont {Mukherjee}}, \bibinfo {author} {\bibfnamefont {A.~G.}\ \bibnamefont {York}}, \bibinfo {author} {\bibfnamefont {S.}~\bibnamefont {Wakatsuki}}, \emph {et~al.},\ }\bibfield  {title} {\bibinfo {title} {Magnetic resonance control of spin-correlated radical pair dynamics in vivo},\ }\href@noop {} {\bibfield  {journal} {\bibinfo  {journal} {Nature}\ }\textbf {\bibinfo {volume} {651}},\ \bibinfo {pages} {940} (\bibinfo {year} {2026})}\BibitemShut {NoStop}%
\bibitem [{\citenamefont {Meng}\ \emph {et~al.}(2026{\natexlab{a}})\citenamefont {Meng}, \citenamefont {Nie}, \citenamefont {Berger}, \citenamefont {von Grafenstein}, \citenamefont {Weber}, \citenamefont {Essen}, \citenamefont {Rizzato}, \citenamefont {Einholz}, \citenamefont {Schleicher},\ and\ \citenamefont {Bucher}}]{Meng2026}%
  \BibitemOpen
  \bibfield  {author} {\bibinfo {author} {\bibfnamefont {K.}~\bibnamefont {Meng}}, \bibinfo {author} {\bibfnamefont {L.}~\bibnamefont {Nie}}, \bibinfo {author} {\bibfnamefont {J.}~\bibnamefont {Berger}}, \bibinfo {author} {\bibfnamefont {N.~R.}\ \bibnamefont {von Grafenstein}}, \bibinfo {author} {\bibfnamefont {S.}~\bibnamefont {Weber}}, \bibinfo {author} {\bibfnamefont {L.-O.}\ \bibnamefont {Essen}}, \bibinfo {author} {\bibfnamefont {R.}~\bibnamefont {Rizzato}}, \bibinfo {author} {\bibfnamefont {C.}~\bibnamefont {Einholz}}, \bibinfo {author} {\bibfnamefont {E.}~\bibnamefont {Schleicher}},\ and\ \bibinfo {author} {\bibfnamefont {D.~B.}\ \bibnamefont {Bucher}},\ }\bibfield  {title} {\bibinfo {title} {Optically detected and radio wave-controlled spin chemistry in flavoproteins},\ }\href@noop {} {\bibfield  {journal} {\bibinfo  {journal} {Nature Biotechnology}\ ,\ \bibinfo {pages} {1}} (\bibinfo {year} {2026}{\natexlab{a}})}\BibitemShut {NoStop}%
\bibitem [{\citenamefont {Meng}\ \emph {et~al.}(2026{\natexlab{b}})\citenamefont {Meng}, \citenamefont {Einholz}, \citenamefont {Krueger}, \citenamefont {Rosenow},\ and\ \citenamefont {Bucher}}]{Meng2026DNA}%
  \BibitemOpen
  \bibfield  {author} {\bibinfo {author} {\bibfnamefont {K.}~\bibnamefont {Meng}}, \bibinfo {author} {\bibfnamefont {C.}~\bibnamefont {Einholz}}, \bibinfo {author} {\bibfnamefont {L.}~\bibnamefont {Krueger}}, \bibinfo {author} {\bibfnamefont {M.}~\bibnamefont {Rosenow}},\ and\ \bibinfo {author} {\bibfnamefont {D.~B.}\ \bibnamefont {Bucher}},\ }\bibfield  {title} {\bibinfo {title} {Optically addressable and programmable spins in dna},\ }\bibfield  {journal} {\bibinfo  {journal} {bioRxiv}\ }\href {https://doi.org/10.64898/2026.09.14.751464} {10.64898/2026.09.14.751464} (\bibinfo {year} {2026}{\natexlab{b}})\BibitemShut {NoStop}%
\bibitem [{\citenamefont {Shan}\ \emph {et~al.}(2025)\citenamefont {Shan}, \citenamefont {Lv}, \citenamefont {Liu}, \citenamefont {Li}, \citenamefont {Wang}, \citenamefont {Gong}, \citenamefont {Zhu}, \citenamefont {Zeng}, \citenamefont {Man}, \citenamefont {Wu},\ and\ \citenamefont {Deng}}]{Shan2025}%
  \BibitemOpen
  \bibfield  {author} {\bibinfo {author} {\bibfnamefont {W.}~\bibnamefont {Shan}}, \bibinfo {author} {\bibfnamefont {F.}~\bibnamefont {Lv}}, \bibinfo {author} {\bibfnamefont {W.}~\bibnamefont {Liu}}, \bibinfo {author} {\bibfnamefont {B.}~\bibnamefont {Li}}, \bibinfo {author} {\bibfnamefont {Y.}~\bibnamefont {Wang}}, \bibinfo {author} {\bibfnamefont {X.}~\bibnamefont {Gong}}, \bibinfo {author} {\bibfnamefont {F.}~\bibnamefont {Zhu}}, \bibinfo {author} {\bibfnamefont {B.}~\bibnamefont {Zeng}}, \bibinfo {author} {\bibfnamefont {T.}~\bibnamefont {Man}}, \bibinfo {author} {\bibfnamefont {Q.}~\bibnamefont {Wu}},\ and\ \bibinfo {author} {\bibfnamefont {S.}~\bibnamefont {Deng}},\ }\bibfield  {title} {\bibinfo {title} {Stimuli-expressed protein qubits for quantum quantification of heavy metals in natural water},\ }\bibfield  {journal} {\bibinfo  {journal} {bioRxiv}\ }\href {https://doi.org/10.64898/2025.12.04.692285} {10.64898/2025.12.04.692285} (\bibinfo {year} {2025})\BibitemShut {NoStop}%
\bibitem [{\citenamefont {Seki}\ \emph {et~al.}(2026)\citenamefont {Seki}, \citenamefont {Aizawa}, \citenamefont {Shigeno}, \citenamefont {Maita}, \citenamefont {Chen}, \citenamefont {Kato}, \citenamefont {Ogasawara}, \citenamefont {Murata}, \citenamefont {Antill},\ and\ \citenamefont {Ishiwata}}]{Seki2026}%
  \BibitemOpen
  \bibfield  {author} {\bibinfo {author} {\bibfnamefont {M.}~\bibnamefont {Seki}}, \bibinfo {author} {\bibfnamefont {S.}~\bibnamefont {Aizawa}}, \bibinfo {author} {\bibfnamefont {Y.}~\bibnamefont {Shigeno}}, \bibinfo {author} {\bibfnamefont {N.}~\bibnamefont {Maita}}, \bibinfo {author} {\bibfnamefont {S.}~\bibnamefont {Chen}}, \bibinfo {author} {\bibfnamefont {M.}~\bibnamefont {Kato}}, \bibinfo {author} {\bibfnamefont {S.}~\bibnamefont {Ogasawara}}, \bibinfo {author} {\bibfnamefont {T.}~\bibnamefont {Murata}}, \bibinfo {author} {\bibfnamefont {L.~M.}\ \bibnamefont {Antill}},\ and\ \bibinfo {author} {\bibfnamefont {H.}~\bibnamefont {Ishiwata}},\ }\bibfield  {title} {\bibinfo {title} {Organelle-specific ph quantification using a protein-based quantum sensor},\ }\bibfield  {journal} {\bibinfo  {journal} {bioRxiv}\ }\href {https://doi.org/10.64898/2026.10.19.760020} {10.64898/2026.10.19.760020} (\bibinfo {year} {2026})\BibitemShut {NoStop}%
\bibitem [{\citenamefont {Aghaei}\ \emph {et~al.}(2026)\citenamefont {Aghaei}, \citenamefont {Noh}, \citenamefont {Ramos-Silva}, \citenamefont {Jiang}, \citenamefont {Chen}, \citenamefont {Chen}, \citenamefont {Goodarzinia}, \citenamefont {Usselman}, \citenamefont {Hemmer}, \citenamefont {Wallace},\ and\ \citenamefont {Burke}}]{Aghaei2026}%
  \BibitemOpen
  \bibfield  {author} {\bibinfo {author} {\bibfnamefont {P.}~\bibnamefont {Aghaei}}, \bibinfo {author} {\bibfnamefont {S.}~\bibnamefont {Noh}}, \bibinfo {author} {\bibfnamefont {J.~N.}\ \bibnamefont {Ramos-Silva}}, \bibinfo {author} {\bibfnamefont {M.}~\bibnamefont {Jiang}}, \bibinfo {author} {\bibfnamefont {P.-L.}\ \bibnamefont {Chen}}, \bibinfo {author} {\bibfnamefont {Y.}~\bibnamefont {Chen}}, \bibinfo {author} {\bibfnamefont {F.}~\bibnamefont {Goodarzinia}}, \bibinfo {author} {\bibfnamefont {R.}~\bibnamefont {Usselman}}, \bibinfo {author} {\bibfnamefont {P.}~\bibnamefont {Hemmer}}, \bibinfo {author} {\bibfnamefont {D.~C.}\ \bibnamefont {Wallace}},\ and\ \bibinfo {author} {\bibfnamefont {P.~J.}\ \bibnamefont {Burke}},\ }\bibfield  {title} {\bibinfo {title} {A quantum interface with mitochondrial bioenergetics},\ }\bibfield  {journal} {\bibinfo  {journal} {bioRxiv}\ }\href {https://doi.org/10.64898/2026.07.03.736226} {10.64898/2026.07.03.736226} (\bibinfo {year} {2026})\BibitemShut {NoStop}%
\bibitem [{\citenamefont {Degen}\ \emph {et~al.}(2017)\citenamefont {Degen}, \citenamefont {Reinhard},\ and\ \citenamefont {Cappellaro}}]{Degen2017}%
  \BibitemOpen
  \bibfield  {author} {\bibinfo {author} {\bibfnamefont {C.~L.}\ \bibnamefont {Degen}}, \bibinfo {author} {\bibfnamefont {F.}~\bibnamefont {Reinhard}},\ and\ \bibinfo {author} {\bibfnamefont {P.}~\bibnamefont {Cappellaro}},\ }\bibfield  {title} {\bibinfo {title} {Quantum sensing},\ }\href@noop {} {\bibfield  {journal} {\bibinfo  {journal} {Reviews of modern physics}\ }\textbf {\bibinfo {volume} {89}},\ \bibinfo {pages} {035002} (\bibinfo {year} {2017})}\BibitemShut {NoStop}%
\bibitem [{\citenamefont {Du}\ \emph {et~al.}(2024)\citenamefont {Du}, \citenamefont {Shi}, \citenamefont {Kong}, \citenamefont {Jelezko},\ and\ \citenamefont {Wrachtrup}}]{Du2024}%
  \BibitemOpen
  \bibfield  {author} {\bibinfo {author} {\bibfnamefont {J.}~\bibnamefont {Du}}, \bibinfo {author} {\bibfnamefont {F.}~\bibnamefont {Shi}}, \bibinfo {author} {\bibfnamefont {X.}~\bibnamefont {Kong}}, \bibinfo {author} {\bibfnamefont {F.}~\bibnamefont {Jelezko}},\ and\ \bibinfo {author} {\bibfnamefont {J.}~\bibnamefont {Wrachtrup}},\ }\bibfield  {title} {\bibinfo {title} {Single-molecule scale magnetic resonance spectroscopy using quantum diamond sensors},\ }\href {https://doi.org/10.1103/RevModPhys.96.025001} {\bibfield  {journal} {\bibinfo  {journal} {Rev. Mod. Phys.}\ }\textbf {\bibinfo {volume} {96}},\ \bibinfo {pages} {025001} (\bibinfo {year} {2024})}\BibitemShut {NoStop}%
\bibitem [{\citenamefont {Staudacher}\ \emph {et~al.}(2013)\citenamefont {Staudacher}, \citenamefont {Shi}, \citenamefont {Pezzagna}, \citenamefont {Meijer}, \citenamefont {Du}, \citenamefont {Meriles}, \citenamefont {Reinhard},\ and\ \citenamefont {Wrachtrup}}]{Staudacher2013}%
  \BibitemOpen
  \bibfield  {author} {\bibinfo {author} {\bibfnamefont {T.}~\bibnamefont {Staudacher}}, \bibinfo {author} {\bibfnamefont {F.}~\bibnamefont {Shi}}, \bibinfo {author} {\bibfnamefont {S.}~\bibnamefont {Pezzagna}}, \bibinfo {author} {\bibfnamefont {J.}~\bibnamefont {Meijer}}, \bibinfo {author} {\bibfnamefont {J.}~\bibnamefont {Du}}, \bibinfo {author} {\bibfnamefont {C.~A.}\ \bibnamefont {Meriles}}, \bibinfo {author} {\bibfnamefont {F.}~\bibnamefont {Reinhard}},\ and\ \bibinfo {author} {\bibfnamefont {J.}~\bibnamefont {Wrachtrup}},\ }\bibfield  {title} {\bibinfo {title} {Nuclear magnetic resonance spectroscopy on a (5-nanometer) 3 sample volume},\ }\href@noop {} {\bibfield  {journal} {\bibinfo  {journal} {Science}\ }\textbf {\bibinfo {volume} {339}},\ \bibinfo {pages} {561} (\bibinfo {year} {2013})}\BibitemShut {NoStop}%
\bibitem [{\citenamefont {Shi}\ \emph {et~al.}(2015)\citenamefont {Shi}, \citenamefont {Zhang}, \citenamefont {Wang}, \citenamefont {Sun}, \citenamefont {Wang}, \citenamefont {Rong}, \citenamefont {Chen}, \citenamefont {Ju}, \citenamefont {Reinhard}, \citenamefont {Chen} \emph {et~al.}}]{Shi2015}%
  \BibitemOpen
  \bibfield  {author} {\bibinfo {author} {\bibfnamefont {F.}~\bibnamefont {Shi}}, \bibinfo {author} {\bibfnamefont {Q.}~\bibnamefont {Zhang}}, \bibinfo {author} {\bibfnamefont {P.}~\bibnamefont {Wang}}, \bibinfo {author} {\bibfnamefont {H.}~\bibnamefont {Sun}}, \bibinfo {author} {\bibfnamefont {J.}~\bibnamefont {Wang}}, \bibinfo {author} {\bibfnamefont {X.}~\bibnamefont {Rong}}, \bibinfo {author} {\bibfnamefont {M.}~\bibnamefont {Chen}}, \bibinfo {author} {\bibfnamefont {C.}~\bibnamefont {Ju}}, \bibinfo {author} {\bibfnamefont {F.}~\bibnamefont {Reinhard}}, \bibinfo {author} {\bibfnamefont {H.}~\bibnamefont {Chen}}, \emph {et~al.},\ }\bibfield  {title} {\bibinfo {title} {Single-protein spin resonance spectroscopy under ambient conditions},\ }\href@noop {} {\bibfield  {journal} {\bibinfo  {journal} {Science}\ }\textbf {\bibinfo {volume} {347}},\ \bibinfo {pages} {1135} (\bibinfo {year} {2015})}\BibitemShut {NoStop}%
\bibitem [{\citenamefont {Lovchinsky}\ \emph {et~al.}(2016)\citenamefont {Lovchinsky}, \citenamefont {Sushkov}, \citenamefont {Urbach}, \citenamefont {de~Leon}, \citenamefont {Choi}, \citenamefont {De~Greve}, \citenamefont {Evans}, \citenamefont {Gertner}, \citenamefont {Bersin}, \citenamefont {M{\"u}ller} \emph {et~al.}}]{Lovchinsky2016}%
  \BibitemOpen
  \bibfield  {author} {\bibinfo {author} {\bibfnamefont {I.}~\bibnamefont {Lovchinsky}}, \bibinfo {author} {\bibfnamefont {A.}~\bibnamefont {Sushkov}}, \bibinfo {author} {\bibfnamefont {E.}~\bibnamefont {Urbach}}, \bibinfo {author} {\bibfnamefont {N.~P.}\ \bibnamefont {de~Leon}}, \bibinfo {author} {\bibfnamefont {S.}~\bibnamefont {Choi}}, \bibinfo {author} {\bibfnamefont {K.}~\bibnamefont {De~Greve}}, \bibinfo {author} {\bibfnamefont {R.}~\bibnamefont {Evans}}, \bibinfo {author} {\bibfnamefont {R.}~\bibnamefont {Gertner}}, \bibinfo {author} {\bibfnamefont {E.}~\bibnamefont {Bersin}}, \bibinfo {author} {\bibfnamefont {C.}~\bibnamefont {M{\"u}ller}}, \emph {et~al.},\ }\bibfield  {title} {\bibinfo {title} {Nuclear magnetic resonance detection and spectroscopy of single proteins using quantum logic},\ }\href@noop {} {\bibfield  {journal} {\bibinfo  {journal} {Science}\ }\textbf {\bibinfo {volume} {351}},\ \bibinfo {pages} {836} (\bibinfo {year} {2016})}\BibitemShut {NoStop}%
\bibitem [{\citenamefont {Aslam}\ \emph {et~al.}(2017)\citenamefont {Aslam}, \citenamefont {Pfender}, \citenamefont {Neumann}, \citenamefont {Reuter}, \citenamefont {Zappe}, \citenamefont {F{\'a}varo~de Oliveira}, \citenamefont {Denisenko}, \citenamefont {Sumiya}, \citenamefont {Onoda}, \citenamefont {Isoya} \emph {et~al.}}]{Aslam2017}%
  \BibitemOpen
  \bibfield  {author} {\bibinfo {author} {\bibfnamefont {N.}~\bibnamefont {Aslam}}, \bibinfo {author} {\bibfnamefont {M.}~\bibnamefont {Pfender}}, \bibinfo {author} {\bibfnamefont {P.}~\bibnamefont {Neumann}}, \bibinfo {author} {\bibfnamefont {R.}~\bibnamefont {Reuter}}, \bibinfo {author} {\bibfnamefont {A.}~\bibnamefont {Zappe}}, \bibinfo {author} {\bibfnamefont {F.}~\bibnamefont {F{\'a}varo~de Oliveira}}, \bibinfo {author} {\bibfnamefont {A.}~\bibnamefont {Denisenko}}, \bibinfo {author} {\bibfnamefont {H.}~\bibnamefont {Sumiya}}, \bibinfo {author} {\bibfnamefont {S.}~\bibnamefont {Onoda}}, \bibinfo {author} {\bibfnamefont {J.}~\bibnamefont {Isoya}}, \emph {et~al.},\ }\bibfield  {title} {\bibinfo {title} {Nanoscale nuclear magnetic resonance with chemical resolution},\ }\href@noop {} {\bibfield  {journal} {\bibinfo  {journal} {Science}\ }\textbf {\bibinfo {volume} {357}},\ \bibinfo {pages} {67} (\bibinfo {year} {2017})}\BibitemShut {NoStop}%
\bibitem [{\citenamefont {Evans}\ \emph {et~al.}(2013)\citenamefont {Evans}, \citenamefont {Dodson}, \citenamefont {Maeda}, \citenamefont {Biskup}, \citenamefont {Wedge},\ and\ \citenamefont {Timmel}}]{Evans2013}%
  \BibitemOpen
  \bibfield  {author} {\bibinfo {author} {\bibfnamefont {E.~W.}\ \bibnamefont {Evans}}, \bibinfo {author} {\bibfnamefont {C.~A.}\ \bibnamefont {Dodson}}, \bibinfo {author} {\bibfnamefont {K.}~\bibnamefont {Maeda}}, \bibinfo {author} {\bibfnamefont {T.}~\bibnamefont {Biskup}}, \bibinfo {author} {\bibfnamefont {C.}~\bibnamefont {Wedge}},\ and\ \bibinfo {author} {\bibfnamefont {C.~R.}\ \bibnamefont {Timmel}},\ }\bibfield  {title} {\bibinfo {title} {Magnetic field effects in flavoproteins and related systems},\ }\href@noop {} {\bibfield  {journal} {\bibinfo  {journal} {Interface focus}\ }\textbf {\bibinfo {volume} {3}},\ \bibinfo {pages} {20130037} (\bibinfo {year} {2013})}\BibitemShut {NoStop}%
\bibitem [{\citenamefont {Ikeya}\ and\ \citenamefont {Woodward}(2021)}]{Ikeya2021}%
  \BibitemOpen
  \bibfield  {author} {\bibinfo {author} {\bibfnamefont {N.}~\bibnamefont {Ikeya}}\ and\ \bibinfo {author} {\bibfnamefont {J.~R.}\ \bibnamefont {Woodward}},\ }\bibfield  {title} {\bibinfo {title} {Cellular autofluorescence is magnetic field sensitive},\ }\href@noop {} {\bibfield  {journal} {\bibinfo  {journal} {Proceedings of the National Academy of Sciences}\ }\textbf {\bibinfo {volume} {118}},\ \bibinfo {pages} {e2018043118} (\bibinfo {year} {2021})}\BibitemShut {NoStop}%
\bibitem [{\citenamefont {Salvia}\ \emph {et~al.}(2026)\citenamefont {Salvia}, \citenamefont {Straub}, \citenamefont {Maity}, \citenamefont {Bogdanov}, \citenamefont {Chaudhuri}, \citenamefont {Han},\ and\ \citenamefont {Han}}]{Salvia2026}%
  \BibitemOpen
  \bibfield  {author} {\bibinfo {author} {\bibfnamefont {W.}~\bibnamefont {Salvia}}, \bibinfo {author} {\bibfnamefont {J.}~\bibnamefont {Straub}}, \bibinfo {author} {\bibfnamefont {S.}~\bibnamefont {Maity}}, \bibinfo {author} {\bibfnamefont {A.}~\bibnamefont {Bogdanov}}, \bibinfo {author} {\bibfnamefont {S.}~\bibnamefont {Chaudhuri}}, \bibinfo {author} {\bibfnamefont {R.}~\bibnamefont {Han}},\ and\ \bibinfo {author} {\bibfnamefont {S.}~\bibnamefont {Han}},\ }\bibfield  {title} {\bibinfo {title} {Quantum transduction from electron spin state to signaling in wild-type aslov2},\ }\bibfield  {journal} {\bibinfo  {journal} {bioRxiv}\ }\href {https://doi.org/10.64898/2026.06.30.735402} {10.64898/2026.06.30.735402} (\bibinfo {year} {2026})\BibitemShut {NoStop}%
\bibitem [{\citenamefont {Steiner}\ and\ \citenamefont {Ulrich}(1989)}]{Steiner1989}%
  \BibitemOpen
  \bibfield  {author} {\bibinfo {author} {\bibfnamefont {U.~E.}\ \bibnamefont {Steiner}}\ and\ \bibinfo {author} {\bibfnamefont {T.}~\bibnamefont {Ulrich}},\ }\bibfield  {title} {\bibinfo {title} {Magnetic field effects in chemical kinetics and related phenomena},\ }\href@noop {} {\bibfield  {journal} {\bibinfo  {journal} {Chemical reviews}\ }\textbf {\bibinfo {volume} {89}},\ \bibinfo {pages} {51} (\bibinfo {year} {1989})}\BibitemShut {NoStop}%
\bibitem [{\citenamefont {Timmel}\ and\ \citenamefont {Henbest}(2004)}]{Timmel2004}%
  \BibitemOpen
  \bibfield  {author} {\bibinfo {author} {\bibfnamefont {C.~R.}\ \bibnamefont {Timmel}}\ and\ \bibinfo {author} {\bibfnamefont {K.~B.}\ \bibnamefont {Henbest}},\ }\bibfield  {title} {\bibinfo {title} {A study of spin chemistry in weak magnetic fields},\ }\href@noop {} {\bibfield  {journal} {\bibinfo  {journal} {Philosophical Transactions: Mathematical, Physical and Engineering Sciences}\ ,\ \bibinfo {pages} {2573}} (\bibinfo {year} {2004})}\BibitemShut {NoStop}%
\bibitem [{\citenamefont {Schulten}\ \emph {et~al.}(1978)\citenamefont {Schulten}, \citenamefont {Swenberg},\ and\ \citenamefont {Weller}}]{schulten1978biomagnetic}%
  \BibitemOpen
  \bibfield  {author} {\bibinfo {author} {\bibfnamefont {K.}~\bibnamefont {Schulten}}, \bibinfo {author} {\bibfnamefont {C.~E.}\ \bibnamefont {Swenberg}},\ and\ \bibinfo {author} {\bibfnamefont {A.}~\bibnamefont {Weller}},\ }\bibfield  {title} {\bibinfo {title} {A biomagnetic sensory mechanism based on magnetic field modulated coherent electron spin motion},\ }\href@noop {} {\bibfield  {journal} {\bibinfo  {journal} {Z. Phys. Chem}\ }\textbf {\bibinfo {volume} {111}},\ \bibinfo {pages} {1} (\bibinfo {year} {1978})}\BibitemShut {NoStop}%
\bibitem [{\citenamefont {Zadeh-Haghighi}\ and\ \citenamefont {Simon}(2022)}]{Zadeh-Haghighi2022}%
  \BibitemOpen
  \bibfield  {author} {\bibinfo {author} {\bibfnamefont {H.}~\bibnamefont {Zadeh-Haghighi}}\ and\ \bibinfo {author} {\bibfnamefont {C.}~\bibnamefont {Simon}},\ }\bibfield  {title} {\bibinfo {title} {Magnetic field effects in biology from the perspective of the radical pair mechanism},\ }\href {https://doi.org/10.1098/rsif.2022.0325} {\bibfield  {journal} {\bibinfo  {journal} {Journal of The Royal Society Interface}\ }\textbf {\bibinfo {volume} {19}},\ \bibinfo {pages} {20220325} (\bibinfo {year} {2022})}\BibitemShut {NoStop}%
\bibitem [{\citenamefont {Hore}\ and\ \citenamefont {Mouritsen}(2016)}]{Hore2016}%
  \BibitemOpen
  \bibfield  {author} {\bibinfo {author} {\bibfnamefont {P.~J.}\ \bibnamefont {Hore}}\ and\ \bibinfo {author} {\bibfnamefont {H.}~\bibnamefont {Mouritsen}},\ }\bibfield  {title} {\bibinfo {title} {The radical-pair mechanism of magnetoreception},\ }\href {https://doi.org/https://doi.org/10.1146/annurev-biophys-032116-094545} {\bibfield  {journal} {\bibinfo  {journal} {Annual Review of Biophysics}\ }\textbf {\bibinfo {volume} {45}},\ \bibinfo {pages} {299} (\bibinfo {year} {2016})}\BibitemShut {NoStop}%
\bibitem [{\citenamefont {Xu}\ \emph {et~al.}(2021)\citenamefont {Xu}, \citenamefont {Jarocha}, \citenamefont {Zollitsch}, \citenamefont {Konowalczyk}, \citenamefont {Henbest}, \citenamefont {Richert}, \citenamefont {Golesworthy}, \citenamefont {Schmidt}, \citenamefont {D{\'e}jean}, \citenamefont {Sowood} \emph {et~al.}}]{Xu2021}%
  \BibitemOpen
  \bibfield  {author} {\bibinfo {author} {\bibfnamefont {J.}~\bibnamefont {Xu}}, \bibinfo {author} {\bibfnamefont {L.~E.}\ \bibnamefont {Jarocha}}, \bibinfo {author} {\bibfnamefont {T.}~\bibnamefont {Zollitsch}}, \bibinfo {author} {\bibfnamefont {M.}~\bibnamefont {Konowalczyk}}, \bibinfo {author} {\bibfnamefont {K.~B.}\ \bibnamefont {Henbest}}, \bibinfo {author} {\bibfnamefont {S.}~\bibnamefont {Richert}}, \bibinfo {author} {\bibfnamefont {M.~J.}\ \bibnamefont {Golesworthy}}, \bibinfo {author} {\bibfnamefont {J.}~\bibnamefont {Schmidt}}, \bibinfo {author} {\bibfnamefont {V.}~\bibnamefont {D{\'e}jean}}, \bibinfo {author} {\bibfnamefont {D.~J.}\ \bibnamefont {Sowood}}, \emph {et~al.},\ }\bibfield  {title} {\bibinfo {title} {Magnetic sensitivity of cryptochrome 4 from a migratory songbird},\ }\href@noop {} {\bibfield  {journal} {\bibinfo  {journal} {Nature}\ }\textbf {\bibinfo {volume} {594}},\ \bibinfo {pages} {535} (\bibinfo {year} {2021})}\BibitemShut {NoStop}%
\bibitem [{\citenamefont {Chen}\ \emph {et~al.}(2026)\citenamefont {Chen}, \citenamefont {Rosberg}, \citenamefont {Dreyer}, \citenamefont {Leberecht}, \citenamefont {Mouritsen}, \citenamefont {Fleischmann},\ and\ \citenamefont {Warrant}}]{Chen2026}%
  \BibitemOpen
  \bibfield  {author} {\bibinfo {author} {\bibfnamefont {H.}~\bibnamefont {Chen}}, \bibinfo {author} {\bibfnamefont {L.}~\bibnamefont {Rosberg}}, \bibinfo {author} {\bibfnamefont {D.}~\bibnamefont {Dreyer}}, \bibinfo {author} {\bibfnamefont {B.}~\bibnamefont {Leberecht}}, \bibinfo {author} {\bibfnamefont {H.}~\bibnamefont {Mouritsen}}, \bibinfo {author} {\bibfnamefont {P.~N.}\ \bibnamefont {Fleischmann}},\ and\ \bibinfo {author} {\bibfnamefont {E.~J.}\ \bibnamefont {Warrant}},\ }\bibfield  {title} {\bibinfo {title} {{Bogong} moths navigate with a light-dependent geomagnetic inclination compass},\ }\bibfield  {journal} {\bibinfo  {journal} {Nature}\ }\href {https://doi.org/10.1038/s41586-026-11322-9} {10.1038/s41586-026-11322-9} (\bibinfo {year} {2026})\BibitemShut {NoStop}%
\bibitem [{\citenamefont {Scholes}\ and\ \citenamefont {Fleming}(2026)}]{Scholes2026}%
  \BibitemOpen
  \bibfield  {author} {\bibinfo {author} {\bibfnamefont {G.~D.}\ \bibnamefont {Scholes}}\ and\ \bibinfo {author} {\bibfnamefont {G.~R.}\ \bibnamefont {Fleming}},\ }\bibfield  {title} {\bibinfo {title} {What is quantum biology?},\ }\href@noop {} {\bibfield  {journal} {\bibinfo  {journal} {Proceedings of the National Academy of Sciences}\ }\textbf {\bibinfo {volume} {123}},\ \bibinfo {pages} {e2531134123} (\bibinfo {year} {2026})}\BibitemShut {NoStop}%
\bibitem [{\citenamefont {Awad}\ \emph {et~al.}(2026)\citenamefont {Awad}, \citenamefont {Bowen}, \citenamefont {Bruinsma}, \citenamefont {Bucher}, \citenamefont {Carr}, \citenamefont {Chou}, \citenamefont {Cui}, \citenamefont {Esser-Kahn}, \citenamefont {Goldsmith}, \citenamefont {Igoshin}, \citenamefont {Ishii}, \citenamefont {Jayakumar}, \citenamefont {Kosuri}, \citenamefont {Leslie}, \citenamefont {Levy}, \citenamefont {Maurer}, \citenamefont {Pearson}, \citenamefont {Plenio}, \citenamefont {Ross}, \citenamefont {Shaevitz}, \citenamefont {Solway}, \citenamefont {Squires}, \citenamefont {Widom},\ and\ \citenamefont {Wong}}]{Awad2026}%
  \BibitemOpen
  \bibfield  {author} {\bibinfo {author} {\bibfnamefont {I.~A.}\ \bibnamefont {Awad}}, \bibinfo {author} {\bibfnamefont {W.~P.}\ \bibnamefont {Bowen}}, \bibinfo {author} {\bibfnamefont {R.~F.}\ \bibnamefont {Bruinsma}}, \bibinfo {author} {\bibfnamefont {D.~B.}\ \bibnamefont {Bucher}}, \bibinfo {author} {\bibfnamefont {L.~D.}\ \bibnamefont {Carr}}, \bibinfo {author} {\bibfnamefont {C.-F.}\ \bibnamefont {Chou}}, \bibinfo {author} {\bibfnamefont {Q.}~\bibnamefont {Cui}}, \bibinfo {author} {\bibfnamefont {A.~P.}\ \bibnamefont {Esser-Kahn}}, \bibinfo {author} {\bibfnamefont {R.~H.}\ \bibnamefont {Goldsmith}}, \bibinfo {author} {\bibfnamefont {O.~A.}\ \bibnamefont {Igoshin}}, \bibinfo {author} {\bibfnamefont {K.}~\bibnamefont {Ishii}}, \bibinfo {author} {\bibfnamefont {N.}~\bibnamefont {Jayakumar}}, \bibinfo {author} {\bibfnamefont {P.}~\bibnamefont {Kosuri}}, \bibinfo {author} {\bibfnamefont {S.~R.}\ \bibnamefont {Leslie}}, \bibinfo {author} {\bibfnamefont {M.}~\bibnamefont {Levy}}, \bibinfo {author}
  {\bibfnamefont {P.~C.}\ \bibnamefont {Maurer}}, \bibinfo {author} {\bibfnamefont {A.~T.}\ \bibnamefont {Pearson}}, \bibinfo {author} {\bibfnamefont {M.~B.}\ \bibnamefont {Plenio}}, \bibinfo {author} {\bibfnamefont {J.~L.}\ \bibnamefont {Ross}}, \bibinfo {author} {\bibfnamefont {J.~W.}\ \bibnamefont {Shaevitz}}, \bibinfo {author} {\bibfnamefont {J.}~\bibnamefont {Solway}}, \bibinfo {author} {\bibfnamefont {A.~H.}\ \bibnamefont {Squires}}, \bibinfo {author} {\bibfnamefont {J.~R.}\ \bibnamefont {Widom}},\ and\ \bibinfo {author} {\bibfnamefont {W.~P.}\ \bibnamefont {Wong}},\ }\bibfield  {title} {\bibinfo {title} {Sensing life beyond the classical limit: Quantum biotechnology from cell to clinic},\ }\href@noop {} {\bibfield  {journal} {\bibinfo  {journal} {arXiv preprint arXiv:2612.07508v1}\ } (\bibinfo {year} {2026})}\BibitemShut {NoStop}%
\bibitem [{\citenamefont {Halavaty}\ and\ \citenamefont {Moffat}(2007)}]{Halavaty2007}%
  \BibitemOpen
  \bibfield  {author} {\bibinfo {author} {\bibfnamefont {A.~S.}\ \bibnamefont {Halavaty}}\ and\ \bibinfo {author} {\bibfnamefont {K.}~\bibnamefont {Moffat}},\ }\bibfield  {title} {\bibinfo {title} {N-and c-terminal flanking regions modulate light-induced signal transduction in the lov2 domain of the blue light sensor phototropin 1 from avena sativa},\ }\href@noop {} {\bibfield  {journal} {\bibinfo  {journal} {Biochemistry}\ }\textbf {\bibinfo {volume} {46}},\ \bibinfo {pages} {14001} (\bibinfo {year} {2007})}\BibitemShut {NoStop}%
\bibitem [{\citenamefont {Kattnig}\ \emph {et~al.}(2016)\citenamefont {Kattnig}, \citenamefont {Evans}, \citenamefont {D{\'e}jean}, \citenamefont {Dodson}, \citenamefont {Wallace}, \citenamefont {Mackenzie}, \citenamefont {Timmel},\ and\ \citenamefont {Hore}}]{Kattnig2016}%
  \BibitemOpen
  \bibfield  {author} {\bibinfo {author} {\bibfnamefont {D.~R.}\ \bibnamefont {Kattnig}}, \bibinfo {author} {\bibfnamefont {E.~W.}\ \bibnamefont {Evans}}, \bibinfo {author} {\bibfnamefont {V.}~\bibnamefont {D{\'e}jean}}, \bibinfo {author} {\bibfnamefont {C.~A.}\ \bibnamefont {Dodson}}, \bibinfo {author} {\bibfnamefont {M.~I.}\ \bibnamefont {Wallace}}, \bibinfo {author} {\bibfnamefont {S.~R.}\ \bibnamefont {Mackenzie}}, \bibinfo {author} {\bibfnamefont {C.~R.}\ \bibnamefont {Timmel}},\ and\ \bibinfo {author} {\bibfnamefont {P.}~\bibnamefont {Hore}},\ }\bibfield  {title} {\bibinfo {title} {Chemical amplification of magnetic field effects relevant to avian magnetoreception},\ }\href@noop {} {\bibfield  {journal} {\bibinfo  {journal} {Nature Chemistry}\ }\textbf {\bibinfo {volume} {8}},\ \bibinfo {pages} {384} (\bibinfo {year} {2016})}\BibitemShut {NoStop}%
\bibitem [{\citenamefont {Gravell}\ \emph {et~al.}(2025)\citenamefont {Gravell}, \citenamefont {Murton}, \citenamefont {Pitcher}, \citenamefont {Henbest}, \citenamefont {Schmidt}, \citenamefont {Buffett}, \citenamefont {Moise}, \citenamefont {Gehrckens}, \citenamefont {Cubbin}, \citenamefont {{\v{S}}tuhec} \emph {et~al.}}]{Gravell2025}%
  \BibitemOpen
  \bibfield  {author} {\bibinfo {author} {\bibfnamefont {J.}~\bibnamefont {Gravell}}, \bibinfo {author} {\bibfnamefont {P.~D.}\ \bibnamefont {Murton}}, \bibinfo {author} {\bibfnamefont {T.~L.}\ \bibnamefont {Pitcher}}, \bibinfo {author} {\bibfnamefont {K.~B.}\ \bibnamefont {Henbest}}, \bibinfo {author} {\bibfnamefont {J.}~\bibnamefont {Schmidt}}, \bibinfo {author} {\bibfnamefont {M.~M.}\ \bibnamefont {Buffett}}, \bibinfo {author} {\bibfnamefont {G.}~\bibnamefont {Moise}}, \bibinfo {author} {\bibfnamefont {A.~S.}\ \bibnamefont {Gehrckens}}, \bibinfo {author} {\bibfnamefont {D.~R.}\ \bibnamefont {Cubbin}}, \bibinfo {author} {\bibfnamefont {A.}~\bibnamefont {{\v{S}}tuhec}}, \emph {et~al.},\ }\bibfield  {title} {\bibinfo {title} {Spectroscopic characterization of radical pair photochemistry in nonmigratory avian cryptochromes: Magnetic field effects in ggcry4a},\ }\href@noop {} {\bibfield  {journal} {\bibinfo  {journal} {Journal of the American Chemical Society}\ }\textbf {\bibinfo {volume} {147}},\ \bibinfo
  {pages} {24286} (\bibinfo {year} {2025})}\BibitemShut {NoStop}%
\bibitem [{\citenamefont {Antill}\ \emph {et~al.}(2026)\citenamefont {Antill}, \citenamefont {Baidoo},\ and\ \citenamefont {Gerhards}}]{Antill2026}%
  \BibitemOpen
  \bibfield  {author} {\bibinfo {author} {\bibfnamefont {L.~M.}\ \bibnamefont {Antill}}, \bibinfo {author} {\bibfnamefont {J.~K.}\ \bibnamefont {Baidoo}},\ and\ \bibinfo {author} {\bibfnamefont {L.}~\bibnamefont {Gerhards}},\ }\bibfield  {title} {\bibinfo {title} {Revealing essential properties for enhanced quantum sensing in engineered aslov2 proteins},\ }\bibfield  {journal} {\bibinfo  {journal} {bioRxiv}\ }\href {https://doi.org/10.64898/2026.02.27.708212} {10.64898/2026.02.27.708212} (\bibinfo {year} {2026})\BibitemShut {NoStop}%
\bibitem [{\citenamefont {Anderson}(1959)}]{Anderson1959}%
  \BibitemOpen
  \bibfield  {author} {\bibinfo {author} {\bibfnamefont {P.~W.}\ \bibnamefont {Anderson}},\ }\bibfield  {title} {\bibinfo {title} {New approach to the theory of superexchange interactions},\ }\href@noop {} {\bibfield  {journal} {\bibinfo  {journal} {Physical Review}\ }\textbf {\bibinfo {volume} {115}},\ \bibinfo {pages} {2} (\bibinfo {year} {1959})}\BibitemShut {NoStop}%
\bibitem [{\citenamefont {Lambert}\ \emph {et~al.}(2024)\citenamefont {Lambert}, \citenamefont {Roger}, \citenamefont {Schmiedel}, \citenamefont {Holzapfel}, \citenamefont {Lukzen},\ and\ \citenamefont {Steiner}}]{Lambert2024}%
  \BibitemOpen
  \bibfield  {author} {\bibinfo {author} {\bibfnamefont {C.}~\bibnamefont {Lambert}}, \bibinfo {author} {\bibfnamefont {C.}~\bibnamefont {Roger}}, \bibinfo {author} {\bibfnamefont {A.}~\bibnamefont {Schmiedel}}, \bibinfo {author} {\bibfnamefont {M.}~\bibnamefont {Holzapfel}}, \bibinfo {author} {\bibfnamefont {N.}~\bibnamefont {Lukzen}},\ and\ \bibinfo {author} {\bibfnamefont {U.~E.}\ \bibnamefont {Steiner}},\ }\bibfield  {title} {\bibinfo {title} {Control of electronic and exchange coupling by bridge substituents in donor acceptor triads with triptycene bridges},\ }\href@noop {} {\bibfield  {journal} {\bibinfo  {journal} {Physical Chemistry Chemical Physics}\ }\textbf {\bibinfo {volume} {26}},\ \bibinfo {pages} {24983} (\bibinfo {year} {2024})}\BibitemShut {NoStop}%
\bibitem [{\citenamefont {Valeev}\ \emph {et~al.}(2006)\citenamefont {Valeev}, \citenamefont {Coropceanu}, \citenamefont {da~Silva~Filho}, \citenamefont {Salman},\ and\ \citenamefont {Br{\'e}das}}]{Valeev2006}%
  \BibitemOpen
  \bibfield  {author} {\bibinfo {author} {\bibfnamefont {E.~F.}\ \bibnamefont {Valeev}}, \bibinfo {author} {\bibfnamefont {V.}~\bibnamefont {Coropceanu}}, \bibinfo {author} {\bibfnamefont {D.~A.}\ \bibnamefont {da~Silva~Filho}}, \bibinfo {author} {\bibfnamefont {S.}~\bibnamefont {Salman}},\ and\ \bibinfo {author} {\bibfnamefont {J.-L.}\ \bibnamefont {Br{\'e}das}},\ }\bibfield  {title} {\bibinfo {title} {Effect of electronic polarization on charge-transport parameters in molecular organic semiconductors},\ }\href@noop {} {\bibfield  {journal} {\bibinfo  {journal} {Journal of the American Chemical Society}\ }\textbf {\bibinfo {volume} {128}},\ \bibinfo {pages} {9882} (\bibinfo {year} {2006})}\BibitemShut {NoStop}%
\bibitem [{\citenamefont {Neese}(2025)}]{Neese2025}%
  \BibitemOpen
  \bibfield  {author} {\bibinfo {author} {\bibfnamefont {F.}~\bibnamefont {Neese}},\ }\bibfield  {title} {\bibinfo {title} {Software update: the orca program system—version 6.0},\ }\href@noop {} {\bibfield  {journal} {\bibinfo  {journal} {Wiley Interdisciplinary Reviews: Computational Molecular Science}\ }\textbf {\bibinfo {volume} {15}},\ \bibinfo {pages} {e70019} (\bibinfo {year} {2025})}\BibitemShut {NoStop}%
\bibitem [{\citenamefont {Tan}\ \emph {et~al.}(1994)\citenamefont {Tan}, \citenamefont {Thurnauer},\ and\ \citenamefont {Norris}}]{Tan1994}%
  \BibitemOpen
  \bibfield  {author} {\bibinfo {author} {\bibfnamefont {J.}~\bibnamefont {Tan}}, \bibinfo {author} {\bibfnamefont {M.~C.}\ \bibnamefont {Thurnauer}},\ and\ \bibinfo {author} {\bibfnamefont {J.~R.}\ \bibnamefont {Norris}},\ }\bibfield  {title} {\bibinfo {title} {Electron spin echo envelope modulation due to exchange and dipolar interactions in a spin-correlated radical pair},\ }\href {https://doi.org/https://doi.org/10.1016/0009-2614(94)87059-4} {\bibfield  {journal} {\bibinfo  {journal} {Chemical Physics Letters}\ }\textbf {\bibinfo {volume} {219}},\ \bibinfo {pages} {283} (\bibinfo {year} {1994})}\BibitemShut {NoStop}%
\bibitem [{\citenamefont {Zwanenburg}\ and\ \citenamefont {Hore}(1995)}]{Zwanenburg1995}%
  \BibitemOpen
  \bibfield  {author} {\bibinfo {author} {\bibfnamefont {G.}~\bibnamefont {Zwanenburg}}\ and\ \bibinfo {author} {\bibfnamefont {P.}~\bibnamefont {Hore}},\ }\bibfield  {title} {\bibinfo {title} {Analytical theory of electron-spin-echo modulations in correlated radical pairs},\ }\href {https://doi.org/https://doi.org/10.1006/jmra.1995.1120} {\bibfield  {journal} {\bibinfo  {journal} {Journal of Magnetic Resonance, Series A}\ }\textbf {\bibinfo {volume} {114}},\ \bibinfo {pages} {139} (\bibinfo {year} {1995})}\BibitemShut {NoStop}%
\bibitem [{\citenamefont {Bodey}\ \emph {et~al.}(2019)\citenamefont {Bodey}, \citenamefont {Stockill}, \citenamefont {Denning}, \citenamefont {Gangloff}, \citenamefont {{\'E}thier-Majcher}, \citenamefont {Jackson}, \citenamefont {Clarke}, \citenamefont {Hugues}, \citenamefont {Gall},\ and\ \citenamefont {Atat{\"u}re}}]{Bodey2019}%
  \BibitemOpen
  \bibfield  {author} {\bibinfo {author} {\bibfnamefont {J.~H.}\ \bibnamefont {Bodey}}, \bibinfo {author} {\bibfnamefont {R.}~\bibnamefont {Stockill}}, \bibinfo {author} {\bibfnamefont {E.~V.}\ \bibnamefont {Denning}}, \bibinfo {author} {\bibfnamefont {D.~A.}\ \bibnamefont {Gangloff}}, \bibinfo {author} {\bibfnamefont {G.}~\bibnamefont {{\'E}thier-Majcher}}, \bibinfo {author} {\bibfnamefont {D.~M.}\ \bibnamefont {Jackson}}, \bibinfo {author} {\bibfnamefont {E.}~\bibnamefont {Clarke}}, \bibinfo {author} {\bibfnamefont {M.}~\bibnamefont {Hugues}}, \bibinfo {author} {\bibfnamefont {C.~L.}\ \bibnamefont {Gall}},\ and\ \bibinfo {author} {\bibfnamefont {M.}~\bibnamefont {Atat{\"u}re}},\ }\bibfield  {title} {\bibinfo {title} {Optical spin locking of a solid-state qubit},\ }\href@noop {} {\bibfield  {journal} {\bibinfo  {journal} {npj Quantum Information}\ }\textbf {\bibinfo {volume} {5}},\ \bibinfo {pages} {95} (\bibinfo {year} {2019})}\BibitemShut {NoStop}%
\bibitem [{\citenamefont {Yan}\ \emph {et~al.}(2013)\citenamefont {Yan}, \citenamefont {Gustavsson}, \citenamefont {Bylander}, \citenamefont {Jin}, \citenamefont {Yoshihara}, \citenamefont {Cory}, \citenamefont {Nakamura}, \citenamefont {Orlando},\ and\ \citenamefont {Oliver}}]{Yan2013}%
  \BibitemOpen
  \bibfield  {author} {\bibinfo {author} {\bibfnamefont {F.}~\bibnamefont {Yan}}, \bibinfo {author} {\bibfnamefont {S.}~\bibnamefont {Gustavsson}}, \bibinfo {author} {\bibfnamefont {J.}~\bibnamefont {Bylander}}, \bibinfo {author} {\bibfnamefont {X.}~\bibnamefont {Jin}}, \bibinfo {author} {\bibfnamefont {F.}~\bibnamefont {Yoshihara}}, \bibinfo {author} {\bibfnamefont {D.~G.}\ \bibnamefont {Cory}}, \bibinfo {author} {\bibfnamefont {Y.}~\bibnamefont {Nakamura}}, \bibinfo {author} {\bibfnamefont {T.~P.}\ \bibnamefont {Orlando}},\ and\ \bibinfo {author} {\bibfnamefont {W.~D.}\ \bibnamefont {Oliver}},\ }\bibfield  {title} {\bibinfo {title} {Rotating-frame relaxation as a noise spectrum analyser of a superconducting qubit undergoing driven evolution},\ }\href@noop {} {\bibfield  {journal} {\bibinfo  {journal} {Nature communications}\ }\textbf {\bibinfo {volume} {4}},\ \bibinfo {pages} {2337} (\bibinfo {year} {2013})}\BibitemShut {NoStop}%
\bibitem [{\citenamefont {Bock}\ \emph {et~al.}(1988)\citenamefont {Bock}, \citenamefont {Stehlik},\ and\ \citenamefont {Thurnauer}}]{Bock1988}%
  \BibitemOpen
  \bibfield  {author} {\bibinfo {author} {\bibfnamefont {C.~H.}\ \bibnamefont {Bock}}, \bibinfo {author} {\bibfnamefont {D.}~\bibnamefont {Stehlik}},\ and\ \bibinfo {author} {\bibfnamefont {M.~C.}\ \bibnamefont {Thurnauer}},\ }\bibfield  {title} {\bibinfo {title} {Experimental evidence for the anisotropic nature of the transient epr spectrum from photosystem i observed in cyanobacteria},\ }\href {https://doi.org/https://doi.org/10.1002/ijch.198800028} {\bibfield  {journal} {\bibinfo  {journal} {Israel Journal of Chemistry}\ }\textbf {\bibinfo {volume} {28}},\ \bibinfo {pages} {177} (\bibinfo {year} {1988})}\BibitemShut {NoStop}%
\bibitem [{\citenamefont {Gierer}\ \emph {et~al.}(1991)\citenamefont {Gierer}, \citenamefont {{van der Est}},\ and\ \citenamefont {Stehlik}}]{Gierer1991}%
  \BibitemOpen
  \bibfield  {author} {\bibinfo {author} {\bibfnamefont {M.}~\bibnamefont {Gierer}}, \bibinfo {author} {\bibfnamefont {A.}~\bibnamefont {{van der Est}}},\ and\ \bibinfo {author} {\bibfnamefont {D.}~\bibnamefont {Stehlik}},\ }\bibfield  {title} {\bibinfo {title} {Transient epr of weakly coupled spin-correlated radical pairs in photosynthetic reaction centres: increase spectral resolution from nutation analysis},\ }\href {https://doi.org/https://doi.org/10.1016/S0009-2614(91)85135-J} {\bibfield  {journal} {\bibinfo  {journal} {Chemical Physics Letters}\ }\textbf {\bibinfo {volume} {186}},\ \bibinfo {pages} {238} (\bibinfo {year} {1991})}\BibitemShut {NoStop}%
\bibitem [{\citenamefont {Bittl}\ \emph {et~al.}(1994)\citenamefont {Bittl}, \citenamefont {van~der Est}, \citenamefont {Kamlowski}, \citenamefont {Lubitz},\ and\ \citenamefont {Stehlik}}]{Bittl1994}%
  \BibitemOpen
  \bibfield  {author} {\bibinfo {author} {\bibfnamefont {R.}~\bibnamefont {Bittl}}, \bibinfo {author} {\bibfnamefont {A.}~\bibnamefont {van~der Est}}, \bibinfo {author} {\bibfnamefont {A.}~\bibnamefont {Kamlowski}}, \bibinfo {author} {\bibfnamefont {W.}~\bibnamefont {Lubitz}},\ and\ \bibinfo {author} {\bibfnamefont {D.}~\bibnamefont {Stehlik}},\ }\bibfield  {title} {\bibinfo {title} {Time-resolved epr of the radical pair p865+. qa-. in bacterial reaction centers. observations of transient nutations, quantum beats and envelope modulation effects},\ }\href@noop {} {\bibfield  {journal} {\bibinfo  {journal} {Chemical physics letters}\ }\textbf {\bibinfo {volume} {226}},\ \bibinfo {pages} {349} (\bibinfo {year} {1994})}\BibitemShut {NoStop}%
\bibitem [{\citenamefont {Sch{\"o}nherr}\ \emph {et~al.}(2024)\citenamefont {Sch{\"o}nherr}, \citenamefont {Boger}, \citenamefont {Lahey-Rudolph}, \citenamefont {Harms}, \citenamefont {Kaiser}, \citenamefont {Nachtschatt}, \citenamefont {Wobbe}, \citenamefont {Duden}, \citenamefont {K{\"o}nig}, \citenamefont {Bourenkov} \emph {et~al.}}]{Schonherr2024}%
  \BibitemOpen
  \bibfield  {author} {\bibinfo {author} {\bibfnamefont {R.}~\bibnamefont {Sch{\"o}nherr}}, \bibinfo {author} {\bibfnamefont {J.}~\bibnamefont {Boger}}, \bibinfo {author} {\bibfnamefont {J.~M.}\ \bibnamefont {Lahey-Rudolph}}, \bibinfo {author} {\bibfnamefont {M.}~\bibnamefont {Harms}}, \bibinfo {author} {\bibfnamefont {J.}~\bibnamefont {Kaiser}}, \bibinfo {author} {\bibfnamefont {S.}~\bibnamefont {Nachtschatt}}, \bibinfo {author} {\bibfnamefont {M.}~\bibnamefont {Wobbe}}, \bibinfo {author} {\bibfnamefont {R.}~\bibnamefont {Duden}}, \bibinfo {author} {\bibfnamefont {P.}~\bibnamefont {K{\"o}nig}}, \bibinfo {author} {\bibfnamefont {G.}~\bibnamefont {Bourenkov}}, \emph {et~al.},\ }\bibfield  {title} {\bibinfo {title} {A streamlined approach to structure elucidation using in cellulo crystallized recombinant proteins, incellcryst},\ }\href@noop {} {\bibfield  {journal} {\bibinfo  {journal} {Nature Communications}\ }\textbf {\bibinfo {volume} {15}},\ \bibinfo {pages} {1709} (\bibinfo {year} {2024})}\BibitemShut
  {NoStop}%
\bibitem [{\citenamefont {D{\'e}jean}\ \emph {et~al.}(2020)\citenamefont {D{\'e}jean}, \citenamefont {Konowalczyk}, \citenamefont {Gravell}, \citenamefont {Golesworthy}, \citenamefont {Gunn}, \citenamefont {Pompe}, \citenamefont {Foster Vander~Elst}, \citenamefont {Tan}, \citenamefont {Oxborrow}, \citenamefont {Aarts} \emph {et~al.}}]{Dejean2020}%
  \BibitemOpen
  \bibfield  {author} {\bibinfo {author} {\bibfnamefont {V.}~\bibnamefont {D{\'e}jean}}, \bibinfo {author} {\bibfnamefont {M.}~\bibnamefont {Konowalczyk}}, \bibinfo {author} {\bibfnamefont {J.}~\bibnamefont {Gravell}}, \bibinfo {author} {\bibfnamefont {M.~J.}\ \bibnamefont {Golesworthy}}, \bibinfo {author} {\bibfnamefont {C.}~\bibnamefont {Gunn}}, \bibinfo {author} {\bibfnamefont {N.}~\bibnamefont {Pompe}}, \bibinfo {author} {\bibfnamefont {O.}~\bibnamefont {Foster Vander~Elst}}, \bibinfo {author} {\bibfnamefont {K.-J.}\ \bibnamefont {Tan}}, \bibinfo {author} {\bibfnamefont {M.}~\bibnamefont {Oxborrow}}, \bibinfo {author} {\bibfnamefont {D.~G.}\ \bibnamefont {Aarts}}, \emph {et~al.},\ }\bibfield  {title} {\bibinfo {title} {Detection of magnetic field effects by confocal microscopy},\ }\href@noop {} {\bibfield  {journal} {\bibinfo  {journal} {Chemical science}\ }\textbf {\bibinfo {volume} {11}},\ \bibinfo {pages} {7772} (\bibinfo {year} {2020})}\BibitemShut {NoStop}%
\bibitem [{\citenamefont {Chicco}\ \emph {et~al.}(2024)\citenamefont {Chicco}, \citenamefont {Allodi}, \citenamefont {Chiesa}, \citenamefont {Garlatti}, \citenamefont {Buch}, \citenamefont {Santini}, \citenamefont {De~Renzi}, \citenamefont {Piligkos},\ and\ \citenamefont {Carretta}}]{Chicco2024}%
  \BibitemOpen
  \bibfield  {author} {\bibinfo {author} {\bibfnamefont {S.}~\bibnamefont {Chicco}}, \bibinfo {author} {\bibfnamefont {G.}~\bibnamefont {Allodi}}, \bibinfo {author} {\bibfnamefont {A.}~\bibnamefont {Chiesa}}, \bibinfo {author} {\bibfnamefont {E.}~\bibnamefont {Garlatti}}, \bibinfo {author} {\bibfnamefont {C.~D.}\ \bibnamefont {Buch}}, \bibinfo {author} {\bibfnamefont {P.}~\bibnamefont {Santini}}, \bibinfo {author} {\bibfnamefont {R.}~\bibnamefont {De~Renzi}}, \bibinfo {author} {\bibfnamefont {S.}~\bibnamefont {Piligkos}},\ and\ \bibinfo {author} {\bibfnamefont {S.}~\bibnamefont {Carretta}},\ }\bibfield  {title} {\bibinfo {title} {Proof-of-concept quantum simulator based on molecular spin qudits},\ }\href@noop {} {\bibfield  {journal} {\bibinfo  {journal} {Journal of the American Chemical Society}\ }\textbf {\bibinfo {volume} {146}},\ \bibinfo {pages} {1053} (\bibinfo {year} {2024})}\BibitemShut {NoStop}%
\bibitem [{\citenamefont {Maeda}\ \emph {et~al.}(2012)\citenamefont {Maeda}, \citenamefont {Robinson}, \citenamefont {Henbest}, \citenamefont {Hogben}, \citenamefont {Biskup}, \citenamefont {Ahmad}, \citenamefont {Schleicher}, \citenamefont {Weber}, \citenamefont {Timmel},\ and\ \citenamefont {Hore}}]{Maeda2012}%
  \BibitemOpen
  \bibfield  {author} {\bibinfo {author} {\bibfnamefont {K.}~\bibnamefont {Maeda}}, \bibinfo {author} {\bibfnamefont {A.~J.}\ \bibnamefont {Robinson}}, \bibinfo {author} {\bibfnamefont {K.~B.}\ \bibnamefont {Henbest}}, \bibinfo {author} {\bibfnamefont {H.~J.}\ \bibnamefont {Hogben}}, \bibinfo {author} {\bibfnamefont {T.}~\bibnamefont {Biskup}}, \bibinfo {author} {\bibfnamefont {M.}~\bibnamefont {Ahmad}}, \bibinfo {author} {\bibfnamefont {E.}~\bibnamefont {Schleicher}}, \bibinfo {author} {\bibfnamefont {S.}~\bibnamefont {Weber}}, \bibinfo {author} {\bibfnamefont {C.~R.}\ \bibnamefont {Timmel}},\ and\ \bibinfo {author} {\bibfnamefont {P.~J.}\ \bibnamefont {Hore}},\ }\bibfield  {title} {\bibinfo {title} {Magnetically sensitive light-induced reactions in cryptochrome are consistent with its proposed role as a magnetoreceptor},\ }\href@noop {} {\bibfield  {journal} {\bibinfo  {journal} {Proceedings of the National Academy of Sciences}\ }\textbf {\bibinfo {volume} {109}},\ \bibinfo {pages} {4774} (\bibinfo {year}
  {2012})}\BibitemShut {NoStop}%
\bibitem [{\citenamefont {Wu}\ \emph {et~al.}(2009)\citenamefont {Wu}, \citenamefont {Frey}, \citenamefont {Lungu}, \citenamefont {Jaehrig}, \citenamefont {Schlichting}, \citenamefont {Kuhlman},\ and\ \citenamefont {Hahn}}]{Wu2009}%
  \BibitemOpen
  \bibfield  {author} {\bibinfo {author} {\bibfnamefont {Y.~I.}\ \bibnamefont {Wu}}, \bibinfo {author} {\bibfnamefont {D.}~\bibnamefont {Frey}}, \bibinfo {author} {\bibfnamefont {O.~I.}\ \bibnamefont {Lungu}}, \bibinfo {author} {\bibfnamefont {A.}~\bibnamefont {Jaehrig}}, \bibinfo {author} {\bibfnamefont {I.}~\bibnamefont {Schlichting}}, \bibinfo {author} {\bibfnamefont {B.}~\bibnamefont {Kuhlman}},\ and\ \bibinfo {author} {\bibfnamefont {K.~M.}\ \bibnamefont {Hahn}},\ }\bibfield  {title} {\bibinfo {title} {A genetically encoded photoactivatable rac controls the motility of living cells},\ }\href@noop {} {\bibfield  {journal} {\bibinfo  {journal} {Nature}\ }\textbf {\bibinfo {volume} {461}},\ \bibinfo {pages} {104} (\bibinfo {year} {2009})}\BibitemShut {NoStop}%
\bibitem [{\citenamefont {Losi}\ \emph {et~al.}(2013)\citenamefont {Losi}, \citenamefont {G{\"a}rtner}, \citenamefont {Raffelberg}, \citenamefont {Cella~Zanacchi}, \citenamefont {Bianchini}, \citenamefont {Diaspro}, \citenamefont {Mandalari}, \citenamefont {Abbruzzetti},\ and\ \citenamefont {Viappiani}}]{Losi2013}%
  \BibitemOpen
  \bibfield  {author} {\bibinfo {author} {\bibfnamefont {A.}~\bibnamefont {Losi}}, \bibinfo {author} {\bibfnamefont {W.}~\bibnamefont {G{\"a}rtner}}, \bibinfo {author} {\bibfnamefont {S.}~\bibnamefont {Raffelberg}}, \bibinfo {author} {\bibfnamefont {F.}~\bibnamefont {Cella~Zanacchi}}, \bibinfo {author} {\bibfnamefont {P.}~\bibnamefont {Bianchini}}, \bibinfo {author} {\bibfnamefont {A.}~\bibnamefont {Diaspro}}, \bibinfo {author} {\bibfnamefont {C.}~\bibnamefont {Mandalari}}, \bibinfo {author} {\bibfnamefont {S.}~\bibnamefont {Abbruzzetti}},\ and\ \bibinfo {author} {\bibfnamefont {C.}~\bibnamefont {Viappiani}},\ }\bibfield  {title} {\bibinfo {title} {A photochromic bacterial photoreceptor with potential for super-resolution microscopy},\ }\href@noop {} {\bibfield  {journal} {\bibinfo  {journal} {Photochemical \& Photobiological Sciences}\ }\textbf {\bibinfo {volume} {12}},\ \bibinfo {pages} {231} (\bibinfo {year} {2013})}\BibitemShut {NoStop}%
\bibitem [{\citenamefont {Cai}\ \emph {et~al.}(2023)\citenamefont {Cai}, \citenamefont {Ao}, \citenamefont {Tian}, \citenamefont {Wu}, \citenamefont {Liu}, \citenamefont {Tchieu}, \citenamefont {Gu}, \citenamefont {Mackie},\ and\ \citenamefont {Guo}}]{Cai2023}%
  \BibitemOpen
  \bibfield  {author} {\bibinfo {author} {\bibfnamefont {H.}~\bibnamefont {Cai}}, \bibinfo {author} {\bibfnamefont {Z.}~\bibnamefont {Ao}}, \bibinfo {author} {\bibfnamefont {C.}~\bibnamefont {Tian}}, \bibinfo {author} {\bibfnamefont {Z.}~\bibnamefont {Wu}}, \bibinfo {author} {\bibfnamefont {H.}~\bibnamefont {Liu}}, \bibinfo {author} {\bibfnamefont {J.}~\bibnamefont {Tchieu}}, \bibinfo {author} {\bibfnamefont {M.}~\bibnamefont {Gu}}, \bibinfo {author} {\bibfnamefont {K.}~\bibnamefont {Mackie}},\ and\ \bibinfo {author} {\bibfnamefont {F.}~\bibnamefont {Guo}},\ }\bibfield  {title} {\bibinfo {title} {Brain organoid reservoir computing for artificial intelligence},\ }\href@noop {} {\bibfield  {journal} {\bibinfo  {journal} {Nature Electronics}\ }\textbf {\bibinfo {volume} {6}},\ \bibinfo {pages} {1032} (\bibinfo {year} {2023})}\BibitemShut {NoStop}%
\bibitem [{\citenamefont {Yee}\ \emph {et~al.}(2015)\citenamefont {Yee}, \citenamefont {Diensthuber}, \citenamefont {Vaidya}, \citenamefont {Borbat}, \citenamefont {Engelhard}, \citenamefont {Freed}, \citenamefont {Bittl}, \citenamefont {Möglich},\ and\ \citenamefont {Crane}}]{Yee2015}%
  \BibitemOpen
  \bibfield  {author} {\bibinfo {author} {\bibfnamefont {E.~F.}\ \bibnamefont {Yee}}, \bibinfo {author} {\bibfnamefont {R.~P.}\ \bibnamefont {Diensthuber}}, \bibinfo {author} {\bibfnamefont {A.~T.}\ \bibnamefont {Vaidya}}, \bibinfo {author} {\bibfnamefont {P.~P.}\ \bibnamefont {Borbat}}, \bibinfo {author} {\bibfnamefont {C.}~\bibnamefont {Engelhard}}, \bibinfo {author} {\bibfnamefont {J.~H.}\ \bibnamefont {Freed}}, \bibinfo {author} {\bibfnamefont {R.}~\bibnamefont {Bittl}}, \bibinfo {author} {\bibfnamefont {A.}~\bibnamefont {Möglich}},\ and\ \bibinfo {author} {\bibfnamefont {B.~R.}\ \bibnamefont {Crane}},\ }\bibfield  {title} {\bibinfo {title} {Signal transduction in light–oxygen–voltage receptors lacking the adduct-forming cysteine residue},\ }\href {https://doi.org/https://doi.org/10.1038/ncomms10079} {\bibfield  {journal} {\bibinfo  {journal} {Nature Communication}\ }\textbf {\bibinfo {volume} {6}},\ \bibinfo {pages} {10079} (\bibinfo {year} {2015})}\BibitemShut {NoStop}%
\bibitem [{\citenamefont {Sridharan}\ \emph {et~al.}(2026)\citenamefont {Sridharan}, \citenamefont {Ross},\ and\ \citenamefont {Lodesani}}]{Sridharan2026}%
  \BibitemOpen
  \bibfield  {author} {\bibinfo {author} {\bibfnamefont {V.}~\bibnamefont {Sridharan}}, \bibinfo {author} {\bibfnamefont {B.~L.}\ \bibnamefont {Ross}},\ and\ \bibinfo {author} {\bibfnamefont {A.}~\bibnamefont {Lodesani}},\ }\bibfield  {title} {\bibinfo {title} {Molecular crowding differentially regulates magnetic field-dependent fluorescence, recovery kinetics, and photostability of the magnetosensitive protein maglov2},\ }\bibfield  {journal} {\bibinfo  {journal} {bioRxiv}\ }\href {https://doi.org/10.64898/2026.10.30.762980} {10.64898/2026.10.30.762980} (\bibinfo {year} {2026})\BibitemShut {NoStop}%
\bibitem [{\citenamefont {Savitsky}\ \emph {et~al.}(2023)\citenamefont {Savitsky}, \citenamefont {Zhang},\ and\ \citenamefont {Suter}}]{savitsky2023}%
  \BibitemOpen
  \bibfield  {author} {\bibinfo {author} {\bibfnamefont {A.}~\bibnamefont {Savitsky}}, \bibinfo {author} {\bibfnamefont {J.}~\bibnamefont {Zhang}},\ and\ \bibinfo {author} {\bibfnamefont {D.}~\bibnamefont {Suter}},\ }\bibfield  {title} {\bibinfo {title} {Variable bandwidth, high efficiency microwave resonator for control of spin-qubits in nitrogen-vacancy centers},\ }\href@noop {} {\bibfield  {journal} {\bibinfo  {journal} {Review of Scientific Instruments}\ }\textbf {\bibinfo {volume} {94}} (\bibinfo {year} {2023})}\BibitemShut {NoStop}%
\bibitem [{\citenamefont {Wedge}\ \emph {et~al.}(2013)\citenamefont {Wedge}, \citenamefont {Lau}, \citenamefont {Ferguson}, \citenamefont {Norman}, \citenamefont {Hore},\ and\ \citenamefont {Timmel}}]{Wedge2013}%
  \BibitemOpen
  \bibfield  {author} {\bibinfo {author} {\bibfnamefont {C.~J.}\ \bibnamefont {Wedge}}, \bibinfo {author} {\bibfnamefont {J.~C.}\ \bibnamefont {Lau}}, \bibinfo {author} {\bibfnamefont {K.-A.}\ \bibnamefont {Ferguson}}, \bibinfo {author} {\bibfnamefont {S.~A.}\ \bibnamefont {Norman}}, \bibinfo {author} {\bibfnamefont {P.}~\bibnamefont {Hore}},\ and\ \bibinfo {author} {\bibfnamefont {C.~R.}\ \bibnamefont {Timmel}},\ }\bibfield  {title} {\bibinfo {title} {Spin-locking in low-frequency reaction yield detected magnetic resonance},\ }\href@noop {} {\bibfield  {journal} {\bibinfo  {journal} {Physical Chemistry Chemical Physics}\ }\textbf {\bibinfo {volume} {15}},\ \bibinfo {pages} {16043} (\bibinfo {year} {2013})}\BibitemShut {NoStop}%
\bibitem [{\citenamefont {Yago}(2024)}]{Yago2024}%
  \BibitemOpen
  \bibfield  {author} {\bibinfo {author} {\bibfnamefont {T.}~\bibnamefont {Yago}},\ }\bibfield  {title} {\bibinfo {title} {Analytical model for spin dynamics in radical pairs under the spin-locking condition},\ }\href@noop {} {\bibfield  {journal} {\bibinfo  {journal} {The Journal of Chemical Physics}\ }\textbf {\bibinfo {volume} {160}} (\bibinfo {year} {2024})}\BibitemShut {NoStop}%
\bibitem [{\citenamefont {Araki}\ \emph {et~al.}(2000)\citenamefont {Araki}, \citenamefont {Maeda},\ and\ \citenamefont {Murai}}]{Araki2000}%
  \BibitemOpen
  \bibfield  {author} {\bibinfo {author} {\bibfnamefont {Y.}~\bibnamefont {Araki}}, \bibinfo {author} {\bibfnamefont {K.}~\bibnamefont {Maeda}},\ and\ \bibinfo {author} {\bibfnamefont {H.}~\bibnamefont {Murai}},\ }\bibfield  {title} {\bibinfo {title} {Observation of two-spin controlling of a radical pair by pulsed irradiation of microwave monitored by absorption detected magnetic resonance},\ }\href@noop {} {\bibfield  {journal} {\bibinfo  {journal} {Chemical Physics Letters}\ }\textbf {\bibinfo {volume} {332}},\ \bibinfo {pages} {515} (\bibinfo {year} {2000})}\BibitemShut {NoStop}%
\bibitem [{\citenamefont {Lee}\ \emph {et~al.}(2011)\citenamefont {Lee}, \citenamefont {Paik}, \citenamefont {McCamey}, \citenamefont {Yu}, \citenamefont {Burn}, \citenamefont {Lupton},\ and\ \citenamefont {Boehme}}]{Lee2011}%
  \BibitemOpen
  \bibfield  {author} {\bibinfo {author} {\bibfnamefont {S.-Y.}\ \bibnamefont {Lee}}, \bibinfo {author} {\bibfnamefont {S.-Y.}\ \bibnamefont {Paik}}, \bibinfo {author} {\bibfnamefont {D.~R.}\ \bibnamefont {McCamey}}, \bibinfo {author} {\bibfnamefont {J.}~\bibnamefont {Yu}}, \bibinfo {author} {\bibfnamefont {P.~L.}\ \bibnamefont {Burn}}, \bibinfo {author} {\bibfnamefont {J.~M.}\ \bibnamefont {Lupton}},\ and\ \bibinfo {author} {\bibfnamefont {C.}~\bibnamefont {Boehme}},\ }\bibfield  {title} {\bibinfo {title} {Tuning hyperfine fields in conjugated polymers for coherent organic spintronics},\ }\href@noop {} {\bibfield  {journal} {\bibinfo  {journal} {Journal of the American Chemical Society}\ }\textbf {\bibinfo {volume} {133}},\ \bibinfo {pages} {2019} (\bibinfo {year} {2011})}\BibitemShut {NoStop}%
\bibitem [{\citenamefont {McCamey}\ \emph {et~al.}(2010)\citenamefont {McCamey}, \citenamefont {van Schooten}, \citenamefont {Baker}, \citenamefont {Lee}, \citenamefont {Paik}, \citenamefont {Lupton},\ and\ \citenamefont {Boehme}}]{McCamey2010}%
  \BibitemOpen
  \bibfield  {author} {\bibinfo {author} {\bibfnamefont {D.~R.}\ \bibnamefont {McCamey}}, \bibinfo {author} {\bibfnamefont {K.~J.}\ \bibnamefont {van Schooten}}, \bibinfo {author} {\bibfnamefont {W.~J.}\ \bibnamefont {Baker}}, \bibinfo {author} {\bibfnamefont {S.-Y.}\ \bibnamefont {Lee}}, \bibinfo {author} {\bibfnamefont {S.-Y.}\ \bibnamefont {Paik}}, \bibinfo {author} {\bibfnamefont {J.~M.}\ \bibnamefont {Lupton}},\ and\ \bibinfo {author} {\bibfnamefont {C.}~\bibnamefont {Boehme}},\ }\bibfield  {title} {\bibinfo {title} {Hyperfine-field-mediated spin beating in electrostatically bound charge carrier pairs},\ }\href {https://doi.org/10.1103/PhysRevLett.104.017601} {\bibfield  {journal} {\bibinfo  {journal} {Phys. Rev. Lett.}\ }\textbf {\bibinfo {volume} {104}},\ \bibinfo {pages} {017601} (\bibinfo {year} {2010})}\BibitemShut {NoStop}%
\bibitem [{\citenamefont {Scholten}\ \emph {et~al.}(2024)\citenamefont {Scholten}, \citenamefont {Singh}, \citenamefont {Healey}, \citenamefont {Robertson}, \citenamefont {Haim}, \citenamefont {Tan}, \citenamefont {Broadway}, \citenamefont {Wang}, \citenamefont {Abe}, \citenamefont {Ohshima} \emph {et~al.}}]{Scholten2024}%
  \BibitemOpen
  \bibfield  {author} {\bibinfo {author} {\bibfnamefont {S.~C.}\ \bibnamefont {Scholten}}, \bibinfo {author} {\bibfnamefont {P.}~\bibnamefont {Singh}}, \bibinfo {author} {\bibfnamefont {A.~J.}\ \bibnamefont {Healey}}, \bibinfo {author} {\bibfnamefont {I.~O.}\ \bibnamefont {Robertson}}, \bibinfo {author} {\bibfnamefont {G.}~\bibnamefont {Haim}}, \bibinfo {author} {\bibfnamefont {C.}~\bibnamefont {Tan}}, \bibinfo {author} {\bibfnamefont {D.~A.}\ \bibnamefont {Broadway}}, \bibinfo {author} {\bibfnamefont {L.}~\bibnamefont {Wang}}, \bibinfo {author} {\bibfnamefont {H.}~\bibnamefont {Abe}}, \bibinfo {author} {\bibfnamefont {T.}~\bibnamefont {Ohshima}}, \emph {et~al.},\ }\bibfield  {title} {\bibinfo {title} {Multi-species optically addressable spin defects in a van der waals material},\ }\href@noop {} {\bibfield  {journal} {\bibinfo  {journal} {Nature Communications}\ }\textbf {\bibinfo {volume} {15}},\ \bibinfo {pages} {6727} (\bibinfo {year} {2024})}\BibitemShut {NoStop}%
\bibitem [{\citenamefont {Robertson}\ \emph {et~al.}(2025)\citenamefont {Robertson}, \citenamefont {Whitefield}, \citenamefont {Scholten}, \citenamefont {Singh}, \citenamefont {Healey}, \citenamefont {Reineck}, \citenamefont {Kianinia}, \citenamefont {Barcza}, \citenamefont {Iv{\'a}dy}, \citenamefont {Broadway} \emph {et~al.}}]{Robertson2025}%
  \BibitemOpen
  \bibfield  {author} {\bibinfo {author} {\bibfnamefont {I.~O.}\ \bibnamefont {Robertson}}, \bibinfo {author} {\bibfnamefont {B.}~\bibnamefont {Whitefield}}, \bibinfo {author} {\bibfnamefont {S.~C.}\ \bibnamefont {Scholten}}, \bibinfo {author} {\bibfnamefont {P.}~\bibnamefont {Singh}}, \bibinfo {author} {\bibfnamefont {A.~J.}\ \bibnamefont {Healey}}, \bibinfo {author} {\bibfnamefont {P.}~\bibnamefont {Reineck}}, \bibinfo {author} {\bibfnamefont {M.}~\bibnamefont {Kianinia}}, \bibinfo {author} {\bibfnamefont {G.}~\bibnamefont {Barcza}}, \bibinfo {author} {\bibfnamefont {V.}~\bibnamefont {Iv{\'a}dy}}, \bibinfo {author} {\bibfnamefont {D.~A.}\ \bibnamefont {Broadway}}, \emph {et~al.},\ }\bibfield  {title} {\bibinfo {title} {A charge transfer mechanism for optically addressable solid-state spin pairs},\ }\href@noop {} {\bibfield  {journal} {\bibinfo  {journal} {Nature Physics}\ }\textbf {\bibinfo {volume} {21}},\ \bibinfo {pages} {1981} (\bibinfo {year} {2025})}\BibitemShut {NoStop}%
\bibitem [{\citenamefont {Rizzato}\ \emph {et~al.}(2025)\citenamefont {Rizzato}, \citenamefont {Hidalgo}, \citenamefont {Nie}, \citenamefont {Blundo}, \citenamefont {von Grafenstein}, \citenamefont {Finley},\ and\ \citenamefont {Bucher}}]{Rizzato2025}%
  \BibitemOpen
  \bibfield  {author} {\bibinfo {author} {\bibfnamefont {R.}~\bibnamefont {Rizzato}}, \bibinfo {author} {\bibfnamefont {A.~A.}\ \bibnamefont {Hidalgo}}, \bibinfo {author} {\bibfnamefont {L.}~\bibnamefont {Nie}}, \bibinfo {author} {\bibfnamefont {E.}~\bibnamefont {Blundo}}, \bibinfo {author} {\bibfnamefont {N.~R.}\ \bibnamefont {von Grafenstein}}, \bibinfo {author} {\bibfnamefont {J.~J.}\ \bibnamefont {Finley}},\ and\ \bibinfo {author} {\bibfnamefont {D.~B.}\ \bibnamefont {Bucher}},\ }\bibfield  {title} {\bibinfo {title} {Quantum sensing with spin defects in boron nitride nanotubes},\ }\href@noop {} {\bibfield  {journal} {\bibinfo  {journal} {Nature Communications}\ }\textbf {\bibinfo {volume} {16}},\ \bibinfo {pages} {11333} (\bibinfo {year} {2025})}\BibitemShut {NoStop}%
\bibitem [{\citenamefont {Zopes}\ \emph {et~al.}(2017)\citenamefont {Zopes}, \citenamefont {Sasaki}, \citenamefont {Cujia}, \citenamefont {Boss}, \citenamefont {Chang}, \citenamefont {Segawa}, \citenamefont {Itoh},\ and\ \citenamefont {Degen}}]{Zopes2017}%
  \BibitemOpen
  \bibfield  {author} {\bibinfo {author} {\bibfnamefont {J.}~\bibnamefont {Zopes}}, \bibinfo {author} {\bibfnamefont {K.}~\bibnamefont {Sasaki}}, \bibinfo {author} {\bibfnamefont {K.}~\bibnamefont {Cujia}}, \bibinfo {author} {\bibfnamefont {J.~M.}\ \bibnamefont {Boss}}, \bibinfo {author} {\bibfnamefont {K.}~\bibnamefont {Chang}}, \bibinfo {author} {\bibfnamefont {T.~F.}\ \bibnamefont {Segawa}}, \bibinfo {author} {\bibfnamefont {K.~M.}\ \bibnamefont {Itoh}},\ and\ \bibinfo {author} {\bibfnamefont {C.~L.}\ \bibnamefont {Degen}},\ }\bibfield  {title} {\bibinfo {title} {High-resolution quantum sensing with shaped control pulses},\ }\href@noop {} {\bibfield  {journal} {\bibinfo  {journal} {Physical review letters}\ }\textbf {\bibinfo {volume} {119}},\ \bibinfo {pages} {260501} (\bibinfo {year} {2017})}\BibitemShut {NoStop}%
\bibitem [{\citenamefont {Nguyen}\ \emph {et~al.}(2023)\citenamefont {Nguyen}, \citenamefont {Spinnler}, \citenamefont {Hogg}, \citenamefont {Zhai}, \citenamefont {Javadi}, \citenamefont {Schrader}, \citenamefont {Erbe}, \citenamefont {Wyss}, \citenamefont {Ritzmann}, \citenamefont {Babin} \emph {et~al.}}]{Nguyen2023}%
  \BibitemOpen
  \bibfield  {author} {\bibinfo {author} {\bibfnamefont {G.~N.}\ \bibnamefont {Nguyen}}, \bibinfo {author} {\bibfnamefont {C.}~\bibnamefont {Spinnler}}, \bibinfo {author} {\bibfnamefont {M.~R.}\ \bibnamefont {Hogg}}, \bibinfo {author} {\bibfnamefont {L.}~\bibnamefont {Zhai}}, \bibinfo {author} {\bibfnamefont {A.}~\bibnamefont {Javadi}}, \bibinfo {author} {\bibfnamefont {C.~A.}\ \bibnamefont {Schrader}}, \bibinfo {author} {\bibfnamefont {M.}~\bibnamefont {Erbe}}, \bibinfo {author} {\bibfnamefont {M.}~\bibnamefont {Wyss}}, \bibinfo {author} {\bibfnamefont {J.}~\bibnamefont {Ritzmann}}, \bibinfo {author} {\bibfnamefont {H.-G.}\ \bibnamefont {Babin}}, \emph {et~al.},\ }\bibfield  {title} {\bibinfo {title} {Enhanced electron-spin coherence in a gaas quantum emitter},\ }\href@noop {} {\bibfield  {journal} {\bibinfo  {journal} {Physical Review Letters}\ }\textbf {\bibinfo {volume} {131}},\ \bibinfo {pages} {210805} (\bibinfo {year} {2023})}\BibitemShut {NoStop}%
\bibitem [{\citenamefont {Li}\ \emph {et~al.}(2026)\citenamefont {Li}, \citenamefont {Shi}, \citenamefont {Xiao}, \citenamefont {Xu}, \citenamefont {Zhang}, \citenamefont {Liang}, \citenamefont {Wu}, \citenamefont {Li},\ and\ \citenamefont {Wang}}]{Li2026}%
  \BibitemOpen
  \bibfield  {author} {\bibinfo {author} {\bibfnamefont {S.}~\bibnamefont {Li}}, \bibinfo {author} {\bibfnamefont {Y.}~\bibnamefont {Shi}}, \bibinfo {author} {\bibfnamefont {Y.}~\bibnamefont {Xiao}}, \bibinfo {author} {\bibfnamefont {H.}~\bibnamefont {Xu}}, \bibinfo {author} {\bibfnamefont {S.}~\bibnamefont {Zhang}}, \bibinfo {author} {\bibfnamefont {A.}~\bibnamefont {Liang}}, \bibinfo {author} {\bibfnamefont {Y.}~\bibnamefont {Wu}}, \bibinfo {author} {\bibfnamefont {X.}~\bibnamefont {Li}},\ and\ \bibinfo {author} {\bibfnamefont {G.}~\bibnamefont {Wang}},\ }\bibfield  {title} {\bibinfo {title} {Spin interferometry generated by cavity memory},\ }\href@noop {} {\bibfield  {journal} {\bibinfo  {journal} {arXiv preprint arXiv:2611.18215}\ } (\bibinfo {year} {2026})}\BibitemShut {NoStop}%
\bibitem [{\citenamefont {Vitanov}\ \emph {et~al.}(2015)\citenamefont {Vitanov}, \citenamefont {Gloger}, \citenamefont {Kaufmann}, \citenamefont {Kaufmann}, \citenamefont {Collath}, \citenamefont {Tanveer~Baig}, \citenamefont {Johanning},\ and\ \citenamefont {Wunderlich}}]{Vitanov2015}%
  \BibitemOpen
  \bibfield  {author} {\bibinfo {author} {\bibfnamefont {N.~V.}\ \bibnamefont {Vitanov}}, \bibinfo {author} {\bibfnamefont {T.~F.}\ \bibnamefont {Gloger}}, \bibinfo {author} {\bibfnamefont {P.}~\bibnamefont {Kaufmann}}, \bibinfo {author} {\bibfnamefont {D.}~\bibnamefont {Kaufmann}}, \bibinfo {author} {\bibfnamefont {T.}~\bibnamefont {Collath}}, \bibinfo {author} {\bibfnamefont {M.}~\bibnamefont {Tanveer~Baig}}, \bibinfo {author} {\bibfnamefont {M.}~\bibnamefont {Johanning}},\ and\ \bibinfo {author} {\bibfnamefont {C.}~\bibnamefont {Wunderlich}},\ }\bibfield  {title} {\bibinfo {title} {Fault-tolerant hahn-ramsey interferometry with pulse sequences of alternating detuning},\ }\href {https://doi.org/10.1103/PhysRevA.91.033406} {\bibfield  {journal} {\bibinfo  {journal} {Phys. Rev. A}\ }\textbf {\bibinfo {volume} {91}},\ \bibinfo {pages} {033406} (\bibinfo {year} {2015})}\BibitemShut {NoStop}%
\bibitem [{\citenamefont {Loretz}\ \emph {et~al.}(2013)\citenamefont {Loretz}, \citenamefont {Rosskopf},\ and\ \citenamefont {Degen}}]{Loretz2013}%
  \BibitemOpen
  \bibfield  {author} {\bibinfo {author} {\bibfnamefont {M.}~\bibnamefont {Loretz}}, \bibinfo {author} {\bibfnamefont {T.}~\bibnamefont {Rosskopf}},\ and\ \bibinfo {author} {\bibfnamefont {C.~L.}\ \bibnamefont {Degen}},\ }\bibfield  {title} {\bibinfo {title} {Radio-frequency magnetometry using a single electron spin},\ }\href@noop {} {\bibfield  {journal} {\bibinfo  {journal} {Physical review letters}\ }\textbf {\bibinfo {volume} {110}},\ \bibinfo {pages} {017602} (\bibinfo {year} {2013})}\BibitemShut {NoStop}%
\bibitem [{\citenamefont {Rizzato}\ \emph {et~al.}(2022)\citenamefont {Rizzato}, \citenamefont {Bruckmaier}, \citenamefont {Liu}, \citenamefont {Glaser},\ and\ \citenamefont {Bucher}}]{Rizzato2022}%
  \BibitemOpen
  \bibfield  {author} {\bibinfo {author} {\bibfnamefont {R.}~\bibnamefont {Rizzato}}, \bibinfo {author} {\bibfnamefont {F.}~\bibnamefont {Bruckmaier}}, \bibinfo {author} {\bibfnamefont {K.}~\bibnamefont {Liu}}, \bibinfo {author} {\bibfnamefont {S.}~\bibnamefont {Glaser}},\ and\ \bibinfo {author} {\bibfnamefont {D.}~\bibnamefont {Bucher}},\ }\bibfield  {title} {\bibinfo {title} {Polarization transfer from optically pumped ensembles of n-v centers to multinuclear spin baths},\ }\href@noop {} {\bibfield  {journal} {\bibinfo  {journal} {Physical Review Applied}\ }\textbf {\bibinfo {volume} {17}},\ \bibinfo {pages} {024067} (\bibinfo {year} {2022})}\BibitemShut {NoStop}%
\bibitem [{\citenamefont {Boehme}\ and\ \citenamefont {Lips}(2003)}]{Boehme2003}%
  \BibitemOpen
  \bibfield  {author} {\bibinfo {author} {\bibfnamefont {C.}~\bibnamefont {Boehme}}\ and\ \bibinfo {author} {\bibfnamefont {K.}~\bibnamefont {Lips}},\ }\bibfield  {title} {\bibinfo {title} {Theory of time-domain measurement of spin-dependent recombination with pulsed electrically detected magnetic resonance},\ }\href {https://doi.org/10.1103/PhysRevB.68.245105} {\bibfield  {journal} {\bibinfo  {journal} {Phys. Rev. B}\ }\textbf {\bibinfo {volume} {68}},\ \bibinfo {pages} {245105} (\bibinfo {year} {2003})}\BibitemShut {NoStop}%
\bibitem [{\citenamefont {Aiello}\ \emph {et~al.}(2026)\citenamefont {Aiello}, \citenamefont {Ross}, \citenamefont {Lodesani},\ and\ \citenamefont {Sosa}}]{Aiello2026}%
  \BibitemOpen
  \bibfield  {author} {\bibinfo {author} {\bibfnamefont {C.~D.}\ \bibnamefont {Aiello}}, \bibinfo {author} {\bibfnamefont {B.~L.}\ \bibnamefont {Ross}}, \bibinfo {author} {\bibfnamefont {A.}~\bibnamefont {Lodesani}},\ and\ \bibinfo {author} {\bibfnamefont {M.~L.}\ \bibnamefont {Sosa}},\ }\bibfield  {title} {\bibinfo {title} {A physicist-friendly primer on the hamiltonian for quantum sensing in proteins: analytical expressions and insights for a toy model of the radical-pair mechanism},\ }\href@noop {} {\bibfield  {journal} {\bibinfo  {journal} {arXiv preprint arXiv:2604.18608}\ } (\bibinfo {year} {2026})}\BibitemShut {NoStop}%
\bibitem [{\citenamefont {Ross}\ \emph {et~al.}(2026)\citenamefont {Ross}, \citenamefont {Lodesani},\ and\ \citenamefont {Aiello}}]{Ross2026}%
  \BibitemOpen
  \bibfield  {author} {\bibinfo {author} {\bibfnamefont {B.~L.}\ \bibnamefont {Ross}}, \bibinfo {author} {\bibfnamefont {A.}~\bibnamefont {Lodesani}},\ and\ \bibinfo {author} {\bibfnamefont {C.~D.}\ \bibnamefont {Aiello}},\ }\bibfield  {title} {\bibinfo {title} {Measuring magnetic field effects in fluorescent flavoproteins via spin-dependent fluorescence intensity requires photoexcitation to be faster than spin-independent ground state recovery},\ }\bibfield  {journal} {\bibinfo  {journal} {bioRxiv}\ }\href {https://doi.org/10.64898/2026.07.08.737352} {10.64898/2026.07.08.737352} (\bibinfo {year} {2026})\BibitemShut {NoStop}%
\bibitem [{\citenamefont {Tetienne}\ \emph {et~al.}(2012)\citenamefont {Tetienne}, \citenamefont {Rondin}, \citenamefont {Spinicelli}, \citenamefont {Chipaux}, \citenamefont {Debuisschert}, \citenamefont {Roch},\ and\ \citenamefont {Jacques}}]{Tetienne2012}%
  \BibitemOpen
  \bibfield  {author} {\bibinfo {author} {\bibfnamefont {J.~P.}\ \bibnamefont {Tetienne}}, \bibinfo {author} {\bibfnamefont {L.}~\bibnamefont {Rondin}}, \bibinfo {author} {\bibfnamefont {P.}~\bibnamefont {Spinicelli}}, \bibinfo {author} {\bibfnamefont {M.}~\bibnamefont {Chipaux}}, \bibinfo {author} {\bibfnamefont {T.}~\bibnamefont {Debuisschert}}, \bibinfo {author} {\bibfnamefont {J.-F.}\ \bibnamefont {Roch}},\ and\ \bibinfo {author} {\bibfnamefont {V.}~\bibnamefont {Jacques}},\ }\bibfield  {title} {\bibinfo {title} {Magnetic-field-dependent photodynamics of single nv defects in diamond: an application to qualitative all-optical magnetic imaging},\ }\href@noop {} {\bibfield  {journal} {\bibinfo  {journal} {New Journal of Physics}\ }\textbf {\bibinfo {volume} {14}},\ \bibinfo {pages} {103033} (\bibinfo {year} {2012})}\BibitemShut {NoStop}%
\bibitem [{\citenamefont {Weber}\ \emph {et~al.}(2010)\citenamefont {Weber}, \citenamefont {Biskup}, \citenamefont {Okafuji}, \citenamefont {Marino}, \citenamefont {Berthold}, \citenamefont {Link}, \citenamefont {Hitomi}, \citenamefont {Getzoff}, \citenamefont {Schleicher},\ and\ \citenamefont {Norris~Jr}}]{Weber2010}%
  \BibitemOpen
  \bibfield  {author} {\bibinfo {author} {\bibfnamefont {S.}~\bibnamefont {Weber}}, \bibinfo {author} {\bibfnamefont {T.}~\bibnamefont {Biskup}}, \bibinfo {author} {\bibfnamefont {A.}~\bibnamefont {Okafuji}}, \bibinfo {author} {\bibfnamefont {A.~R.}\ \bibnamefont {Marino}}, \bibinfo {author} {\bibfnamefont {T.}~\bibnamefont {Berthold}}, \bibinfo {author} {\bibfnamefont {G.}~\bibnamefont {Link}}, \bibinfo {author} {\bibfnamefont {K.}~\bibnamefont {Hitomi}}, \bibinfo {author} {\bibfnamefont {E.~D.}\ \bibnamefont {Getzoff}}, \bibinfo {author} {\bibfnamefont {E.}~\bibnamefont {Schleicher}},\ and\ \bibinfo {author} {\bibfnamefont {J.~R.}\ \bibnamefont {Norris~Jr}},\ }\bibfield  {title} {\bibinfo {title} {Origin of light-induced spin-correlated radical pairs in cryptochrome},\ }\href@noop {} {\bibfield  {journal} {\bibinfo  {journal} {The Journal of Physical Chemistry B}\ }\textbf {\bibinfo {volume} {114}},\ \bibinfo {pages} {14745} (\bibinfo {year} {2010})}\BibitemShut {NoStop}%
\bibitem [{\citenamefont {Hino}\ \emph {et~al.}(2026)\citenamefont {Hino}, \citenamefont {Frantzov}, \citenamefont {Kurashige},\ and\ \citenamefont {Antill}}]{Hino2026}%
  \BibitemOpen
  \bibfield  {author} {\bibinfo {author} {\bibfnamefont {K.}~\bibnamefont {Hino}}, \bibinfo {author} {\bibfnamefont {D.~S.}\ \bibnamefont {Frantzov}}, \bibinfo {author} {\bibfnamefont {Y.}~\bibnamefont {Kurashige}},\ and\ \bibinfo {author} {\bibfnamefont {L.~M.}\ \bibnamefont {Antill}},\ }\bibfield  {title} {\bibinfo {title} {Introduction to modeling radical pair quantum spin dynamics with tensor networks},\ }\href@noop {} {\bibfield  {journal} {\bibinfo  {journal} {The Journal of Chemical Physics}\ }\textbf {\bibinfo {volume} {164}} (\bibinfo {year} {2026})}\BibitemShut {NoStop}%
\bibitem [{\citenamefont {Eisenreich}\ \emph {et~al.}(2008)\citenamefont {Eisenreich}, \citenamefont {Joshi}, \citenamefont {Weber}, \citenamefont {Bacher},\ and\ \citenamefont {Fischer}}]{nas13cNMRsopwpp}%
  \BibitemOpen
  \bibfield  {author} {\bibinfo {author} {\bibfnamefont {W.}~\bibnamefont {Eisenreich}}, \bibinfo {author} {\bibfnamefont {M.}~\bibnamefont {Joshi}}, \bibinfo {author} {\bibfnamefont {S.}~\bibnamefont {Weber}}, \bibinfo {author} {\bibfnamefont {A.}~\bibnamefont {Bacher}},\ and\ \bibinfo {author} {\bibfnamefont {M.}~\bibnamefont {Fischer}},\ }\bibfield  {title} {\bibinfo {title} {Natural abundance solution $^{13}c$ nmr studies of a phototropin with photoinduced polarization},\ }\href {https://doi.org/10.1021/ja805856r} {\bibfield  {journal} {\bibinfo  {journal} {Journal of the American Chemical Society}\ }\textbf {\bibinfo {volume} {130}},\ \bibinfo {pages} {13544} (\bibinfo {year} {2008})}\BibitemShut {NoStop}%
\bibitem [{\citenamefont {Hayward}\ \emph {et~al.}(2024)\citenamefont {Hayward}, \citenamefont {Rai}, \citenamefont {Lazzari-Dean}, \citenamefont {Lefebvre}, \citenamefont {York},\ and\ \citenamefont {Ingaramo}}]{york2024maglov}%
  \BibitemOpen
  \bibfield  {author} {\bibinfo {author} {\bibfnamefont {R.~F.}\ \bibnamefont {Hayward}}, \bibinfo {author} {\bibfnamefont {A.}~\bibnamefont {Rai}}, \bibinfo {author} {\bibfnamefont {J.~R.}\ \bibnamefont {Lazzari-Dean}}, \bibinfo {author} {\bibfnamefont {A.~E.}\ \bibnamefont {Lefebvre}}, \bibinfo {author} {\bibfnamefont {A.~G.}\ \bibnamefont {York}},\ and\ \bibinfo {author} {\bibfnamefont {M.}~\bibnamefont {Ingaramo}},\ }\href {https://doi.org/10.5281/ZENODO.8137174} {\bibinfo {title} {Magnetic control of the brightness of fluorescent proteins}} (\bibinfo {year} {2024})\BibitemShut {NoStop}%
\bibitem [{\citenamefont {Jo}\ \emph {et~al.}(2008)\citenamefont {Jo}, \citenamefont {Kim}, \citenamefont {Iyer},\ and\ \citenamefont {Im}}]{jo2008charmmgui}%
  \BibitemOpen
  \bibfield  {author} {\bibinfo {author} {\bibfnamefont {S.}~\bibnamefont {Jo}}, \bibinfo {author} {\bibfnamefont {T.}~\bibnamefont {Kim}}, \bibinfo {author} {\bibfnamefont {V.~G.}\ \bibnamefont {Iyer}},\ and\ \bibinfo {author} {\bibfnamefont {W.}~\bibnamefont {Im}},\ }\bibfield  {title} {\bibinfo {title} {Charmm‐gui: A web‐based graphical user interface for charmm},\ }\href {https://doi.org/10.1002/jcc.20945} {\bibfield  {journal} {\bibinfo  {journal} {Journal of Computational Chemistry}\ }\textbf {\bibinfo {volume} {29}},\ \bibinfo {pages} {1859} (\bibinfo {year} {2008})}\BibitemShut {NoStop}%
\bibitem [{\citenamefont {Lee}\ \emph {et~al.}(2020)\citenamefont {Lee}, \citenamefont {Hitzenberger}, \citenamefont {Rieger}, \citenamefont {Kern}, \citenamefont {Zacharias},\ and\ \citenamefont {Im}}]{lee2020charmmgui}%
  \BibitemOpen
  \bibfield  {author} {\bibinfo {author} {\bibfnamefont {J.}~\bibnamefont {Lee}}, \bibinfo {author} {\bibfnamefont {M.}~\bibnamefont {Hitzenberger}}, \bibinfo {author} {\bibfnamefont {M.}~\bibnamefont {Rieger}}, \bibinfo {author} {\bibfnamefont {N.~R.}\ \bibnamefont {Kern}}, \bibinfo {author} {\bibfnamefont {M.}~\bibnamefont {Zacharias}},\ and\ \bibinfo {author} {\bibfnamefont {W.}~\bibnamefont {Im}},\ }\bibfield  {title} {\bibinfo {title} {Charmm-gui supports the amber force fields},\ }\href {https://doi.org/10.1063/5.0012280} {\bibfield  {journal} {\bibinfo  {journal} {The Journal of Chemical Physics}\ }\textbf {\bibinfo {volume} {153}},\ \bibinfo {pages} {035103} (\bibinfo {year} {2020})}\BibitemShut {NoStop}%
\bibitem [{\citenamefont {Huang}\ \emph {et~al.}(2016)\citenamefont {Huang}, \citenamefont {Rauscher}, \citenamefont {Nawrocki}, \citenamefont {Ran}, \citenamefont {Feig}, \citenamefont {de~Groot}, \citenamefont {Grubm\"{u}ller},\ and\ \citenamefont {MacKerell}}]{huang2016charmm36m}%
  \BibitemOpen
  \bibfield  {author} {\bibinfo {author} {\bibfnamefont {J.}~\bibnamefont {Huang}}, \bibinfo {author} {\bibfnamefont {S.}~\bibnamefont {Rauscher}}, \bibinfo {author} {\bibfnamefont {G.}~\bibnamefont {Nawrocki}}, \bibinfo {author} {\bibfnamefont {T.}~\bibnamefont {Ran}}, \bibinfo {author} {\bibfnamefont {M.}~\bibnamefont {Feig}}, \bibinfo {author} {\bibfnamefont {B.~L.}\ \bibnamefont {de~Groot}}, \bibinfo {author} {\bibfnamefont {H.}~\bibnamefont {Grubm\"{u}ller}},\ and\ \bibinfo {author} {\bibfnamefont {A.~D.}\ \bibnamefont {MacKerell}},\ }\bibfield  {title} {\bibinfo {title} {Charmm36m: an improved force field for folded and intrinsically disordered proteins},\ }\href {https://doi.org/10.1038/nmeth.4067} {\bibfield  {journal} {\bibinfo  {journal} {Nature Methods}\ }\textbf {\bibinfo {volume} {14}},\ \bibinfo {pages} {71} (\bibinfo {year} {2016})}\BibitemShut {NoStop}%
\bibitem [{\citenamefont {Jorgensen}\ \emph {et~al.}(1983)\citenamefont {Jorgensen}, \citenamefont {Chandrasekhar}, \citenamefont {Madura}, \citenamefont {Impey},\ and\ \citenamefont {Klein}}]{jorgensen1983comparison}%
  \BibitemOpen
  \bibfield  {author} {\bibinfo {author} {\bibfnamefont {W.~L.}\ \bibnamefont {Jorgensen}}, \bibinfo {author} {\bibfnamefont {J.}~\bibnamefont {Chandrasekhar}}, \bibinfo {author} {\bibfnamefont {J.~D.}\ \bibnamefont {Madura}}, \bibinfo {author} {\bibfnamefont {R.~W.}\ \bibnamefont {Impey}},\ and\ \bibinfo {author} {\bibfnamefont {M.~L.}\ \bibnamefont {Klein}},\ }\bibfield  {title} {\bibinfo {title} {Comparison of simple potential functions for simulating liquid water},\ }\href {https://doi.org/10.1063/1.445869} {\bibfield  {journal} {\bibinfo  {journal} {The Journal of Chemical Physics}\ }\textbf {\bibinfo {volume} {79}},\ \bibinfo {pages} {926} (\bibinfo {year} {1983})}\BibitemShut {NoStop}%
\bibitem [{\citenamefont {Aleksandrov}(2019)}]{aleksandrov2019molecular}%
  \BibitemOpen
  \bibfield  {author} {\bibinfo {author} {\bibfnamefont {A.}~\bibnamefont {Aleksandrov}},\ }\bibfield  {title} {\bibinfo {title} {A molecular mechanics model for flavins},\ }\href {https://doi.org/10.1002/jcc.26061} {\bibfield  {journal} {\bibinfo  {journal} {Journal of Computational Chemistry}\ }\textbf {\bibinfo {volume} {40}},\ \bibinfo {pages} {2834} (\bibinfo {year} {2019})}\BibitemShut {NoStop}%
\bibitem [{\citenamefont {Olsson}\ \emph {et~al.}(2011)\citenamefont {Olsson}, \citenamefont {S{\o}ndergaard}, \citenamefont {Rostkowski},\ and\ \citenamefont {Jensen}}]{olsson2011propka3}%
  \BibitemOpen
  \bibfield  {author} {\bibinfo {author} {\bibfnamefont {M.~H.~M.}\ \bibnamefont {Olsson}}, \bibinfo {author} {\bibfnamefont {C.~R.}\ \bibnamefont {S{\o}ndergaard}}, \bibinfo {author} {\bibfnamefont {M.}~\bibnamefont {Rostkowski}},\ and\ \bibinfo {author} {\bibfnamefont {J.~H.}\ \bibnamefont {Jensen}},\ }\bibfield  {title} {\bibinfo {title} {Propka3: Consistent treatment of internal and surface residues in empirical pk a predictions},\ }\href {https://doi.org/10.1021/ct100578z} {\bibfield  {journal} {\bibinfo  {journal} {Journal of Chemical Theory and Computation}\ }\textbf {\bibinfo {volume} {7}},\ \bibinfo {pages} {525} (\bibinfo {year} {2011})}\BibitemShut {NoStop}%
\bibitem [{\citenamefont {Case}\ \emph {et~al.}(2025)\citenamefont {Case}, \citenamefont {Cerutti}, \citenamefont {Cruzeiro}, \citenamefont {Darden}, \citenamefont {Duke}, \citenamefont {Ghazimirsaeed}, \citenamefont {Giamba\c{s}u}, \citenamefont {Giese}, \citenamefont {G\"{o}tz}, \citenamefont {Harris}, \citenamefont {Kasavajhala}, \citenamefont {Lee}, \citenamefont {Li}, \citenamefont {Lin}, \citenamefont {Liu}, \citenamefont {Miao}, \citenamefont {Salomon-Ferrrer}, \citenamefont {Shen}, \citenamefont {Snyder}, \citenamefont {Swails}, \citenamefont {Walker}, \citenamefont {Wang}, \citenamefont {Wu}, \citenamefont {Zeng}, \citenamefont {Cheatham}, \citenamefont {Roe}, \citenamefont {Roitberg}, \citenamefont {Simmerling}, \citenamefont {York}, \citenamefont {Nagan},\ and\ \citenamefont {Merz}}]{case2025recent}%
  \BibitemOpen
  \bibfield  {author} {\bibinfo {author} {\bibfnamefont {D.~A.}\ \bibnamefont {Case}}, \bibinfo {author} {\bibfnamefont {D.~S.}\ \bibnamefont {Cerutti}}, \bibinfo {author} {\bibfnamefont {V.~W.~D.}\ \bibnamefont {Cruzeiro}}, \bibinfo {author} {\bibfnamefont {T.~A.}\ \bibnamefont {Darden}}, \bibinfo {author} {\bibfnamefont {R.~E.}\ \bibnamefont {Duke}}, \bibinfo {author} {\bibfnamefont {M.}~\bibnamefont {Ghazimirsaeed}}, \bibinfo {author} {\bibfnamefont {G.~M.}\ \bibnamefont {Giamba\c{s}u}}, \bibinfo {author} {\bibfnamefont {T.~J.}\ \bibnamefont {Giese}}, \bibinfo {author} {\bibfnamefont {A.~W.}\ \bibnamefont {G\"{o}tz}}, \bibinfo {author} {\bibfnamefont {J.~A.}\ \bibnamefont {Harris}}, \bibinfo {author} {\bibfnamefont {K.}~\bibnamefont {Kasavajhala}}, \bibinfo {author} {\bibfnamefont {T.-S.}\ \bibnamefont {Lee}}, \bibinfo {author} {\bibfnamefont {Z.}~\bibnamefont {Li}}, \bibinfo {author} {\bibfnamefont {C.}~\bibnamefont {Lin}}, \bibinfo {author} {\bibfnamefont {J.}~\bibnamefont {Liu}}, \bibinfo {author}
  {\bibfnamefont {Y.}~\bibnamefont {Miao}}, \bibinfo {author} {\bibfnamefont {R.}~\bibnamefont {Salomon-Ferrrer}}, \bibinfo {author} {\bibfnamefont {J.}~\bibnamefont {Shen}}, \bibinfo {author} {\bibfnamefont {R.}~\bibnamefont {Snyder}}, \bibinfo {author} {\bibfnamefont {J.}~\bibnamefont {Swails}}, \bibinfo {author} {\bibfnamefont {R.~C.}\ \bibnamefont {Walker}}, \bibinfo {author} {\bibfnamefont {J.}~\bibnamefont {Wang}}, \bibinfo {author} {\bibfnamefont {X.}~\bibnamefont {Wu}}, \bibinfo {author} {\bibfnamefont {J.}~\bibnamefont {Zeng}}, \bibinfo {author} {\bibfnamefont {T.~E.}\ \bibnamefont {Cheatham}}, \bibinfo {author} {\bibfnamefont {D.~R.}\ \bibnamefont {Roe}}, \bibinfo {author} {\bibfnamefont {A.}~\bibnamefont {Roitberg}}, \bibinfo {author} {\bibfnamefont {C.}~\bibnamefont {Simmerling}}, \bibinfo {author} {\bibfnamefont {D.~M.}\ \bibnamefont {York}}, \bibinfo {author} {\bibfnamefont {M.~C.}\ \bibnamefont {Nagan}},\ and\ \bibinfo {author} {\bibfnamefont {K.~M.}\ \bibnamefont {Merz}},\ }\bibfield  {title}
  {\bibinfo {title} {Recent developments in amber biomolecular simulations},\ }\href {https://doi.org/10.1021/acs.jcim.5c01063} {\bibfield  {journal} {\bibinfo  {journal} {Journal of Chemical Information and Modeling}\ }\textbf {\bibinfo {volume} {65}},\ \bibinfo {pages} {7835} (\bibinfo {year} {2025})}\BibitemShut {NoStop}%
\bibitem [{\citenamefont {Loncharich}\ \emph {et~al.}(1992)\citenamefont {Loncharich}, \citenamefont {Brooks},\ and\ \citenamefont {Pastor}}]{loncharich1992langevin}%
  \BibitemOpen
  \bibfield  {author} {\bibinfo {author} {\bibfnamefont {R.~J.}\ \bibnamefont {Loncharich}}, \bibinfo {author} {\bibfnamefont {B.~R.}\ \bibnamefont {Brooks}},\ and\ \bibinfo {author} {\bibfnamefont {R.~W.}\ \bibnamefont {Pastor}},\ }\bibfield  {title} {\bibinfo {title} {Langevin dynamics of peptides: The frictional dependence of isomerization rates of n‐acetylalanyl‐n'‐methylamide},\ }\href {https://doi.org/10.1002/bip.360320508} {\bibfield  {journal} {\bibinfo  {journal} {Biopolymers}\ }\textbf {\bibinfo {volume} {32}},\ \bibinfo {pages} {523} (\bibinfo {year} {1992})}\BibitemShut {NoStop}%
\bibitem [{\citenamefont {{\AA}qvist}\ \emph {et~al.}(2004)\citenamefont {{\AA}qvist}, \citenamefont {Wennerstr\"{o}m}, \citenamefont {Nervall}, \citenamefont {Bjelic},\ and\ \citenamefont {Brandsdal}}]{aqvist2004molecular}%
  \BibitemOpen
  \bibfield  {author} {\bibinfo {author} {\bibfnamefont {J.}~\bibnamefont {{\AA}qvist}}, \bibinfo {author} {\bibfnamefont {P.}~\bibnamefont {Wennerstr\"{o}m}}, \bibinfo {author} {\bibfnamefont {M.}~\bibnamefont {Nervall}}, \bibinfo {author} {\bibfnamefont {S.}~\bibnamefont {Bjelic}},\ and\ \bibinfo {author} {\bibfnamefont {B.~O.}\ \bibnamefont {Brandsdal}},\ }\bibfield  {title} {\bibinfo {title} {Molecular dynamics simulations of water and biomolecules with a monte carlo constant pressure algorithm},\ }\href {https://doi.org/10.1016/j.cplett.2003.12.039} {\bibfield  {journal} {\bibinfo  {journal} {Chemical Physics Letters}\ }\textbf {\bibinfo {volume} {384}},\ \bibinfo {pages} {288} (\bibinfo {year} {2004})}\BibitemShut {NoStop}%
\bibitem [{\citenamefont {Ryckaert}\ \emph {et~al.}(1977)\citenamefont {Ryckaert}, \citenamefont {Ciccotti},\ and\ \citenamefont {Berendsen}}]{ryckaert1977numerical}%
  \BibitemOpen
  \bibfield  {author} {\bibinfo {author} {\bibfnamefont {J.-P.}\ \bibnamefont {Ryckaert}}, \bibinfo {author} {\bibfnamefont {G.}~\bibnamefont {Ciccotti}},\ and\ \bibinfo {author} {\bibfnamefont {H.~J.}\ \bibnamefont {Berendsen}},\ }\bibfield  {title} {\bibinfo {title} {Numerical integration of the cartesian equations of motion of a system with constraints: molecular dynamics of n-alkanes},\ }\href {https://doi.org/10.1016/0021-9991(77)90098-5} {\bibfield  {journal} {\bibinfo  {journal} {Journal of Computational Physics}\ }\textbf {\bibinfo {volume} {23}},\ \bibinfo {pages} {327} (\bibinfo {year} {1977})}\BibitemShut {NoStop}%
\bibitem [{\citenamefont {Teo}\ \emph {et~al.}(2020)\citenamefont {Teo}, \citenamefont {Du}, \citenamefont {Vera}, \citenamefont {Migliore},\ and\ \citenamefont {Beratan}}]{teo2020correlation}%
  \BibitemOpen
  \bibfield  {author} {\bibinfo {author} {\bibfnamefont {R.~D.}\ \bibnamefont {Teo}}, \bibinfo {author} {\bibfnamefont {X.}~\bibnamefont {Du}}, \bibinfo {author} {\bibfnamefont {H.~L.~T.}\ \bibnamefont {Vera}}, \bibinfo {author} {\bibfnamefont {A.}~\bibnamefont {Migliore}},\ and\ \bibinfo {author} {\bibfnamefont {D.~N.}\ \bibnamefont {Beratan}},\ }\bibfield  {title} {\bibinfo {title} {Correlation between charge transport and base excision repair in the muty–dna glycosylase},\ }\href {https://doi.org/10.1021/acs.jpcb.0c08598} {\bibfield  {journal} {\bibinfo  {journal} {The Journal of Physical Chemistry B}\ }\textbf {\bibinfo {volume} {125}},\ \bibinfo {pages} {17} (\bibinfo {year} {2020})}\BibitemShut {NoStop}%
\bibitem [{\citenamefont {Perdew}\ \emph {et~al.}(1996)\citenamefont {Perdew}, \citenamefont {Burke},\ and\ \citenamefont {Ernzerhof}}]{PBE}%
  \BibitemOpen
  \bibfield  {author} {\bibinfo {author} {\bibfnamefont {J.~P.}\ \bibnamefont {Perdew}}, \bibinfo {author} {\bibfnamefont {K.}~\bibnamefont {Burke}},\ and\ \bibinfo {author} {\bibfnamefont {M.}~\bibnamefont {Ernzerhof}},\ }\bibfield  {title} {\bibinfo {title} {Generalized gradient approximation made simple},\ }\href {https://doi.org/10.1103/physrevlett.77.3865} {\bibfield  {journal} {\bibinfo  {journal} {Phys. Rev. Lett.}\ }\textbf {\bibinfo {volume} {77}},\ \bibinfo {pages} {3865} (\bibinfo {year} {1996})}\BibitemShut {NoStop}%
\bibitem [{\citenamefont {Adamo}\ and\ \citenamefont {Barone}(1999)}]{pbe01}%
  \BibitemOpen
  \bibfield  {author} {\bibinfo {author} {\bibfnamefont {C.}~\bibnamefont {Adamo}}\ and\ \bibinfo {author} {\bibfnamefont {V.}~\bibnamefont {Barone}},\ }\bibfield  {title} {\bibinfo {title} {Toward reliable density functional methods without adjustable parameters: The {PBE}0 model},\ }\href {https://doi.org/10.1063/1.478522} {\bibfield  {journal} {\bibinfo  {journal} {J. Chem. Phys.}\ }\textbf {\bibinfo {volume} {110}},\ \bibinfo {pages} {6158} (\bibinfo {year} {1999})}\BibitemShut {NoStop}%
\bibitem [{\citenamefont {Ernzerhof}\ and\ \citenamefont {Scuseria}(1999)}]{pbe02}%
  \BibitemOpen
  \bibfield  {author} {\bibinfo {author} {\bibfnamefont {M.}~\bibnamefont {Ernzerhof}}\ and\ \bibinfo {author} {\bibfnamefont {G.~E.}\ \bibnamefont {Scuseria}},\ }\bibfield  {title} {\bibinfo {title} {Assessment of the perdew{\textendash}burke{\textendash}ernzerhof exchange-correlation functional},\ }\href {https://doi.org/10.1063/1.478401} {\bibfield  {journal} {\bibinfo  {journal} {J. Chem. Phys.}\ }\textbf {\bibinfo {volume} {110}},\ \bibinfo {pages} {5029} (\bibinfo {year} {1999})}\BibitemShut {NoStop}%
\bibitem [{\citenamefont {Grimme}\ \emph {et~al.}(2011)\citenamefont {Grimme}, \citenamefont {Ehrlich},\ and\ \citenamefont {Goerigk}}]{dspbj}%
  \BibitemOpen
  \bibfield  {author} {\bibinfo {author} {\bibfnamefont {S.}~\bibnamefont {Grimme}}, \bibinfo {author} {\bibfnamefont {S.}~\bibnamefont {Ehrlich}},\ and\ \bibinfo {author} {\bibfnamefont {L.}~\bibnamefont {Goerigk}},\ }\bibfield  {title} {\bibinfo {title} {Effect of the damping function in dispersion corrected density functional theory},\ }\href {https://doi.org/10.1002/jcc.21759} {\bibfield  {journal} {\bibinfo  {journal} {J. Comput. Chem.}\ }\textbf {\bibinfo {volume} {32}},\ \bibinfo {pages} {1456} (\bibinfo {year} {2011})}\BibitemShut {NoStop}%
\bibitem [{\citenamefont {Grimme}\ \emph {et~al.}(2010)\citenamefont {Grimme}, \citenamefont {Antony}, \citenamefont {Ehrlich},\ and\ \citenamefont {Krieg}}]{dspbj1}%
  \BibitemOpen
  \bibfield  {author} {\bibinfo {author} {\bibfnamefont {S.}~\bibnamefont {Grimme}}, \bibinfo {author} {\bibfnamefont {J.}~\bibnamefont {Antony}}, \bibinfo {author} {\bibfnamefont {S.}~\bibnamefont {Ehrlich}},\ and\ \bibinfo {author} {\bibfnamefont {H.}~\bibnamefont {Krieg}},\ }\bibfield  {title} {\bibinfo {title} {A consistent and accurate ab initio parametrization of density functional dispersion correction ({DFT}-d) for the 94 elements h-pu},\ }\href {https://doi.org/10.1063/1.3382344} {\bibfield  {journal} {\bibinfo  {journal} {J. Chem. Phys.}\ }\textbf {\bibinfo {volume} {132}},\ \bibinfo {pages} {154104} (\bibinfo {year} {2010})}\BibitemShut {NoStop}%
\bibitem [{\citenamefont {Schäfer}\ \emph {et~al.}(1992)\citenamefont {Schäfer}, \citenamefont {Horn},\ and\ \citenamefont {Ahlrichs}}]{SVP}%
  \BibitemOpen
  \bibfield  {author} {\bibinfo {author} {\bibfnamefont {A.}~\bibnamefont {Schäfer}}, \bibinfo {author} {\bibfnamefont {H.}~\bibnamefont {Horn}},\ and\ \bibinfo {author} {\bibfnamefont {R.}~\bibnamefont {Ahlrichs}},\ }\bibfield  {title} {\bibinfo {title} {Fully optimized contracted gaussian basis sets for atoms li to kr},\ }\href {https://doi.org/10.1063/1.463096} {\bibfield  {journal} {\bibinfo  {journal} {J Chem Phys}\ }\textbf {\bibinfo {volume} {97}},\ \bibinfo {pages} {2571} (\bibinfo {year} {1992})}\BibitemShut {NoStop}%
\bibitem [{\citenamefont {Zheng}\ \emph {et~al.}(2010)\citenamefont {Zheng}, \citenamefont {Xu},\ and\ \citenamefont {Truhlar}}]{ma}%
  \BibitemOpen
  \bibfield  {author} {\bibinfo {author} {\bibfnamefont {J.}~\bibnamefont {Zheng}}, \bibinfo {author} {\bibfnamefont {X.}~\bibnamefont {Xu}},\ and\ \bibinfo {author} {\bibfnamefont {D.~G.}\ \bibnamefont {Truhlar}},\ }\bibfield  {title} {\bibinfo {title} {Minimally augmented karlsruhe basis sets},\ }\href {https://doi.org/10.1007/s00214-010-0846-z} {\bibfield  {journal} {\bibinfo  {journal} {Theoretical Chemistry Accounts}\ }\textbf {\bibinfo {volume} {128}},\ \bibinfo {pages} {295} (\bibinfo {year} {2010})}\BibitemShut {NoStop}%
\end{thebibliography}
\end{document}